\pdfoutput=1
\documentclass[11pt]{amsart}
\usepackage[margin=1.15in]{geometry}
\usepackage{amsmath,amssymb,amsthm,mathtools}
\usepackage{graphicx,booktabs,array,enumitem,xcolor}
\usepackage{fancyvrb}
\usepackage{cite}
\usepackage[section]{placeins}
\usepackage[colorlinks=true,linkcolor=blue!50!black,citecolor=blue!50!black,urlcolor=blue!50!black]{hyperref}
\setlist{itemsep=1pt,topsep=3pt}

\newtheorem{theorem}{Theorem}[section]
\newtheorem{proposition}[theorem]{Proposition}
\newtheorem{corollary}[theorem]{Corollary}
\newtheorem{lemma}[theorem]{Lemma}
\newtheorem*{theoremA}{Theorem A}
\newtheorem*{theoremB}{Theorem B}
\newtheorem*{theoremC}{Theorem C}
\newtheorem*{theoremD}{Theorem D}
\newtheorem*{theoremE}{Theorem E}
\newtheorem*{theoremF}{Theorem F}
\newtheorem*{theoremG}{Theorem G}
\theoremstyle{definition}
\newtheorem{definition}[theorem]{Definition}
\newtheorem{example}[theorem]{Example}
\theoremstyle{remark}
\newtheorem{remark}[theorem]{Remark}

\newcommand{\R}{\mathbb{R}}
\newcommand{\Q}{\mathbb{Q}}
\newcommand{\Z}{\mathbb{Z}}
\newcommand{\HH}{\mathbb{H}}
\newcommand{\V}{\mathbb{V}}
\newcommand{\G}{\Gamma}
\newcommand{\K}{\mathcal{K}}
\newcommand{\Fix}{\operatorname{Fix}}
\newcommand{\Stab}{\operatorname{Stab}}
\newcommand{\im}{\operatorname{Im}}
\newcommand{\re}{\operatorname{Re}}
\newcommand{\SO}{\mathrm{SO}}
\newcommand{\Or}{\mathrm{O}}
\newcommand{\ip}[2]{\langle #1,#2\rangle}
\newcommand{\cj}[1]{\overline{#1}}
\newcommand{\nA}{n_A}
\newcommand{\nB}{n_B}
\newcommand{\Ghat}{\widehat{G}}
\newcommand{\Chat}{\widehat{C}}
\newcommand{\plain}[1]{\par\smallskip\noindent\colorbox{black!7}{\parbox{\dimexpr\linewidth-2\fboxsep}{%
\small\textbf{In plain terms.} #1}}\par\smallskip}

\title[Symmetry strata of grain boundary space]{The space of grain boundaries as a Stiefel manifold:
symmetry strata, fundamental zones and forced critical points}
\author{Ian Chesser}
\address{Materials and Data Group (XCP-5), Los Alamos National Laboratory, Los Alamos, NM 87545, USA}

\begin{document}
\begin{abstract}
A flat grain boundary between two crystals of the same material is specified macroscopically by five parameters:
three for the misorientation of the crystals and two for the orientation of the boundary plane. Because of
crystal symmetry many descriptions denote the same boundary, so that a boundary property such as excess energy
is a function on the five-parameter space taken modulo a finite group of equivalences. In this work, we propose
a grain boundary description well suited to exact computations in the full five-dimensional space. A boundary
is described by an orthonormal pair of vectors $(m,t)$ in $\R^4$, a point of the Stiefel manifold $V_2(\R^4)$;
every equivalence acts by $(m,t)\mapsto(gm,\epsilon gt)$ with $g\in\Or(4)$ and $\epsilon=\pm1$; and the
octonion distance between grain boundaries introduced by Francis \emph{et al.}\ is a function of the Euclidean
distance under an equivariant embedding in $\R^{14}$. The boundaries that share a given symmetry form a
\emph{symmetry stratum} (an orbit type of the group action). We show that the boundaries fixed by a group of
equivalences form either the set of orthonormal pairs in a subspace or a product of two spheres, and deduce
that symmetry strata have dimension $0$, $1$, $2$, $3$ or $5$, never $4$. We determine all symmetry strata for
the $32$ crystallographic point groups by an exhaustive computation in exact arithmetic ($404$ strata in all,
$23$ for the cubic class $m\bar3m$). We classify the boundaries that are completely fixed by their symmetry,
apart from planes in a perfect crystal, for every finite centrosymmetric point group: they are the half-period
twists, one for each class of rotation axes (among them the coherent twin), and two crossed-axis boundaries for
each pair of classes of axes of even order; there are five for $m\bar3m$ and nine for $6/mmm$ and $4/mmm$.
Because no stratum has dimension four, a five-dimensional fundamental zone (a region containing every boundary once), unlike the misorientation
fundamental zone, is not bounded by mirror planes: its faces are cuts that are glued together in pairs, and
boundaries with symmetry of their own occupy only a part of its surface of dimension at most three. Because the
distance is Euclidean in this embedding, fundamental zones of Voronoi type are cut out by linear inequalities. We prove that every scalar property is stationary or
has a cusp at each of the completely fixed boundaries, and that the disorientation angle is never
differentiable there. Finally we show that the octonion distance, like other distances that compare the two
bicrystals grain by grain, is unchanged when both boundaries are twisted about their normals, an operation that
is not an equivalence and turns a plane in a perfect crystal into a twist boundary (the $\{111\}$ plane into the
coherent twin); we give closed-form distances which remove this hidden symmetry.
\end{abstract}
\maketitle
\tableofcontents

\newcommand{\tableall}{%
\begin{tabular}{@{}llcccccccccc@{}}\toprule
system & point group & order & Laue & type & \multicolumn{5}{c}{strata of dimension} & isolated & frame\\
 & & & class & & 0 & 1 & 2 & 3 & 5 & non-trivial & maps\\\midrule
triclinic & $1$ & 1 & $\bar{1}$ & chiral & 0 & 0 & 0 & 1 & 1 & 0 & 4\\
 & $\bar{1}$ & 2 & $\bar{1}$ & centro. & 0 & 0 & 2 & 1 & 1 & 0 & 8\\
\addlinespace[2pt]
monoclinic & $2$ & 2 & $2/m$ & chiral & 0 & 2 & 0 & 1 & 1 & 0 & 16\\
 & $m$ & 2 & $2/m$ & acentric & 0 & 2 & 4 & 1 & 1 & 0 & 8\\
 & $2/m$ & 4 & $2/m$ & centro. & 2 & 4 & 4 & 1 & 1 & \textbf{1} & 32\\
\addlinespace[2pt]
orthorhombic & $222$ & 4 & $mmm$ & chiral & 0 & 6 & 0 & 1 & 1 & 0 & 64\\
 & $mm2$ & 4 & $mmm$ & acentric & 4 & 6 & 5 & 1 & 1 & \textbf{3} & 32\\
 & $mmm$ & 8 & $mmm$ & centro. & 12 & 12 & 8 & 1 & 1 & \textbf{9} & 128\\
\addlinespace[2pt]
tetragonal & $4$ & 4 & $4/m$ & chiral & 0 & 2 & 0 & 1 & 1 & 0 & 64\\
 & $\bar{4}$ & 4 & $4/m$ & acentric & 2 & 2 & 2 & 1 & 1 & \textbf{1} & 32\\
 & $4/m$ & 8 & $4/m$ & centro. & 2 & 4 & 4 & 1 & 1 & \textbf{1} & 128\\
 & $422$ & 8 & $4/mmm$ & chiral & 0 & 6 & 0 & 1 & 1 & 0 & 256\\
 & $4mm$ & 8 & $4/mmm$ & acentric & 4 & 6 & 5 & 1 & 1 & \textbf{3} & 128\\
 & $\bar{4}2m$ & 8 & $4/mmm$ & acentric & 4 & 6 & 3 & 1 & 1 & \textbf{3} & 128\\
 & $4/mmm$ & 16 & $4/mmm$ & centro. & 12 & 12 & 8 & 1 & 1 & \textbf{9} & 512\\
\addlinespace[2pt]
trigonal & $3$ & 3 & $\bar{3}$ & chiral & 0 & 2 & 0 & 1 & 1 & 0 & 36\\
 & $\bar{3}$ & 6 & $\bar{3}$ & centro. & 2 & 2 & 2 & 1 & 1 & \textbf{1} & 72\\
 & $32$ & 6 & $\bar{3}m$ & chiral & 0 & 3 & 0 & 1 & 1 & 0 & 144\\
 & $3m$ & 6 & $\bar{3}m$ & acentric & 4 & 4 & 4 & 1 & 1 & \textbf{3} & 72\\
 & $\bar{3}m$ & 12 & $\bar{3}m$ & centro. & 4 & 5 & 4 & 1 & 1 & \textbf{2} & 288\\
\addlinespace[2pt]
hexagonal & $6$ & 6 & $6/m$ & chiral & 0 & 2 & 0 & 1 & 1 & 0 & 144\\
 & $\bar{6}$ & 6 & $6/m$ & acentric & 2 & 4 & 4 & 1 & 1 & \textbf{1} & 72\\
 & $6/m$ & 12 & $6/m$ & centro. & 2 & 4 & 4 & 1 & 1 & \textbf{1} & 288\\
 & $622$ & 12 & $6/mmm$ & chiral & 0 & 6 & 0 & 1 & 1 & 0 & 576\\
 & $6mm$ & 12 & $6/mmm$ & acentric & 4 & 6 & 5 & 1 & 1 & \textbf{3} & 288\\
 & $\bar{6}m2$ & 12 & $6/mmm$ & acentric & 6 & 7 & 5 & 1 & 1 & \textbf{4} & 288\\
 & $6/mmm$ & 24 & $6/mmm$ & centro. & 12 & 12 & 8 & 1 & 1 & \textbf{9} & 1152\\
\addlinespace[2pt]
cubic & $23$ & 12 & $m\bar{3}$ & chiral & 0 & 3 & 0 & 1 & 1 & 0 & 576\\
 & $m\bar{3}$ & 24 & $m\bar{3}$ & centro. & 4 & 5 & 3 & 1 & 1 & \textbf{2} & 1152\\
 & $432$ & 24 & $m\bar{3}m$ & chiral & 0 & 4 & 0 & 1 & 1 & 0 & 2304\\
 & $\bar{4}3m$ & 24 & $m\bar{3}m$ & acentric & 6 & 5 & 3 & 1 & 1 & \textbf{4} & 1152\\
 & $m\bar{3}m$ & 48 & $m\bar{3}m$ & centro. & 8 & 8 & 5 & 1 & 1 & \textbf{5} & 4608\\
\bottomrule\end{tabular}}
\newcommand{\tablehex}{%
\begin{tabular}{@{}clllllc@{}}\toprule
no. & kind & planes & in-plane directions ($A\parallel B$) & disorientation & bicrystal group & order\\\midrule
1 & $30^\circ$ twist & $(0001)_A\parallel(0001)_B$ & $\langle2\bar1\bar10\rangle\parallel\langle01\bar10\rangle$, $\langle01\bar10\rangle\parallel\langle2\bar1\bar10\rangle$ & $30.00^\circ$ $[0001]$ & $D_{6d}$ & 24\\
2 & $90^\circ$ twist & $\{2\bar1\bar10\}_A\parallel\{2\bar1\bar10\}_B$ & $[0001]\parallel\langle01\bar10\rangle$, $\langle01\bar10\rangle\parallel[0001]$ & $90.00^\circ$ $\langle2\bar1\bar10\rangle$ & $D_{2d}$ & 8\\
3 & $90^\circ$ twist & $\{01\bar10\}_A\parallel\{01\bar10\}_B$ & $\langle2\bar1\bar10\rangle\parallel[0001]$, $[0001]\parallel\langle2\bar1\bar10\rangle$ & $90.00^\circ$ $\langle01\bar10\rangle$ & $D_{2d}$ & 8\\
4 & asymmetric & $\{2\bar1\bar10\}_A\parallel(0001)_B$ & $[0001]\parallel\langle01\bar10\rangle$, $\langle01\bar10\rangle\parallel\langle2\bar1\bar10\rangle$ & $93.84^\circ$ & $C_{2v}$ & 4\\
5 & asymmetric & $\{2\bar1\bar10\}_A\parallel(0001)_B$ & $[0001]\parallel\langle2\bar1\bar10\rangle$, $\langle01\bar10\rangle\parallel\langle01\bar10\rangle$ & $90.00^\circ$ $\langle01\bar10\rangle$ & $C_{2v}$ & 4\\
6 & asymmetric & $\{2\bar1\bar10\}_A\parallel\{01\bar10\}_B$ & $[0001]\parallel[0001]$, $\langle01\bar10\rangle\parallel\langle2\bar1\bar10\rangle$ & $30.00^\circ$ $[0001]$ & $C_{2v}$ & 4\\
7 & asymmetric & $\{2\bar1\bar10\}_A\parallel\{01\bar10\}_B$ & $[0001]\parallel\langle2\bar1\bar10\rangle$, $\langle01\bar10\rangle\parallel[0001]$ & $93.84^\circ$ & $C_{2v}$ & 4\\
8 & asymmetric & $\{01\bar10\}_A\parallel(0001)_B$ & $\langle2\bar1\bar10\rangle\parallel\langle01\bar10\rangle$, $[0001]\parallel\langle2\bar1\bar10\rangle$ & $93.84^\circ$ & $C_{2v}$ & 4\\
9 & asymmetric & $\{01\bar10\}_A\parallel(0001)_B$ & $\langle2\bar1\bar10\rangle\parallel\langle2\bar1\bar10\rangle$, $[0001]\parallel\langle01\bar10\rangle$ & $90.00^\circ$ $\langle2\bar1\bar10\rangle$ & $C_{2v}$ & 4\\
\bottomrule\end{tabular}}
\newcommand{\tabletet}{%
\begin{tabular}{@{}clllllc@{}}\toprule
no. & kind & planes & in-plane directions ($A\parallel B$) & disorientation & bicrystal group & order\\\midrule
1 & $45^\circ$ twist & $(001)_A\parallel(001)_B$ & $\langle100\rangle\parallel\langle110\rangle$, $\langle110\rangle\parallel\langle100\rangle$ & $45.00^\circ$ $[001]$ & $D_{4d}$ & 16\\
2 & $90^\circ$ twist & $\{100\}_A\parallel\{100\}_B$ & $\langle100\rangle\parallel[001]$, $[001]\parallel\langle100\rangle$ & $90.00^\circ$ $\langle100\rangle$ & $D_{2d}$ & 8\\
3 & $90^\circ$ twist & $\{110\}_A\parallel\{110\}_B$ & $\langle110\rangle\parallel[001]$, $[001]\parallel\langle110\rangle$ & $90.00^\circ$ $\langle110\rangle$ & $D_{2d}$ & 8\\
4 & asymmetric & $\{100\}_A\parallel\{110\}_B$ & $\langle100\rangle\parallel[001]$, $[001]\parallel\langle110\rangle$ & $98.42^\circ$ & $C_{2v}$ & 4\\
5 & asymmetric & $\{100\}_A\parallel\{110\}_B$ & $\langle100\rangle\parallel\langle110\rangle$, $[001]\parallel[001]$ & $45.00^\circ$ $[001]$ & $C_{2v}$ & 4\\
6 & asymmetric & $\{100\}_A\parallel(001)_B$ & $\langle100\rangle\parallel\langle100\rangle$, $[001]\parallel\langle100\rangle$ & $90.00^\circ$ $\langle100\rangle$ & $C_{2v}$ & 4\\
7 & asymmetric & $\{100\}_A\parallel(001)_B$ & $\langle100\rangle\parallel\langle110\rangle$, $[001]\parallel\langle110\rangle$ & $98.42^\circ$ & $C_{2v}$ & 4\\
8 & asymmetric & $(001)_A\parallel\{110\}_B$ & $\langle100\rangle\parallel\langle110\rangle$, $\langle100\rangle\parallel[001]$ & $98.42^\circ$ & $C_{2v}$ & 4\\
9 & asymmetric & $(001)_A\parallel\{110\}_B$ & $\langle110\rangle\parallel\langle110\rangle$, $\langle110\rangle\parallel[001]$ & $90.00^\circ$ $\langle110\rangle$ & $C_{2v}$ & 4\\
\bottomrule\end{tabular}}
\newcommand{\tableortho}{%
\begin{tabular}{@{}lllllc@{}}\toprule
kind & planes & in-plane directions ($A\parallel B$) & disorientation & bicrystal group & order\\\midrule
$90^\circ$ twist & $(001)_A\parallel(001)_B$ & $[010]\parallel[100]$, $[100]\parallel[010]$ & $90.00^\circ$ $[001]$ & $D_{2d}$ & 8\\
$90^\circ$ twist & $(010)_A\parallel(010)_B$ & $[001]\parallel[100]$, $[100]\parallel[001]$ & $90.00^\circ$ $[010]$ & $D_{2d}$ & 8\\
$90^\circ$ twist & $(100)_A\parallel(100)_B$ & $[001]\parallel[010]$, $[010]\parallel[001]$ & $90.00^\circ$ $[100]$ & $D_{2d}$ & 8\\
asymmetric & $(001)_A\parallel(010)_B$ & $[010]\parallel[001]$, $[100]\parallel[100]$ & $90.00^\circ$ $[100]$ & $C_{2v}$ & 4\\
asymmetric & $(001)_A\parallel(010)_B$ & $[010]\parallel[100]$, $[100]\parallel[001]$ & $120.00^\circ$ & $C_{2v}$ & 4\\
asymmetric & $(001)_A\parallel(100)_B$ & $[010]\parallel[001]$, $[100]\parallel[010]$ & $120.00^\circ$ & $C_{2v}$ & 4\\
asymmetric & $(001)_A\parallel(100)_B$ & $[010]\parallel[010]$, $[100]\parallel[001]$ & $90.00^\circ$ $[010]$ & $C_{2v}$ & 4\\
asymmetric & $(100)_A\parallel(010)_B$ & $[001]\parallel[001]$, $[010]\parallel[100]$ & $90.00^\circ$ $[001]$ & $C_{2v}$ & 4\\
asymmetric & $(100)_A\parallel(010)_B$ & $[001]\parallel[100]$, $[010]\parallel[001]$ & $120.00^\circ$ & $C_{2v}$ & 4\\
\bottomrule\end{tabular}}
\newcommand{\tablecubic}{%
\begin{tabular}{@{}lllllc@{}}\toprule
kind & planes & in-plane directions ($A\parallel B$) & disorientation & bicrystal group & order\\\midrule
$45^\circ$ twist & $\{100\}_A\parallel\{100\}_B$ & $\langle100\rangle\parallel\langle110\rangle$, $\langle110\rangle\parallel\langle100\rangle$ & $45.00^\circ$ $\langle100\rangle$ & $D_{4d}$ & 16\\
$60^\circ$ twist & $\{111\}_A\parallel\{111\}_B$ & $\langle110\rangle\parallel\langle110\rangle$, $\langle112\rangle\parallel\langle112\rangle$ & $60.00^\circ$ $\langle111\rangle$ & $D_{3h}$ & 12\\
same plane & $\{110\}_A\parallel\{110\}_B$ & $\langle100\rangle\parallel\langle110\rangle$, $\langle110\rangle\parallel\langle100\rangle$ & $62.80^\circ$ & $D_{2d}$ & 8\\
asymmetric & $\{100\}_A\parallel\{110\}_B$ & $\langle110\rangle\parallel\langle100\rangle$, $\langle110\rangle\parallel\langle110\rangle$ & $62.80^\circ$ & $C_{2v}$ & 4\\
asymmetric & $\{110\}_A\parallel\{100\}_B$ & $\langle100\rangle\parallel\langle100\rangle$, $\langle110\rangle\parallel\langle100\rangle$ & $45.00^\circ$ $\langle100\rangle$ & $C_{2v}$ & 4\\
\bottomrule\end{tabular}}
\newcommand{\tabletrig}{%
\begin{tabular}{@{}lllllc@{}}\toprule
kind & planes & in-plane directions ($A\parallel B$) & disorientation & bicrystal group & order\\\midrule
$60^\circ$ twist & $(0001)_A\parallel(0001)_B$ & $\langle2\bar1\bar10\rangle\parallel\langle2\bar1\bar10\rangle$, $\langle01\bar10\rangle\parallel\langle01\bar10\rangle$ & $60.00^\circ$ $[0001]$ & $D_{3h}$ & 12\\
$90^\circ$ twist & $\{2\bar1\bar10\}_A\parallel\{2\bar1\bar10\}_B$ & $[0001]\parallel\langle01\bar10\rangle$, $\langle01\bar10\rangle\parallel[0001]$ & $90.00^\circ$ $\langle2\bar1\bar10\rangle$ & $S_{4}$ & 4\\
\bottomrule\end{tabular}}
\newcommand{\tablemthree}{%
\begin{tabular}{@{}lllllc@{}}\toprule
kind & planes & in-plane directions ($A\parallel B$) & disorientation & bicrystal group & order\\\midrule
$90^\circ$ twist & $\{100\}_A\parallel\{100\}_B$ & $\langle100\rangle\parallel\langle100\rangle$, $\langle110\rangle\parallel\langle110\rangle$ & $90.00^\circ$ $\langle100\rangle$ & $D_{2d}$ & 8\\
$60^\circ$ twist & $\{111\}_A\parallel\{111\}_B$ & $\langle110\rangle\parallel\langle110\rangle$, $\langle112\rangle\parallel\langle112\rangle$ & $60.00^\circ$ $\langle111\rangle$ & $C_{3h}$ & 6\\
\bottomrule\end{tabular}}
\newcommand{\tablefourm}{%
\begin{tabular}{@{}lllllc@{}}\toprule
kind & planes & in-plane directions ($A\parallel B$) & disorientation & bicrystal group & order\\\midrule
$45^\circ$ twist & $(001)_A\parallel(001)_B$ & $\langle100\rangle\parallel\langle110\rangle$, $\langle110\rangle\parallel\langle100\rangle$ & $45.00^\circ$ $[001]$ & $S_{8}$ & 8\\
\bottomrule\end{tabular}}
\newcommand{\tablesixm}{%
\begin{tabular}{@{}lllllc@{}}\toprule
kind & planes & in-plane directions ($A\parallel B$) & disorientation & bicrystal group & order\\\midrule
$30^\circ$ twist & $(0001)_A\parallel(0001)_B$ & $\langle2\bar1\bar10\rangle\parallel\langle01\bar10\rangle$, $\langle01\bar10\rangle\parallel\langle2\bar1\bar10\rangle$ & $30.00^\circ$ $[0001]$ & $S_{12}$ & 12\\
\bottomrule\end{tabular}}
\newcommand{\tablethreebar}{%
\begin{tabular}{@{}lllllc@{}}\toprule
kind & planes & in-plane directions ($A\parallel B$) & disorientation & bicrystal group & order\\\midrule
$60^\circ$ twist & $(0001)_A\parallel(0001)_B$ & $\langle2\bar1\bar10\rangle\parallel\langle2\bar1\bar10\rangle$, $\langle01\bar10\rangle\parallel\langle01\bar10\rangle$ & $60.00^\circ$ $[0001]$ & $C_{3h}$ & 6\\
\bottomrule\end{tabular}}
\newcommand{\tabletwom}{%
\begin{tabular}{@{}lllllc@{}}\toprule
kind & planes & in-plane directions ($A\parallel B$) & disorientation & bicrystal group & order\\\midrule
$90^\circ$ twist & $(001)_A\parallel(001)_B$ & $[010]\parallel[100]$, $[100]\parallel[010]$ & $90.00^\circ$ $[001]$ & $S_{4}$ & 4\\
\bottomrule\end{tabular}}
\newcommand{\tablesixmm}{%
\begin{tabular}{@{}lllllc@{}}\toprule
kind & planes & in-plane directions ($A\parallel B$) & disorientation & bicrystal group & order\\\midrule
$30^\circ$ twist & $(0001)_A\parallel(0001)_B$ & $\langle2\bar1\bar10\rangle\parallel\langle01\bar10\rangle$, $\langle01\bar10\rangle\parallel\langle2\bar1\bar10\rangle$ & $30.00^\circ$ $[0001]$ & $C_{6v}$ & 12\\
same plane & $(0001)_A\parallel(0001)_B$ & $\langle2\bar1\bar10\rangle\parallel\langle01\bar10\rangle$, $\langle01\bar10\rangle\parallel\langle2\bar1\bar10\rangle$ & $180.00^\circ$ & $D_{6d}$ & 24\\
same plane & $(0001)_A\parallel(0001)_B$ & $\langle2\bar1\bar10\rangle\parallel\langle2\bar1\bar10\rangle$, $\langle01\bar10\rangle\parallel\langle01\bar10\rangle$ & $180.00^\circ$ $\langle01\bar10\rangle$ & $D_{6h}$ & 24\\
\bottomrule\end{tabular}}
\newcommand{\tablefourmm}{%
\begin{tabular}{@{}lllllc@{}}\toprule
kind & planes & in-plane directions ($A\parallel B$) & disorientation & bicrystal group & order\\\midrule
$45^\circ$ twist & $(001)_A\parallel(001)_B$ & $\langle100\rangle\parallel\langle110\rangle$, $\langle110\rangle\parallel\langle100\rangle$ & $45.00^\circ$ $[001]$ & $C_{4v}$ & 8\\
same plane & $(001)_A\parallel(001)_B$ & $\langle100\rangle\parallel\langle100\rangle$, $\langle110\rangle\parallel\langle110\rangle$ & $180.00^\circ$ $\langle110\rangle$ & $D_{4h}$ & 16\\
same plane & $(001)_A\parallel(001)_B$ & $\langle100\rangle\parallel\langle110\rangle$, $\langle110\rangle\parallel\langle100\rangle$ & $180.00^\circ$ & $D_{4d}$ & 16\\
\bottomrule\end{tabular}}
\newcommand{\tablezb}{%
\begin{tabular}{@{}lllllc@{}}\toprule
kind & planes & in-plane directions ($A\parallel B$) & disorientation & bicrystal group & order\\\midrule
$90^\circ$ twist & $\{100\}_A\parallel\{100\}_B$ & $\langle100\rangle\parallel\langle100\rangle$, $\langle110\rangle\parallel\langle110\rangle$ & $90.00^\circ$ $\langle100\rangle$ & $D_{2h}$ & 8\\
$60^\circ$ twist & $\{111\}_A\parallel\{111\}_B$ & $\langle110\rangle\parallel\langle110\rangle$, $\langle112\rangle\parallel\langle112\rangle$ & $60.00^\circ$ $\langle111\rangle$ & $C_{3v}$ & 6\\
same plane & $\{111\}_A\parallel\{111\}_B$ & $\langle110\rangle\parallel\langle110\rangle$, $\langle112\rangle\parallel\langle112\rangle$ & $70.53^\circ$ $\langle110\rangle$ & $D_{3h}$ & 12\\
same plane & $\{111\}_A\parallel\{111\}_B$ & $\langle110\rangle\parallel\langle110\rangle$, $\langle112\rangle\parallel\langle112\rangle$ & $90.00^\circ$ $\langle100\rangle$ & $D_{3d}$ & 12\\
\bottomrule\end{tabular}}
\newcommand{\tablethreem}{%
\begin{tabular}{@{}lllllc@{}}\toprule
kind & planes & in-plane directions ($A\parallel B$) & disorientation & bicrystal group & order\\\midrule
$60^\circ$ twist & $(0001)_A\parallel(0001)_B$ & $\langle2\bar1\bar10\rangle\parallel\langle2\bar1\bar10\rangle$, $\langle01\bar10\rangle\parallel\langle01\bar10\rangle$ & $60.00^\circ$ $[0001]$ & $C_{3v}$ & 6\\
same plane & $(0001)_A\parallel(0001)_B$ & $\langle2\bar1\bar10\rangle\parallel\langle2\bar1\bar10\rangle$, $\langle01\bar10\rangle\parallel\langle01\bar10\rangle$ & $180.00^\circ$ $\langle01\bar10\rangle$ & $D_{3d}$ & 12\\
same plane & $(0001)_A\parallel(0001)_B$ & $\langle2\bar1\bar10\rangle\parallel\langle2\bar1\bar10\rangle$, $\langle01\bar10\rangle\parallel\langle01\bar10\rangle$ & $180.00^\circ$ $\langle2\bar1\bar10\rangle$ & $D_{3h}$ & 12\\
\bottomrule\end{tabular}}
\newcommand{\tablesixbar}{%
\begin{tabular}{@{}lllllc@{}}\toprule
kind & planes & in-plane directions ($A\parallel B$) & disorientation & bicrystal group & order\\\midrule
$60^\circ$ twist & $(0001)_A\parallel(0001)_B$ & $\langle2\bar1\bar10\rangle\parallel\langle2\bar1\bar10\rangle$, $\langle01\bar10\rangle\parallel\langle01\bar10\rangle$ & $60.00^\circ$ $[0001]$ & $D_{3d}$ & 12\\
$90^\circ$ twist & $\{2\bar1\bar10\}_A\parallel\{2\bar1\bar10\}_B$ & $[0001]\parallel\langle01\bar10\rangle$, $\langle01\bar10\rangle\parallel[0001]$ & $90.00^\circ$ $\langle2\bar1\bar10\rangle$ & $C_{2v}$ & 4\\
same plane & $\{2\bar1\bar10\}_A\parallel\{2\bar1\bar10\}_B$ & $[0001]\parallel[0001]$, $\langle01\bar10\rangle\parallel\langle01\bar10\rangle$ & $60.00^\circ$ $[0001]$ & $D_{2h}$ & 8\\
same plane & $\{2\bar1\bar10\}_A\parallel\{2\bar1\bar10\}_B$ & $[0001]\parallel\langle01\bar10\rangle$, $\langle01\bar10\rangle\parallel[0001]$ & $104.48^\circ$ & $D_{2d}$ & 8\\
\bottomrule\end{tabular}}
\newcommand{\tablefourbar}{%
\begin{tabular}{@{}lllllc@{}}\toprule
kind & planes & in-plane directions ($A\parallel B$) & disorientation & bicrystal group & order\\\midrule
$90^\circ$ twist & $(001)_A\parallel(001)_B$ & $\langle100\rangle\parallel\langle100\rangle$, $\langle110\rangle\parallel\langle110\rangle$ & $90.00^\circ$ $[001]$ & $D_{2h}$ & 8\\
same plane & $\{100\}_A\parallel\{100\}_B$ & $\langle100\rangle\parallel[001]$, $[001]\parallel\langle100\rangle$ & $120.00^\circ$ & $S_{4}$ & 4\\
same plane & $\{100\}_A\parallel\{100\}_B$ & $\langle100\rangle\parallel\langle100\rangle$, $[001]\parallel[001]$ & $90.00^\circ$ $[001]$ & $C_{2h}$ & 4\\
\bottomrule\end{tabular}}
\newcommand{\tablemmtwo}{%
\begin{tabular}{@{}lllllc@{}}\toprule
kind & planes & in-plane directions ($A\parallel B$) & disorientation & bicrystal group & order\\\midrule
$90^\circ$ twist & $(001)_A\parallel(001)_B$ & $[010]\parallel[100]$, $[100]\parallel[010]$ & $90.00^\circ$ $[001]$ & $C_{2v}$ & 4\\
same plane & $(001)_A\parallel(001)_B$ & $[010]\parallel[010]$, $[100]\parallel[100]$ & $180.00^\circ$ $[010]$ & $D_{2h}$ & 8\\
same plane & $(001)_A\parallel(001)_B$ & $[010]\parallel[100]$, $[100]\parallel[010]$ & $180.00^\circ$ & $D_{2d}$ & 8\\
\bottomrule\end{tabular}}
\newcommand{\tabletwins}{%
\begin{tabular}{@{}lccccc@{}}\toprule
metal & $c/a$ & twin plane inclined & misorientation & deviation & $\Omega$ to the\\
 & & from basal & about $\langle2\bar1\bar10\rangle$ & from $90^\circ$ & BP/PB interface\\\midrule
Be & 1.568 & $42.15^\circ$ & $84.31^\circ$ & $5.69^\circ$ & $45.09^\circ$\\
Ti & 1.587 & $42.50^\circ$ & $85.00^\circ$ & $5.00^\circ$ & $45.07^\circ$\\
Zr & 1.593 & $42.61^\circ$ & $85.21^\circ$ & $4.79^\circ$ & $45.06^\circ$\\
Co & 1.623 & $43.14^\circ$ & $86.28^\circ$ & $3.72^\circ$ & $45.04^\circ$\\
Mg & 1.624 & $43.16^\circ$ & $86.31^\circ$ & $3.69^\circ$ & $45.04^\circ$\\
Zn & 1.856 & $46.98^\circ$ & $86.04^\circ$ & $3.96^\circ$ & $45.04^\circ$\\
Cd & 1.886 & $47.44^\circ$ & $85.13^\circ$ & $4.87^\circ$ & $45.06^\circ$\\
\bottomrule\end{tabular}}

\section{Introduction}\label{sec:intro}

A \emph{grain boundary} is a planar interface between two crystals of the same material in different
orientations. Its macroscopic geometry has five degrees of freedom: three for the relative rotation of the two
crystals (the \emph{misorientation}) and two for the orientation of the interface plane. Physical properties of
boundaries (e.g.\ energy, mobility) are functions on the resulting five-dimensional configuration space, and
much experimental and computational work in materials science has been concerned
with measuring, computing, interpolating and modeling such functions
\cite{OlmstedFoilesHolm2009I,Bulatov2014,Francis2019,Chesser2020,Baird2021,Rohrer2023,Johnson2026,Morawiec2025}.

On the computational side, grain boundary properties such as the excess energy have typically been computed
with respect to one or two macroscopic degrees of freedom (for example a tilt or twist angle, or the
inclination of the boundary plane), and special boundaries have been identified as extrema of a property within
such a subspace \cite{SuttonBalluffi1987,Bulatov2014,Rohrer2023}; such special boundaries are central to grain
boundary engineering \cite{Watanabe2011}. In fcc (face centered cubic) metals the coherent twin
boundary is thought to have the lowest energy among all high angle boundaries
\cite{OlmstedFoilesHolm2009I} and was hypothesized by Bulatov \emph{et al.}\ \cite{Bulatov2014} to be a minimum of the
energy with respect to all five degrees of freedom. The present paper enumerates the symmetry classes of grain boundaries in the
five-dimensional space for all $32$ crystallographic point groups, and proves that a small set of special
boundaries, among them the $(111)$ coherent twin for cubic metals, are forced by crystal symmetry to be critical points for any scalar property in all five dimensions. A
property is either stationary or has a cusp (Theorem~F) and crystal symmetry alone does not distinguish whether such a point is
a minimum.

Many descriptions denote the same boundary. A rotation in the point group $P\subset\Or(3)$ of either crystal
changes the description of a boundary but not the boundary; so does viewing it from the other side (the grain exchange symmetry, called \emph{reference alternation} in
\cite{JohnsonBaird2026}); and, for
\emph{scalar properties}, so does passing to the mirror image. These equivalences form a finite group acting on the
configuration space. For the point group $m\bar3m$ of the cubic metals its order is
$4608=2\cdot2\cdot2\cdot24^2$: there are $24^2$ pairs of symmetry rotations of the two crystal lattices, a factor
$2$ for exchanging the two crystals, a factor $2$ for the mirror image, and a factor $2$ because rotations
are described here by unit quaternions, and the two quaternions $q$ and $-q$ describe the same rotation (the
group $S^3$ of unit quaternions is a double cover of the rotation group $\SO(3)$).

In this work we propose a grain boundary representation which is well suited to addressing the following
questions:
\begin{itemize}
\item Which boundaries are mapped to themselves by some of the equivalences, that is, have symmetry of their
own, and what are their symmetry groups? (In mathematical terms: what are the \emph{isotropy groups}?)
\item How are the symmetric boundaries organized into families: how many kinds are there, and how many free
parameters does each kind have? (What are the \emph{orbit types}, or \emph{symmetry strata}?)
\item What does a region containing every boundary exactly once look like? (What are the \emph{fundamental
zones}?)
\item What does the invariance of a property under the group of equivalences force on its dependence on the
five parameters, for instance on the location of its extrema and cusps?
\item Which measures of distance between boundaries respect the equivalences, and what do they have in common?
\end{itemize}

Terminology is defined in \S\ref{sec:setting} and the main results are stated in \S\ref{sec:results}; the relation
of this work to earlier work is summarized in \S\ref{sec:relation}. The body of the paper follows the order of
the questions above. Section~\ref{sec:space} describes the configuration space and the distance, and
Section~\ref{sec:groups} the groups of equivalences. Section~\ref{sec:fixed} determines the fixed-point sets and
the dimensions of the symmetry strata, Section~\ref{sec:census} gives the census of the strata for the
crystallographic point groups, and Section~\ref{sec:isolated} classifies the isolated boundaries.
Section~\ref{sec:zones} treats fundamental zones, Section~\ref{sec:critical} invariant functions and their forced
critical points, Section~\ref{sec:distances} distances and invariant metrics, and Section~\ref{sec:remarks} the
topology of the space of boundaries modulo the equivalences. The appendices contain the strata and isolated
boundaries of the other ten centrosymmetric point groups (Appendix~\ref{app:groups}), the connection to recent work on
grain boundary chirality \cite{JohnsonBaird2026} (Appendix~\ref{app:equiv}), and the program for the
enumeration of the symmetry strata (Appendix~\ref{app:code}). Informal plain-language summaries targeting a materials science
audience are given in gray boxes throughout.

\subsection{Setting and terminology}\label{sec:setting}
We collect here the notions used in the statements of the main results; precise definitions and proofs are given in
Sections~\ref{sec:space}--\ref{sec:fixed} and~\ref{sec:zones}. The symbols used in this work are listed in Table~\ref{tab:notation}.

\emph{Frames.} We use $\HH$ for the space of quaternions and identify $\R^4=\HH$ and $\R^3=\im\HH$ (the purely
imaginary quaternions). A boundary will be described by an orthonormal pair of vectors $(m,t)$ in $\R^4$, which
we call a \emph{frame}: $m$ is the misorientation as a unit quaternion and $t=\nA m$, where the unit vector
$\nA$ is the normal of the interface plane in the coordinates of the first crystal. The set of all frames is the
\emph{Stiefel manifold}
\[
\V=V_2(\R^4)=\{(m,t)\in S^3\times S^3:\ \ip mt=0\},
\]
a compact manifold of dimension $5$.

\emph{Equivalences.} Let $\K=\Or(4)\times\{\pm1\}$ act on $\V$ by $(g,\epsilon)\cdot(m,t)=(gm,\epsilon gt)$,
where $g$ is an orthogonal $4\times4$ matrix. For every finite point group $P\subset\Or(3)$ the equivalences of
boundaries will form a finite subgroup $\G_P\subset\K$ (\S\ref{sec:groups}); two frames \emph{denote the same
boundary} when one is mapped to the other by an element of $\G_P$. The set of all frames denoting one boundary
is an \emph{orbit} of $\G_P$; we use `boundary' and `orbit' interchangeably when no confusion can arise. A
function $f$ on $\V$ is
\emph{invariant} if $f(\gamma x)=f(x)$ for all $\gamma\in\G_P$; every scalar property of boundaries is an
invariant function.

\emph{Symmetry of a boundary.} For a frame $x$ and a finite group $\G\subset\K$, the \emph{isotropy group}
$\G_x=\{\gamma\in\G:\ \gamma x=x\}$ consists of the equivalences that leave $x$ unchanged. Its elements are the
symmetry operations of the bicrystal, and $\G_x$ is its point group in the sense of bicrystallography; we shall
also call it the \emph{symmetry group} of the boundary. A boundary with $\G_x=\{1\}$ is \emph{generic}.

\emph{Fixed-point sets and symmetry strata.} For a subgroup $H\subset\K$, the \emph{fixed-point set}
$\V^H=\{x\in\V:\ hx=x\ \text{for all }h\in H\}$ is the family of all boundaries that have at least the symmetry
$H$; here $\Fix(g)=\{v\in\R^4:\ gv=v\}$ denotes the subspace of vectors fixed by a matrix $g$. The set of all
boundaries whose symmetry group is exactly $H$, or is conjugate to $H$ in $\G$ (that is, equal to $H$ in
another, equivalent description), is a \emph{symmetry stratum}; in the theory of group actions it is called an
orbit-type stratum \cite{Bredon1972}. The strata partition $\V$. The \emph{dimension} of a stratum is its number
of free parameters: for instance, for cubic crystals the twist boundaries on $\{100\}$ planes form a stratum of
dimension $1$ (the twist angle). A boundary is \emph{isolated} if its stratum has dimension $0$: it is completely
fixed by its symmetry. A frame is \emph{trivial} if its misorientation is a symmetry rotation of the crystal;
there is then no boundary, only a perfect crystal with a marked plane.

\emph{Fundamental zones.} A \emph{fundamental zone} (in mathematics, a fundamental domain) is a closed region
$D\subset\V$ whose images $\gamma D$, $\gamma\in\G$, cover $\V$ and overlap only along their boundaries, so that
every boundary has a description in $D$, and no two points of the interior of $D$ describe the same boundary.

\emph{Distance.} The \emph{grain boundary octonion distance} $\Omega$ of Francis \emph{et al.}
\cite{Francis2019} is the angle between two boundaries regarded as points of the unit sphere in $\R^8$ (pairs of
unit quaternions, one for each crystal). It has to be minimized over a rotation of the reference frame about
the interface normal, a one-parameter group $U(1)$, and then over the equivalences. The first minimization can
be carried out in closed form by solving for the rotation angle \cite{Francis2019,JohnsonBaird2026}. Throughout, $\Omega$ denotes the distance already minimized
over $U(1)$. A \emph{twist} by the angle $\varphi$ is the rotation of one crystal by $\varphi$ about the
boundary normal; it changes a boundary into a different boundary.

\begin{table}[!tbp]
\caption{Notation, with the section in which each symbol is defined.}\label{tab:notation}
\centering\footnotesize
\begin{tabular}{@{}l>{\raggedright\arraybackslash}p{0.64\linewidth}l@{}}
\toprule
symbol & meaning & \S\\
\midrule
$\HH$, $\im\HH$, $\cj q$ & quaternions; purely imaginary quaternions ($=\R^3$); conjugate of $q$ & \ref{sec:space}\\
$\ip xy$ & Euclidean inner product in $\R^4=\HH$ & \ref{sec:space}\\
$S(U)$, $V_2(U)$ & unit sphere of a subspace $U\subset\R^4$; set of orthonormal pairs of vectors in $U$ &
\ref{sec:space}, \ref{sec:fixed}\\
$\Fix(g)$ & subspace $\{v\in\R^4:\ gv=v\}$ of vectors fixed by $g$ & \ref{sec:space}\\
$(q_A,q_B)$, $U(1)$ & orientations of the two crystals in a frame attached to the interface; rotations of that
frame about the normal $z$ & \ref{sec:model}\\
$(m,t)$; $\nA=t\cj m$, $\nB=\cj mt$ & frame of a boundary; interface normal in the coordinates of crystals
$A$, $B$ & \ref{sec:model}\\
$\V=V_2(\R^4)$ & the space of frames (five-dimensional) & \ref{sec:model}\\
$T_\varphi$, $\tau=T_\pi$ & twist of one crystal by $\varphi$ about the normal; twist by $180^\circ$,
$(m,t)\mapsto(t,-m)$ & \ref{sec:metrics}, \ref{sec:twists}\\
$\Omega$, $\Phi$ & distance between boundaries; embedding $\V\to\R^{14}$ with
$\sin^2\frac\Omega2=\frac18|\Phi(x)-\Phi(y)|^2$ & \ref{sec:model}\\
$\K=\Or(4)\times\{\pm1\}$, $\epsilon$ & ambient group; $(g,\epsilon)$ acts by $(m,t)\mapsto(gm,\epsilon gt)$,
the sign $\epsilon=-1$ marking a mirror image & \ref{sec:ambient}\\
types 1--4 & the four types of element of $\K$, by $\det g$ and $\epsilon$ (Table~\ref{tab:types}) &
\ref{sec:isotropy}\\
$\G_x$ & isotropy group (symmetry group) of the frame $x$ & \ref{sec:isotropy}\\
$L_{a,b}$, $E$, $I$ & the maps $x\mapsto ax\cj b$ and $x\mapsto\cj x$ of $\HH$; the element
$(\mathrm{id},-1)$ of $\K$ & \ref{sec:pointgroup}\\
$P$; $G$, $C$ & point group; its rotations $P\cap\SO(3)$; $\{R\in\SO(3):-R\in P\}$ & \ref{sec:pointgroup}\\
$\Ghat$, $\Chat$ & the unit quaternions $\pm q$ representing the rotations in $G$, $C$ & \ref{sec:pointgroup}\\
$\G_P$, $\G_P^{\,s}$ & group of equivalences for scalar properties; its subgroup of structural equivalences
($\epsilon=+1$) & \ref{sec:pointgroup}\\
$\mathcal N_P$ & set of trivial frames ($m\in\Ghat$: perfect crystal, no boundary) & \ref{sec:pointgroup}\\
$\V^H$; $U_H$, $W_H$ & fixed-point set of a group $H$; the subspaces containing $m$ and $t$ for
$(m,t)\in\V^H$ & \ref{sec:fixed}\\
$F(U,W)$ & frames $(m,t)$ with $m\in U$, $t\in W$ & \ref{sec:fixed}\\
$\V_{(H)}$ & symmetry stratum: frames whose isotropy group is conjugate to $H$ & \ref{sec:fixed}\\
$U_h$, $W_h$ & $\Fix(g)$ and $\Fix(\epsilon g)$ for $h=(g,\epsilon)$ & \ref{sec:enumeration}\\
$s_d$, $\iota$, $\iota^*$ & numbers of strata of dimension $d$, of non-trivial isolated strata, and of
non-trivial isolated boundaries & \ref{sec:enumeration}\\
NB & `no boundary': a trivial isolated frame, a perfect crystal with a marked plane & \ref{sec:pointgroup}\\
$c_n(\psi)$ & quaternion $\cos\frac\psi2+\sin\frac\psi2\,n$ of the rotation by $\psi$ about the unit vector $n$ &
\ref{sec:isolated}\\
$\Pi$ & the plane $\{m,t\}^\perp\subset\R^4$ at a frame $(m,t)$ & \ref{sec:isolated}\\
$D(x_0)$, $D_h$ & Dirichlet (Voronoi) fundamental zone of a generic frame $x_0$; its face shared with
$hD(x_0)$ & \ref{sec:zones}\\
$\ell_h$, $w_h$ & function linear in $\Phi(x)$ with $D(x_0)=\{\ell_h\ge0\ \forall h\}$; vector with
$\ell_h(m,nm)=\ip{p_h}m+\ip n{w_h(m)}$ & \ref{sec:zones}\\
$\delta(x)$, $\delta^*$, $x^*$ & distance from $x$ to its nearest equivalent copy; its maximum; a most generic
boundary & \ref{sec:zones}\\
$N_x$, $\partial f(x)$ & normal space of the stratum at $x$; Clarke generalized gradient & \ref{sec:critical}\\
$\rho_P$ & distance to $\mathcal N_P$ (half the disorientation angle) & \ref{sec:rho}\\
$g_{A,B,C}$ & the $\K$-invariant Riemannian metrics on $\V$ & \ref{sec:metrics}\\
$d_{a,b,c}$, $\Phi_{a,b,c}$ & weighted Euclidean distances; the weighted embedding defining them &
\ref{sec:dabc}\\
$x_{\rm tw}$, $\rho_{\rm tw}$ & frame of the coherent twin; distance to its orbit & \ref{sec:twin}\\
$H_i(X;\Q)$, $\chi(X)$ & rational homology; Euler characteristic & \ref{sec:remarks}\\
\bottomrule
\end{tabular}
\end{table}

\subsection{Results}\label{sec:results}
Fix a unit vector $z\in\im\HH$. In the description of Francis \emph{et al.} \cite{Francis2019} a boundary is a pair
$(q_A,q_B)\in S^3\times S^3$ of unit quaternions giving the orientations of the two crystals in a reference
frame whose third axis $z$ is the interface normal, considered up to the rotations of that frame about $z$:
the configuration space is $(S^3\times S^3)/U(1)$, where $U(1)=\{u\in S^3:\ uz=zu\}$ acts by
$(q_A,q_B)\cdot u=(q_Au,q_Bu)$ (\S\ref{sec:model}).

\begin{theoremA}[Theorem~\ref{thm:frame}, Propositions~\ref{prop:dist} and~\ref{prop:group}]
The map $(q_A,q_B)\mapsto(q_A\cj{q_B},\,q_Az\cj{q_B})$ induces a diffeomorphism $(S^3\times S^3)/U(1)\to\V$. For
every finite $P\subset\Or(3)$ the equivalences of boundaries form a finite subgroup $\G_P\subset\K$, of order
$4|G|^2$ if $P$ contains only rotations and $8|G|^2$ otherwise, where $G=P\cap\SO(3)$. The distance $\Omega$ is
given by $\sin^2(\Omega/2)=\frac18|\Phi(x)-\Phi(y)|^2$ for an explicit $\K$-equivariant embedding
$\Phi:\V\to\R^{14}$.
\end{theoremA}

\plain{The five-parameter space of grain boundaries is the space of orthonormal pairs of vectors in $\R^4$,
every equivalence of boundaries (crystal symmetry, exchange of the crystals, mirror image) acts on such a pair by
a single orthogonal $4\times4$ matrix and a sign, and the distance between two boundaries is obtained from the
ordinary Euclidean distance between two vectors in $\R^{14}$ built from their misorientations and normals. The
value is the same as that of the octonion distance of Francis \emph{et al.} \cite{Francis2019} after its
minimization over the $U(1)$ symmetry; what Theorem~A adds is a form in which no reference frame appears and
every equivalence acts linearly, and this is the form used in the rest of the paper.}

\begin{theoremB}[Theorem~\ref{thm:fix}, Proposition~\ref{prop:strata}, Corollary~\ref{cor:nowalls}]
Let $H$ be any subgroup of $\K$, and put $U=\bigcap_{(g,\epsilon)\in H}\Fix(g)$ and
$W=\bigcap_{(g,\epsilon)\in H}\Fix(\epsilon g)$, two linear subspaces of $\R^4$. A frame $(m,t)$ is fixed by $H$
if and only if $m\in U$ and $t\in W$, and:
\begin{enumerate}
\item[(a)] if every element of $H$ has $\epsilon=+1$, then $U=W$ and the fixed-point set $\V^H$ is the set
$V_2(U)$ of orthonormal pairs in $U$, of dimension $2\dim U-3\in\{1,3,5\}$ if it is not empty;
\item[(b)] otherwise $U\perp W$ and $\V^H$ is the product $S(U)\times S(W)$ of the unit spheres of $U$ and
$W$, of dimension $\dim U+\dim W-2\in\{0,1,2\}$ if it is not empty.
\end{enumerate}
Here $S(U)$ is the set of unit vectors in $U$, a sphere of dimension $\dim U-1$: two points, a circle or a
two-sphere when $\dim U=1$, $2$ or $3$.
In particular a non-empty fixed-point set never has dimension $4$. Consequently, for every finite subgroup
$\G\subset\K$, every symmetry stratum has dimension $0$, $1$, $2$, $3$ or $5$, and the boundaries with
non-trivial symmetry form a set of dimension at most $3$.
\end{theoremB}

\plain{The boundaries sharing a given symmetry are those whose two vectors $m$ and $t$ lie in two fixed
subspaces of $\R^4$, and counting dimensions shows that such a family has $0$, $1$, $2$ or $3$ free parameters,
never $4$. Almost every boundary therefore has no symmetry of its own, and the boundaries that do have symmetry
form families of at most three parameters in the five-parameter space.}

\begin{theoremC}[Theorem~\ref{thm:census}; computer-assisted]
For each of the $32$ crystallographic point groups the numbers of symmetry strata of $\G_P$ of each dimension
are those of Table~\ref{tab:census}. For $m\bar3m$ there are $23$ strata: eight of dimension $0$, eight of
dimension $1$, five of dimension $2$, one of dimension $3$ and one of dimension $5$. For each of $6/mmm$,
$4/mmm$ and $mmm$ there are $34$: twelve of dimension $0$, twelve of dimension $1$, eight of dimension $2$,
one of dimension $3$ and one of dimension $5$.
\end{theoremC}

The computation is exact. All coordinates that occur are numbers of the form $a+b\sqrt2+c\sqrt3+d\sqrt6$ with
rational $a,b,c,d$. The reason is that the quaternions of the crystallographic rotations have components of
this form (the half-angles of rotation are multiples of $30^\circ$ or $45^\circ$), and everything else is
obtained from them by multiplication and by solving linear equations. These numbers form a field, denoted $\Q(\sqrt2,\sqrt3)$, in which arithmetic can be carried out
without rounding, so that no decision of the program depends on a numerical tolerance. A complete program that
reproduces Table~\ref{tab:census} is listed in Appendix~\ref{app:code}.

\plain{This is the analog, for grain boundaries, of the table of Wyckoff positions of a space group. For
cubic metals there are $23$ kinds of boundary distinguished by symmetry: generic boundaries (known in the
materials science literature as general boundaries), one
three-parameter family (the two crystals related by a $180^\circ$ rotation about an axis in the boundary plane),
five two-parameter families, eight one-parameter families (for example the twist boundaries on $\{100\}$,
$\{110\}$ and $\{111\}$ and the symmetric tilt boundaries about $\langle100\rangle$ and $\langle110\rangle$),
and eight boundaries with no free parameter, of which three are planes in a perfect crystal and five are genuine
boundaries (Table~\ref{tab:iso-cubic}).}

\begin{theoremD}[Theorem~\ref{thm:isolated}]
Let $P=G\times\{\pm1\}$ with $G\subset\SO(3)$ finite. The non-trivial isolated boundaries, up to equivalence,
are: for each $G$-class of rotation axes, of order $n_0\ge2$, the twist by $\pi/n_0$ about that axis; and for
each unordered pair of distinct classes of axes of even order, exactly two boundaries in which the interface
normal is an axis of one class in the first crystal and of the other class in the second. Their number is
$p+2\binom k2$, where $p$ is the number of classes of rotation axes and $k$ the number of those of even order:
$5$ for $m\bar3m$, $9$ for $6/mmm$, $4/mmm$ and $mmm$, and $3$ for the icosahedral group.
\end{theoremD}

\plain{The boundaries completely pinned by symmetry are of two kinds: twist boundaries at half the repeat
angle of the twist ($45^\circ$ on $\{100\}$, $60^\circ$ on $\{111\}$, which is the coherent twin, and $90^\circ$
on $\{110\}$ for cubic crystals), and boundaries whose plane is perpendicular to even-fold axes of two different
kinds in the two crystals, with the in-plane axes aligned in one of two ways. For cubic crystals the latter are
the two boundaries with orientation relationships
$\{100\}\langle100\rangle_A\parallel\{110\}\langle100\rangle_B$ and
$\{100\}\langle110\rangle_A\parallel\{110\}\langle100\rangle_B$. In this notation
$\{hkl\}\langle uvw\rangle_A\parallel\{h'k'l'\}\langle u'v'w'\rangle_B$ means that the plane $\{hkl\}$ of
crystal $A$ and the plane $\{h'k'l'\}$ of crystal $B$ are both parallel to the boundary, and that the direction
$\langle uvw\rangle$ of $A$ and the direction $\langle u'v'w'\rangle$ of $B$, which lie in the boundary, are
parallel to each other.}

\begin{theoremE}[Corollary~\ref{cor:fd}, Theorem~\ref{thm:dirichlet}]
Let $\G\subset\K$ be finite.
\begin{enumerate}
\item[(i)] No boundary with non-trivial symmetry lies in the interior of a fundamental zone.
\item[(ii)] Let $x_0\in\V$ have trivial isotropy. The set
\begin{align*}
D(x_0)&=\{x\in\V:\ \Omega(x,x_0)\le\Omega(x,hx_0)\ \ \forall h\in\G\}\\
&=\{x\in\V:\ \ip{\Phi(x)}{\Phi(x_0)-\Phi(hx_0)}\ge0\ \ \forall h\in\G\}
\end{align*}
is a fundamental zone, whose image under $\Phi$ is the intersection of $\Phi(\V)$ with a convex polyhedral
cone in $\R^{14}$. Its faces
$D_h=D(x_0)\cap hD(x_0)$, $h\neq1$, are identified in pairs (or with themselves) by elements of $\G$, through
$h^{-1}D_h=D_{h^{-1}}$.
\item[(iii)] No four-dimensional part of the surface of the Dirichlet (Voronoi) zone $D(x_0)$ is fixed
pointwise by a non-trivial element of $\G$.
\end{enumerate}
\end{theoremE}

\plain{Since families of symmetric boundaries have at most three free parameters (Theorem~B), five-dimensional
fundamental zones differ from the familiar misorientation and boundary-plane fundamental zones. The
misorientation fundamental zone is bounded mostly by mirror planes: faces whose points are each fixed by a
symmetry operation (Fig.~\ref{fig:fz}). Such a face would be a four-parameter family of symmetric boundaries in
the five-dimensional space, and none exists: a reflection of $\R^4$ fixes a hyperplane, but a boundary is fixed
only if both $m$ and $t$ lie in that hyperplane, which costs two dimensions, not one. So the faces of a
five-dimensional fundamental zone are not mirror planes. They are surfaces along which the space has been cut
open, which we call \emph{cuts}: their position depends on the choice of zone, they are matched in pairs by
symmetry operations, and the symmetric boundaries form a set of measure zero in them: a subset of dimension at
most three of a four-dimensional surface. A convenient zone is the set of boundaries that are at least as close
to a fixed generic boundary $x_0$ as to any of its symmetric copies (the Voronoi cell of $x_0$); because the
distance is computed from the Euclidean distance in $\R^{14}$, each of these conditions is a linear
inequality.}

\begin{theoremF}[Theorem~\ref{thm:crit}, Proposition~\ref{prop:cut}]
Let $f:\V\to\R$ be $\G$-invariant and $x\in\V$ with isotropy group $H$. If $f$ is differentiable at $x$ then
$\nabla f(x)$ is tangent to the stratum of $x$. If $f$ has one-sided directional derivatives at $x$ then
$f'(x;\cdot)$ is $H$-invariant, and its restriction to the normal space of the stratum is either zero or
not linear. If $f$ is locally Lipschitz and $x$ is isolated then $0$ belongs to the Clarke generalized gradient of $f$
at $x$. Moreover, for $\G=\G_P$ the distance $\rho_P$ to the set of trivial frames (perfect crystals), which is
half the disorientation angle, is not differentiable at any non-trivial isolated boundary.
\end{theoremF}

\plain{A scalar property can change, to first order, only along the family of
boundaries that share the symmetry of a given boundary, not across it. At an isolated boundary there is no such
family, so the property has zero slope in all five directions, or else a cusp (a point where it is not
differentiable).}

The first assertion of Theorem~F is the principle of symmetric criticality \cite{Michel1971,Palais1979},
applied here to the five-dimensional space of macroscopic degrees of freedom of grain boundaries. The non-smooth
forms are needed because special boundaries are known to form cusps in the grain boundary energy landscape.

\begin{theoremG}[Propositions~\ref{prop:twistiso}, \ref{prop:metrics} and~\ref{prop:dabc}]
\begin{enumerate}
\item[(a)] Every twist $T_\varphi$ preserves the distance $\Omega$, although it is not an equivalence of
boundaries. The twist by $180^\circ$, $\tau:(m,t)\mapsto(t,-m)$, maps equivalent boundaries to equivalent
boundaries and symmetry strata to symmetry strata of the same dimension, for every point group; for cubic
crystals it exchanges the coherent twin with the perfect crystal in which a $\{111\}$ plane is marked.
\item[(b)] A tangent vector to $\V$ has three parts: a change $\alpha$ of the twist angle, a change $p$ of the
misorientation by a rotation about an axis in the boundary plane, and a change $p'$ of the boundary plane at
fixed misorientation. The Riemannian metrics on $\V$ invariant under $\K$ are exactly
$g_{A,B,C}=A\,\alpha^2+B\,|p|^2+C\,|p'|^2$ with $A,B,C>0$; the line element of $\Omega$ is $g_{1,1,1}$; and the
twists are isometries of $g_{A,B,C}$ if and only if $B=C$.
\item[(c)] For $a,b,c>0$ let $d_{a,b,c}$ be the Euclidean distance between the vectors
\[
\Phi_{a,b,c}(m,t)=(a\,m,\ b\,t,\ c\,\nA,\ c\,\nB)\in\R^{14}.
\]
It is a distance on $\V$ invariant under $\K$, with line element $g_{A,B,C}$, $A=a^2+b^2$, $B=a^2+2c^2$, $C=b^2+2c^2$. It is a function of $\Omega$ for
$(a,b,c)=(1,1,\frac1{\sqrt2})$, it is preserved by the twists if and only if $a=b$, and its fundamental zones
of Voronoi type are cut out by linear inequalities for all $a,b,c$.
\end{enumerate}
\end{theoremG}

\plain{Twisting one crystal about the boundary normal turns a boundary into a different one, but the octonion
distance between two boundaries does not notice when both are twisted by the same angle. The distance gives
equal weight to two different kinds of change of a
boundary: tilting the boundary plane, and changing the misorientation about an axis in the plane. Nothing
physical requires these weights to be equal. Weighting the vectors $m$ and $t$ differently gives distances that
are just as easy to compute, respect every crystal symmetry, and do not have the extra symmetry.}

\emph{Dependence of the results on the distance.} Theorems~B, C, D and~F, part~(i) of Theorem~E and the
topological results of \S\ref{sec:remarks} do not involve a distance, and the construction of fundamental zones
in Theorem~E (Theorem~\ref{thm:dirichlet}) applies to every $d_{a,b,c}$. What depends on the particular choice of
$\Omega$, that is, on the equal weights $A=B=C$, are the quantities computed with it: the identification of the
distance to the perfect crystal with half the disorientation angle (Lemma~\ref{lem:rho}); the most generic
boundaries and the value of $\delta^*$, the largest distance that a boundary can have from its nearest
other equivalent description (Remark~\ref{rem:generic}); and the distances to the coherent twin
(\S\ref{sec:twin}, Proposition~\ref{prop:twinprofile}). With other weights these numbers change, while the
strata, the isolated boundaries and the forced critical points stay the same.

\subsection{Relation to earlier work}\label{sec:relation}
We take earlier work in the order in which the corresponding topics appear in the paper, beginning with the
description of the space (\S\ref{sec:space}). Francis \emph{et al.} \cite{Francis2019} described a boundary by
the pair of unit quaternions giving the orientations of the two crystals in a frame attached to the interface.
This description has one parameter too many, the $U(1)$ symmetry: a rotation of the entire bicrystal about the
boundary normal changes both quaternions but not the boundary. Morawiec
\cite{Morawiec2004,Morawiec2019,Morawiec2019b} observed that equivalences act linearly on an `interface matrix',
built from the misorientation and the two normals, in which this redundancy does not occur. Mason and Patala
\cite{MasonPatala2019} treated the space as $\SO(3)\times\SO(3)/\SO(2)$ and used the representation theory of
$\SO(4)$ to construct an orthonormal basis of functions in which distributions and properties of boundaries can
be expanded. The frame description of \S\ref{sec:space} builds directly on these descriptions: the pair $(m,t)$
is unchanged by the rotation of the bicrystal about the normal, and every equivalence acts on it linearly.

Multiple distance metrics have been defined in the space of grain boundaries. Olmsted \cite{Olmsted2009}
compared the two bicrystals grain by grain: the distance is built from the rotation that takes the first crystal
of one bicrystal to the first crystal of the other, and from the corresponding rotation for the second crystals,
and is minimized over the $U(1)$ symmetry and over the equivalences. The octonion-based distance of Francis
\emph{et al.} \cite{Francis2019} compares the same two pairs of orientations, as the angle between the two pairs
of quaternions regarded as vectors in $\R^8$; its advantage is that the minimization over $U(1)$ can be carried
out in closed form. With this distance Francis \emph{et al.} interpolated between boundaries along geodesics.
Morawiec \cite{Morawiec2019,Morawiec2019b} compared the misorientations and the two boundary-plane
normals directly, through the interface matrix, which requires no minimization over $U(1)$.
In this paper the octonion distance is reformulated in the second manner, in terms of the misorientations and
the normals (Proposition~\ref{prop:dist}), which makes it a Euclidean distance on which every equivalence acts
linearly. Theorem~G then separates the two constructions: distances that compare the crystals grain by grain,
such as Olmsted's and the octonion distance, are unchanged by a twist of both boundaries about their normals,
whereas a distance built from misorientations and normals in general is not (Remark~\ref{rem:otherdist}); and
it gives the complete family of invariant metrics from which a distance can be chosen.

The symmetry of bicrystals (\S\S\ref{sec:groups}--\ref{sec:isolated}) has a long history in bicrystallography
and materials science. Kalonji and Cahn \cite{KalonjiCahn1982} determined, at a fixed misorientation, the
symmetry group of the dependence of an interfacial property on the boundary plane (the `group of the Wulff
plot'), in order to predict equilibrium shapes and faceting. Pond and Vlachavas \cite{PondVlachavas1983}
classified the symmetry groups of bicrystals, in order to predict which interfacial structures and defects can
occur, and Vlachavas \cite{Vlachavas1985} determined them for all interface orientations at a given
misorientation. Patala and Schuh \cite{PatalaSchuh2013} determined the group of the Wulff plot, and the
corresponding fundamental zones of boundary planes, for every misorientation with non-trivial symmetry and all
$32$ point groups; see also \cite{Homer2015}. Most recently, Johnson and Baird \cite{JohnsonBaird2026} separated
the equivalences that preserve the structure of a bicrystal from the identification of a bicrystal with its
mirror image, which preserves only scalar properties, showed that the \emph{achiral} boundaries (those
equivalent to their mirror image) form a set of dimension at most two, and listed classes of them. In this work
chirality becomes a property of the symmetry group of a boundary (\S\ref{sec:chirality}); the strata census
counts all achiral strata, and lists them with their symmetry groups for the centrosymmetric classes
(\S\ref{sec:census}, Appendix~\ref{app:groups}).

Fundamental zones (\S\ref{sec:zones}) are well understood in lower dimensions. The fundamental zone of
misorientations was determined by Mackenzie \cite{Mackenzie1958} for cubic crystals, by Frank \cite{Frank1988}
in Rodrigues coordinates, and by Heinz and Neumann \cite{HeinzNeumann1991} for the other crystal systems; see
\cite{Morawiec2004}. The fundamental zones of boundary planes at a fixed misorientation are those of Patala and
Schuh \cite{PatalaSchuh2013} mentioned above. In five dimensions, Baird \emph{et al.} \cite{Baird2021}
introduced fundamental zones of Voronoi type in the space of octonions, defined by a randomly chosen reference
boundary, and used them to interpolate boundary properties. Morawiec \cite{Morawiec2025} introduced
interface-plane coordinates (the two boundary-plane normals and an angle) and gave in them an explicit
fundamental region for centrosymmetric cubic crystals: a product of two standard triangles and a circle, with
additional inequalities. Johnson \emph{et al.} \cite{Johnson2026} characterized the shape of the cubic zone of
Voronoi type numerically.

Interface-plane coordinates are well suited to the construction of a fundamental region, which requires a choice
of description only for the generic boundaries. However, they do not lend themselves to a classification of the
symmetry strata, for two reasons. First, a crystal rotation acts simply on the two normals but changes the angle by an amount that
depends nonlinearly on all the parameters, so that the condition for a boundary to be fixed by an equivalence is
a nonlinear equation. Second, the equivalences do act on the interface matrix by linear maps of the space of
$4\times4$ matrices (as they act on the coordinates $\Phi(x)\in\R^{14}$ used here by linear maps of $\R^{14}$,
\S\ref{sec:ambient}), but the set of interface matrices is
a curved subset of the space of $4\times4$ matrices (it contains a copy of $\SO(3)$), and no analog of
Theorem~B is available that would describe its intersection with the subspace fixed by a group element; this
intersection has to be worked out separately for each element.

In octonion coordinates the equivalences act linearly, and the difference from the frame description lies in
how the $U(1)$ symmetry is treated. Two octonions $o$ and $ou$, $u\in U(1)$, describe the same boundary, so a
boundary is fixed by an element $\gamma$ when $\gamma o=ou$ for \emph{some} $u\in U(1)$, and the distance from a
boundary $x$ to the nearest symmetric copy of a boundary $y$ requires a separate closed-form minimization over
$U(1)$ for each element of $\G_P$: $|\G_P|$ such minimizations per pair of boundaries, that is $4608$ for
$m\bar3m$. In the frame description the $U(1)$ symmetry is removed once, before the group acts. The distances
from $x$ to all $|\G_P|$ symmetric copies of $y$ are then read off from a single product of the $|\G_P|\times14$
matrix with rows $\Phi(\gamma y)$, $\gamma\in\G_P$, with the vector $\Phi(x)$ (Remark~\ref{rem:vfz}). Both
computations take $O(|\G_P|)$ operations per pair; the efficiency gained by the frame description is a
constant factor and the absence of a
trigonometric solve for each group element. More important for this paper, the condition $\gamma x=x$ becomes a
pair of linear equations, which makes the enumeration of the symmetry strata finite and exact. We compare our
numerical results with those of \cite{Johnson2026} in Remark~\ref{rem:numerical}.

Finally, the forced critical points of \S\ref{sec:critical} go back to the observation of Cahn and Kalonji
\cite{CahnKalonji1982,CahnKalonji1994} that a configuration with more symmetry than its neighbors must be an
extremum of the energy by symmetry alone. Gratias and Portier \cite{GratiasPortier1982} applied the principle of symmetric criticality to the
rigid translation of one crystal with respect to the other at a fixed boundary, proving that the translations of
special symmetry are extrema without any explicit energy calculations. Theorem~F applies the same principle to the five macroscopic parameters.
Bulatov, Reed and Kumar \cite{Bulatov2014} constructed an energy function for grain boundaries in fcc metals
over all five parameters. Its construction rests on the hypothesis that the energy landscape is organized by
low-dimensional sets of special boundaries, which they call `grofs', along which the energy varies smoothly
while it has a cusp in the transverse directions; a few such sets of high symmetry serve as a scaffolding for
the interpolation in the five-dimensional space. They observed that the connectivity of these sets is
determined by crystal symmetry, and left their precise attribution as an open question. The symmetry strata
of dimension at most three are low-dimensional sets determined by symmetry alone, and by Theorem~F an invariant
function with directional derivatives is stationary or not differentiable in the directions transverse to a
stratum (\S\ref{sec:critical}); whether it has a cusp, and whether that is a minimum, symmetry does not decide.

Against this background the contributions of the present paper are the following: The frame description is a
modest reformulation of the earlier ones, but it is the step that makes a census of the strata finite: the $U(1)$
minimization is removed entirely, and every equivalence acts by one orthogonal matrix and a sign. From it follow the results that we
believe to be new: the possible dimensions of the symmetry strata (Theorem~B); the complete census of the strata
for all $32$ point groups, in exact arithmetic (Theorem~C); the classification of the isolated boundaries,
including the crossed-axis boundaries (Theorem~D); fundamental zones of Voronoi type cut out by exact linear
inequalities (Theorem~E); the forms of the
symmetry-dictated critical points (stationary or cusp) that apply to energies with cusps, together with the list of boundaries at which they
are forced (Theorem~F); and the classification of the invariant metrics, with a family of closed-form distances
without the twist symmetry (Theorem~G).

\subsection{Conventions}
Statements labeled `computer-assisted' rest on the exact computation described in \S\ref{sec:census}, and so do
the entries of the tables and the particular values quoted from them in the text (symbols of symmetry groups,
disorientation angles, the counts of Table~\ref{tab:hess}, numbers of nearest group elements). All theorems,
propositions, lemmas and corollaries not so labeled are proved in the text. Numerical observations are confined
to remarks and to \S\ref{sec:twin}, and are labeled as such.

\section{The configuration space}\label{sec:space}

\subsection{Quaternions}\label{sec:quaternions}
We recall the facts about quaternions that are used; see \cite{ConwaySmith2003,Morawiec2004}. A
\emph{quaternion} is an expression $q=q_0+q_1i+q_2j+q_3k$ with real $q_0,\dots,q_3$, multiplied by the rules
$i^2=j^2=k^2=ijk=-1$. We write $q=q_0+\mathbf q$ with \emph{scalar part} $\re q=q_0$ and \emph{vector part}
$\mathbf q=(q_1,q_2,q_3)$; the quaternions with $q_0=0$ are the \emph{purely imaginary} ones, $\im\HH$, and are
identified with the vectors of $\R^3$. In these terms the product is
\[
(p_0+\mathbf p)(q_0+\mathbf q)=\big(p_0q_0-\mathbf p\cdot\mathbf q\big)+\big(p_0\mathbf q+q_0\mathbf p+
\mathbf p\times\mathbf q\big);
\]
it is associative but not commutative. In particular $\mathbf a\mathbf b=-\mathbf a\cdot\mathbf
b+\mathbf a\times\mathbf b$ for two vectors, and $n^2=-1$ for a unit vector $n$. The \emph{conjugate} of $q$ is
$\cj q=q_0-\mathbf q$, and $\cj{pq}=\cj q\,\cj p$. The quaternions form a four-dimensional real vector space
$\HH=\R^4$ with Euclidean inner product $\ip pq=\sum_ip_iq_i=\re(\cj pq)=\re(p\cj q)$; we use repeatedly that
$\re(abc)=\re(bca)$. The quaternions of unit length form the sphere $S^3$, and $q^{-1}=\cj q$ for $q\in S^3$.

For a unit quaternion $q=\cos\frac\theta2+\sin\frac\theta2\,n$, with $n$ a unit
vector, the map $v\mapsto qv\cj q$ takes vectors to vectors and is the rotation by the angle $\theta$ about the
axis $n$. Every rotation arises in this way from exactly two unit quaternions, $q$ and $-q$; thus $S^3\to\SO(3)$
is a two-to-one homomorphism. This is the usual description of crystal orientations and misorientations by unit
quaternions, and the sign ambiguity is the source of the factor $2$ in the orders of the groups below.

For unit quaternions $a,b$ the map $x\mapsto ax\cj b$ of $\HH=\R^4$
preserves lengths. These maps are exactly the rotations of $\R^4$ (the group $\SO(4)$), the pair $(a,b)$ being
determined up to a common sign, and the maps $x\mapsto a\cj x\cj b$ are exactly the orthogonal maps of $\R^4$ of
determinant $-1$ (the elements of $\Or(4)\setminus\SO(4)$) \cite[\S4.1]{ConwaySmith2003}. The simplest of these are
the \emph{reflections}: for a unit vector $u$, the reflection in the hyperplane perpendicular to $u$ fixes every
vector of that hyperplane and reverses $u$; it is $x\mapsto x-2\ip xu\,u=-u\cj xu$. Every orthogonal map of
determinant $-1$ is a reflection followed by a rotation (if $s$ is any reflection, then $gs$ is a rotation and
$g=(gs)s$). For a linear map $g$
we write $\Fix(g)=\ker(g-1)=\{v:\ gv=v\}$ for the subspace of vectors it fixes, and $S(U)$ for the unit sphere of
a subspace $U$. This is the set of vectors of $U$ of length $1$; it is a sphere of dimension $\dim U-1$: two
points if $\dim U=1$, a circle if $\dim U=2$, a two-sphere if $\dim U=3$, and so on.

\subsection{A model for the macroscopic geometry of a grain boundary}\label{sec:model}
Consider a bicrystal: two half-spaces filled with the same crystal in two orientations, meeting in a plane. We
describe it in a Cartesian reference frame whose third axis $z$ is the normal of the interface, directed from
the first crystal ($A$) to the second ($B$). Following \cite{Francis2019}, the orientations of the two crystal
lattices in this frame are given by a pair of unit quaternions $(q_A,q_B)\in S^3\times S^3$, with the
convention that a vector with frame coordinates $v$ has coordinates $q\,v\,\cj q$ in the crystal. This uses six
parameters, one more than the five macroscopic degrees of freedom, because the first two axes of the reference
frame can be chosen freely in the interface: a rotation of the frame about its third axis by an angle $\zeta$
replaces $(q_A,q_B)$ by $(q_Au,q_Bu)$, where $u=\cos\frac\zeta2+z\sin\frac\zeta2$. These $u$ are the unit
quaternions that commute with $z$; they form a group isomorphic to the circle group, which we denote
\[
U(1)=\{u\in S^3:\ uz=zu\}=\{\cos\tfrac\zeta2+z\sin\tfrac\zeta2\}.
\]
Two pairs that differ by an element of $U(1)$ describe the same bicrystal, and the configuration space is the
set of pairs with this redundancy removed.

\begin{definition}
The \emph{configuration space} is $X=(S^3\times S^3)/U(1)$, the quotient by the free right action
$(q_A,q_B)\cdot u=(q_Au,q_Bu)$. For a configuration, $m=q_A\cj{q_B}$ is its \emph{misorientation} and
$\nA=q_Az\cj{q_A}$, $\nB=q_Bz\cj{q_B}\in S(\im\HH)$ are the interface normal in the coordinates of the two
crystals.
\end{definition}

\begin{theorem}\label{thm:frame}
The map
\[
\pi:S^3\times S^3\to\V,\qquad \pi(q_A,q_B)=(m,t)=(q_A\cj{q_B},\ q_Az\,\cj{q_B}),
\]
is a surjective submersion whose fibers are the $U(1)$-orbits. It induces a diffeomorphism $X\to\V$, equivariant
for the left actions of $S^3\times S^3$ given by $(a,b)\cdot(q_A,q_B)=(aq_A,bq_B)$ and
$(a,b)\cdot(m,t)=(am\cj b,at\cj b)$. Moreover
\begin{equation}\label{eq:tn}
t=\nA m=m\,\nB,\qquad \nA=t\,\cj m,\qquad \nB=\cj m\,t .
\end{equation}
In particular $X$ is diffeomorphic to the unit tangent bundle of $S^3$, hence to $S^3\times S^2$.
\end{theorem}
\begin{proof}
\emph{Idea.} The map $\pi$ is the orbit map of the frame $(1,z)$ under a group acting on $\V$. We show that the
action is transitive and that the stabilizer of $(1,z)$ is the diagonal copy of $U(1)$; the standard description
of a homogeneous space as a group modulo a stabilizer then gives the claim.

The group $S^3\times S^3$ acts on $\HH$ by the orthogonal maps $x\mapsto ax\cj b$, hence on $\V$, and
$\pi(a,b)=(a,b)\cdot(1,z)$ is the orbit map of the frame $(1,z)$. The action on $\V$ is transitive: given
$(m,t)\in\V$, the quaternion $n=t\cj m$ has $\re n=\ip tm=0$, so $n\in S(\im\HH)$; choose $q_A\in S^3$ with
$q_Az\cj{q_A}=n$ and put $q_B=\cj mq_A$; then $q_A\cj{q_B}=q_A\cj{q_A}m=m$ and
$q_Az\cj{q_B}=(q_Az\cj{q_A})m=nm=t$. The stabilizer of $(1,z)$ consists of the pairs with $a\cj b=1$ and
$az\cj b=z$, that is, $a=b\in U(1)$. Consequently $\pi(q_A,q_B)=\pi(q_A',q_B')$ exactly when
$(q_A',q_B')=(q_Au,q_Bu)$ for some $u\in U(1)$, so the fibers of $\pi$ are the $U(1)$-orbits. Since the orbit map
of a smooth transitive action of a compact Lie group is a submersion and induces a diffeomorphism from the
group modulo the stabilizer, $\pi$ induces a diffeomorphism of the homogeneous space
$(S^3\times S^3)/\Delta U(1)$ onto $\V$, where $\Delta U(1)$ acts on the right; this is $X$. Equivariance is
clear, and~(\ref{eq:tn}) follows from $t\cj m=q_Az\cj{q_B}q_B\cj{q_A}=\nA$ and
$\cj mt=q_B\cj{q_A}q_Az\cj{q_B}=\nB$. Finally $\V$ is the unit sphere bundle of $TS^3$ (a unit vector $t$
orthogonal to the point $m\in S^3$ is a unit tangent vector at $m$), and this bundle is trivial: explicitly,
$(m,t)\mapsto(m,t\cj m)=(m,\nA)$ is a diffeomorphism $\V\to S^3\times S^2$ with inverse $(m,n)\mapsto(m,nm)$.
\end{proof}

\plain{Once the arbitrary choice of in-plane axes is divided out, a grain boundary is exactly an orthonormal pair of
vectors $(m,t)$ in $\R^4$: $m$ is the misorientation written as a unit quaternion, and $t=\nA m$ carries the
boundary-plane normal. The set of such pairs is a compact manifold of dimension $5$: three dimensions for $m$
on the unit sphere $S^3$, and two for $t$ on the unit sphere of the three-dimensional subspace orthogonal to
$m$. For the coherent twin of a cubic crystal (rotation by $60^\circ$ about $[111]$, plane $(111)$),
$m=(\frac{\sqrt3}2,\frac1{2\sqrt3},\frac1{2\sqrt3},\frac1{2\sqrt3})$ and
$t=\nA m=(-\frac12,\frac12,\frac12,\frac12)$.}

From now on we identify $X$ with $\V$ and call its points \emph{frames} or \emph{configurations}. The two
projections $\V\to S^3$, $(m,t)\mapsto m$, and $\V\to S^2\times S^2$, $(m,t)\mapsto(\nA,\nB)$, are the
`misorientation' and `interface-plane' descriptions of the literature \cite{WolfLutsko1989,Morawiec2025}; the
second is a principal circle bundle whose fiber coordinate is the twist angle $\varphi$:
\begin{equation}\label{eq:twist}
(m,t)\ \longmapsto\ \big(\cos\tfrac\varphi2\,m+\sin\tfrac\varphi2\,t,\ \cos\tfrac\varphi2\,t-\sin\tfrac\varphi2\,m\big),
\end{equation}
which is left multiplication of $m$ and $t$ by $\cos\frac\varphi2+\nA\sin\frac\varphi2$ and fixes $\nA$, $\nB$.

\subsection{Metric}
Write $o=(q_A,q_B)/\sqrt2\in S^7\subset\HH^2$. For two configurations with representatives $o_1,o_2$ let
\begin{equation}\label{eq:Omega}
\Omega(x_1,x_2)=2\arccos\Big(\max_{u\in U(1)}\ip{o_1}{o_2u}\Big)\in[0,\pi].
\end{equation}
This is the distance of \cite{Francis2019} minimized over the $U(1)$ freedom; $\frac12\Omega$ is the restriction
to the image of $\{|q_A|=|q_B|\}$ of the Fubini--Study distance on $S^7/U(1)\cong\mathbb{CP}^3$, where $\HH^2$ is
made complex by right multiplication by $z$, and is therefore a metric. Proposition~\ref{prop:volume} below
computes the Riemannian metric $d\Omega^2$ that $\Omega$ defines infinitesimally; the geodesic distance of that
metric agrees with $\Omega$ to leading order for nearby configurations but is not equal to it, because $\Omega$
is a chordal distance.

\begin{proposition}\label{prop:dist}
Let $\Phi:\V\to\R^{14}=\HH\oplus\HH\oplus\im\HH\oplus\im\HH$,
\begin{equation}\label{eq:Phi}
\Phi(m,t)=\big(m,\ t,\ \tfrac1{\sqrt2}\,t\cj m,\ \tfrac1{\sqrt2}\,\cj mt\big)
=\big(m,t,\tfrac1{\sqrt2}\nA,\tfrac1{\sqrt2}\nB\big).
\end{equation}
Then $\Phi$ is an embedding, $|\Phi|^2=3$, and for $x_i=(m_i,t_i)$ with normals $n_{Ai},n_{Bi}$,
\begin{equation}\label{eq:dist}
\begin{aligned}
4\cos^2\frac{\Omega(x_1,x_2)}2&=1+\ip{m_1}{m_2}+\ip{t_1}{t_2}+\tfrac12\ip{n_{A1}}{n_{A2}}+\tfrac12\ip{n_{B1}}{n_{B2}},\\
\sin^2\frac{\Omega(x_1,x_2)}2&=\tfrac18\big|\Phi(x_1)-\Phi(x_2)\big|^2 .
\end{aligned}
\end{equation}
\end{proposition}
\begin{proof}
\emph{Idea.} As the frame angle $\zeta$ of $u\in U(1)$ varies, the inner product in~(\ref{eq:Omega}) is a
sinusoid $\alpha\cos\frac\zeta2-\beta\sin\frac\zeta2$, so its maximum over $U(1)$ is the amplitude
$(\alpha^2+\beta^2)^{1/2}$ and no search over $\zeta$ is needed. The amplitude is first written in components of
the two rotations that carry the crystals of the first configuration to those of the second; the rest of the proof
expresses these components through quantities that do not depend on a reference frame, namely the inner products
of the normals and of the frames $(m,t)$.

\emph{Step 1: the maximum over $U(1)$.} Let the configurations be $\pi(q_A,q_B)$ and $\pi(q_C,q_D)$ and put
$p=\cj{q_A}q_C$, $r=\cj{q_B}q_D$, with components $p=p_0+p_1i'+p_2j'+p_3z$ in an orthonormal basis $(i',j',z)$
of $\im\HH$. For $u=\cos\frac\zeta2+z\sin\frac\zeta2$, using $\ip{q_A}{q_Cu}=\re(\cj{q_A}q_Cu)$,
\[
2\ip{o_1}{o_2u}=\re(pu)+\re(ru)=(p_0+r_0)\cos\tfrac\zeta2-(p_3+r_3)\sin\tfrac\zeta2 ,
\]
whose maximum over $\zeta$ is $\big((p_0+r_0)^2+(p_3+r_3)^2\big)^{1/2}$. Hence
\[
4\cos^2\tfrac\Omega2=(p_0^2+p_3^2)+(r_0^2+r_3^2)+2(p_0r_0+p_3r_3).
\]
\emph{Step 2: the squared terms are the normals.} The $zz$ entry of the rotation $v\mapsto
pv\cj p$ is $p_0^2+p_3^2-p_1^2-p_2^2=2(p_0^2+p_3^2)-1$, and it equals
$\ip z{pz\cj p}=\ip z{\cj{q_A}n_{A2}q_A}=\ip{n_{A1}}{n_{A2}}$; so $p_0^2+p_3^2=\frac12(1+\ip{n_{A1}}{n_{A2}})$,
and likewise $r_0^2+r_3^2=\frac12(1+\ip{n_{B1}}{n_{B2}})$.

\emph{Step 3: the cross term is the frame.} We have $\ip{m_1}{m_2}=\re(q_B\cj{q_A}q_C\cj{q_D})=\re(p\,\cj
r)=\sum_ip_ir_i$ and $\ip{t_1}{t_2}=\re(q_B\cj z\cj{q_A}q_Cz\cj{q_D})=\re\big((\cj zpz)\cj
r\big)=p_0r_0-p_1r_1-p_2r_2+p_3r_3$, since $\cj zpz$ is $p$ with its vector part rotated by $\pi$ about $z$.
Adding, $\ip{m_1}{m_2}+\ip{t_1}{t_2}=2(p_0r_0+p_3r_3)$. Substituting Steps 2 and 3 into Step 1 gives the first
formula.

\emph{Step 4: the embedding.} We have $|\Phi|^2=1+1+\frac12+\frac12=3$, and by the first formula
$\ip{\Phi(x_1)}{\Phi(x_2)}=4\cos^2\frac\Omega2-1$; hence $|\Phi(x_1)-\Phi(x_2)|^2=6-2(4\cos^2\frac\Omega2-1)
=8\sin^2\frac\Omega2$, the second formula. The first two components of $\Phi$ are the frame itself, so $\Phi$ is
an injective immersion, and an embedding since $\V$ is compact.
\end{proof}

\begin{remark}\label{rem:closedform}
The maximization in~(\ref{eq:Omega}) can be carried out in closed form by solving for the angle $\zeta$
\cite{Francis2019}; the choice of the branch of the solution was corrected in \cite{JohnsonBaird2026}.
Substituting the maximizer gives $4\cos^2\frac\Omega2=(p_0+r_0)^2+(p_3+r_3)^2$ in the notation of the proof above,
which is the expression from which~(\ref{eq:dist}) was derived, so that the two give the same value. The point of
(\ref{eq:dist}) is its form: it involves no reference frame and no angle, only the misorientations and the
normals, and every equivalence acts on $\Phi$ by an orthogonal map. For example, two
configurations with the same misorientation are at distance $\Omega=\angle(n_{A1},n_{A2})$, and two twists
about the same normal, by angles $\omega_1,\omega_2$, at distance $\frac12|\omega_1-\omega_2|$.
\end{remark}

\begin{corollary}[Determinantal form of the distance]\label{cor:det}
Write a frame $x=(m,t)$ as the $4\times2$ matrix $X=[\,m\ \,t\,]$ with orthonormal columns, and for two frames
$x_1,x_2$ let
\[
M=X_1^{\top}X_2=\begin{pmatrix}\ip{m_1}{m_2}&\ip{m_1}{t_2}\\ \ip{t_1}{m_2}&\ip{t_1}{t_2}\end{pmatrix}.
\]
Then $\det M=\frac12\big(\ip{n_{A1}}{n_{A2}}+\ip{n_{B1}}{n_{B2}}\big)$, and therefore
\begin{equation}\label{eq:det}
4\cos^2\frac{\Omega(x_1,x_2)}2=1+\operatorname{tr}M+\det M=\det\big(1+X_1^{\top}X_2\big).
\end{equation}
\end{corollary}
\begin{proof}
\emph{Idea.} Both sides of the formula for $\det M$ are unchanged when the same rotation of $\R^4$ is applied
to both frames, and these rotations can move the first frame to the standard position $(1,i)$; there the
formula is a direct computation.

The first equality in~(\ref{eq:det}) follows from~(\ref{eq:dist}) once the formula for $\det M$ is shown,
since $\operatorname{tr}M=\ip{m_1}{m_2}+\ip{t_1}{t_2}$, and the second holds for every $2\times2$ matrix $M$.
Both sides of the formula for $\det M$ are unchanged when the two
frames are replaced by their images under $(m,t)\mapsto(am\cj b,at\cj b)$ with $a,b\in S^3$, which is an
orthogonal map of $\R^4$ applied to all four vectors and replaces every $\nA$ by $a\nA\cj a$ and every $\nB$ by
$b\nB\cj b$. As this action is transitive on $\V$ (Theorem~\ref{thm:frame}), we may assume $(m_1,t_1)=(1,i)$, so
that $n_{A1}=t_1\cj{m_1}=i$ and $n_{B1}=\cj{m_1}t_1=i$. Write $m_2=\mu_0+\boldsymbol\mu$ and $t_2=\tau_0+\boldsymbol\tau$ with scalar and vector
parts. The vector parts of $n_{A2}=t_2\cj{m_2}$ and of $n_{B2}=\cj{m_2}t_2$ are
$\mu_0\boldsymbol\tau-\tau_0\boldsymbol\mu\mp\boldsymbol\tau\times\boldsymbol\mu$, so that
$\ip i{n_{A2}}+\ip i{n_{B2}}=2(\mu_0\tau_1-\tau_0\mu_1)$, which is $2\det M$ because the rows of $M$ are
$(\mu_0,\tau_0)$ and $(\mu_1,\tau_1)$.
\end{proof}

The right-hand side of~(\ref{eq:det}) does not change when $X_1$ and $X_2$ are both multiplied on the left by a
matrix $g\in\Or(4)$, or on the right by a matrix $A\in\Or(2)$, since then $M$ is replaced by $A^{\top}MA$. The
left multiplications, together with $A=\mathrm{diag}(1,\pm1)$, are the maps from which the equivalences of
boundaries are built in \S\ref{sec:groups}. The right multiplications by rotations are the
twists~(\ref{eq:twist}), which are not equivalences; the meaning of this additional symmetry of $\Omega$ is
studied in \S\ref{sec:twists}, and distances that do not have it are described in \S\ref{sec:dabc}.

\begin{proposition}[Line element and volume]\label{prop:volume}
Let $(q_A,q_B)$ move to $\big(q_A(1+\frac12a),q_B(1+\frac12b)\big)$ to first order, with $a,b\in\im\HH$, and put
$\delta=b-a$, $\bar\omega=\frac12(a+b)$, and $\bar\omega_\perp$ for the component of $\bar\omega$ perpendicular
to $z$. Then
\begin{equation}\label{eq:line}
d\Omega^2=\tfrac14|\delta|^2+|\bar\omega_\perp|^2 .
\end{equation}
The Riemannian metric $\frac14d\Omega^2$ on $\V$ is invariant under $\K$ (acting as in \S\ref{sec:groups}), and
its total volume is $\pi^3/4$.
\end{proposition}
\begin{proof}
\emph{Idea.} By Proposition~\ref{prop:dist}, $\Omega$ is a function of the Euclidean distance between the
points $\Phi(x)$, so to second order $d\Omega^2$ is a multiple of $|d\Phi|^2$; we compute the first-order changes
of the four components $m,t,\nA,\nB$ of $\Phi$. The volume is then obtained from the round volume of
$S^3\times S^3$ by dividing out the length of the $U(1)$-orbits.

For small $\Omega$, (\ref{eq:dist}) gives $\frac14\Omega^2\approx\sin^2\frac\Omega2=\frac18|\Delta\Phi|^2$, that
is, $d\Omega^2=\frac12|d\Phi|^2$. To first order $dm=\frac12q_A(a-b)\cj{q_B}$, $dt=\frac12q_A(az-zb)\cj{q_B}$,
$d\nA=\frac12q_A(az-za)\cj{q_A}=q_A(a\times z)\cj{q_A}$ and $d\nB=q_B(b\times z)\cj{q_B}$. Since
$az-zb=\ip{b-a}z+(a+b)\times z$, we get $|dm|^2=\frac14|\delta|^2$,
$|dt|^2=\frac14\ip\delta z^2+|\bar\omega_\perp|^2$, $|d\nA|^2+|d\nB|^2=|a_\perp|^2+|b_\perp|^2=
2|\bar\omega_\perp|^2+\frac12|\delta_\perp|^2$. Hence $d\Omega^2=\frac12|d\Phi|^2=
\frac12\big(|dm|^2+|dt|^2+\frac12|d\nA|^2+\frac12|d\nB|^2\big)=\frac14|\delta|^2+|\bar\omega_\perp|^2$, using
$\ip\delta z^2+|\delta_\perp|^2=|\delta|^2$; this is~(\ref{eq:line}). Invariance holds
because $\K$ acts on $\Phi(\V)$ by restrictions of orthogonal maps (\S\ref{sec:ambient}), which preserve
$|d\Phi|^2$. For the volume, the
coordinates $\frac12a$, $\frac12b$ are orthonormal for the round metrics on the two factors, so the measure
$d^3a\,d^3b$ has total mass $(8\cdot2\pi^2)^2=256\pi^4$ on $S^3\times S^3$; the $U(1)$-orbits are the curves
$a=b=\zeta z$, $\zeta\in[0,4\pi)$, of length $4\pi$ in the coordinate $\bar\omega_z$, and $(a,b)\mapsto
(\delta,\bar\omega)$ has unit Jacobian, so the quotient measure $d^3\delta\,d^2\bar\omega_\perp$ has mass
$64\pi^3$. In these coordinates $\frac14d\Omega^2=\frac1{16}|\delta|^2+\frac14|\bar\omega_\perp|^2$ has volume
density $(\frac14)^3(\frac12)^2=\frac1{256}$, and the total volume is $64\pi^3/256=\pi^3/4$.
\end{proof}

\plain{The distance $\Omega$ between two boundaries is given by inner products of their misorientations and of their
normals; no minimization over an angle associated with the $U(1)$ symmetry is needed. Equivalently, each boundary is a point $\Phi(x)$ on the sphere
of radius $\sqrt3$ in $\R^{14}$, and $\Omega$ is determined by the Euclidean distance between two such
points: $\Omega=2\arcsin\big(|\Phi(x_1)-\Phi(x_2)|/(2\sqrt2)\big)$. Infinitesimally, $d\Omega^2=\frac14|\delta|^2+|\bar\omega_\perp|^2$: tilting the
boundary plane by a small angle at fixed misorientation contributes that angle to $d\Omega$, and changing the
misorientation by a small rotation contributes half of its angle.}

\section{The groups of equivalences}\label{sec:groups}

Two frames can describe the same boundary, and a frame can be mapped to itself by an operation that is a
symmetry of the boundary. Both facts are expressed by one finite group $\G_P$ of maps of $\V$, determined by the
point group $P$ of the crystal. We first describe what can be said before the crystal is specified: how an equivalence acts
on a frame, the four types of equivalence, and the symmetry group of a single boundary
(\S\ref{sec:ambient}). We then define $\G_P$ (\S\ref{sec:pointgroup}). Proofs and further discussion are in
Appendix~\ref{app:equiv}.

\subsection{Equivalences, their four types, and the symmetry group of a boundary}\label{sec:ambient}\label{sec:isotropy}
Every equivalence used in this paper acts on a frame in the same way: an orthogonal map $g$ of $\R^4$ is applied
to $m$ and to $t$, and the sign of $t$ may be reversed. We therefore let the group
$\K=\Or(4)\times\{\pm1\}$, the \emph{ambient group}, act on $\V$ by
\begin{equation}\label{eq:action}
(g,\epsilon)\cdot(m,t)=(gm,\ \epsilon\,gt),
\end{equation}
with products taken componentwise, $(g,\epsilon)(g',\epsilon')=(gg',\epsilon\epsilon')$. Two examples: the map
$(m,t)\mapsto(\cj m,\cj t)$, with $\epsilon=+1$, describes the same bicrystal seen from the other side; and
for a crystal with a center of symmetry the map $(m,t)\mapsto(m,-t)$, with $\epsilon=-1$, keeps the
misorientation and reverses both normals, $(\nA,\nB)\mapsto(-\nA,-\nB)$, which is the result of inverting the
whole bicrystal in a point of the boundary plane.

An orthogonal map $g$ of $\R^4$ either preserves or reverses orientation, and is accordingly of the form
$x\mapsto ax\cj b$ or $x\mapsto a\cj x\cj b$ with unit quaternions $a,b$ (\S\ref{sec:quaternions}). From~(\ref{eq:tn})
one finds that the two normals transform by
\begin{equation}\label{eq:normals-action}
(\nA,\nB)\longmapsto(\epsilon\,a\nA\cj a,\ \epsilon\,b\nB\cj b)\quad\text{or}\quad
(\nA,\nB)\longmapsto(-\epsilon\,a\nB\cj a,\ -\epsilon\,b\nA\cj b)
\end{equation}
respectively (for instance, in the first case $\nA=t\cj m\mapsto\epsilon\,at\cj b\,b\cj m\cj a=\epsilon\,a\nA\cj
a$). In the first case each normal is rotated within its own crystal; in the second the two normals are
exchanged. Since these are orthogonal maps of $\im\HH\oplus\im\HH$, the group $\K$ acts on $\Phi(\V)$ by
restrictions of orthogonal maps of $\R^{14}$, and by Proposition~\ref{prop:dist} it preserves the distance
$\Omega$.

\emph{The four types.} An element $(g,\epsilon)$ of $\K$, in particular every equivalence, thus has two yes-or-no properties. The first, whether $g$
contains the quaternion conjugation $x\mapsto\cj x$ (equivalently, $\det g=-1$), says
by~(\ref{eq:normals-action}) whether the two crystals are \emph{exchanged}. The second, whether $\epsilon=-1$,
says for an equivalence whether the bicrystal is replaced by its \emph{mirror image}; this meaning of the sign is established in
\S\ref{sec:pointgroup}. The four combinations are the four types of Table~\ref{tab:types}. Under composition
the types multiply like the two signs $\det g$ and $\epsilon$, so that, for example, an element of type 2
composed with one of type 3 is of type 4.

\begin{table}[h]
\caption{The four types of element $h=(g,\epsilon)$ of $\K$ and, when $h$ maps a bicrystal to itself, the kind of
symmetry operation that it is; see Figure~\ref{fig:types}.}\label{tab:types}
\begin{tabular}{@{}cllll@{}}
\toprule
type & $\epsilon$ & $g$ & crystals & symmetry operation\\
\midrule
1 & $+1$ & $a\,x\,\cj b$ & kept & rotation about the boundary normal\\
2 & $+1$ & $a\,\cj x\,\cj b$ & exchanged & two-fold rotation about an axis in the boundary plane\\
3 & $-1$ & $a\,x\,\cj b$ & kept & reflection in a plane containing the normal\\
4 & $-1$ & $a\,\cj x\,\cj b$ & exchanged & reflection in the boundary plane, inversion,\\
 & & & & or rotoinversion about the normal\\
\bottomrule
\end{tabular}
\end{table}

\begin{figure}[!tp]
\centering
\includegraphics[width=\linewidth]{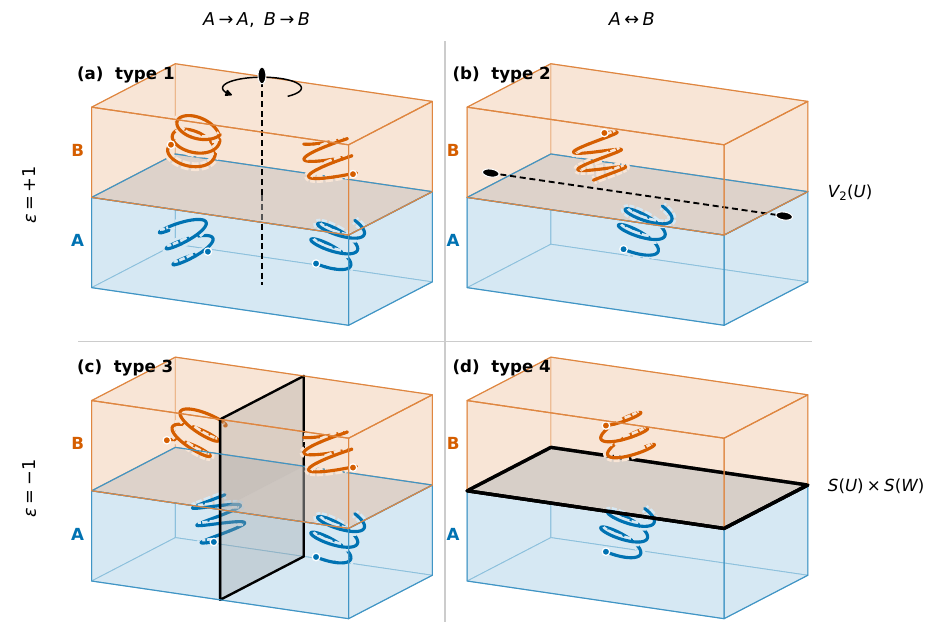}
\caption{The four types of equivalence (Table~\ref{tab:types}), each shown as a symmetry operation of a
schematic bicrystal. Crystal $A$ (blue, below) and crystal $B$ (orange, above) meet in the boundary plane
(gray). Each crystal carries a motif, a helix with a bead at one end, shown together with its image under the
operation. A rotation maps a right-handed helix to a right-handed one; an improper operation maps it to a
left-handed one. Columns: the operation maps each crystal to itself ($A\to A$, $B\to B$) or exchanges the two
crystals ($A\leftrightarrow B$). Rows: the operation is a rotation (sign $\epsilon=+1$ in the notation of
\S\ref{sec:ambient}) or an improper operation ($\epsilon=-1$). (a) Type 1: a rotation about the boundary
normal, here two-fold (dashed axis). (b) Type 2: a two-fold rotation about an axis lying in the boundary plane
(dashed). (c) Type 3: a reflection in a plane containing the normal (dark plane). (d) Type 4: here the
reflection in the boundary plane (heavy outline); the inversion in a point of the boundary plane and the
rotoinversions about the normal are of the same type. At the right: the set of frames fixed by a group of
equivalences (Theorem~\ref{thm:fix}) is $V_2(U)$, the orthonormal pairs in a subspace $U\subset\R^4$, if all its
elements have $\epsilon=+1$, and $S(U)\times S(W)$, a product of unit spheres of two subspaces, as soon as one
has $\epsilon=-1$.}
\label{fig:types}
\end{figure}

\emph{The symmetry group of a boundary.} Let $\G\subset\K$ be a subgroup; from
\S\ref{sec:pointgroup} on, $\G=\G_P$. For $x\in\V$ let $\G_x=\{h\in\G:\ hx=x\}$, the \emph{isotropy group} of
$x$: the elements of $\G$ that map the frame to itself. For $\G=\G_P$ its elements are the symmetry operations
of the bicrystal, and
$\G_x$ is isomorphic to the point group of the bicrystal as defined in bicrystallography
\cite{PondVlachavas1983,Vlachavas1985}. As a symmetry operation, an element of each of the four types is an
operation of a definite geometric kind (last column of Table~\ref{tab:types}; Figure~\ref{fig:types}), which
determines the Schoenflies symbol of $\G_x$ used in the tables below. For example, the rotations about the
normal that are symmetries of a twist boundary (the four-fold rotation for a twist boundary on $\{100\}$) are
of type 1, and the reflection in the boundary plane, a symmetry of the coherent twin boundary, is of type 4
(its three mirror planes containing the normal are of type 3).

The element $-1:=(-\mathrm{id},+1)$, $(m,t)\mapsto(-m,-t)$, of type 1, fixes no frame. It corresponds to the
choice of sign of a quaternion representing a rotation, and the physical configuration space is
$\V/\{\pm1\}\cong(\SO(3)\times\SO(3))/\SO(2)$. Since $-1\notin\G_x$, the group $\G_x$ maps isomorphically onto the
isotropy group of the image of $x$ in $\V/\{\pm1\}$ under $\G/\{\pm1\}$ whenever $-1\in\G$, as is the case for $\G_P$ (Proposition~\ref{prop:group}).

\subsection{The group of equivalences of a crystal}\label{sec:pointgroup}
Let $P\subset\Or(3)$ be a finite group, here one of the $32$ crystallographic point groups. Unit quaternions
describe rotations only, so we write each
improper operation of $P$ (a mirror, the inversion, a rotoinversion) as the inversion $-1\in\Or(3)$ composed with a
rotation $R$. The point group then enters through two sets of rotations,
\[
G=P\cap\SO(3),\qquad C=\{R\in\SO(3):\ -R\in P\}:
\]
$G$ is the rotation subgroup of $P$, and $C$ consists of the rotation parts of its improper operations. Exactly
one of three cases occurs (Appendix~\ref{app:cases}):
\begin{itemize}
\item $P$ is \emph{chiral}: it contains rotations only, and $C=\emptyset$. Example: $P=432$.
\item $P$ is \emph{centrosymmetric}: it contains the inversion, and $C=G$. Example: $P=m\bar3m$, with $G=C=432$.
\item $P$ has improper operations but not the inversion: $C$ has as many elements as $G$ and none in common
with it. Example: $P=\bar43m$, with $G=23$ and $C=432\setminus23$.
\end{itemize}
We write $\Ghat,\Chat\subset S^3$ for the sets of unit quaternions $\pm q$ representing the rotations in $G$ and
in $C$. For $m\bar3m$, $\Ghat=\Chat$ is the binary octahedral group of order $48$.

Every equivalence of boundaries is a composite of operations of three kinds. Write
$L_{a,b}$ for the map $x\mapsto ax\cj b$ of $\HH$ and $E$ for quaternion conjugation $x\mapsto\cj x$.
\begin{itemize}
\item[(i)] \emph{Crystal symmetry}: $(L_{a,b},+1)$ with $a,b\in\Ghat$, $(m,t)\mapsto(am\cj b,at\cj b)$. A
symmetry rotation is applied to the lattice of each crystal. The bicrystal is unchanged; only its description
changes. (For $a=-1$, $b=1$ this is the element $-1$.)
\item[(ii)] \emph{View from the other side}: $(E,+1)$, $(m,t)\mapsto(\cj m,\cj t)$. The bicrystal is turned
over by a $180^\circ$ rotation about an axis in the boundary plane, so that the two crystals exchange their
roles and the normal is reversed. Again the bicrystal is unchanged.
\item[(iii)] \emph{Mirror image}: $(L_{a,b},-1)$ with $a,b\in\Chat$. The whole bicrystal is inverted in a point
of the boundary plane, which produces its mirror image. This is available only when $P$ has improper operations
($C\neq\emptyset$), since only then is the inverted crystal a rotated copy of the original one. For
centrosymmetric $P$ it includes $I=(\mathrm{id},-1)$, $(m,t)\mapsto(m,-t)$.
\end{itemize}
Remark~\ref{rem:physical} in Appendix~\ref{app:equiv} derives these formulas from operations on the pair of
crystal orientations $(q_A,q_B)$.

\begin{definition}\label{def:Gamma}
$\G_P\subset\K$ is the set of elements $(g,\epsilon)$ with
\[
g(x)=a\,x\,\cj b\quad\text{or}\quad g(x)=a\,\cj x\,\cj b,\qquad
(a,b)\in\Ghat\times\Ghat\ \text{if }\epsilon=+1,\qquad (a,b)\in\Chat\times\Chat\ \text{if }\epsilon=-1 .
\]
The \emph{structural group} is $\G_P^{\,s}=\G_P\cap(\Or(4)\times\{1\})=\G_G$.
\end{definition}

Thus $\G_P$ consists of the operations (i)--(iii) and their composites: $(L_{a,b}E,\epsilon)$ is
$(L_{a,b},\epsilon)$ composed with $(E,+1)$.

\begin{proposition}\label{prop:group}
$\G_P$ is a subgroup of $\K$ containing $-1$, of order $4|G|^2$ if $P$ is chiral and $8|G|^2$ otherwise. It acts
on $\V$ by isometries of $\Omega$.
\end{proposition}
The proof is a direct verification (Appendix~\ref{app:cases}). For $m\bar3m$, where $|G|=24$, the group $\G_P$ has
$8\cdot24^2=4608$ elements.

The three kinds of operation account for the four types of Table~\ref{tab:types}. In a composite of
operations (i)--(iii), the conjugation is present, so that the crystals are exchanged, exactly when (ii) has
been used an odd number of times; and $\epsilon=-1$ exactly when (iii), which produces the mirror image, has
been used an odd number of times. Operations of kind (i) change neither property. Hence the \emph{case} of the
point group decides which \emph{kinds} of operation exist, (i) and (ii) always and (iii) unless $P$ is
chiral, and these decide which \emph{types} of element occur: types 1 and 2 always, types 3 and 4 unless $P$
is chiral (Table~\ref{tab:three-lists}). The type refers to the element as it acts on frames, where the first
crystal remains the first: an operation (iii) alone, such as $I$, contains no conjugation, although the
inversion moves each crystal to the other side of the plane. An inversion that is a \emph{symmetry} of a
bicrystal maps crystal $A$ onto crystal $B$; it is a composite of (iii) with (ii) and is of type 4
(Remark~\ref{rem:physical}).

\begin{table}[h]
\caption{The three cases of the point group $P$, the kinds of operation they provide, and the resulting types
of element of $\G_P$.}\label{tab:three-lists}
\begin{tabular}{@{}lllll@{}}
\toprule
point group $P$ & example & kinds of operation & types of element & $|\G_P|$\\
\midrule
chiral ($C=\emptyset$) & $432$ & (i), (ii) & 1, 2 & $4|G|^2$\\
centrosymmetric ($C=G$) & $m\bar3m$ & (i), (ii), (iii) including $I$ & 1, 2, 3, 4 & $8|G|^2$\\
improper, no inversion & $\bar43m$ & (i), (ii), (iii) & 1, 2, 3, 4 & $8|G|^2$\\
\bottomrule
\end{tabular}
\end{table}

The elements with $\epsilon=+1$, of types 1 and 2, form the structural group $\G_P^{\,s}$: they relate
descriptions of one and the same bicrystal. The elements with $\epsilon=-1$ relate a bicrystal to its mirror
image, which is in general a different structure but has the same value of every scalar property
(\S\ref{sec:intro}), such as the excess energy \cite{JohnsonBaird2026}. \emph{In this paper we work with
$\G_P$ unless stated otherwise.} Since $\G_P^{\,s}=\G_G$, every result for $\G_P$ yields the corresponding
result for structural equivalence on replacing $P$ by its rotation group $G$ (for $m\bar3m$: by $432$);
Appendix~\ref{app:equiv} discusses the two groups and their relation to the literature.

Two classes of frames are named for later use.

\begin{definition}\label{def:trivial}
A configuration $(m,t)$ is \emph{trivial} if $m\in\Ghat$. The set $\mathcal N_P$ of trivial configurations is
$\G_P$-invariant, and is a disjoint union of $2|G|$ two-spheres.
\end{definition}
For a trivial configuration the misorientation is a symmetry rotation of the crystal, so the two lattices
coincide: there is no boundary, only a perfect crystal with a marked plane. In the diagram of strata of
Figure~\ref{fig:skeleton} the trivial configurations that form zero-dimensional strata are labeled NB (`no
boundary').

A configuration $x$ is called \emph{achiral} if some element of $\G_x$ has $\epsilon=-1$, that is, is of type
3 or 4. Since the elements with $\epsilon=-1$ relate a bicrystal to its mirror image, an achiral boundary is one
that is structurally equivalent to its own mirror image (\S\ref{sec:chirality}). For example, let $P$ be
centrosymmetric and let $n\in S(\im\HH)$ be any unit normal. The frame $(m,t)=(n,-1)$ has $\nA=t\cj m=n$ and
$\nB=\cj m\,t=n$, and its misorientation is the rotation by $\pi$ about the normal. It is fixed by the element
$(-E,-1)$, $(m,t)\mapsto(-\cj m,\cj t)$, which lies in $\G_P$ because $-1\in\Chat=\Ghat$, and is of type 4: the
boundary plane is a mirror plane of the bicrystal, as in Figure~\ref{fig:types}(d), each crystal being the
mirror image of the other. For $m\bar3m$ and $n$ along a $\langle111\rangle$ direction this boundary is the
coherent twin boundary.

\section{Fixed-point sets and symmetry strata}\label{sec:fixed}

This section determines, for an arbitrary group $H$ of equivalences, the set of boundaries that $H$ leaves
fixed (Theorem~\ref{thm:fix}), and then sorts all boundaries by their symmetry group into finitely many
\emph{symmetry strata} (Proposition~\ref{prop:strata}). The census of \S\ref{sec:census} and the classification of
the isolated boundaries in \S\ref{sec:isolated} are built on these two results.

\subsection{Fixed-point sets}
An element $h=(g,\epsilon)\in\K$ fixes the frame $(m,t)$ if and only if $m\in\Fix(g)$ and
$t\in\Fix(\epsilon g)$. For a subgroup $H\subset\K$ put
\begin{equation}\label{eq:UW}
U_H=\bigcap_{(g,\epsilon)\in H}\Fix(g),\qquad W_H=\bigcap_{(g,\epsilon)\in H}\Fix(\epsilon g),
\end{equation}
so that $\V^H=\{(m,t)\in\V:\ m\in U_H,\ t\in W_H\}$.

\begin{theorem}\label{thm:fix}
Let $H$ be a subgroup of $\K$, $U=U_H$, $W=W_H$, $u=\dim U$, $w=\dim W$.
\begin{enumerate}
\item[(a)] If $H\subset\Or(4)\times\{1\}$, then $U=W$ and $\V^H=V_2(U)$, the set of orthonormal $2$-frames in
$U$. It is empty if $u\le1$, and otherwise a closed submanifold of dimension $2u-3\in\{1,3,5\}$.
\item[(b)] Otherwise $U\perp W$ and $\V^H=S(U)\times S(W)$, where $S(U)$ denotes the unit sphere of $U$, of
dimension $u-1$ (two points, a circle or a two-sphere for $u=1,2,3$). It is empty if $u=0$ or $w=0$, and
otherwise a closed submanifold of dimension $u+w-2\in\{0,1,2\}$.
\end{enumerate}
In particular $\dim\V^H\neq4$, and $\dim\V^H\le2$ unless $H\subset\Or(4)\times\{1\}$.
\end{theorem}
\begin{proof}
\emph{Idea.} The conditions on $m$ and on $t$ are separate linear conditions; the only coupling is
$\ip mt=0$, which is either a genuine condition (case (a)) or automatic (case (b)).

(a) If all $\epsilon=1$, the two intersections in~(\ref{eq:UW}) coincide, so $U=W$, and $\V^H$ is the set of
orthonormal pairs in $U$. This is empty if $u\le1$. For $u\ge2$ it is the Stiefel manifold $V_2(U)$, a compact
submanifold of $\V$ of dimension $(u-1)+(u-2)=2u-3$ ($u-1$ for the unit vector $m\in U$, $u-2$ for the unit
vector $t\in U$ perpendicular to it); as $2\le u\le4$, this is $1$, $3$ or $5$.

(b) Let $(g_0,-1)\in H$. Then $U\subset\Fix(g_0)=\ker(g_0-1)$ and $W\subset\Fix(-g_0)=\ker(g_0+1)$.
Eigenspaces of an orthogonal map for different eigenvalues are orthogonal, so $U\perp W$. The condition
$\ip mt=0$ is then automatic, and $\V^H=S(U)\times S(W)$, which is empty if $u=0$ or $w=0$ and otherwise a
compact submanifold of dimension $(u-1)+(w-1)$. Since $U\perp W$ in $\R^4$, $u+w\le4$, so this dimension is at
most $2$.

The final assertion follows: the dimension is odd in case (a) and at most $2$ in case (b).
\end{proof}

\plain{The set of boundaries fixed by a group $H$ of symmetry operations is cut out by linear conditions: $m$ must lie
in a subspace $U\subset\R^4$ and $t$ in a subspace $W$. If no operation in $H$ involves the mirror-image
identification ($\epsilon=-1$), then $U=W$ and the fixed set consists of the orthonormal pairs in $U$. If
$\dim U=u$ there are $u-1$ parameters for the unit vector $m$ and $u-2$ for the unit vector $t$ perpendicular to
it, $2u-3$ in all; for example $3+2=5$ for $u=4$ (no symmetry at all, a general boundary). Otherwise $U\perp W$,
$m$ and $t$ are chosen independently on the unit spheres of $U$ and $W$, and the dimension is
$(\dim U-1)+(\dim W-1)\le2$, because $\dim U+\dim W\le4$. Dimension $4$ never occurs. The reason is that a
reflection of $\R^4$ fixes a hyperplane, which meets the sphere of misorientations in a set of codimension one,
but a boundary is fixed only if \emph{both} $m$ and $t$ lie in that hyperplane, which is two independent
conditions.}

We call a pair $(U,W)$ of subspaces of $\R^4$ \emph{admissible} if either $U=W$ and $u\ge2$, or $U\perp W$ and
$u,w\ge1$, and write $F(U,W)=\{(m,t)\in\V:\ m\in U,\ t\in W\}\neq\emptyset$. The pair is recovered from
$F(U,W)$ as the pair of linear spans of its two components. By Theorem~\ref{thm:fix}, the non-empty
fixed-point sets are exactly the sets $F(U_H,W_H)$ with $(U_H,W_H)$ admissible.

\begin{lemma}\label{lem:subflat}
Let $(U,W)$, $(U',W')$ be admissible with $U'\subset U$, $W'\subset W$ and $(U',W')\neq(U,W)$. Then
$\dim F(U',W')<\dim F(U,W)$.
\end{lemma}
\begin{proof}
\emph{Idea.} Compare the dimension formulas of Theorem~\ref{thm:fix} for each combination of the two kinds of
pair. If both pairs are of the first kind ($U=W$, $U'=W'$), then $u'<u$ and $2u'-3<2u-3$. If both are of the
second kind, then $u'\le u$, $w'\le w$ with one inequality strict, and $u'+w'-2<u+w-2$. If $U'\perp W'$ and
$U=W$, then $U'\oplus W'\subset U$, so $u'+w'\le u$ and $u'+w'-2\le u-2<2u-3$ because $u\ge2$. The remaining
combination, $U'=W'$ with $U\perp W$, does not occur: $U'\subset U\cap W=0$ contradicts $u'\ge2$.
\end{proof}

\subsection{Symmetry strata}
Let $\G\subset\K$ be a finite subgroup. For a subgroup $H\subset\G$ let $\V_H=\{x:\ \G_x=H\}$ and
$\V_{(H)}=\G\cdot\V_H$, the set of points whose isotropy group is conjugate to $H$. Since $\G_{\gamma
x}=\gamma\G_x\gamma^{-1}$, these are the boundaries whose symmetry group is $H$ in some equivalent description
of the boundary. The non-empty sets $\V_{(H)}$ are the \emph{symmetry strata} (the orbit-type strata of
\cite{Bredon1972}); in crystallographic terms they are the analog of the Wyckoff positions of a space group,
$\G_x$ being the site symmetry and $|\G|/|\G_x|$ the multiplicity (the number of frames equivalent to $x$; since
$x$ and $-x$ describe the same boundary, the number of distinct descriptions is half of it).

\begin{proposition}\label{prop:strata}
If $H$ is an isotropy group, $\V_H$ is an open dense subset of $\V^H$, and $\V_{(H)}$ is a submanifold of $\V$,
of pure dimension $\dim\V^H\in\{0,1,2,3,5\}$, which we call the dimension of the stratum.
\end{proposition}
\begin{proof}
\emph{Idea.} The points of $\V^H$ with more symmetry than $H$ lie in finitely many fixed-point sets of
smaller dimension; removing them leaves an open dense set.

\emph{Step 1: $\V_H$ is open and dense in $\V^H$.} A point of $\V^H$ has isotropy group containing $H$, so
$\V^H\setminus\V_H$ is the union of the sets $\V^{H'}$ over the finitely many subgroups $H'\supsetneq H$ of
$\G$. Each non-empty $\V^{H'}$ is $F(U_{H'},W_{H'})$ with $(U_{H'},W_{H'})$ admissible and contained in
$(U_H,W_H)$. The two pairs differ: a point $x$ with $\G_x=H$ lies in $\V^H$ but not in $\V^{H'}$, since
$H'\not\subset\G_x$. By Lemma~\ref{lem:subflat}, $\V^{H'}$ is therefore a closed submanifold of $\V^H$ of smaller
dimension. As $\V^H$ has pure dimension (Theorem~\ref{thm:fix}), the complement of a finite union of such sets
is open and dense in it. In particular $\V_H$ is a submanifold of $\V$ of dimension $\dim\V^H$.

\emph{Step 2: the union over conjugates.} The finitely many sets $\gamma\V_H=\V_{\gamma H\gamma^{-1}}$ are
pairwise equal or disjoint. Two different ones are separated: if $H'=\gamma H\gamma^{-1}\ne H$, the closure of
$\V_{H'}$ lies in $\V^{H'}$, which does not meet $\V_H$, because a point $x\in\V_H\cap\V^{H'}$ would have
$H'\subset\G_x=H$, which is impossible as $|H'|=|H|$ and $H'\neq H$. So each of them is open in the union, and
the union $\V_{(H)}$ is a submanifold of the same dimension.
\end{proof}

\plain{The boundaries whose symmetry group is exactly $H$ are obtained from the family of boundaries with at
least the symmetry $H$ by removing the finitely many smaller families that have more symmetry. What remains is
an open dense part of the family, so the stratum has the same number of free parameters as the family. For
example, the $\{100\}$ twist boundaries of a cubic crystal form a circle (the twist angle); removing the perfect
crystal and the $45^\circ$ twist, which have more symmetry, leaves the stratum of $\{100\}$ twist boundaries, of
dimension $1$.}

\begin{corollary}[No walls]\label{cor:nowalls}
For every finite $\G\subset\K$ the set of points of $\V$ with non-trivial isotropy is a finite union of closed
submanifolds of dimension at most $3$. There is no stratum of dimension $4$.
\end{corollary}
\begin{proof}
The set is the union of the fixed-point sets $\V^H$ of the finitely many non-trivial subgroups $H\subset\G$. If
$H\subset\Or(4)\times\{1\}$ is non-trivial, it contains some $(g,1)$ with $g\ne1$, so $u\le\dim\Fix(g)\le3$
and $\dim\V^H\le3$; otherwise $\dim\V^H\le2$ (Theorem~\ref{thm:fix}). The second statement is
Proposition~\ref{prop:strata}.
\end{proof}

The name refers to the consequence drawn in \S\ref{sec:zones}: a fundamental zone of $\V$, unlike the
fundamental zone of misorientations, has no mirror walls, since a wall would be a four-dimensional family of
boundaries with a common symmetry.

\begin{proposition}\label{prop:three}
For every finite $P\subset\Or(3)$ the action of $\G_P$ on $\V$ has exactly one stratum of dimension $5$ (the
points with trivial isotropy) and exactly one of dimension $3$. The latter is the stratum of the group of
order two generated by $(\rho_1,+1)$, where $\rho_s(x)=-s\,\cj x\,s$ is the reflection of $\R^4$ in the
hyperplane $s^\perp$; its closure is $\G_P\cdot V_2(\im\HH)$, the set of configurations that are equivalent to
one whose misorientation is a rotation by $\pi$ about an axis lying in the interface.
\end{proposition}
\begin{proof}
\emph{Idea.} By Theorem~\ref{thm:fix} the dimensions $5$ and $3$ occur only in case (a) with $u=4$ and $u=3$;
we identify the groups that fix all of $\R^4$, respectively a hyperplane, and show that the latter are all
conjugate.

\emph{Dimension $5$.} Here $U=\R^4$, so every element of $H$ is $(1,1)$: $H$ is trivial. The points with
trivial isotropy form a stratum, non-empty by Corollary~\ref{cor:nowalls}.

\emph{Dimension $3$: the possible groups.} Here $H\subset\Or(4)\times\{1\}$ and $u=3$, so every $g$ with
$(g,1)\in H$ fixes the hyperplane $U$ pointwise and is either the identity or the reflection $\rho$ in $U$.
Hence $H=\{1,(\rho,1)\}$. A reflection in $v^\perp$ is $x\mapsto-v\cj xv$; it has the form $L_{a,b}E$ with
$(a,b)=\pm(-v,\cj v)$, and so belongs to $\G_P$ exactly when $v\in\Ghat$. The elements $(\rho_s,1)$,
$s\in\Ghat$, are all conjugate in $\G_P$: $L_{a,b}\,\rho_s\,L_{a,b}^{-1}=\rho_{as\cj b}$, and $a=s'\cj s$,
$b=1$ carries $\rho_s$ to $\rho_{s'}$. So there is at most one stratum of dimension $3$.

\emph{Dimension $3$: existence.} For $s\in\Ghat$ the elements of $\G_P$ fixing $V_2(s^\perp)$ pointwise are $1$
and $(\rho_s,1)$, since such an element $(g,\epsilon)$ must have $g=\epsilon g=1$ on $s^\perp$. A point $x$ of
$V_2(s^\perp)$ whose isotropy group is larger lies in the fixed-point set $\V^{\G_x}$, which is then properly
contained in $V_2(s^\perp)$ and so of smaller dimension (Lemma~\ref{lem:subflat}); as there are finitely many
such sets, the points of $V_2(s^\perp)$ with isotropy group exactly $\{1,(\rho_s,1)\}$ form an open dense subset.
Taking $s=1$, the closure of the stratum is $\G_P\cdot V_2(\im\HH)$.

Finally, $(m,t)\in V_2(\im\HH)$ means that $m$ is a rotation by $\pi$ about the axis $m$ and that
$\nA=t\cj m$, the product of two orthogonal imaginary units, is perpendicular to it.
\end{proof}

\plain{For every crystal class there is exactly one three-parameter family of symmetric boundaries: those
in which the second crystal is the first rotated by $180^\circ$ about an axis lying in the boundary plane (two
parameters for the plane, one for the direction of the axis in it). Their symmetry is that two-fold axis. All
other symmetric boundaries have at most two free parameters, or lie in this family.}

\section{The symmetry strata of the crystallographic point groups}\label{sec:census}

This section states a finite computation of all symmetry strata (\S\ref{sec:enumeration}) and gives its result
for the $32$ point groups, with a particular focus on cubic crystals (\S\ref{sec:cubic}).

\subsection{The enumeration and its result}\label{sec:enumeration}
Let $\G\subset\K$ be finite. For $h=(g,\epsilon)\in\G$ put $U_h=\Fix(g)$, $W_h=\Fix(\epsilon g)$, and for a
subset $S\subset\G$ put $U_S=\bigcap_{h\in S}U_h$, $W_S=\bigcap_{h\in S}W_h$; these depend only on the subgroup
generated by $S$. By Theorem~\ref{thm:fix} the non-empty fixed-point sets $\V^H$ of subgroups $H\subset\G$ are
the sets $F(U_H,W_H)$ with $(U_H,W_H)$ admissible; from now on `fixed-point set' (or `fixed set') means one of
these. Let $\mathcal F$ be the (finite) collection of all of them. For $F\in\mathcal F$ let
$\Stab(F)=\{h\in\G:\ hx=x\ \forall x\in F\}$, the pointwise stabilizer of $F$: the group of the symmetry
operations common to all boundaries in $F$. Proposition~\ref{prop:galois} below shows that the symmetry
strata correspond to the $\G$-orbits on $\mathcal F$, which leads to the following procedure.

\begin{center}
\fbox{\begin{minipage}{0.94\linewidth}\small
\textbf{Algorithm} (symmetry strata of $\V$ under $\G_P$).\\[2pt]
\textbf{Input:} generators of the point group $P$, as unit quaternions with a flag for improper elements.\\
\textbf{1. Group.} Generate $\Ghat$ and $\Chat$. List the distinct elements $h=(g,\epsilon)$ of $\G_P$: the
$4\times4$ matrices $g$ of $x\mapsto ax\cj b$ and $x\mapsto a\cj x\cj b$ with $(a,b)\in\Ghat\times\Ghat$
($\epsilon=+1$) or $(a,b)\in\Chat\times\Chat$ ($\epsilon=-1$).\\
\textbf{2. Elementary pairs.} For each $h$ compute $U_h=\ker(g-1)$ and $W_h=\ker(\epsilon g-1)$, in a canonical
form (reduced row echelon basis). Keep the admissible pairs: $U=W$ with $\dim U\ge2$, or $U\perp W$ with
$\dim U,\dim W\ge1$.\\
\textbf{3. Closure.} $\mathcal F\leftarrow$ admissible elementary pairs. Repeat until nothing new appears: for
$(U,W)\in\mathcal F$ and each elementary pair $(U_h,W_h)$, form $(U\cap U_h,\,W\cap W_h)$ and add it to
$\mathcal F$ if it is admissible.\\
\textbf{4. Strata.} Partition $\mathcal F$ into orbits under $(U,W)\mapsto(gU,gW)$, $(g,\epsilon)\in\G_P$. Each
orbit is one symmetry stratum, of dimension $2\dim U-3$ if $U=W$ and $\dim U+\dim W-2$ otherwise; its symmetry
group is $\{h:\ U\subset U_h,\ W\subset W_h\}$.\\
\textbf{Output:} the numbers $s_d$ of strata of each dimension $d$; for $d=0$, whether the misorientation
(the unit vector spanning $U$) is a symmetry rotation of the crystal, and the number of $\G_P$-orbits on the
points $(\pm m,\pm t)$.
\end{minipage}}
\end{center}

\noindent The computation is exact. For the crystallographic point groups in their standard settings the
elements of $\Ghat$ and $\Chat$ have coordinates in the field $k=\Q(\sqrt2,\sqrt3)$ of the numbers
$a+b\sqrt2+c\sqrt3+d\sqrt6$ with rational $a,b,c,d$ (the half-angles of the crystallographic rotations have
cosines and sines $0$, $\frac12$, $\frac{\sqrt2}2$, $\frac{\sqrt3}2$, $1$), hence so have the matrices of all
elements of $\G_P$, and equality, inclusion, orthogonality and dimensions of the subspaces that occur are decided
by exact linear algebra over $k$. A complete Python program implementing the algorithm for the $32$ point groups,
using only exact arithmetic and the standard library, is listed in Appendix~\ref{app:code}.

\begin{theorem}[computer-assisted]\label{thm:census}
For each of the $32$ crystallographic point groups $P$, the number of fixed-point sets of $\G_P$, the numbers
$s_d$ of symmetry strata of dimension $d$, the number $\iota$ of zero-dimensional strata consisting of
non-trivial configurations, and the number $\iota^*$ of $\G_P$-orbits of non-trivial isolated points are those
of Table~\ref{tab:census}. There are $6095$ fixed-point sets and $404$ strata in all. For $P=m\bar3m$ the strata,
their isotropy groups and representative fixed-point sets are those of Tables~\ref{tab:cubic}
and~\ref{tab:cubic-sets}.
\end{theorem}

\begin{table}[t]
\caption{The symmetry strata of $\V$ under $\G_P$ for the $32$ crystallographic point groups
(Theorem~\ref{thm:census}). Type: c centrosymmetric, e chiral (enantiomorphic), a acentric and achiral. Sets:
number of fixed-point sets. $s_d$:
number of strata of dimension $d$; $\iota$: number of zero-dimensional strata of non-trivial configurations;
$\iota^*$: number of orbits of non-trivial isolated points. The structural group $\G_P^{\,s}$ of any $P$ has the
census of the row of its rotation group $G=P\cap\SO(3)$.}\label{tab:census}
\centering\small
\begin{tabular}{@{}lrrrrrrrrrrr@{}}
\toprule
$P$ & $|P|$ & type & $|\Gamma_P|$ & sets & $s_0$ & $s_1$ & $s_2$ & $s_3$ & $s_5$ & $\iota$ & $\iota^{\ast}$\\
\midrule
$1$ & 1 & e & 4 & 2 & 0 & 0 & 0 & 1 & 1 & 0 & 0\\
$\bar{1}$ & 2 & c & 8 & 4 & 0 & 0 & 2 & 1 & 1 & 0 & 0\\
\addlinespace[2pt]
$2$ & 2 & e & 16 & 5 & 0 & 2 & 0 & 1 & 1 & 0 & 0\\
$m$ & 2 & a & 8 & 8 & 0 & 2 & 4 & 1 & 1 & 0 & 0\\
$2/m$ & 4 & c & 32 & 19 & 2 & 4 & 4 & 1 & 1 & 1 & 1\\
\addlinespace[2pt]
$222$ & 4 & e & 64 & 23 & 0 & 6 & 0 & 1 & 1 & 0 & 0\\
$mm2$ & 4 & a & 32 & 33 & 4 & 6 & 5 & 1 & 1 & 3 & 5\\
$mmm$ & 8 & c & 128 & 145 & 12 & 12 & 8 & 1 & 1 & 9 & 9\\
\addlinespace[2pt]
$4$ & 4 & e & 64 & 7 & 0 & 2 & 0 & 1 & 1 & 0 & 0\\
$\bar{4}$ & 4 & a & 32 & 13 & 2 & 2 & 2 & 1 & 1 & 1 & 1\\
$4/m$ & 8 & c & 128 & 33 & 2 & 4 & 4 & 1 & 1 & 1 & 1\\
$422$ & 8 & e & 256 & 59 & 0 & 6 & 0 & 1 & 1 & 0 & 0\\
$4mm$ & 8 & a & 128 & 95 & 4 & 6 & 5 & 1 & 1 & 3 & 5\\
$\bar{4}2m$ & 8 & a & 128 & 79 & 4 & 6 & 3 & 1 & 1 & 3 & 3\\
$4/mmm$ & 16 & c & 512 & 477 & 12 & 12 & 8 & 1 & 1 & 9 & 9\\
\addlinespace[2pt]
$3$ & 3 & e & 36 & 6 & 0 & 2 & 0 & 1 & 1 & 0 & 0\\
$\bar{3}$ & 6 & c & 72 & 18 & 2 & 2 & 2 & 1 & 1 & 1 & 1\\
$32$ & 6 & e & 144 & 27 & 0 & 3 & 0 & 1 & 1 & 0 & 0\\
$3m$ & 6 & a & 72 & 60 & 4 & 4 & 4 & 1 & 1 & 3 & 5\\
$\bar{3}m$ & 12 & c & 288 & 141 & 4 & 5 & 4 & 1 & 1 & 2 & 2\\
\addlinespace[2pt]
$6$ & 6 & e & 144 & 9 & 0 & 2 & 0 & 1 & 1 & 0 & 0\\
$\bar{6}$ & 6 & a & 72 & 26 & 2 & 4 & 4 & 1 & 1 & 1 & 1\\
$6/m$ & 12 & c & 288 & 47 & 2 & 4 & 4 & 1 & 1 & 1 & 1\\
$622$ & 12 & e & 576 & 111 & 0 & 6 & 0 & 1 & 1 & 0 & 0\\
$6mm$ & 12 & a & 288 & 189 & 4 & 6 & 5 & 1 & 1 & 3 & 5\\
$\bar{6}m2$ & 12 & a & 288 & 203 & 6 & 7 & 5 & 1 & 1 & 4 & 6\\
$6/mmm$ & 24 & c & 1152 & 1001 & 12 & 12 & 8 & 1 & 1 & 9 & 9\\
\addlinespace[2pt]
$23$ & 12 & e & 576 & 63 & 0 & 3 & 0 & 1 & 1 & 0 & 0\\
$m\bar{3}$ & 24 & c & 1152 & 345 & 4 & 5 & 3 & 1 & 1 & 2 & 2\\
$432$ & 24 & e & 2304 & 219 & 0 & 4 & 0 & 1 & 1 & 0 & 0\\
$\bar{4}3m$ & 24 & a & 1152 & 567 & 6 & 5 & 3 & 1 & 1 & 4 & 6\\
$m\bar{3}m$ & 48 & c & 4608 & 2061 & 8 & 8 & 5 & 1 & 1 & 5 & 5\\
\bottomrule
\end{tabular}

\end{table}

\plain{Table~\ref{tab:census} is the analog, for the five-dimensional space of grain boundaries, of the table of
Wyckoff positions of a space group. For each crystal class it gives the number of symmetry strata (kinds of
boundary with equivalent symmetry groups) of each dimension. For $m\bar3m$ (last row) there are $23$: the
generic one of dimension $5$, one of dimension $3$, five of dimension $2$, eight of dimension $1$, and eight of
dimension $0$ (Table~\ref{tab:cubic}). Six of the $23$ consist of planes in a perfect crystal (marked $^\circ$
in Table~\ref{tab:cubic}: three of dimension $0$, two of dimension $1$, one of dimension $2$). The other $17$
are genuine boundaries; among them are four two-parameter and six one-parameter families, and five
`distinguished' boundaries with no free parameter (Table~\ref{tab:iso-cubic}).}

\subsection{Cubic crystals}\label{sec:cubic}
\begin{figure}[t]
\centering
\includegraphics[width=0.9\linewidth]{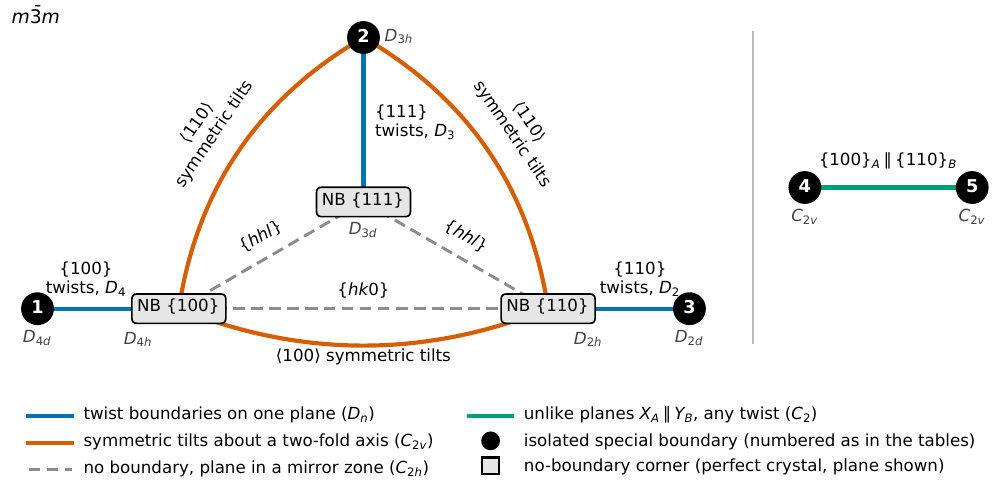}
\caption{The strata of dimension $0$ (nodes) and $1$ (edges) of $\G_{m\bar3m}$, with their incidences (layout
schematic): an edge ends at a node when the isolated boundary lies in the closure of the one-parameter family.
Rectangles labeled `NB' (no boundary): the trivial isolated points, a perfect crystal with the plane indicated
(strata 1, 3, 5 of Table~\ref{tab:cubic}); dashed: the trivial one-dimensional strata, planes $\{hk0\}$ and
$\{hhl\}$ in a perfect crystal (strata 11, 14); numbered nodes: the five non-trivial isolated boundaries,
numbered as in Table~\ref{tab:iso-cubic} (the `tables' of the legend; they are strata 2, 4, 6, 7, 8 of Table~\ref{tab:cubic}). Blue: twist families (strata 9, 10, 13);
orange: symmetric tilt families (strata 12, 15); green: the family $\{100\}_A\|\{110\}_B$ (stratum 16).}
\label{fig:skeleton}
\end{figure}

Tables~\ref{tab:cubic} and~\ref{tab:cubic-sets} list the $23$ strata of $m\bar3m$, and Fig.~\ref{fig:skeleton}
shows how those of dimension $0$ and $1$ connect to each other.

\begin{table}[t]
\caption{The $23$ symmetry strata of $\V$ under $\G_{m\bar3m}$ (order $4608$). $H$: isotropy group, as the point
group of the bicrystal in Schoenflies notation; boundaries: the family in the usual terminology (planes and
directions refer to the two crystals $A$, $B$; a twist is a rotation about the boundary normal, a tilt a
rotation about an axis in the boundary plane). $^\circ$: trivial configurations (perfect crystal). The five
non-trivial strata of dimension $0$, nos.~$2$, $4$, $6$, $7$, $8$, are the isolated boundaries $1$--$5$ of
Table~\ref{tab:iso-cubic}.}
\label{tab:cubic}
\centering\small
\begin{tabular}{@{}rclrl@{}}
\toprule
no. & dim & $H$ & $|H|$ & boundaries\\
\midrule
1$^\circ$ & 0 & $D_{4h}$ & 16 & perfect crystal, plane $\{100\}$\\
2 & 0 & $D_{4d}$ & 16 & $45^\circ$ twist on $\{100\}$\\
3$^\circ$ & 0 & $D_{3d}$ & 12 & perfect crystal, plane $\{111\}$\\
4 & 0 & $D_{3h}$ & 12 & $60^\circ$ twist on $\{111\}$: coherent twin, $\Sigma3\{111\}$\\
5$^\circ$ & 0 & $D_{2h}$ & 8 & perfect crystal, plane $\{110\}$\\
6 & 0 & $D_{2d}$ & 8 & $90^\circ$ twist on $\{110\}$\\
7 & 0 & $C_{2v}$ & 4 & $\{100\}_A\|\{110\}_B$, in-plane $\langle100\rangle_A\|\langle100\rangle_B$\\
8 & 0 & $C_{2v}$ & 4 & $\{100\}_A\|\{110\}_B$, in-plane $\langle110\rangle_A\|\langle100\rangle_B$\\
\addlinespace[2pt]
9 & 1 & $D_{4}$ & 8 & twist boundaries on $\{100\}$\\
10 & 1 & $D_{3}$ & 6 & twist boundaries on $\{111\}$\\
11$^\circ$ & 1 & $C_{2h}$ & 4 & perfect crystal, planes $\{hk0\}$\\
12 & 1 & $C_{2v}$ & 4 & symmetric tilt boundaries about $\langle100\rangle$\\
13 & 1 & $D_{2}$ & 4 & twist boundaries on $\{110\}$\\
14$^\circ$ & 1 & $C_{2h}$ & 4 & perfect crystal, planes $\{hhl\}$\\
15 & 1 & $C_{2v}$ & 4 & symmetric tilt boundaries about $\langle110\rangle$\\
16 & 1 & $C_{2}$ & 2 & $\{100\}_A\|\{110\}_B$, any twist angle\\
\addlinespace[2pt]
17 & 2 & $C_{s}$ & 2 & tilt boundaries about $\langle100\rangle$, any plane\\
18$^\circ$ & 2 & $C_{i}$ & 2 & perfect crystal, general plane $\{hkl\}$\\
19 & 2 & $C_{s}$ & 2 & $180^\circ$ twist on a general plane $\{hkl\}$ (mirror twins)\\
20 & 2 & $C_{s}$ & 2 & tilt boundaries about an axis $\langle100\rangle_A\|\langle110\rangle_B$\\
21 & 2 & $C_{s}$ & 2 & tilt boundaries about $\langle110\rangle$, any plane\\
\addlinespace[2pt]
22 & 3 & $C_{2}$ & 2 & $180^\circ$ rotation about an axis in the boundary plane\\
\addlinespace[2pt]
23 & 5 & $C_{1}$ & 1 & general boundaries\\
\bottomrule
\end{tabular}

\end{table}

\begin{table}[t]
\caption{Data for the strata of Table~\ref{tab:cubic}, with the same numbering. $(n_1,\dots,n_4)$: numbers of
elements of the isotropy group of the four types of Table~\ref{tab:types}; $U$, $W$: the subspaces of one
fixed-point set of the stratum, each given by a basis in the coordinates $1,i,j,k$ of $\HH$; sets: number of
fixed-point sets in the stratum.}
\label{tab:cubic-sets}
\centering\footnotesize
\begin{tabular}{@{}rccllr@{}}
\toprule
no. & dim & $(n_1,n_2,n_3,n_4)$ & $U$ & $W$ & sets\\
\midrule
1$^\circ$ & 0 & $(4,4,4,4)$ & $(1,0,0,0)$ & $(0,1,0,0)$ & 72\\
2 & 0 & $(4,4,4,4)$ & $(1,1-\sqrt2,0,0)$ & $(1,1+\sqrt2,0,0)$ & 72\\
3$^\circ$ & 0 & $(3,3,3,3)$ & $(1,0,0,0)$ & $(0,1,1,1)$ & 96\\
4 & 0 & $(3,3,3,3)$ & $(1,-1/3,-1/3,-1/3)$ & $(1,1,1,1)$ & 96\\
5$^\circ$ & 0 & $(2,2,2,2)$ & $(1,0,0,0)$ & $(0,1,-1,0)$ & 144\\
6 & 0 & $(2,2,2,2)$ & $(1,-\sqrt2/2,-\sqrt2/2,0)$ & $(1,\sqrt2/2,\sqrt2/2,0)$ & 144\\
7 & 0 & $(2,0,2,0)$ & $(1,1-\sqrt2,0,0)$ & $(0,0,1,-1-\sqrt2)$ & 288\\
8 & 0 & $(2,0,2,0)$ & $(1,-\sqrt2/2,-\sqrt2/2,0)$ & $(0,1,-1,-\sqrt2)$ & 288\\
\addlinespace[2pt]
9 & 1 & $(4,4,0,0)$ & $(1,0,0,0), (0,1,0,0)$ & $=U$ & 18\\
10 & 1 & $(3,3,0,0)$ & $(1,0,0,0), (0,1,1,1)$ & $=U$ & 32\\
11$^\circ$ & 1 & $(1,1,1,1)$ & $(1,0,0,0)$ & $(0,0,1,0), (0,0,0,1)$ & 72\\
12 & 1 & $(1,1,1,1)$ & $(1,0,0,0), (0,1,0,0)$ & $(0,0,1,-1)$ & 72\\
13 & 1 & $(2,2,0,0)$ & $(1,0,0,0), (0,1,1,0)$ & $=U$ & 72\\
14$^\circ$ & 1 & $(1,1,1,1)$ & $(1,0,0,0)$ & $(0,1,-1,0), (0,0,0,1)$ & 144\\
15 & 1 & $(1,1,1,1)$ & $(1,0,0,0), (0,1,1,0)$ & $(0,1,-1,0)$ & 144\\
16 & 1 & $(2,0,0,0)$ & $(1,0,0,1-\sqrt2), (0,1,-1+\sqrt2,0)$ & $=U$ & 72\\
\addlinespace[2pt]
17 & 2 & $(1,0,1,0)$ & $(1,0,0,0), (0,1,0,0)$ & $(0,0,1,0), (0,0,0,1)$ & 18\\
18$^\circ$ & 2 & $(1,0,0,1)$ & $(1,0,0,0)$ & $\im\HH$ & 24\\
19 & 2 & $(1,0,0,1)$ & $\im\HH$ & $(1,0,0,0)$ & 24\\
20 & 2 & $(1,0,1,0)$ & $(1,0,0,1-\sqrt2), (0,1,-1+\sqrt2,0)$ & $(1,0,0,1+\sqrt2), (0,1,-1-\sqrt2,0)$ & 72\\
21 & 2 & $(1,0,1,0)$ & $(1,0,0,0), (0,1,1,0)$ & $(0,1,-1,0), (0,0,0,1)$ & 72\\
\addlinespace[2pt]
22 & 3 & $(1,1,0,0)$ & $\im\HH$ & $=U$ & 24\\
\addlinespace[2pt]
23 & 5 & $(1,0,0,0)$ & $\R^4$ & $=U$ & 1\\
\bottomrule
\end{tabular}

\end{table}

\emph{How to read the tables.} The rows of Table~\ref{tab:cubic} are ordered by dimension, that is, by the
number of free parameters of the family. The trivial strata 1, 3, 5, 11, 14, 18 (planes in a perfect crystal)
correspond to the orbit types of $m\bar3m$ on the sphere of normals of a single crystal: the three classes of
rotation axes, the two classes of mirror planes, and the general directions. The five other strata of dimension
$0$ are the isolated boundaries of \S\ref{sec:isolated}. In stratum 19 the misorientation is a rotation by $\pi$
about an arbitrary normal and the interface is a mirror plane of the bicrystal ($m\in\im\HH$, $t=\pm1$); strata
17, 20, 21 have a mirror plane containing the normal, common to both crystals; stratum 22 is that of
Proposition~\ref{prop:three}. Table~\ref{tab:cubic-sets} gives, for each stratum, one fixed-point set $F(U,W)$
and the types of the symmetry operations of its boundaries.

\begin{example}[The $\{100\}$ twists]\label{ex:fixed}
Let $\G=\G_{m\bar3m}$ and let $h=(L_{a,a},+1)$ with $a=(1+i)/\sqrt2$, the rotation of both crystals by
$90^\circ$ about $[100]$. Then $U_h=W_h=\mathrm{span}\{1,i\}$: as $\epsilon=+1$, both
are $\Fix(g)$, and $g(x)=ax\cj a$ equals $x$ exactly when $x$ commutes with $a$, that is, with $i$, which holds
exactly for $x\in\mathrm{span}\{1,i\}$. The fixed-point set
$F=V_2(\mathrm{span}\{1,i\})$ consists of the frames
\[
m=\cos\tfrac\psi2+\sin\tfrac\psi2\,i,\qquad t=\pm i\,m ,
\]
that is, of the twist boundaries on the plane $(100)$, with twist angle $\psi$ and normal $\nA=\nB=\pm[100]$:
two circles. Its group $\Stab(F)$ has order $8$ (the bicrystal point group $D_4$), which is the symmetry group of
a general $(100)$ twist boundary. Inside $F$ lie smaller fixed-point sets with more symmetry: zero-dimensional
fixed-point sets of two kinds: for example the four frames with $m\propto\pm(1+(1-\sqrt2)i)$,
$t\propto\pm(1+(1+\sqrt2)i)$, which are the $45^\circ$ twist (group of order $16$), and the four frames with
$m=\pm1$, $t=\pm i$, the perfect crystal with the plane $(100)$ marked; $F$ contains four sets of each kind. Removing them
from $F$ leaves the boundaries with symmetry group exactly $\Stab(F)$. The $18$ images of $F$ under $\G$ are the
twist families on the other $\{100\}$ planes and their other descriptions; together they make up one symmetry
stratum, no.~9 of Table~\ref{tab:cubic}.
\end{example}

The strata of dimension $0$ and $1$ and the way they adjoin one another form a
graph (Fig.~\ref{fig:skeleton}): the isolated boundaries are the nodes, and each one-parameter family of
symmetric boundaries is an edge joining the isolated boundaries at which it ends. For instance, the circle of
$\{100\}$ twists of Example~\ref{ex:fixed} becomes the blue edge from the perfect crystal (node NB$\{100\}$,
twist angle $0$) to the $45^\circ$ twist (node 1); larger twist angles give equivalent boundaries. The image of a stratum in $\V/\G_P$ need not be connected: the circle of symmetric
tilts about $\langle110\rangle$ (stratum 15) is cut by the coherent twin (node 2, stratum 4) into two
inequivalent arcs, the two orange edges meeting at node 2, and the trivial stratum 14 is likewise cut in two
by the points of stratum 3. Nodes 4 and 5 (strata 7 and 8), the boundaries $\{100\}_A\|\{110\}_B$, are joined
only to each other, by the green edge of stratum 16, and form a component of the graph of their own: no
one-dimensional stratum connects them to the other isolated boundaries or to the perfect crystal. They are
connected to the rest only through higher-dimensional strata, the first being of dimension $2$: the closure of
stratum 20 (which contains no stratum of dimension $1$) contains nodes 4 and 5 and also nodes 1 and 3, that of
stratum 17 contains node 4 and the nodes NB$\{100\}$ and NB$\{110\}$, and that of stratum 21 contains node 5,
node 2 and all three nodes NB.

\plain{Every symmetric boundary of a cubic crystal lies in one of the $22$ non-generic families of
Table~\ref{tab:cubic}. Figure~\ref{fig:skeleton} is the skeleton of this classification: the five isolated
boundaries and three perfect-crystal planes, joined by the one-parameter families (twists, symmetric tilts, and
the family $\{100\}_A\|\{110\}_B$ connecting the isolated boundaries 4 and 5).}

\subsection{Justification of the algorithm and further remarks}\label{sec:census-proof}
The algorithm rests on the following correspondence between fixed-point sets and isotropy groups. The collection
$\mathcal F$ is closed under non-empty intersections and permuted by $\G$, since
$\gamma\V^H=\V^{\gamma H\gamma^{-1}}$.

\begin{proposition}\label{prop:galois}
\begin{enumerate}
\item[(i)] For $F=F(U,W)\in\mathcal F$, $\Stab(F)=\{h:\ U\subset U_h,\ W\subset W_h\}$ and $\V^{\Stab(F)}=F$.
\item[(ii)] $F\mapsto\Stab(F)$ is a $\G$-equivariant bijection from $\mathcal F$ to the set of isotropy groups
of points of $\V$, with inverse $H\mapsto\V^H$; the points with isotropy group $\Stab(F)$ form the complement in
$F$ of the fixed-point sets properly contained in $F$.
\item[(iii)] Consequently the symmetry strata correspond bijectively to the $\G$-orbits on $\mathcal F$, the
dimension of a stratum being that of its fixed-point sets.
\item[(iv)] If $S\subset\G$ and $(U_S,W_S)$ is not admissible, then $(U_{S'},W_{S'})$ is not admissible for any
$S'\supset S$.
\end{enumerate}
\end{proposition}
\begin{proof}
\emph{Idea.} A fixed-point set and the group of operations common to its points determine each other, because
a fixed-point set is spanned by its points.

(i) The first components of the points of $F$ span $U$ and the second components span $W$, which gives the
description of $\Stab(F)$. If $F=\V^H$ then $H\subset\Stab(F)$, hence $F\subset\V^{\Stab(F)}\subset\V^H=F$.
(ii) If $x\in\V$, then $F=\V^{\G_x}$ belongs to $\mathcal F$, $\G_x\subset\Stab(F)$, and $\Stab(F)$ fixes
$x\in F$; so $\G_x=\Stab(F)$. Conversely let $F\in\mathcal F$ and $x\in F$. Then $\G_x\supset\Stab(F)$ and
$\V^{\G_x}\subset F$ is a fixed-point set containing $x$; it is properly contained in $F$ unless
$\G_x=\Stab(F)$, by (i). The fixed-point sets properly contained in $F$ are finitely many closed submanifolds of
smaller dimension (Lemma~\ref{lem:subflat}), so points with $\G_x=\Stab(F)$ exist. (iii) follows, with
Proposition~\ref{prop:strata}. (iv) By Theorem~\ref{thm:fix} applied to the groups generated by $S$ and $S'$, a
non-admissible pair has $U_S=W_S$ of dimension at most one, or $U_S\perp W_S$ with one of them zero. In the
first case $U_{S'},W_{S'}$ are contained in a common line and are equal or orthogonal, so they are equal of
dimension at most one, or one of them is zero; in the second case one of them is zero.
\end{proof}

\plain{A fixed-point set is a family of boundaries defined by a symmetry they all share, such as `all twist
boundaries on $(100)$', and is described by a pair of subspaces $(U,W)$ of $\R^4$. The proposition says that
such families and symmetry groups determine each other: every family has a group of operations common to all its
members; the general member of the family has exactly this symmetry group; and the members with more symmetry
form smaller families of the same kind inside it. Listing the kinds of symmetric boundary is therefore the same
as listing these pairs of subspaces and sorting them into sets of equivalent ones, a finite problem in linear
algebra.}

Step 3 produces all pairs $(U_S,W_S)$ that are admissible, because
discarding a non-admissible intersection loses nothing, by (iv); step 4 is (iii), and the symmetry group in
step 4 is (i). Conjugate subgroups $P$ of $\Or(3)$ give conjugate subgroups $\G_P$ of $\K$, so the result does
not depend on the setting.

The program of Appendix~\ref{app:code} prints the entries of Table~\ref{tab:census} and the zero-dimensional
strata of $m\bar3m$. We have verified computationally (with an implementation of the same algorithm in exact arithmetic), for every group, the order of $\G_P$
(Proposition~\ref{prop:group}), the closure and $\G$-invariance of $\mathcal F$, statements (i) and (ii) of
Proposition~\ref{prop:galois} (the latter by computing the isotropy group of an explicit point of each
fixed-point set off all smaller ones), and the conclusions of Theorem~\ref{thm:fix}.

For every $P$, $s_5=s_3=1$ (Proposition~\ref{prop:three}) and $s_4=0$. If $P$ is
chiral, all isotropy groups lie in $\Or(4)\times\{1\}$ and only odd dimensions occur
(Theorem~\ref{thm:fix}(a)). Since $\G_P^{\,s}=\G_G$, the strata for structural equivalence of a crystal of
class $P$ are those in the row of its rotation group $G$: for $m\bar3m$ (rotation group $432$) there are six,
four of dimension $1$, one of dimension $3$ and one of dimension $5$, and no isolated point. The elements with
$\epsilon=-1$ of $\G_P$ create all strata of dimensions $0$ and $2$, which consist of achiral configurations
(\S\ref{sec:pointgroup}).

A zero-dimensional fixed-point set is $\{(\pm m,\pm t)\}$, and $(m,-t)$ lies in the
orbit of $(m,t)$ when $P$ is centrosymmetric, but not necessarily otherwise: $(m,-t)$ has the same
misorientation and both normals reversed, and in a crystal with polar directions these may be inequivalent.
Then one stratum contains two orbits, which is why $\iota^*>\iota$ for $mm2$, $4mm$, $3m$, $6mm$, $\bar6m2$ and
$\bar43m$. The two-dimensional strata of achiral configurations have an isotropy group of
order two, generated by an element of type 3 (a mirror plane containing the normal, common to the two crystals)
or of type 4 (an operation exchanging the crystals); for $m\bar3m$ these are strata 17, 20, 21 and strata 18,
19, respectively. Those of the first kind are the classes of achiral boundaries tabulated in
\cite{JohnsonBaird2026}.

\section{Classification of the isolated boundaries}\label{sec:isolated}

\begin{figure}[!tb]
\centering
\includegraphics[width=\linewidth]{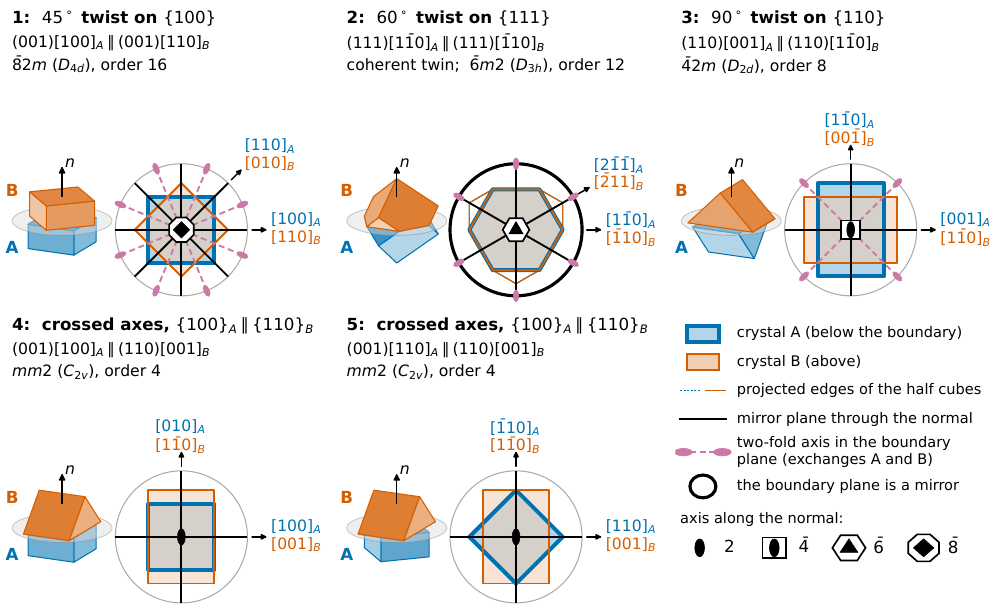}
\caption{The five non-trivial isolated boundaries of $m\bar3m$, numbered as in Table~\ref{tab:iso-cubic}.
For each boundary, left: a schematic bicrystal made of two half unit cubes, each cut through its center
parallel to the boundary plane, crystal $A$ below and crystal $B$ above, $n$ the boundary normal. Right: the
view along the normal, showing the sections of the two cubes by the boundary plane (thick outline: $A$;
thin outline: $B$), the remaining cube edges in projection ($A$ dashed), and the symmetry elements of the
bicrystal: mirror planes containing the normal (solid lines), two-fold axes lying in the boundary plane,
which exchange the two crystals (dashed lines with lens symbols), and the axis along the normal (central
symbol; an open polygon denotes a rotoinversion axis). A heavy circle indicates that the boundary plane is
itself a mirror plane, which occurs only for the coherent twin. The arrows mark the two pairs of parallel
directions in the interface listed in Table~\ref{tab:iso-cubic}. Each heading gives the orientation
relationship $(hkl)[uvw]_A\parallel(h'k'l')[u'v'w']_B$ (parallel planes and parallel directions in them) and the
symmetry group of the bicrystal in Hermann--Mauguin and Schoenflies notation with its order. The three
half-period twists have a rotoinversion axis along the normal ($\bar8$, $\bar6$, $\bar4$); the two
crossed-axis boundaries have the symmetry $mm2$ and no operation exchanging the crystals.}
\label{fig:bicrystals}
\end{figure}

The isolated boundaries, those whose symmetry stratum has dimension $0$, are the distinguished points of the
space. This section states their classification for every
centrosymmetric point group (Theorem~\ref{thm:isolated}) and lists them for the classes $m\bar3m$, $6/mmm$ and $4/mmm$
(Tables~\ref{tab:iso-cubic} and~\ref{tab:iso-hex}, Fig.~\ref{fig:bicrystals}; for $mmm$ see
Table~\ref{tab:app-iso-mmm}); the proof follows in
\S\S\ref{sec:iso-strategy}--\ref{sec:iso-distinct}.

In this section $G\subset\SO(3)$ is an arbitrary finite group, $P=G\times\{\pm1\}$, and $\G=\G_P$; thus
$\Chat=\Ghat$ and $I=(\mathrm{id},-1)\in\G$. A \emph{rotation axis} of $G$ is a line $\R n$, $n\in S(\im\HH)$,
fixed pointwise by some non-trivial element of $G$; its \emph{order} is the order $n_0$ of the cyclic group
$G_n$ of all elements of $G$ fixing $n$. We write $c_n(\psi)=\cos\frac\psi2+\sin\frac\psi2\,n$ for the
quaternion of the rotation by $\psi$ about $n$, and $\Ghat_n=\{c_n(2\pi j/n_0)\}$ for the preimage of $G_n$,
cyclic of order $2n_0$. $G$ permutes its rotation axes; let $p$ be the number of orbits (\emph{classes}) and
$k$ the number of classes of axes of even order.

\begin{theorem}\label{thm:isolated}
The non-trivial isolated orbits of $\G_P$ on $\V$ (that is, the non-trivial isolated boundaries up to equivalence)
are the following, and they are pairwise distinct.
\begin{enumerate}
\item[(T)] For each class of rotation axes, with representative $\R n$ of order $n_0$, the orbit of the
\emph{half-period twist}
\[
x=(c,\,cn),\qquad c=c_n(\pi/n_0),
\]
for which $\nA=\nB=n$ and the misorientation is the rotation by $\pi/n_0$ about the normal.
\item[(X)] For each unordered pair $\{X,Y\}$ of distinct classes of axes of even order, exactly two orbits of
\emph{crossed-axis configurations}: those with $\R\nA\in X$, $\R\nB\in Y$ for which some rotation by $\pi$ of
the first crystal about an axis perpendicular to the normal coincides with one of the second crystal. If
$x(\chi)$ denotes the configuration obtained from one of them by rotating the second crystal by $\chi$ about
the normal, the isolated ones are $x(j\pi/L)$, $j\in\Z$, with $L=\operatorname{lcm}(p_X,p_Y)$ the least common
multiple of the orders of the two axes, and the two orbits are distinguished by the parity of $j$.
\end{enumerate}
Hence the number of non-trivial isolated orbits is $p+2\binom k2$.
\end{theorem}

\plain{A boundary is an isolated fixed point of its own symmetry group (its symmetry stratum has dimension $0$, so that no
neighboring boundary has the same symmetry) in exactly two situations. (T) A twist boundary on the plane
perpendicular to a rotation axis of order $n_0$, with twist angle $\pi/n_0$, half the period of the twist:
$90^\circ$, $60^\circ$, $45^\circ$, $30^\circ$ for $n_0=2,3,4,6$. For $n_0=3$ in a cubic crystal this is the
coherent twin. (X) A boundary whose normal is along an even-order axis in each crystal, the two axes being
inequivalent, with the crystals rotated about the normal so that two of their mirror planes coincide; up to
equivalence this can be done in exactly two ways. For crystals of class $m\bar3m$ these two situations give five non-trivial boundaries
(Table~\ref{tab:iso-cubic}, Fig.~\ref{fig:bicrystals}); for $6/mmm$, $4/mmm$ and $mmm$, nine.}

By the classification of the finite subgroups of $\SO(3)$ the possibilities are: cyclic groups $C_n$, $n\ge2$
($p=1$; one orbit); dihedral groups $D_n$ with $n$ odd ($p=2$, $k=1$; two orbits) and with $n$ even ($p=k=3$;
$3+6=9$ orbits); the tetrahedral group ($p=2$, $k=1$; two); the octahedral group ($p=3$, $k=2$; $3+2=5$); the
icosahedral group ($p=3$, $k=1$; three). For the eleven crystallographic cases (the Laue classes) these numbers
agree with the column $\iota^*$ of Table~\ref{tab:census}, which was obtained independently.

For cubic crystals the five boundaries are listed in Table~\ref{tab:iso-cubic} and drawn in
Fig.~\ref{fig:bicrystals}; the last column of the table gives the number of each in Table~\ref{tab:cubic}. For
$P=6/mmm$ and $P=4/mmm$ the nine non-trivial isolated boundaries are listed in Table~\ref{tab:iso-hex}. The
strata and the isolated boundaries of the other centrosymmetric classes are tabulated and illustrated in
Appendix~\ref{app:groups}.

\begin{table}[t]
\caption{The five non-trivial isolated boundaries for $P=m\bar3m$. Kind: as in Theorem~\ref{thm:isolated}.
Disorientation: the misorientation of smallest rotation angle among the equivalent descriptions, as angle and
axis; the axis $\langle1\,1\,\sqrt2{-}1\rangle$ is that of the maximal disorientation of cubic crystals
\cite{Mackenzie1958}. $H$: isotropy group. Str.: number of the stratum in Table~\ref{tab:cubic}.}
\label{tab:iso-cubic}
\centering\small
\setlength{\tabcolsep}{4.5pt}
\begin{tabular}{@{}cllllll@{}}
\toprule
no. & kind & $\nA\,\|\,\nB$ & parallel directions in the interface & disorientation & $H$, $|H|$ & str.\\
\midrule
1 & (T), $n_0=4$ & $\langle100\rangle\,\|\,\langle100\rangle$ & $\langle100\rangle\|\langle110\rangle$,
$\langle110\rangle\|\langle100\rangle$ & $45^\circ\ \langle100\rangle$ & $D_{4d}$, 16 & 2\\
2 & (T), $n_0=3$ & $\langle111\rangle\,\|\,\langle111\rangle$ & $\langle110\rangle\|\langle110\rangle$,
$\langle112\rangle\|\langle112\rangle$ & $60^\circ\ \langle111\rangle$ & $D_{3h}$, 12 & 4\\
3 & (T), $n_0=2$ & $\langle110\rangle\,\|\,\langle110\rangle$ & $\langle100\rangle\|\langle110\rangle$,
$\langle110\rangle\|\langle100\rangle$ & $62.80^\circ\ \langle1\,1\,\sqrt2{-}1\rangle$ & $D_{2d}$, 8 & 6\\
4 & (X) & $\langle100\rangle\,\|\,\langle110\rangle$ & $\langle100\rangle\|\langle100\rangle$,
$\langle100\rangle\|\langle110\rangle$ & $45^\circ\ \langle100\rangle$ & $C_{2v}$, 4 & 7\\
5 & (X) & $\langle100\rangle\,\|\,\langle110\rangle$ & $\langle110\rangle\|\langle100\rangle$,
$\langle110\rangle\|\langle110\rangle$ & $62.80^\circ\ \langle1\,1\,\sqrt2{-}1\rangle$ & $C_{2v}$, 4 & 8\\
\bottomrule
\end{tabular}
\end{table}

\begin{table}[!htb]
\caption{The nine non-trivial isolated orbits for $P=6/mmm$ (top) and $P=4/mmm$ (bottom): three of kind (T) and
two of kind (X) for each of the three pairs of classes of axes. In the column `kind', a twist angle denotes the
half-period twist (T) by that angle, and `asymmetric' denotes a crossed-axis boundary (X). They do not depend
on the axial ratio $c/a$. Where the axis of the disorientation is irrational it is omitted.}\label{tab:iso-hex}
\centering\scriptsize
\tablehex\\[6pt]
\tabletet
\end{table}

\subsection{Strategy of the proof}\label{sec:iso-strategy}
\emph{1. Criterion} (\S\ref{sec:iso-criterion}). Every symmetry operation of a bicrystal maps the interface
plane to itself. By Theorem~\ref{thm:fix}, $x$ is isolated exactly when $U$ and $W$ are lines. This forces an
improper operation of the bicrystal ($\epsilon=-1$; otherwise we are in case (a) of Theorem~\ref{thm:fix}),
and it forces the operations, acting on the interface plane through $g$ and through $\epsilon g$, to fix no
vector of it, which for a finite group of plane isometries means containing a non-trivial rotation
(Lemma~\ref{lem:criterion}).

\emph{2. Normal form} (\S\ref{sec:iso-normal}). Right multiplication by $\cj m$ moves $x$ to the frame $(1,n)$,
$n=\nA$, in which the misorientation is the identity. There the symmetry group splits into four explicit sets
$R_1,\dots,R_4$, one for each type of operation of Table~\ref{tab:types} (Lemma~\ref{lem:R}).

\emph{3. Two cases.} If there is an improper operation of type 4 (\S\ref{sec:iso-twist}), $x$ is a twist about
a common rotation axis, and the rotation condition picks out the half-period twists (T). If not
(\S\ref{sec:iso-crossed}), the normal must be a rotation axis of both crystals with a common rotation, and
there must be a common mirror plane; the two axes are then of different classes, and turning one crystal about
the normal gives the crossed-axis configurations (X), isolated at the multiples of $\pi/L$.

\emph{4. Distinctness} (\S\ref{sec:iso-distinct}). Equivalences preserve the classes of the two normals.

\subsection{The criterion}\label{sec:iso-criterion}
We first record what Theorem~\ref{thm:fix} says about isolated points of an arbitrary finite group.

\begin{corollary}\label{cor:isolated-basic}
Let $x=(m,t)$ lie in a stratum of dimension $0$ (an \emph{isolated} point), $H=\G_x$.
\begin{enumerate}
\item[(i)] $U_H=\R m$, $W_H=\R t$, and $H$ contains an element with $\epsilon=-1$. In particular
$\G_P^{\,s}$ has no isolated points, for any $P$, and $\G_P$ has none if $P$ is chiral.
\item[(ii)] $\pm m$ are the only points of $S^3$ fixed by the group $\{g:\ (g,\epsilon)\in H\}$: the
misorientation of an isolated configuration is an isolated fixed point for the induced action on $S^3$.
\end{enumerate}
\end{corollary}
\begin{proof}
By Proposition~\ref{prop:strata}, $\dim\V^H=0$. Case (a) of Theorem~\ref{thm:fix} gives odd dimensions, so we
are in case (b): $H$ contains an element with $\epsilon=-1$, and $u+w-2=0$, that is, $u=w=1$. As $m\in U_H$ and
$t\in W_H$, $U_H=\R m$ and $W_H=\R t$. The groups $\G_P^{\,s}$, and $\G_P$ for chiral $P$, contain no element
with $\epsilon=-1$. (ii) is a restatement of $U_H=\R m$.
\end{proof}

Let $x=(m,t)\in\V$, $H=\G_x$ and $\Pi=\{m,t\}^\perp\subset\HH$. Every $h=(g,\epsilon)\in H$ satisfies
$gm=m$, $gt=\epsilon t$, so $g$ preserves the plane $\Pi$.

\begin{lemma}\label{lem:criterion}
Suppose that $H\not\subset\Or(4)\times\{1\}$. Then $U_H=\R m\oplus\Pi^{(1)}$ and
$W_H=\R t\oplus\Pi^{(\epsilon)}$, where $\Pi^{(1)}$ is the space of vectors of $\Pi$ fixed by all $g|_\Pi$ and
$\Pi^{(\epsilon)}$ the space of vectors fixed by all $\epsilon g|_\Pi$, $(g,\epsilon)\in H$. Consequently a
point $x$ with arbitrary isotropy group $H$ is isolated if and only if
\begin{enumerate}
\item[(i)] $H$ contains an element with $\epsilon=-1$;
\item[(ii)] the group $\{g|_\Pi\}\subset\Or(\Pi)$ contains a non-trivial rotation;
\item[(iii)] the group $\{\epsilon g|_\Pi\}\subset\Or(\Pi)$ contains a non-trivial rotation.
\end{enumerate}
\end{lemma}
\begin{proof}
\emph{The subspaces.} Write a vector of $\HH$ as $\alpha m+\beta t+v$ with $v\in\Pi$. It is mapped by $g$ to
$\alpha m+\epsilon\beta t+gv$ and by $\epsilon g$ to $\epsilon\alpha m+\beta t+\epsilon gv$. As some element of
$H$ has $\epsilon=-1$, the vector is fixed by all $g$ if and only if $\beta=0$ and $v\in\Pi^{(1)}$, and by all
$\epsilon g$ if and only if $\alpha=0$ and $v\in\Pi^{(\epsilon)}$. This gives $U_H$ and $W_H$.

\emph{The criterion.} By Corollary~\ref{cor:isolated-basic}, $x$ is isolated exactly when (i) holds and
$U_H=\R m$, $W_H=\R t$, that is, $\Pi^{(1)}=\Pi^{(\epsilon)}=0$; conversely these conditions give
$\dim\V^H=0$ by Theorem~\ref{thm:fix}(b). Finally, $h\mapsto g|_\Pi$ and $h\mapsto\epsilon g|_\Pi$ are
homomorphisms, so their images are finite subgroups of $\Or(2)$, and a finite subgroup of $\Or(2)$ fixes a
non-zero vector if and only if it contains no non-trivial rotation. Indeed, a non-trivial rotation fixes no
non-zero vector; and a subgroup without one has at most one reflection, since the product of two distinct
reflections is a non-trivial rotation, and so fixes the axis of that reflection (or everything).
\end{proof}

\subsection{Normal form of the isotropy group}\label{sec:iso-normal}
Right multiplication by $\cj m$, $r(y)=y\cj m$, is an isometry of $\HH$ and maps $x$ to the frame $(1,n)$ with
$n=t\cj m=\nA$. It conjugates $\G$ to the group $\G'=r\G r^{-1}$ consisting of the pairs $(g,\epsilon)$ with
\[
g(y)=a\,y\,\cj{b'}\quad(a\in\Ghat,\ b'\in\Ghat'),\qquad\text{or}\qquad g(y)=c\,\cj y\,\cj d\quad(c\in\Ghat\cj m,\ d\in m\Ghat),
\]
where $\Ghat'=m\Ghat\cj m$ is the lift of the group $G'$ of rotations of the second crystal, expressed in the
axes of the first. (For instance $r\circ L_{a,b}\circ r^{-1}$ is $y\mapsto a\,y\,\cj{mb\cj m}$.) The plane $\Pi$
becomes $\Pi_n=\{v\in\im\HH:\ v\perp n\}$, the interface plane in the axes of the first crystal.

\begin{lemma}\label{lem:R}
The isotropy group of $(1,n)$ in $\G'$ is the disjoint union of the four sets
\begin{itemize}
\item[$R_1$:] $y\mapsto a\,y\,\cj a$, $\epsilon=+1$, with $a\in\Ghat\cap\Ghat'$, $an=na$;
\item[$R_2$:] $y\mapsto c\,\cj y\,\cj c$, $\epsilon=+1$, with $c\in\Ghat\cj m\cap m\Ghat$, $c\in\Pi_n$;
\item[$R_3$:] $y\mapsto a\,y\,\cj a$, $\epsilon=-1$, with $a\in\Ghat\cap\Ghat'$, $a\in\Pi_n$;
\item[$R_4$:] $y\mapsto c\,\cj y\,\cj c$, $\epsilon=-1$, with $c\in\Ghat\cj m\cap m\Ghat$, $cn=nc$,
\end{itemize}
which correspond to the elements of $H$ of types $1$ to $4$ of Table~\ref{tab:types}. On $\Pi_n$, an element of
$R_1$ with $a=c_n(\varphi)$ acts as the rotation by $\varphi$, an element of $R_4$ with $c=c_n(\psi)$ as the
rotation by $\psi+\pi$, and the elements of $R_2$ and $R_3$ as reflections. Moreover $R_2R_3\subset R_4$.
\end{lemma}
\begin{proof}
\emph{Membership.} An element fixes $(1,n)$ when $g(1)=1$ and $\epsilon g(n)=n$. For $g(y)=a\,y\,\cj{b'}$,
$g(1)=a\cj{b'}=1$ gives $b'=a\in\Ghat\cap\Ghat'$, and then $\epsilon\,an\cj a=n$ means that $a$ commutes with $n$
($\epsilon=1$), or anticommutes with it ($\epsilon=-1$), in which case $a$ is a unit vector perpendicular to
$n$. Likewise for $g(y)=c\,\cj y\,\cj d$, $c\cj d=1$ gives $c=d$, and $\epsilon\,c\cj n\cj c=-\epsilon\,cn\cj
c=n$ means that $c$ anticommutes with $n$ ($\epsilon=1$) or commutes with it ($\epsilon=-1$).

\emph{Action on $\Pi_n$.} For $a=c_n(\varphi)$, $v\mapsto av\cj a$ is the rotation by $\varphi$ about $n$. For
$v\in\Pi_n$, $c\cj v\cj c=-cv\cj c$, which for $c=c_n(\psi)$ is the rotation by $\psi$ followed by $-1$, that is,
the rotation by $\psi+\pi$; for $c\in\Pi_n$ it is minus the rotation by $\pi$ about $c$, a reflection; and
$av\cj a$ for $a\in\Pi_n$ is the rotation by $\pi$ about $a$, again a reflection of $\Pi_n$.

\emph{Products.} The types multiply as the group $\{\pm1\}^2$ (the determinant of $g$ and $\epsilon$), so type 2
times type 3 is type 4.
\end{proof}

The elements $a\in\Ghat\cap\Ghat'$ of $R_1$ are the common rotations of the two crystals about the normal;
those of $R_3$ are the rotations by $\pi$ about axes in the interface that are common to the two crystals
(equivalently, since $P\ni-1$, common mirror planes containing the normal). By Lemmas~\ref{lem:criterion}
and~\ref{lem:R}, $x$ is isolated if and only if $R_3\cup R_4\neq\emptyset$ and the rotations of $\Pi_n$
induced by $R_1\cup R_4$ include a non-trivial one both for $g$ and for $\epsilon g$; the elements of
$R_2\cup R_3$ induce reflections and do not help. We now distinguish whether $R_4$ is empty.

\subsection{Case \texorpdfstring{$R_4\neq\emptyset$}{R4 nonempty}: twists}\label{sec:iso-twist}
\emph{Step 1: $x$ is equivalent to a twist.} Let $c\in R_4$, so $c=g_1\cj m=mg_2$ with $g_1,g_2\in\Ghat$ and
$c=c_n(\psi)$ (the unit quaternions commuting with $n$ are the $c_n(\psi)$). Then $c^2=g_1g_2\in\Ghat$. The
element $(L_{1,\cj{g_2}},1)\in\G$ maps $x$ to $x'=(mg_2,tg_2)=(c,nc)=(c,cn)$, because $\nA=t\cj m$ is unchanged.
So $x$ is equivalent to a twist about the common normal $n$, with $c^2\in\Ghat\cap\{c_n(\cdot)\}=\Ghat_n$,
i.e.\ $\psi\in(\pi/n_0)\Z$, where $n_0\ge1$ is the order of $G_n$.

\emph{Step 2: trivial or not.} If $\psi$ is an even multiple of $\pi/n_0$ then $c\in\Ghat_n$ and $x'$ is
trivial. Let $\psi$ be an odd multiple; then $c\notin\Ghat$ (an element of $\Ghat$ commuting with $n$ lies in
$\Ghat_n$), so $x'$ is non-trivial.

\emph{Step 3: the sets $R_1$, $R_4$ for $x'$.} For $x'$ we have $m=c$ and $\Ghat'=c\Ghat\cj c\supset\Ghat_n$,
and one finds
\[
R_1=\Ghat_n,\qquad R_4=c\,\Ghat_n
\]
(for $cg$ with $g\in\Ghat$ commutes with $n$ only if $g\in\Ghat_n$, and then $cg\in\Ghat\cj c$ because
$cgc=c^2g\in\Ghat$).

\emph{Step 4: the criterion.} Condition (i) of Lemma~\ref{lem:criterion} holds. The rotations of $\Pi_n$ in (iii)
are by the angles $2\pi j/n_0$ (from $R_1$) and $\psi+2\pi j/n_0$ (from $R_4$; recall the factor $\epsilon=-1$),
and the latter are odd multiples of $\pi/n_0$, never trivial; so (iii) holds. The rotations in (ii) are by
$2\pi j/n_0$ and $\psi+\pi+2\pi j/n_0$. If $n_0\ge2$, (ii) holds. If $n_0=1$ then $\psi\equiv\pi$ and all of
them are trivial; since every rotation in the group $\{g|_{\Pi_n}\}$ is induced by an element of $R_1\cup R_4$,
(ii) fails. Hence:

\emph{The non-trivial isolated configurations with $R_4\ne\emptyset$ are those equivalent to
$(c,cn)$ with $\R n$ a rotation axis of order $n_0\ge2$ and $c=c_n(\psi)$, $\psi$ an odd multiple of
$\pi/n_0$.}

\emph{Step 5: one orbit per class of axes.} For a given axis these form one orbit: $(L_{1,g},1)$ with
$g\in\Ghat_n$ adds a multiple of $2\pi/n_0$ to $\psi$, and $(E,-1)\in\G$ maps $(c,cn)$ to $(\cj c,\cj cn)$,
changing the sign of $\psi$. Axes in the same class give the same orbit: if $g\in\Ghat$ and $gn\cj g=\pm n'$, then
$(L_{g,g},1)$ maps $(c_n(\psi),c_n(\psi)n)$ to $(c_{n'}(\pm\psi),\pm c_{n'}(\pm\psi)n')$, which is a
half-period twist about $n'$, or the image of one under $I=(\mathrm{id},-1)\in\G$. This is (T).

\emph{Cubic example.} For $m\bar3m$ the axes $\langle100\rangle$, $\langle111\rangle$, $\langle110\rangle$ have
orders $n_0=4,3,2$. For $n=[100]$, $R_1=\Ghat_n$ gives the rotations by multiples of $90^\circ$ about the normal
and $R_4$ those by $45^\circ+j\,90^\circ$ in (iii), so (ii) and (iii) hold and the bicrystal has a rotoinversion
axis $\bar8$ along the normal: this is the $45^\circ$ twist on $\{100\}$, boundary~1 of
Table~\ref{tab:iso-cubic}. The twist by
$90^\circ$ on the same plane is $c\in\Ghat_n$, a perfect crystal. In the same way $n_0=3$ gives the $60^\circ$
twist on $\{111\}$, the coherent twin, and $n_0=2$ the $90^\circ$ twist on $\{110\}$ (boundaries 2 and 3).

\subsection{Case \texorpdfstring{$R_4=\emptyset$}{R4 empty}: crossed axes}\label{sec:iso-crossed}
\emph{Step 1: the criterion.} By (i), $R_3\ne\emptyset$, hence $R_2=\emptyset$ by the last statement of
Lemma~\ref{lem:R}, and the isotropy group is $R_1\cup R_3$. The rotations in (ii) and in (iii) are then the
same, namely those of $R_1$. So

\emph{a configuration with $R_4=\emptyset$ is isolated if and only if $R_1\ne\{\pm1\}$ and
$R_3\neq\emptyset$:} the normal is a rotation axis of both crystals, with a non-trivial common rotation, and
some rotation by $\pi$ about an axis in the interface is common to both.

Let $x$ be such a configuration, and let $X$, $Y$ be the classes of the axes $\R\nA$, $\R\nB$ of $G$ (note that
$\nB=\cj m\nA m$ is an axis of $G$ exactly when $n=\nA$ is an axis of $G'$), of orders $p_X$, $p_Y$. The group
of common rotations about $n$ is cyclic of order $\gcd(p_X,p_Y)$, so $\gcd(p_X,p_Y)\ge2$. An element of $R_3$
is a rotation in $G$ reversing $n$; hence $n$ and $-n$ are equivalent under $G$.

\emph{Step 2: $X\ne Y$.} Suppose $X=Y$. Then $\nB=\pm g\nA\cj g$ for some $g\in\Ghat$, and by the preceding
remark we may take the sign $+$. Replacing $x$ by its image under $(L_{1,\cj g},1)$, which maps $\nB$ to $\cj
g\nB g$ and fixes $\nA$, we may assume $\nB=\nA=n$, so that $m$ commutes with $n$, $m=c_n(\chi)$. If
$a,a'\in\Ghat\cap\Pi_n$ then $a\cj{a'}\in\Ghat_n$; so the rotations by $\pi$ of $G$ about axes perpendicular to
$n$ have their axes spaced by multiples of $\pi/n_0$, and those of $G'$ are obtained from them by the rotation
by $\chi$ about $n$. A common one exists only if $\chi\in(\pi/n_0)\Z$. But then $c=m$ satisfies $c^2\in\Ghat$
and $cn=nc$, so $c=c^2\cj m\in\Ghat\cj m$, $c\in m\Ghat$, and $R_4\ne\emptyset$, a contradiction. (The type of
an element is invariant under conjugation in $\G$, so $R_4=\emptyset$ is a property of the orbit.)

\emph{Step 3: which pairs of classes occur.} Conversely, let $X\neq Y$ be classes with $\gcd(p_X,p_Y)\ge2$, such
that the axes of each class are perpendicular to the axis of some rotation by $\pi$ in $G$ (both conditions are
necessary by Step 1). By the classification, this is the case exactly for the pairs of distinct classes of axes
of even order, which exist only for the dihedral groups $D_n$ with $n$ even (three classes: the principal axis
and two classes of two-fold axes, or three classes of two-fold axes if $n=2$) and for the octahedral group (the
four-fold and two-fold axes); in each case every even axis is perpendicular to the axis of a rotation by $\pi$.
If $\R\nA\in X$ and $\R\nB\in Y$ then every element of the isotropy group has type 1 or 3, because
by~(\ref{eq:normals-action}) an element of type 2 or 4 would give $\nA=\pm a\nB\cj a$ with $a\in\Ghat$; in
particular $R_4=\emptyset$, and such configurations are non-trivial, since $m\in\Ghat$ would give $\nB=\cj
m\nA m\in X$.

\emph{Step 4: the one-parameter family and its isolated points.} Fix unit vectors $n$ and $y_0$ along axes of
the classes $X$ and $Y$. Every configuration with $\R\nA\in X$, $\R\nB\in Y$ is equivalent, by an element
$(L_{a,b},1)$, to one with $\nA=n$, $\nB=y_0$ (again because $n\sim-n$ and $y_0\sim-y_0$ under $G$). Fix
$m_0\in S^3$ with $\cj{m_0}nm_0=y_0$. The frames with $\nA=n$, $\nB=y_0$ are
\[
x(\chi)=\bigl(c_n(\chi)m_0,\ n\,c_n(\chi)m_0\bigr),\qquad\chi\in\R/4\pi\Z,\qquad x(\chi+2\pi)=-x(\chi):
\]
the second crystal is rotated by $\chi$ about the normal. Let $a_0\in\Ghat\cap\Pi_n$ and $b_0\in
m_0\Ghat\cj{m_0}\cap\Pi_n$, and let $\beta$ be the angle from $a_0$ to $b_0$ about $n$. As in Step 2, the
elements of $\Ghat\cap\Pi_n$ are $\pm a_0$ rotated by multiples of $\pi/p_X$, and those of $\Ghat'\cap\Pi_n$ for
the configuration $x(\chi)$ are $\pm b_0$ rotated by $\chi$ plus multiples of $\pi/p_Y$. Hence $R_3\ne\emptyset$
for $x(\chi)$ if and only if $\beta+\chi\in(\pi/p_X)\Z+(\pi/p_Y)\Z=(\pi/L)\Z$, with
$L=\operatorname{lcm}(p_X,p_Y)$. Since $R_1\ne\{\pm1\}$ for every $\chi$, we conclude: \emph{$x(\chi)$ is
isolated if and only if $\chi\in\Lambda:=-\beta+(\pi/L)\Z$.}

\emph{Step 5: equivalences among the isolated $x(\chi)$.} Suppose $\gamma\in\G$ maps $x(\chi)$ to $\pm
x(\chi')$. As $X\ne Y$, $\gamma=(L_{a,b},\epsilon)$, and by~(\ref{eq:normals-action}) $\epsilon\,an\cj a=n$ and
$\epsilon\,by_0\cj b=y_0$. If $\epsilon=1$, then $a=c_n(2\pi\mu/p_X)$ and $m_0\cj b\cj{m_0}=c_n(-2\pi\nu/p_Y)$
with $\mu,\nu\in\Z$, and $a\,c_n(\chi)m_0\cj b=c_n(\chi+2\pi\mu/p_X-2\pi\nu/p_Y)m_0$: these $\gamma$ act on
$\chi$ by the translations through $(2\pi/p_X)\Z+(2\pi/p_Y)\Z=(2\pi/L)\Z$. If $\epsilon=-1$, then
$a\in\Ghat\cap\Pi_n$ and $b'=m_0\cj b\cj{m_0}\in m_0\Ghat\cj{m_0}\cap\Pi_n$; since $a$ anticommutes with $n$ and
$ab'=-c_n(-2\theta)$, where $\theta$ is the angle from $a$ to $b'$,
\[
a\,c_n(\chi)\,b'=c_n(-\chi)\,ab'=-c_n(-\chi-2\theta),\qquad\theta\in\beta+(\pi/p_X)\Z+(\pi/p_Y)\Z=\beta+(\pi/L)\Z,
\]
so these $\gamma$ act by the reflections $\chi\mapsto2\chi_*-\chi$ in the points $\chi_*\in\Lambda$. Writing
$\chi=-\beta+j\pi/L$, the equivalences among the $x(\chi)$, $\chi\in\Lambda$, are therefore generated by
$j\mapsto j+2$ and $j\mapsto2j_*-j$. They preserve the parity of $j$ and are transitive on each parity class.
(The sign in $\pm x(\chi')$ changes nothing, since $x(\chi+2\pi)=-x(\chi)$ and $2\pi$ is an even multiple of
$\pi/L$.) Hence the isolated configurations with $\{\R\nA,\R\nB\}$ in the classes $\{X,Y\}$ form exactly two
orbits (the configurations with $\R\nA\in Y$, $\R\nB\in X$ are their images under $(E,1)$). This is (X).

\emph{Cubic example.} For $m\bar3m$ the only pair is $X=\langle100\rangle$ ($p_X=4$), $Y=\langle110\rangle$
($p_Y=2$), so $L=4$. Take $\nA=[100]$ in the first crystal. The axes of its rotations by $180^\circ$ lying in the interface,
$[010]$, $[001]$, $[011]$, $[01\bar1]$, are $45^\circ$ apart; those of the second crystal perpendicular to its normal
$\langle110\rangle$, one $\langle100\rangle$ and one $\langle110\rangle$ direction, are $90^\circ$ apart. As the
second crystal turns about the normal, its two axes fall on two of the first crystal every $45^\circ$, and the
common rotation by $180^\circ$ about the normal is always present. At even steps they fall on the
$\langle100\rangle$ axes of the first crystal and at odd steps on its $\langle110\rangle$ axes: these are the
boundaries 4 and 5 of Table~\ref{tab:iso-cubic}.

\subsection{Distinctness and count}\label{sec:iso-distinct}
By~(\ref{eq:normals-action}) every element of $\G$ preserves the unordered pair of classes of the lines $\R\nA$,
$\R\nB$. This pair is $\{X,X\}$ for the orbits (T) and $\{X,Y\}$, $X\ne Y$, for the orbits (X), so orbits
belonging to different classes or pairs of classes are distinct; the two orbits of one pair are distinct by the
preceding paragraph. The count $p+2\binom k2$ follows. This completes the proof of Theorem~\ref{thm:isolated}.
\qed

\begin{remark}[Isotropy groups of the isolated boundaries]\label{rem:iso-groups}
(a) The isotropy group of a half-period twist is $R_1\cup R_2\cup R_3\cup R_4$ with $|R_1|=|R_4|=n_0$ (as
maps, i.e.\ after dividing by $\pm1$). If the axis is perpendicular to the axis of a rotation by $\pi$ in $G$
(for example every axis for $P=mmm$, $4/mmm$, $6/mmm$, $m\bar3m$, the three-fold axis for $\bar3m$, and the
two-fold axes for $m\bar3$), it is the bicrystal point group $D_{n_0d}$ ($n_0$ even) or $D_{n_0h}$ ($n_0$ odd),
of order $4n_0$, generated by a rotoreflection of order $2n_0$ about the normal and a two-fold rotation in the
interface. Otherwise $R_2=R_3=\emptyset$ and it is cyclic of order $2n_0$, generated by that rotoreflection
($S_{2n_0}$ for $n_0$ even, $C_{n_0h}$ for $n_0$ odd). For $n_0=4$ and $6$ these bicrystal groups contain
eight-fold and twelve-fold rotoreflections, which no crystal has.

(b) For acentric achiral $P$ the same method applies, with $\Chat\neq\Ghat$ in $R_3$ and $R_4$, but the
orbits of $(m,t)$ and $(m,-t)$ need no longer coincide and further isolated configurations appear (for instance
with $m\in\Chat$); see Table~\ref{tab:census}.
\end{remark}

\section{Fundamental zones}\label{sec:zones}
A fundamental zone contains a description of every boundary and, apart from its surface, only one. The familiar
zones of misorientations and of boundary planes are bounded largely by mirror walls. We show that in five
dimensions there are none: every face of a zone is a cut, glued to another face by a symmetry operation
(\S\ref{sec:walls}). We then construct zones explicitly, as Dirichlet (Voronoi) cells cut out of
$\Phi(\V)\subset\R^{14}$ by linear inequalities (Theorem~\ref{thm:dirichlet}).

\subsection{Mirror walls, cuts and fold lines}\label{sec:walls}
\begin{figure}[!tp]
\centering
\includegraphics[width=0.76\linewidth]{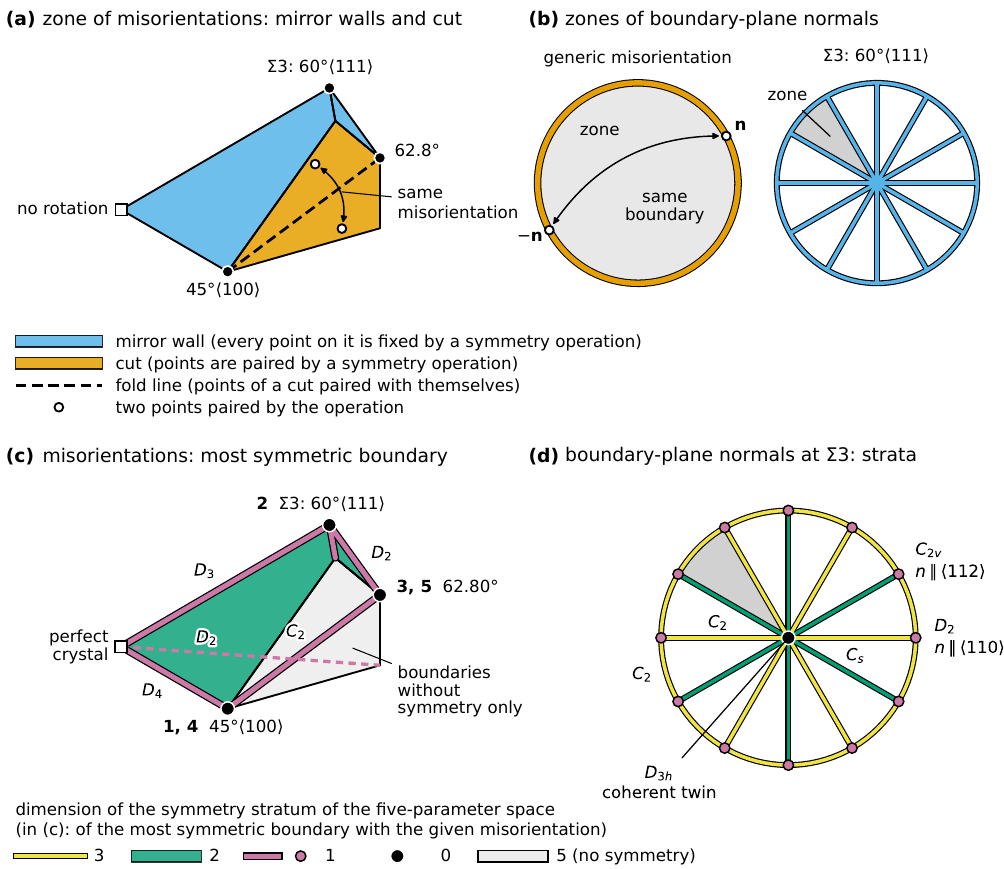}
\caption{The familiar fundamental zones for $P=m\bar3m$. Top row: their bounding surfaces classified into
mirror walls and cuts. Bottom row: the same zones labeled by the symmetry strata of the five-parameter
space~$\V$.
(a)~The fundamental zone of misorientations in Rodrigues coordinates (the rotation by $\theta$ about the unit
axis $n$ is the point $\tan\frac\theta2\,n$). Blue: mirror walls, every point of which is fixed by a symmetry
operation. Orange: the one cut, which a two-fold operation folds onto itself about the dashed fold line; the two
open circles are an example of a pair of points glued together, and represent the same misorientation.
(b)~Zones for the boundary-plane normal at a fixed misorientation, in stereographic projection of the hemisphere
of normals about the rotation axis. Left: at a generic misorientation the only equivalence that fixes the
misorientation is the reversal $n\mapsto-n$; any hemisphere is a zone (gray) and its rim is a cut. Right: at
$\Sigma3$ ($60^\circ$ about $\langle111\rangle$) the induced group has order $24$; the seven great circles of
its reflections are mirror lines, and a zone is one of the twelve sectors (gray).
(c)~The zone of (a), with every misorientation colored by the dimension of the stratum of its most symmetric
boundary. Green: the mirror walls (dimension $2$). Purple lines: misorientations that carry a one-dimensional
stratum, labeled by its largest group; one segment is hidden behind the zone and drawn dashed. Black dots: the
misorientations of the non-trivial isolated boundaries, numbered as in Table~\ref{tab:iso-cubic}; square: the
perfect crystal. Light gray: only boundaries without symmetry.
(d)~The $\Sigma3$ hemisphere of (b), with every boundary colored by the dimension of its stratum and labeled by
its symmetry group; the center is the coherent twin.}\label{fig:fz}
\end{figure}

The familiar fundamental zones for misorientations and for boundary planes at fixed misorientation are shown in
Fig.~\ref{fig:fz}. They are bounded by faces of two different kinds. Let $D$ be a fundamental zone (informally, a closed region containing a
description of every boundary, and only one apart from its surface; the precise definition is recalled at the start of the next subsection) and consider a face of $D$, that is, a part of its surface of codimension one.
\begin{itemize}
\item The face is a \emph{mirror wall} if every point of it is fixed by a non-trivial element of the group. That
element then acts as a reflection across the face; the face cannot be moved, since it consists of symmetric
points, and an invariant differentiable function has zero derivative normal to it.
\item Otherwise the face is a \emph{cut}. Its points are not symmetric; instead each point $p$ of the cut is
equivalent to another point $\gamma p$ of the surface of $D$, and the zone is closed up by gluing $p$ to
$\gamma p$. A cut is a matter of convention: the zone could equally have been cut elsewhere.
\item A cut may be glued to a different face or to itself. In the second case the gluing map folds the face onto
itself, and the points that are glued to themselves form the \emph{fold line}; they are fixed by a group element
and are symmetric, but they form a set of codimension two.
\end{itemize}

For misorientations of cubic crystals, the group induced on the sphere $S^3$ of unit quaternions contains the
reflections $\rho_s(x)=-s\,\cj xs$, $s\in\Ghat$, of Proposition~\ref{prop:three}, whose fixed sets have
codimension one, and four of the five faces of the standard fundamental zone are mirror walls; the fifth is a
cut folded onto itself by a two-fold rotation (Fig.~\ref{fig:fz}(a)). Likewise, at a misorientation $m$ with
non-trivial stabilizer the group induced on the sphere $S(m^\perp)\cong S^2$ of boundary-plane normals may
contain reflections, whose fixed great circles bound the boundary-plane fundamental zones of
\cite{PatalaSchuh2013,Homer2015} (Fig.~\ref{fig:fz}(b)).

Panels (c) and (d) place the strata of Table~\ref{tab:cubic} and the isolated boundaries of
Table~\ref{tab:iso-cubic} on these familiar zones. A misorientation on a mirror wall of the misorientation zone is
equivalent to a rotation by $180^\circ$ about some axis $a$; the boundary whose normal is along $a$ lies in a
two-dimensional stratum (group $C_s$, the boundary plane being a mirror plane), and the boundaries whose normal is
perpendicular to $a$ lie in the three-dimensional stratum (group $C_2$, a two-fold axis in the boundary plane).
The special lines of the zone carry the one-dimensional strata: the rotations about $\langle100\rangle$ ($D_4$),
$\langle111\rangle$ ($D_3$) and $\langle110\rangle$ ($D_2$), whose most symmetric boundaries are twist
boundaries, and the fold line ($C_2$, the boundaries $\{100\}_A\parallel\{110\}_B$). The cut face carries no symmetric boundary except along
its fold line. On the $\Sigma3$ hemisphere (d), the mirror lines lie in the three-dimensional stratum ($C_2$) or in a
two-dimensional one ($C_s$, a mirror plane perpendicular to the boundary): although they have codimension one on
the sphere of normals, they lie in strata of dimension only $3$ or $2$ of~$\V$.

\subsection{Fundamental zones and the Dirichlet construction}
A \emph{fundamental zone} (fundamental domain) for $\G$ is a closed subset $D\subset\V$ such that $\G\cdot D=\V$ and
$\operatorname{int}D\cap\gamma\operatorname{int}D=\emptyset$ for all $\gamma\in\G\setminus\{1\}$: every
boundary has a description in $D$, and no two points of the interior of $D$ describe the same boundary.

\begin{corollary}\label{cor:fd}
Let $D$ be a fundamental zone for a finite group $\G\subset\K$. Then no point of $\operatorname{int}D$ has
non-trivial isotropy; that is, the points of $D$ with non-trivial isotropy lie in $\partial D$, where they form
a set of dimension at most $3$.
\end{corollary}
\begin{proof}
If $hx=x$ with $h\neq1$ and $x\in\operatorname{int}D$, then $x\in\operatorname{int}D\cap h\operatorname{int}D$.
The dimension statement is Corollary~\ref{cor:nowalls}.
\end{proof}

Corollary~\ref{cor:fd} holds for every zone; the next theorem constructs one, the Voronoi cell of a generic
reference boundary in its orbit.

\begin{theorem}[Dirichlet fundamental zones]\label{thm:dirichlet}
Let $\G\subset\K$ be finite and $x_0\in\V$ a point with trivial isotropy. For $h\in\G$ let
$\ell_h(x)=\ip{\Phi(x)}{\Phi(x_0)-\Phi(hx_0)}$, and put
\[
D(x_0)=\{x\in\V:\ \ell_h(x)\ge0\ \ \forall h\in\G\},\qquad
D^{>}(x_0)=\{x\in\V:\ \ell_h(x)>0\ \ \forall h\neq1\}.
\]
\begin{enumerate}
\item[(i)] $D(x_0)=\{x:\ \Omega(x,x_0)\le\Omega(x,hx_0)\ \forall h\}$, and $\G\cdot D(x_0)=\V$; a point $x$ is
moved into $D(x_0)$ by any $h$ maximizing $\ip{\Phi(hx)}{\Phi(x_0)}$.
\item[(ii)] The sets $\gamma D^{>}(x_0)$, $\gamma\in\G$, are pairwise disjoint, and $D(x_0)\setminus D^{>}(x_0)$
is closed, nowhere dense and of measure zero. Hence $D(x_0)$ is a fundamental zone, and its volume for the
metric $\frac14d\Omega^2$ is $\pi^3/(4|\G|)$.
\item[(iii)] For $h\ne1$ the set $D_h=D(x_0)\cap\{\ell_h=0\}=D(x_0)\cap hD(x_0)$ satisfies
$h^{-1}D_h=D_{h^{-1}}$. No subset of $D_h$ that is a four-dimensional submanifold of $\V$ is fixed pointwise by
a non-trivial element of $\G$.
\end{enumerate}
Thus $D(x_0)$ is the intersection of the five-dimensional submanifold $\Phi(\V)\subset\R^{14}$ with a convex
polyhedral cone; its boundary is contained in the union of the sets $D_h$, which we call its \emph{faces}, and
these are identified in pairs (or with themselves) by elements of $\G$.
\end{theorem}
\begin{proof}
\emph{Strategy.} Two facts are used throughout: $\Omega(x,y)$ is a strictly decreasing function of
$\ip{\Phi(x)}{\Phi(y)}$ (Proposition~\ref{prop:dist}), which turns $\ell_h\ge0$ into a comparison of distances,
and $\G$ acts by isometries. Covering and disjointness are the usual arguments for Voronoi cells, analyticity
makes $D(x_0)\setminus D^>(x_0)$ small, and $h^{-1}$ transports the case of equality to pair the faces.

\emph{Step 1: distances and covering, (i).} Since $\ell_h(x)=\ip{\Phi(x)}{\Phi(x_0)}-\ip{\Phi(x)}{\Phi(hx_0)}$,
the inequality $\ell_h(x)\ge0$ means $\Omega(x,x_0)\le\Omega(x,hx_0)$. Given $x$, choose $h$ minimizing
$\Omega(hx,x_0)=\Omega(x,h^{-1}x_0)$, that is, maximizing $\ip{\Phi(hx)}{\Phi(x_0)}$. For every $\gamma$,
$\Omega(hx,\gamma x_0)=\Omega(\gamma^{-1}hx,x_0)\ge\Omega(hx,x_0)$ by the choice of $h$, so $hx\in D(x_0)$.

\emph{Step 2: the open cells are disjoint, (ii).} If $x$ and $hx$ both lie in $D^{>}(x_0)$ with $h\ne1$, then
$\Omega(x,x_0)<\Omega(x,h^{-1}x_0)=\Omega(hx,x_0)<\Omega(hx,hx_0)=\Omega(x,x_0)$, a contradiction. If two
translates $\gamma D^>(x_0)$ and $\gamma'D^>(x_0)$, $\gamma\ne\gamma'$, had a common point, applying $\gamma^{-1}$
would give points $y$, $z$ of $D^>(x_0)$ with $y=hz$, $h=\gamma^{-1}\gamma'\neq1$, which we have just excluded.

\emph{Step 3: the rest of the zone is small, (ii).} For $h\neq1$ the function $\ell_h$ is real-analytic on the
connected manifold $\V$, and it is not identically zero: $\ell_h(x_0)=3-\ip{\Phi(x_0)}{\Phi(hx_0)}>0$ since
$hx_0\ne x_0$ and $\Phi$ is injective. Hence its zero set is closed, nowhere dense and null. The set
$D(x_0)\setminus D^{>}(x_0)$ is closed and contained in the finite union of these zero sets, so it is closed,
nowhere dense and null as well.

\emph{Step 4: fundamental zone and volume, (ii).} $D(x_0)$ is closed and $\G\cdot D(x_0)=\V$ (Step~1). For
$\gamma\neq1$, $D(x_0)\cap\gamma D(x_0)$ lies in the null set $(D(x_0)\setminus D^>(x_0))\cup\gamma(D(x_0)\setminus
D^>(x_0))$ by Step~2, so it contains no non-empty open set; in particular the interiors of $D(x_0)$ and $\gamma
D(x_0)$ are disjoint. Thus the $|\G|$ translates of $D(x_0)$ cover $\V$ and overlap in null sets, and the volume
of $D(x_0)$ is that of $\V$ (Proposition~\ref{prop:volume}) divided by $|\G|$.

\emph{Step 5: faces, (iii).} By (i), $hD(x_0)$ is the set of points to which $hx_0$ is a nearest point of
the orbit $\G x_0$. For $x\in D(x_0)$ the point $x_0$ is a nearest one, so $x$ lies in $hD(x_0)$ exactly when $\Omega(x,hx_0)\le\Omega(x,x_0)$, i.e.\ when
$\ell_h(x)=0$. If $\ell_h(x)=0$ and $x\in D(x_0)$, then $y=h^{-1}x$ satisfies
$\Omega(y,x_0)=\Omega(x,hx_0)=\Omega(x,x_0)=\Omega(y,h^{-1}x_0)$ and
$\Omega(y,\gamma x_0)=\Omega(x,h\gamma x_0)\ge\Omega(x,x_0)$ for all $\gamma$, so $y\in D_{h^{-1}}$; the converse
is symmetric. Finally, a four-dimensional submanifold fixed pointwise by a non-trivial element would lie in a
fixed-point set, and fixed-point sets have dimension at most $3$ (Corollary~\ref{cor:nowalls}).
\end{proof}

\plain{Fix a generic boundary $x_0$. The set $D(x_0)$ of boundaries that are at least as close to $x_0$ as to each of
its symmetric copies $hx_0$ is a fundamental zone: the Voronoi cell of $x_0$ in its orbit. Since $\Omega$ is
an increasing function of the Euclidean distance in $\R^{14}$, each condition is a linear inequality
$\ip{\Phi(x)}{\Phi(x_0)-\Phi(hx_0)}\ge0$, so $D(x_0)$ is the intersection of $\Phi(\V)$ with a polyhedral cone. Its faces move when $x_0$ is changed, and they are mapped onto one another in pairs by symmetry
operations; they are not fixed pointwise, as the mirror planes bounding the misorientation zone are. Boundaries
with non-trivial symmetry lie on $\partial D(x_0)$ for every choice of $x_0$, but they form a subset of
dimension at most $3$ of this four-dimensional surface.}

\begin{figure}[t]
\centering
\includegraphics[width=0.93\linewidth]{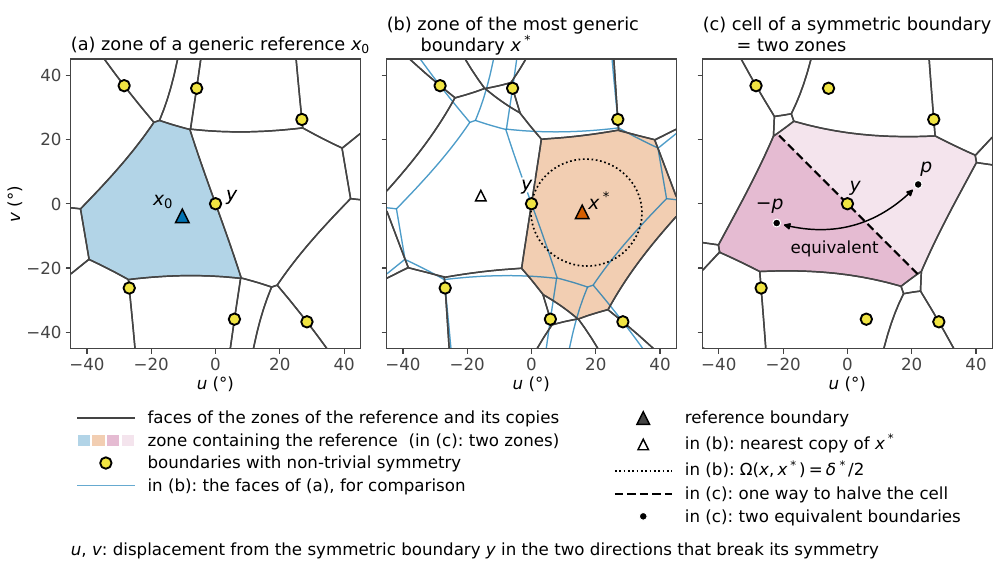}
\caption{A two-dimensional section of the five-dimensional space $\V$ for $P=m\bar3m$, through a boundary $y$
of the three-dimensional stratum (the second crystal is the first rotated by $180^\circ$ about an axis in the
boundary plane; symmetry group of order $2$). The coordinates $u$, $v$ are displacements from $y$ in the two
directions that break its symmetry ($u$ changes the rotation angle away from $180^\circ$; $v$ tilts the boundary
plane so that it no longer contains the rotation axis), in degrees of $\Omega$ to first order. In this section
the symmetry operation $h$ of $y$ acts as the point reflection $(u,v)\mapsto(-u,-v)$. Lines: the faces of the
Dirichlet zones of a reference boundary and of all its symmetric copies. (a) Reference $x_0$, a
generic boundary $11^\circ$ from $y$; its zone is shaded. (b) Reference $x^*$, a most generic boundary
(Remark~\ref{rem:generic}); the section is chosen to contain it, together with its nearest copy $hx^*$ (open
triangle). The dotted curve is the set of boundaries at distance $\frac12\delta^*=15.57^\circ$ from $x^*$: the
ball that it bounds contains no boundary with non-trivial symmetry, and it touches $y$. The faces
of (a), repeated faintly, differ from those of (b): they are cuts, whose position depends on the reference. The boundaries with non-trivial symmetry that lie in the section (yellow) are the same in all
panels. All seven belong to the three-dimensional stratum, like $y$; a two-dimensional section meets it in
isolated points and in general misses the lower strata. They lie on faces in (a) and (b), never inside a zone
(Corollary~\ref{cor:fd}). (c) Reference $y$ itself: the set of boundaries nearer to $y$ than to its other
copies is symmetric under the point reflection and consists of two zones. Either half, cut along any line
through $y$ (dashed: one choice), is a fundamental zone with $y$ on its surface; the points $p$ and $-p$ are
equivalent boundaries. So the cells in (c) are not zones, and a symmetric boundary can lie inside one: $y$, and the two yellow points
whose symmetry operation is also that of the copy of $y$ at the center of their cell.}\label{fig:slice}
\end{figure}

Figure~\ref{fig:slice} shows the theorem in a two-dimensional section of $\V$, and why the reference must be
generic: if $y$ has isotropy group $H\ne\{1\}$, the cell
$D(y)=\{x:\ \Omega(x,y)\le\Omega(x,\gamma y)\ \forall\gamma\}$ of boundaries nearer to $y$ than to its other
copies is invariant under $H$ and consists of $|H|$ fundamental zones that meet at $y$
(Fig.~\ref{fig:slice}(c)). Such a cell can contain symmetric boundaries in its interior, but only those whose
symmetry is shared by its center: if $hz=z$ and $h\notin H$, then $hy\neq y$ and
$\Omega(z,hy)=\Omega(hz,hy)=\Omega(z,y)$, so $z$ is equidistant from two different copies of $y$ and lies on the
surface of the cell. Thus a boundary $z$ in the interior of $D(y)$ has $\G_z\subset\G_y$, which for a generic
reference is Corollary~\ref{cor:fd}.

\begin{remark}[Earlier constructions in five dimensions]\label{rem:vfz}\label{rem:chesser}
Baird \emph{et al.} \cite{Baird2021} introduced Voronoi fundamental zones in the space of octonions. The zone $D(x_0)$ is the same construction carried out in $\V$, where the rotation about
the normal has already been eliminated: its defining conditions are exact linear inequalities in $\Phi(x)$, and
comparing a boundary with all symmetric copies of another costs one product of the $|\G|\times14$ matrix of an
orbit with $\Phi(x)$. Baird \emph{et al.} observed that the borders of their zones consist of low-symmetry
boundaries, `in contrast to typical FZs', so that a path leaving the zone reappears at a distant point of it, and
they expected a zone bounded by mirror-symmetric boundaries to be preferable for interpolation. By
Corollary~\ref{cor:nowalls} no such zone exists: every face of every five-dimensional zone is a cut, so treating
the gluing exactly is necessary for any zone. Chesser \emph{et al.} \cite{Chesser2020} visualized datasets of cubic boundaries
\cite{OlmstedFoilesHolm2009I} via pairwise octonion distance kernels approximated in three dimensions by
multidimensional scaling, and hypothesized `the existence of a grain boundary fundamental zone in the 5D space with high symmetry boundaries on the surface
and general boundaries contained within the volume'. Corollary~\ref{cor:fd} confirms this for every zone: every
boundary with non-trivial symmetry lies on the surface. The converse does not hold: the symmetric boundaries form
a subset of dimension at most three of the four-dimensional surface, and the rest of it consists of generic
boundaries on cuts.
\end{remark}

\begin{remark}[A canonical reference boundary]\label{rem:generic}
The zone $D(x_0)$ depends on the generic boundary $x_0$, and one may ask for a distinguished choice, such as the
general grain boundary farthest from the boundaries of high symmetry. To make this precise, let
\[
\delta(x)=\min_{\gamma\in\G,\ \gamma\neq1}\Omega(x,\gamma x)
\]
be the distance from $x\in\V$ to its nearest distinct symmetric copy. By~(\ref{eq:dist}) it is obtained from a
finite maximum of inner products, and $\delta(x)=0$ exactly when $x$ has non-trivial symmetry. Since $\Omega$ is
a metric and $\G$ acts by isometries, the triangle inequality shows that the open ball of radius
$\frac12\delta(x)$ about $x$ contains no boundary with non-trivial symmetry (if $hy=y$ with $h\neq1$, then
$\Omega(x,hx)\le\Omega(x,y)+\Omega(hy,hx)=2\Omega(x,y)$), contains no two equivalent boundaries, and lies in
$D(x)$. So the ball injects into the quotient $\V/\G$ and is inscribed in the Dirichlet zone about its center. A boundary
$x^*$ at which $\delta$ attains its maximum $\delta^*$ has the largest ball with these guarantees; we call it a
`most generic' boundary. It is a natural reference for a standard fundamental zone.
These are lower bounds, and they hold for every $\G$-invariant distance. They become exact for a geodesic
distance. Let $d_{\rm geo}$ be the geodesic distance of an invariant Riemannian metric and $\delta_{\rm geo}$ the
corresponding function. The midpoint of a shortest geodesic from $x$ to a nearest copy $\gamma x$ is at the
distance $\frac12\delta_{\rm geo}(x)$ from both, hence lies on the surface of the Dirichlet zone of $x$ and is
equivalent to a second point of the closed ball. So $\frac12\delta_{\rm geo}(x)$ is exactly the radius of the
largest ball about $x$ that injects into $\V/\G$, and exactly the inradius of the Dirichlet zone of $x$. If
moreover $\gamma$ fixes that midpoint, which happens whenever $\gamma$ has order two and the shortest geodesic
is unique, the midpoint is a boundary with non-trivial symmetry, and $\frac12\delta_{\rm geo}(x)$ is also exactly
the distance from $x$ to the nearest such boundary. The distance $\Omega$ is chordal, not geodesic
(\S\ref{sec:space}), so for $\Omega$ only the lower bounds are available in general.

\emph{Numerical observations.} A most generic boundary is defined relative to a distance; the values in
Table~\ref{tab:generic} are for $\Omega$ (\S\ref{sec:results}). For $\G_{m\bar3m}$ the maximum of $\delta$ is
$\delta^*=31.14^\circ$, attained at two inequivalent boundaries $x^*$ and $\tau x^*$, $13.38^\circ$ apart. Here
$\tau:(m,t)\mapsto(t,-m)$ is the twist by $180^\circ$ about the boundary normal, which is not an equivalence but
is an isometry of $\Omega$ that normalizes $\G_P$ (Proposition~\ref{prop:twistiso}, proved in
\S\ref{sec:twists}), so that it preserves $\delta$. Each of the two has six nearest copies at the distance
$\delta^*$, three obtained by two-fold rotations about axes in the boundary plane and three by mirror planes
containing the boundary normal; the next copy is at $32.13^\circ$, and the nearest boundary with non-trivial
symmetry is at $\frac12\delta^*=15.57^\circ$. The two boundaries were found by maximizing $\delta$ from random
starting points; a subsequent exhaustive search in floating-point arithmetic (a subdivision of a fundamental
region into about $4\times10^7$ boxes, with an upper bound for $\delta$ on each box) found no boundary with
$\delta\ge\delta^*$ outside small neighborhoods of these two. We do not state this as a theorem. The same
random search gives $\delta^*\approx39.74^\circ$ for $6/mmm$ and $\delta^*\approx49.33^\circ$ for $4/mmm$.

How much of this depends on the distance? For the geodesic distance of $d\Omega^2$, maximization from $402$
starting points gives $\delta_{\rm geo}^*=31.17^\circ$, attained at two boundaries exchanged by $\tau$ that lie
only $0.07^\circ$ from $x^*$ and $\tau x^*$. Their six nearest copies are given by the same six operations as
for $\Omega$, and the six geodesic midpoints are boundaries with non-trivial symmetry, so that the nearest such
boundary is at exactly $\frac12\delta_{\rm geo}^*=15.58^\circ$. For the distances $d_{a,b,c}$ of
Proposition~\ref{prop:dabc} with weights $(a,b,c)=(2,1,\frac1{\sqrt2})$, $(1,2,\frac1{\sqrt2})$ and $(1,1,1.5)$,
the maximizers lie $8.2^\circ$, $8.2^\circ$ and $6.1^\circ$ (measured in $\Omega$) from $x^*$ or $\tau x^*$. For
$a=b$ they again form a pair exchanged by $\tau$; for $a\neq b$ there is a single maximizer, and that of
$d_{b,a,c}$ is the image under $\tau$ of that of $d_{a,b,c}$, because
$d_{a,b,c}(\tau x,\tau y)=d_{b,a,c}(x,y)$. In all five cases the maximizer has exactly six nearest copies, all
obtained by operations of order two (two-fold axes in the boundary plane and mirror planes containing the
normal, and for $a\neq b$ one two-fold axis along the normal), with a clear gap to the seventh. So the position
of the most generic boundary changes by several degrees with the choice of distance, while this local picture
does not. These searches used random starting points only, without an exhaustive check.

\end{remark}

\begin{table}[t]
\caption{The two most generic boundaries of $m\bar3m$ (Remark~\ref{rem:generic}; numerical values). Each is given
by its disorientation and by the boundary-plane normals $\nA$, $\nB$ in the coordinates of the two crystals.
Both have $\delta=\delta^*=31.14^\circ$, and the nearest boundary with non-trivial symmetry is at
$\frac12\delta^*=15.57^\circ$.}\label{tab:generic}
\centering\footnotesize
\begin{tabular}{@{}lclll@{}}
\toprule
 & \multicolumn{2}{l}{disorientation: angle, axis} & $\nA$ & $\nB$\\
\midrule
$x^*$ & $44.34^\circ$ & $[0.682,\,0.661,\,0.312]$ & $(-0.391,\,0.582,\,0.713)$ & $(-0.416,\,0.906,\,0.082)$\\
$\tau x^*$ & $54.08^\circ$ & $[0.768,\,0.640,\,0.015]$ & $(-0.416,\,-0.906,\,0.082)$ &
$(-0.582,\,-0.713,\,0.391)$\\
\bottomrule
\end{tabular}
\end{table}

\begin{figure}[!tp]
\centering
\includegraphics[width=0.9\linewidth]{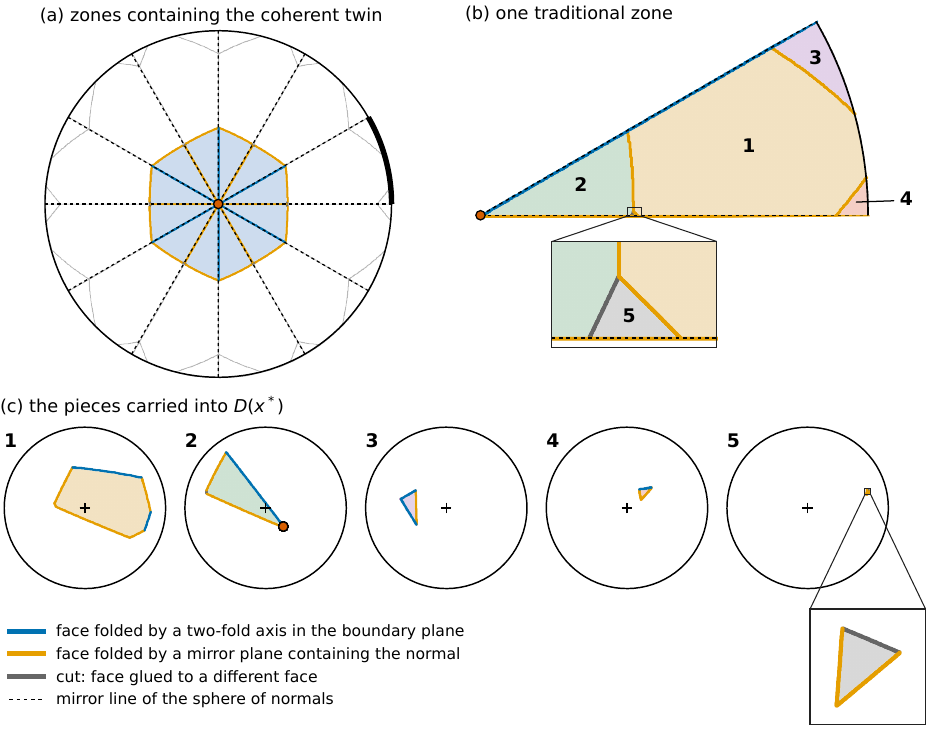}
\caption{The sphere of boundary-plane normals $\nA$ at the $\Sigma3$ misorientation ($60^\circ$ about $[111]$) for
$P=m\bar3m$, cut by the faces of the zones $\gamma D(x^*)$, $\gamma\in\G$, of all copies of $x^*$, one of the two
most generic boundaries (Remark~\ref{rem:generic}). In (a) and (b): the hemisphere about $[111]$ in stereographic
projection, as in Fig.~\ref{fig:fz}(b); the center (dot) is the coherent twin, and the rim, drawn in black, is also a mirror line (the faces along it are
folded by a two-fold axis in the boundary plane and appear in blue in (c)).
Faces are colored by the operation that glues them: blue, folded onto itself by a two-fold axis in the boundary
plane; orange, folded onto itself by a mirror plane containing the normal; heavy gray, a cut, glued to a
different face; thin gray, faces between other zones.
(a)~The zones that contain the coherent twin (shaded), permuted by its symmetry group, of order $12$;
the thick arc marks the sector of (b).
(b)~One traditional boundary-plane zone, a sector between two mirror lines, enlarged. The faces divide it into
five pieces, each belonging to a different zone, numbered by decreasing area; piece~2 is one of the twelve cells shaded in (a). Piece~5, only $0.07\%$ of the
area of the sector, is shown in the inset, magnified $12$ times; one of its edges is a cut.
(c)~The five pieces carried back into the single zone $D(x^*)$, each into its section at a misorientation
equivalent to $\Sigma3$. The discs, all at the same scale, are centered at the
normal $\nA$ of $x^*$ ($+$) and have angular radius $40^\circ$; the inset magnifies piece~5 $20$ times relative to the discs.
The dot in piece~2 is the coherent twin, at a
corner of $D(x^*)$. The misorientations of the five sections differ from that of $x^*$ by rotations of
$21.6^\circ$, $31.2^\circ$, $47.8^\circ$, $50.1^\circ$ and $49.2^\circ$, and the pieces occupy $66.8$, $28.6$, $3.7$,
$0.9$ and $0.07\%$ of the sector.}
\label{fig:sigma3}
\end{figure}

\begin{remark}[Sections at a fixed misorientation]\label{rem:sections}
The sections of a Dirichlet zone at fixed misorientation are known exactly. Recall that $\ell_h(x)\ge0$ is the
condition that $x$ be at least as close to the reference $x_0$ as to its copy $hx_0$, and that the face $D_h$ lies
on the set $\ell_h=0$ (Theorem~\ref{thm:dirichlet}). Write
$\Phi(x_0)-\Phi(hx_0)=(p_h,q_h,r_h,s_h)\in\HH\oplus\HH\oplus\im\HH\oplus\im\HH$. The frame with misorientation $m$
and normal $\nA=n$ is $(m,nm)$, with $\nB=\cj mnm$, and
\[
\ell_h(m,nm)=\ip{p_h}m+\ip n{w_h(m)},\qquad w_h(m)=\im(q_h\cj m)+\tfrac1{\sqrt2}\big(r_h+m\,s_h\,\cj m\big),
\]
because $\ip{q_h}{nm}=\ip{q_h\cj m}n$ and $\ip{s_h}{\cj mnm}=\ip{ms_h\cj m}n$. Thus at fixed $m$ the function
$\ell_h$ is affine in the normal $n\in\R^3$, with constant term $\ip{p_h}m$ and gradient the vector
$w_h(m)\in\R^3$. So the part of $D(x_0)$ over the
misorientation $m$ is the unit sphere of normals cut by the half-spaces $\ip{p_h}m+\ip n{w_h(m)}\ge0$ of $\R^3$:
each of its edges is an arc of a circle on the sphere, with axis $w_h(m)$ and angular radius
$\arccos\big(-\ip{p_h}m/|w_h(m)|\big)$. An element $h=(g,\epsilon)\in\G$ maps the sphere of normals over $m$ onto the
sphere of normals over $gm$ by an isometry~(\ref{eq:normals-action}); hence, by
Theorem~\ref{thm:dirichlet}(iii), $h^{-1}$ carries the arc of the face $D_h$ in the section at $m$ isometrically onto
the arc of the face $D_{h^{-1}}$ in the section at $g^{-1}m$. The same holds, with the evident changes, for the
distances $d_{a,b,c}$ of Proposition~\ref{prop:dabc} (\S\ref{sec:dabc}).

Figure~\ref{fig:sigma3} applies this to the $\Sigma3$ misorientation, with the zones $\gamma D(x^*)$,
$\gamma\in\G$, of all copies of the reference $x^*$ of Remark~\ref{rem:generic}, and compares the result with the
traditional boundary-plane zone of Fig.~\ref{fig:fz}(b). The traditional zone describes the inclination
alone, with the misorientation held in one fixed description; the symmetry operations that keep this
description act on the sphere of normals as a group of order $24$, and one of the twelve sectors of a hemisphere
between its mirror lines contains every boundary plane of this misorientation exactly once. A five-dimensional zone
$D(x^*)$ contains, for every boundary, the description that is nearest to $x^*$, and nearness involves the
misorientation and the plane together. The $\Sigma3$ misorientation has $96$ equivalent descriptions; which of them lies nearest to $x^*$ changes
with the boundary plane, and the sector breaks up wherever it changes. The traditional zone is therefore fragmented
(Fig.~\ref{fig:sigma3}(b)): the faces of the five-dimensional zones divide the sector into five pieces, and
the boundaries of different pieces have their nearest descriptions at different misorientations. Carried
into $D(x^*)$, the pieces lie apart, each being the section of $D(x^*)$ at one of the five descriptions of the $\Sigma3$
misorientation that occur in $D(x^*)$ (Fig.~\ref{fig:sigma3}(c)); a property tabulated over the sector is thus
spread over several parts of one zone. The number of pieces, their areas and positions, the types of the faces that divide the sector, and the fact
that each piece is a whole section are computed numerically and depend on the
reference $x^*$.

Around a symmetric boundary such as the coherent twin (Fig.~\ref{fig:sigma3}(a)), the zones are arranged
regularly, because the symmetry operations of the boundary permute the zones that contain it. The zones that
contain a boundary $x$ are the $\gamma D(x^*)$ with $\gamma^{-1}x\in D(x^*)$, and $\gamma\mapsto\gamma^{-1}x$ is
$|\G_x|$-to-one onto the descriptions of $x$ in $D(x^*)$, so that
\[
\#\{\text{zones that contain }x\}=|\G_x|\times\#\{\text{descriptions of }x\text{ in one zone}\}.
\]
For the coherent twin, $|\G_x|=12$, and the computation finds a single description of it in $D(x^*)$, at a
corner of the section of piece~2; so twelve zones meet at the twin. For a boundary without symmetry in the
relative interior of exactly one face of $D(x^*)$ the count reads $2=1\times2$.
\end{remark}

\begin{remark}[Numerical observations on the size of the zones]\label{rem:numerical}
All values in this remark are for the distance $\Omega$. For $\G_{m\bar3m}$ and random references, sampling found
between $54$ and $69$ faces of $D(x_0)$ (lower bounds), and $41$--$58$ and $39$--$55$ for $6/mmm$ and $4/mmm$,
against $5$ or $6$ faces for the corresponding zones of misorientations. A zone of $\G_{m\bar3m}$ has the volume
of a ball of radius $\Omega\approx23^\circ$, and for a boundary farther than $12^\circ$ from all its symmetric
copies the fraction of the space within $\Omega=6^\circ$ of it is $0.123\%$ (Proposition~\ref{prop:volume}, to
leading order in the radius). The boundaries farthest from the coherent twin are at $\Omega=55.21^\circ$ from it
(\S\ref{sec:twin}), among them the $45^\circ$ twist on $\{100\}$, for $\G_{m\bar3m}$ and for its structural
subgroup alike; so $55.21^\circ$ is a lower bound for the diameter of $\V/\G_{m\bar3m}$, and local maximization
from two dozen random pairs found no larger value. The zone $D(x^*)$ of
Remark~\ref{rem:generic} has r.m.s.\ extents $11.0^\circ$, $10.5^\circ$, $9.1^\circ$, $7.9^\circ$ and
$7.8^\circ$ along its principal axes, inradius $15.57^\circ$ about $x^*$, and its farthest point from $x^*$, the
perfect crystal with a $\{100\}$ plane marked, is at $42.19^\circ$.

Johnson \emph{et al.} \cite{Johnson2026} estimated such quantities from $50\,000$ boundaries sampled uniformly in
a Voronoi zone, with distances evaluated by the chord approximation $\Omega\approx2|o_1-o_2|$ in the notation
of~(\ref{eq:Omega}). Their fraction
of the space within $6^\circ$ of a boundary, $0.12\%$, agrees with the value above. Their largest sampled distance is $52.88^\circ$ for the property group and $53.23^\circ$ for the structural group, in
units in which twice the chord is expressed in degrees; this corresponds to $\Omega\approx53.4^\circ$ and
$53.7^\circ$, against $55.21^\circ$ here ($54.68^\circ$ in their units). A finite sample is expected to fall
short, since the farthest pair found here consists of two isolated boundaries, near which few points fall. From
a principal component analysis Johnson \emph{et al.} concluded that the zone is `of a low aspect-ratio', its five
dominant dimensions having similar diameters, consistent with the extents of $D(x^*)$ above.
\end{remark}

\section{Invariant functions}\label{sec:critical}

A boundary property such as the energy is a $\G$-invariant function on $\V$. We sort the small changes of a
boundary $x$ by how its symmetry group acts on them (Lemma~\ref{lem:tangent}); the main result,
Theorem~\ref{thm:crit}, says that the slope of an invariant function can point only along the stratum of $x$, so
that at an isolated boundary there is zero slope or a cusp (Fig.~\ref{fig:critical}). We then count the free
second derivatives (Table~\ref{tab:hess}), pass to fixed-point sets (Corollary~\ref{cor:flats}), and end with
the distance to the perfect crystal, which has a cusp at every non-trivial isolated boundary
(Proposition~\ref{prop:cut}).

Throughout, $\G\subset\K$ is finite, $f:\V\to\R$ is $\G$-invariant, $x=(m,t)\in\V$ and $H=\G_x$.
We use the Riemannian metric on $\V$ induced by the embedding $\V\subset\HH\oplus\HH$; it is $\K$-invariant, so
its exponential map satisfies $h\exp_x(v)=\exp_x(dh_xv)$ for $h\in H$, and $H$ acts orthogonally on $T_x\V$ by
$h\mapsto dh_x$. (Any other $\G$-invariant metric, for instance $\frac14d\Omega^2$, serves equally.)

\subsection{The isotropy representation}
\begin{lemma}\label{lem:tangent}
\begin{enumerate}
\item[(i)] $T_x\V=\{(\alpha t+p,\,-\alpha m+p'):\ \alpha\in\R,\ p,p'\in\Pi\}$, where $\Pi=\{m,t\}^\perp$, and
$h=(g,\epsilon)\in H$ acts by $(\alpha,p,p')\mapsto(\epsilon\alpha,\ gp,\ \epsilon gp')$. Thus, as a
representation of $H$,
\[
T_x\V\ \cong\ \sigma\ \oplus\ \Pi\ \oplus\ (\sigma\otimes\Pi),
\]
where $\sigma(g,\epsilon)=\epsilon$ and $H$ acts on $\Pi$ through $g$.
\item[(ii)] The space $(T_x\V)^H$ of $H$-fixed vectors is the tangent space at $x$ of $\V^H$, hence of the
stratum of $x$.
\end{enumerate}
\end{lemma}
\begin{proof}
(i) Differentiating $|m|^2=|t|^2=1$ and $\ip mt=0$ shows that $T_x\V$ is the space of pairs $(\delta m,\delta
t)$ with $\delta m\perp m$, $\delta t\perp t$ and $\ip{\delta m}t+\ip m{\delta t}=0$. Write $\delta m=\alpha
t+p$ and $\delta t=\beta m+p'$ with $p,p'\in\Pi$; the third condition says $\beta=-\alpha$. The element $h$ acts
on tangent vectors by the linear map $(\delta m,\delta t)\mapsto(g\,\delta m,\,\epsilon g\,\delta t)$. Since
$gm=m$ and $gt=\epsilon t$, the orthogonal map $g$ preserves $\Pi$, and $(\alpha t+p,\,-\alpha m+p')$ is mapped
to $(\epsilon\alpha t+gp,\,-\epsilon\alpha m+\epsilon gp')$.

(ii) A tangent vector is fixed by all $h\in H$ exactly when $\delta m\in U_H$ and $\delta t\in W_H$
(as in Theorem~\ref{thm:fix}). If $U_H=W_H$ (Theorem~\ref{thm:fix}(a)), these are the tangent vectors of $V_2(U_H)$;
if $U_H\perp W_H$ (Theorem~\ref{thm:fix}(b)), the third condition of (i) holds automatically and they are the
tangent vectors of $S(U_H)\times S(W_H)$. In both cases they form $T_x\V^H$. Near $x$ the stratum of $x$
coincides with $\V^H$: a point $y\in\V^H$ has $\G_y\supset H$, and if $y$ is close enough to $x$ then
$\G_y\subset\G_x=H$, because each of the finitely many $\gamma\notin H$ moves $x$ and hence all points near $x$.
\end{proof}

\plain{Near a boundary $x$ the five independent small changes of the boundary can be sorted into three sets,
on which the symmetry operations of $x$ act separately: a change of the twist angle about the boundary normal
(one direction, $\alpha$); a tilt of the boundary plane at fixed misorientation (two directions, $p'$); and a
change of the misorientation by a small rotation about an axis lying in the boundary plane (two directions,
$p$). A direction is `along the family' of boundaries sharing the symmetry of $x$ if all symmetry operations of
$x$ leave it unchanged, and these directions are exactly the tangent directions of the stratum.}

We write $N_x$ for the orthogonal complement of $(T_x\V)^H$ in $T_x\V$, the normal space of the stratum; it
contains no non-zero $H$-fixed vector.

\subsection{Forced critical points}
Interfacial energies have cusps, so we also use derivatives that exist at non-smooth points. For a
function $f$ defined near $x$ and $v\in T_x\V$, the one-sided directional derivative is
$f'(x;v)=\lim_{s\downarrow0}s^{-1}\big(f(\exp_x(sv))-f(x)\big)$, when the limit exists. For locally Lipschitz
$f$ we denote by $\partial f(x)\subset T_x\V$ the generalized gradient of Clarke \cite{Clarke1983}: the convex
hull of the limits of gradients $\nabla f(x_i)$ at points of differentiability $x_i\to x$. It is non-empty,
compact and convex, reduces to $\{\nabla f(x)\}$ if $f$ is $C^1$, and contains $0$ if $x$ is a local minimum
or maximum of $f$.

\begin{theorem}\label{thm:crit}
Let $f$ be $\G$-invariant and $H=\G_x$.
\begin{enumerate}
\item[(a)] If $f$ is differentiable at $x$, then $\nabla f(x)\in(T_x\V)^H$: the gradient is tangent to the
stratum. In particular, $x$ is a critical point of $f$ if it is a critical point of the restriction of $f$ to
its stratum, and every isolated point is a critical point.
\item[(b)] If the one-sided directional derivatives of $f$ exist at $x$, then $f'(x;dh_xv)=f'(x;v)$ for all
$h\in H$. If moreover the restriction of $f'(x;\cdot)$ to $N_x$ is linear, it vanishes. If $-v\in\{dh_xv:\ h\in
H\}$, then $f'(x;-v)=f'(x;v)$.
\item[(c)] If $f$ is Lipschitz near $x$, then $\partial f(x)$ is $H$-invariant and
$\partial f(x)\cap(T_x\V)^H\neq\emptyset$. In particular $0\in\partial f(x)$ at every isolated point.
\item[(d)] If $f$ is twice differentiable at a critical point $x$, its Hessian is an $H$-invariant quadratic
form on $T_x\V$. The dimension of the space of such forms is
$|H|^{-1}\sum_{h\in H}\frac12\big(\tau(h)^2+\tau(h^2)\big)$, where $\tau(g,\epsilon)=\epsilon+(1+\epsilon)\,
\mathrm{tr}(g|_\Pi)$ is the character of $T_x\V$.
\end{enumerate}
\end{theorem}
\begin{proof}
\emph{Idea.} Each $h\in H$ fixes $x$ and preserves $f$ and the metric, so $f$ takes the same values along
$v$ and along $dh_xv$; each statement is this identity, differentiated or averaged over $H$. From $f\circ h=f$ and $h\exp_x(v)=\exp_x(dh_xv)$,
\begin{equation}\label{eq:finv}
f(\exp_x(dh_xv))=f(\exp_x(v))\qquad\text{for }h\in H\text{ and }v\text{ small.}
\end{equation}

(a) Differentiating~(\ref{eq:finv}) at $v=0$ gives $df_x\circ dh_x=df_x$. Since $dh_x$ is orthogonal, this says
$dh_x\nabla f(x)=\nabla f(x)$ for all $h\in H$, i.e.\ $\nabla f(x)\in(T_x\V)^H$, which is the tangent space of
the stratum by Lemma~\ref{lem:tangent}(ii). If the restriction of $f$ to the stratum is critical at $x$, the
gradient, being tangent to the stratum, vanishes. At an isolated point $(T_x\V)^H=0$.

(b) Replace $v$ by $sv$ in~(\ref{eq:finv}), subtract $f(x)$, divide by $s>0$ and let $s\downarrow0$: this gives
$f'(x;dh_xv)=f'(x;v)$. If $f'(x;\cdot)|_{N_x}$ is the linear form $v\mapsto\ip wv$ with $w\in N_x$, this
invariance gives $\ip{dh_x^{-1}w}v=\ip wv$ for all $v\in N_x$, so $dh_xw=w$ for all $h$, and $w=0$ because $N_x$
contains no non-zero fixed vector. If $-v=dh_xv$, then $f'(x;-v)=f'(x;dh_xv)=f'(x;v)$.

(c) Each $h\in H$ is a diffeomorphism fixing $x$, so by the chain rule for generalized gradients
\cite[Theorem~2.3.10]{Clarke1983} (with equality, as $dh_x$ is invertible), $\partial f(x)=\partial(f\circ
h)(x)=(dh_x)^{T}\partial f(x)$; as $(dh_x)^T=dh_x^{-1}$, the set $\partial f(x)$ is $H$-invariant. For
$w\in\partial f(x)$ the average $|H|^{-1}\sum_hdh_xw$ therefore lies in $\partial f(x)$, by convexity, and it is
$H$-fixed. At an isolated point $(T_x\V)^H=0$, so this average is $0$.

(d) Differentiating~(\ref{eq:finv}) twice at $v=0$ shows that the Hessian $Q$ satisfies
$Q(dh_xv,dh_xv)=Q(v,v)$. The invariant quadratic forms are the $H$-fixed vectors of the symmetric square of
$T_x\V$, whose dimension is the average over $H$ of the character $\frac12(\tau(h)^2+\tau(h^2))$ of the
symmetric square. By Lemma~\ref{lem:tangent}(i), $\tau(g,\epsilon)=\operatorname{tr}dh_x=\epsilon+\mathrm{tr}
(g|_\Pi)+\epsilon\,\mathrm{tr}(g|_\Pi)$.
\end{proof}

Statement (a) is the principle of symmetric criticality of Michel \cite{Michel1971} and Palais
\cite{Palais1979} for a finite group (see also \cite{KrawcewiczMarzantowicz1990} for locally Lipschitz
functions); in bicrystallography it is the principle of `symmetry-dictated extrema' of Cahn and Kalonji
\cite{CahnKalonji1982,CahnKalonji1994}, and for the dependence of the energy on the relative translation of the
two crystals it was stated by Gratias and Portier \cite{GratiasPortier1982}. Statements (b) and (c) are the
forms appropriate to energies with cusps. Together with
Theorems~\ref{thm:census} and~\ref{thm:isolated} they give:

\begin{corollary}\label{cor:forced}
Let $P$ be a finite subgroup of $\Or(3)$ and $f$ any $\G_P$-invariant function on $\V$ with one-sided
directional derivatives. At each isolated configuration (for centrosymmetric $P$ the non-trivial ones are the
half-period twists and the crossed-axis configurations of Theorem~\ref{thm:isolated}; for the crystallographic
groups they are the points of the zero-dimensional strata of Table~\ref{tab:census}), $f$ is either critical or
not differentiable, and in the
second case $f'(x;\cdot)$ is an $H$-invariant positively homogeneous function that is linear on no
$H$-invariant subspace on which it does not vanish. If $f$ is locally Lipschitz, every isolated configuration
is a critical point in the sense of Clarke.
\end{corollary}
\begin{proof}
At an isolated point $N_x=T_x\V$, so Theorem~\ref{thm:crit}(a), (b) and (c) give the statements about
differentiable functions, about $f'(x;\cdot)$ on $T_x\V$, and about Lipschitz functions. An $H$-invariant
subspace of $T_x\V$ contains no non-zero fixed vector, so the argument of (b) applies to it as well.
\end{proof}

\begin{figure}[!tb]
\centering
\includegraphics[width=\linewidth]{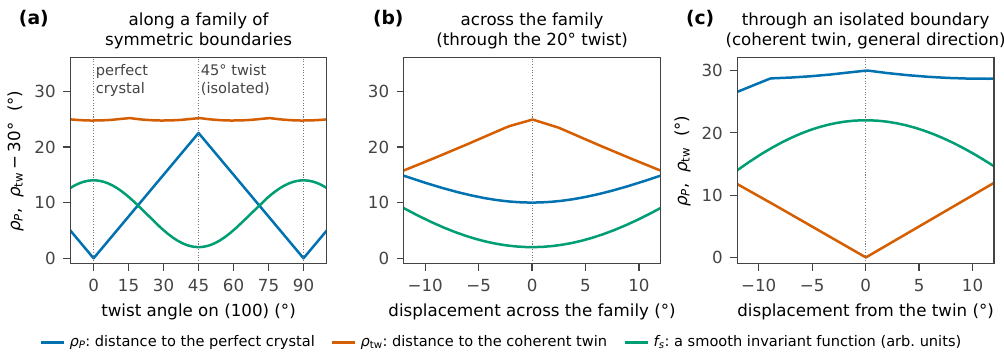}
\caption{Three functions invariant under $\G_{m\bar3m}$, evaluated along paths in the five-dimensional space:
the distance $\rho_P$ to the perfect crystal (half the disorientation angle; blue), the distance
$\rho_{\rm tw}$ to the coherent twin (orange), and the smooth invariant function $f_s$ defined in the text (green; rescaled). (a) Along the
fixed-point set of twist boundaries on $(100)$, as a function of the twist angle; the perfect crystal
($0^\circ$, $90^\circ$) and the $45^\circ$ twist are isolated boundaries. (b) Along a path through the
$20^\circ$ twist boundary in a direction transverse to that fixed-point set. (c) Along a path through the
coherent twin in a generic direction.
Displacements are measured in degrees of $\Omega$.}\label{fig:critical}
\end{figure}

\plain{Let $f$ be any scalar property invariant under the symmetry group (energy, mobility, excess volume or
other interface-related properties) and $x$ an isolated boundary with symmetry group $H$. The group $H$ acts
linearly on the five-dimensional tangent space at $x$ and fixes no non-zero vector there. If $f$ is
differentiable at $x$, its gradient is an $H$-invariant tangent vector, hence zero. If $f$ is not differentiable
but has one-sided directional derivatives, the function $v\mapsto f'(x;v)$ is $H$-invariant and therefore cannot
be a non-zero linear function: $f$ has either a critical point or a genuine singularity (a cusp) at $x$, never an
ordinary non-zero slope. Symmetry does not decide between the two, nor between minimum, maximum and saddle
(Fig.~\ref{fig:critical}(c)).}

Figure~\ref{fig:critical} illustrates these statements with three invariant functions for $P=m\bar3m$: the
distance $\rho_P$ to the perfect crystal (\S\ref{sec:rho}) and the distance $\rho_{\rm tw}$ to the coherent
twin (\S\ref{sec:twin}), which are not differentiable everywhere, and the smooth invariant function
\[
f_s(x)=\frac1{|\G_P|}\sum_{\gamma\in\G_P}\exp\big(6\,\ip{\Phi(x)}{\Phi(\gamma x_r)}\big),
\]
the group average of a smooth function peaked at a generic boundary $x_r$. Along a family of symmetric
boundaries (a) each function is unconstrained except at the isolated boundaries. Transverse to the stratum of the
family (b), and in every direction through an isolated boundary (c), each function is stationary or has a cusp,
whose two one-sided slopes need not be equal in magnitude (Remark~\ref{rem:even}).

\begin{remark}[Shape of a cusp]\label{rem:even}
By Theorem~\ref{thm:crit}(b), $f'(x;\cdot)$ is even on an $H$-invariant subspace $T'\subset T_x\V$ whenever $-1$
belongs to the image of $H$ in $\Or(T')$. Consider the three summands $\sigma$ (twist angle), $\sigma\otimes\Pi$
(interface normal) and $\Pi$ (misorientation) of Lemma~\ref{lem:tangent}. At an isolated point, $-1$ is in the image on $\sigma$. For a half-period twist about an axis of order $n_0$, the
computation in \S\ref{sec:isolated} shows that the rotations induced on $\sigma\otimes\Pi$ are those by the
multiples of $\pi/n_0$, which include $-1$, while those induced on $\Pi$ are the multiples of $\pi/n_0$ if $n_0$
is even and of $2\pi/n_0$ if $n_0$ is odd. For the crossed-axis configurations the rotation by $\pi$ about the
normal acts as $-1$ on both planes. Hence at every isolated orbit of Theorem~\ref{thm:isolated} the function
$f'(x;\cdot)$ is even on each of the three summands, with one exception: on the summand $\Pi$ at a half-period
twist about an axis of odd order (for crystals, $n_0=3$: the coherent twin), where the symmetry is only that
of a regular $n_0$-gon and a conical point may be steeper on one side than on the other. Evenness on each
summand does not imply evenness on $T_x\V$, since $f'(x;\cdot)$ need not be additive.
\end{remark}

\subsection{Second derivatives}
Table~\ref{tab:hess} lists, for the non-trivial strata of dimension at most $2$ of the groups $m\bar3m$,
$6/mmm$ and $4/mmm$, the dimension of $(T_x\V)^H$ (the number of first derivatives of a
differentiable invariant function that are not forced to vanish), the number of independent second derivatives
given by Theorem~\ref{thm:crit}(d), and the multiplicities of the eigenvalues of a generic invariant Hessian.
For instance, at a half-period twist about an axis of order $n_0\ge3$ the three summands of
Lemma~\ref{lem:tangent} are irreducible and pairwise inequivalent, so the Hessian of a smooth invariant function
has three independent entries, with eigenvalues of multiplicity $1,2,2$, in place of fifteen at a generic
point; for $n_0=2$ and isotropy group $D_{2d}$ the two planes are equivalent representations and there are
four (five if the isotropy group is the cyclic group $S_4$).

\begin{table}[t]
\caption{Constraints on a twice differentiable invariant function at the non-trivial strata of dimension at
most $2$, for $P=m\bar3m$, $6/mmm$, $4/mmm$ (computed from Theorem~\ref{thm:crit}(d) and the isotropy groups of
the census). $d_1=\dim(T_x\V)^H$; $d_2$: number of independent second derivatives; multiplicities: those of the
eigenvalues of a generic invariant quadratic form, i.e.\ the dimensions of the irreducible constituents of
$T_x\V$.}\label{tab:hess}
\centering\small
\begin{tabular}{@{}llccc@{}}
\toprule
stratum & $H$ & $d_1$ & $d_2$ & multiplicities\\
\midrule
half-period twist, $n_0=3,4,6$ & $D_{3h}$, $D_{4d}$, $D_{6d}$ & 0 & 3 & 2, 2, 1\\
half-period twist, $n_0=2$ & $D_{2d}$ & 0 & 4 & 2, 2, 1\\
crossed-axis configurations & $C_{2v}$ & 0 & 7 & 1, 1, 1, 1, 1\\
\addlinespace[2pt]
twists about an axis of order $n_0\ge3$ & $D_3$, $D_4$, $D_6$ & 1 & 4 & 2, 2, 1\\
twists about a two-fold axis & $D_2$ & 1 & 7 & all 1\\
symmetric tilts about an even axis & $C_{2v}$ & 1 & 6 & all 1\\
crossed axes, arbitrary rotation about the normal & $C_2$ & 1 & 11 & all 1\\
\addlinespace[2pt]
common mirror plane through the normal & $C_s$ & 2 & 9 & all 1\\
mirror twins on a general plane & $C_s$ & 2 & 9 & all 1\\
\bottomrule
\end{tabular}
\end{table}

\subsection{Fixed-point sets}
Theorem~\ref{thm:crit} concerns one point at a time. Applied along a whole fixed-point set it gives:

\begin{corollary}\label{cor:flats}
Let $f$ be a differentiable $\G$-invariant function and $F$ a fixed-point set. Every critical point of the
restriction $f|_F$ is a critical point of $f$. In particular the maximum and the minimum of $f$ on each
fixed-point set (a compact manifold) are critical points of $f$ on $\V$.
\end{corollary}
\begin{proof}
Let $y\in F$. Every element of $\Stab(F)$ fixes $y$, so $\G_y\supset\Stab(F)$ and therefore
$\V^{\G_y}\subset\V^{\Stab(F)}=F$. By Theorem~\ref{thm:crit}(a) and Lemma~\ref{lem:tangent}(ii),
$\nabla f(y)\in T_y\V^{\G_y}\subset T_yF$: the gradient of $f$ is tangent to $F$, so it equals the gradient of
$f|_F$. If $f|_F$ is critical at $y$, it vanishes.
\end{proof}

Thus every one-parameter family of symmetric boundaries (a union of circles) carries at least two
critical points of every differentiable invariant function, or the function is constant on it, and transverse to
the stratum of the family the function is stationary at every point (Fig.~\ref{fig:critical}(a), (b)).

\subsection{The distance to the perfect crystal}\label{sec:rho}
The simplest invariant functions are distances to invariant sets. Let $\rho_P(x)=\min\{\Omega(x,y):\
y\in\mathcal N_P\}$ be the distance from $x$ to the set of trivial configurations
(Definition~\ref{def:trivial}), the planes in a perfect crystal. It depends only on the misorientation:

\begin{lemma}\label{lem:rho}
For $x=(m,t)\in\V$ and $s\in S^3$, $\min_{t'}\Omega\big((m,t),(s,t')\big)=\arccos\ip ms$, the distance from $m$
to $s$ on the unit sphere. Hence $\rho_P(x)=\min_{s\in\Ghat}\arccos\ip ms$ is the distance on $S^3$ from $m$ to
the finite set $\Ghat$, which is half the smallest rotation angle among the rotations $ms^{-1}$, $s\in\Ghat$
(the `disorientation angle').
\end{lemma}
\begin{proof}
\emph{Idea.} Minimizing $\Omega$ over the boundary plane amounts to maximizing a linear function over a sphere.
Let $x=\pi(q_A,q_B)$, so that $m=q_A\cj{q_B}$. The configurations with misorientation $s$ are those with
representatives $(sq,q)$, $q\in S^3$, and this family of representatives is stable under $U(1)$, so
by~(\ref{eq:Omega}) the maximum of $\cos\frac\Omega2$ over $t'$ is the maximum of $\ip{o_1}{o_2}$ over these
representatives. As $\ip{q_A}{sq}=\ip{\cj sq_A}q$ and right multiplication by $\cj{q_B}$ is an isometry,
\[
\max_{q\in S^3}\tfrac12\big(\ip{q_A}{sq}+\ip{q_B}q\big)=\max_{q\in S^3}\tfrac12\ip{\cj sq_A+q_B}q=
\tfrac12|\cj sq_A+q_B|=\tfrac12|\cj sm+1|.
\]
As $|\cj sm+1|^2=2+2\ip ms$, this equals $\big(\tfrac12(1+\ip ms)\big)^{1/2}=
\cos\big(\tfrac12\arccos\ip ms\big)$, which proves the first statement. For the last one, if $ms^{-1}$ is the
rotation by $\theta\in[0,2\pi]$, then $\ip ms=\re(m\cj s)=\cos\frac\theta2$; as $\Ghat=-\Ghat$, replacing $s$
by $-s$ replaces $\theta$ by $2\pi-\theta$, and the minimum over $\Ghat$ is half the smallest rotation angle.
\end{proof}

\begin{proposition}\label{prop:cut}
Let $P\subset\Or(3)$ be finite and $x=(m,t)$ a non-trivial isolated point for $\G_P$. Then the set
$\mathcal S\subset\Ghat$ of elements nearest to $m$ has at least two elements; the unit tangent vectors $e_s\in
T_mS^3$, $s\in\mathcal S$, of the minimal geodesics from $m$ to $s$ are distinct and satisfy $\sum_{s\in\mathcal
S}e_s=0$; and
\[
\rho_P'(x;v)=-\max_{s\in\mathcal S}\ip{e_s}{\delta m}\ \le\ 0\qquad\text{for }v=(\delta m,\delta t)\in T_x\V,
\]
with equality only if $\delta m\perp e_s$ for all $s\in\mathcal S$. In particular $\rho_P$ is not differentiable
at $x$, and $m$ lies on the boundary of the Dirichlet--Voronoi cells of $\Ghat$ in $S^3$.
\end{proposition}
\begin{proof}
\emph{Idea.} Near $m$, $\rho_P$ is the minimum of the distances to the nearest points of $\Ghat$; the
symmetry of $x$ permutes them, forcing at least two, with directions that cancel.

Every $(g,\epsilon)\in\G_P$ maps $\Ghat$ to itself (because $\Chat\Ghat\Chat=\Ghat$, Lemma~\ref{lem:cases}, and $\cj{\Ghat}=\Ghat$), and
for $(g,\epsilon)\in H=\G_x$ the isometry $g$ of $S^3$ fixes $m$; so the group $H_0=\{g:\ (g,\epsilon)\in H\}$
permutes $\mathcal S$. If $\mathcal S=\{s\}$, then $s$ is fixed by $H_0$, so $s\in U_H=\R m$
(Corollary~\ref{cor:isolated-basic}), $m=\pm s\in\Ghat$, and $x$ is trivial. Hence $|\mathcal S|\ge2$.

The common distance $d$ from $m$ to the points of $\mathcal S$ satisfies $0<d\le\pi/2$, because $x$ is
non-trivial and $\pm1\in\Ghat$. So the functions $d_s=\arccos\ip\cdot s$ are smooth near $m$, with gradient
$-e_s$, and the $e_s$ are distinct because the points $s$ are. Near $m$ the distance to $\Ghat$ is
$\min_{s\in\mathcal S}d_s$, since the other points of $\Ghat$ are farther away; its one-sided derivative in the
direction $\delta m$ is therefore $\min_s\ip{-e_s}{\delta m}=-\max_s\ip{e_s}{\delta m}$, and by
Lemma~\ref{lem:rho} this is $\rho_P'(x;v)$.

The vector $\sum_se_s\in T_mS^3=m^\perp$ is fixed by $H_0$, which permutes the $e_s$; hence it lies in
$U_H\cap m^\perp=0$. A family of numbers $\ip{e_s}{\delta m}$ with sum $0$ has a non-negative maximum, which is
$0$ only if all of them vanish; this gives the sign of $\rho_P'(x;v)$ and the case of equality. Finally
$\rho'_P(x;\cdot)$ is not linear: it is $\le0$ in every direction and vanishes only on a proper subspace, while
a non-zero linear form takes both signs.
\end{proof}

Proposition~\ref{prop:cut} has the following consequences, valid for every point group. The misorientation of
every non-trivial isolated boundary lies on the surface of the classical fundamental zone of misorientations
(the Voronoi cell of the identity), at a point where the disorientation angle has a ridge: it decreases, to
first order, in every direction in which it changes at all. It is a strict local maximum of the distance to
$\Ghat$ on $S^3$ when the $e_s$ span $T_mS^3$. Thus $\rho_P$ is a natural invariant function that realizes
alternative (b) of Theorem~\ref{thm:crit}, a cusp, at \emph{every} non-trivial isolated boundary
(Fig.~\ref{fig:critical}).

From the exact computation: for $P=m\bar3m$ the numbers of nearest elements are $|\mathcal S|=2,2,4,2,4$ for the boundaries $1$ to $5$ of Table~\ref{tab:iso-cubic};
boundaries 3 and 5 project to the vertices of the zone at which the disorientation angle attains its maximum
$62.80^\circ$ \cite{Mackenzie1958}, boundaries 1 and 4 to the vertex $45^\circ\langle100\rangle$, and boundary 2
to the vertex $60^\circ\langle111\rangle$ (Fig.~\ref{fig:fz}(c)). For $6/mmm$ and $4/mmm$ the nine
isolated boundaries project to four points of the surface of the zone: the
half-period rotation about the principal axis, the rotations by $\pi/2$ about the two classes of two-fold axes,
and one vertex, at which three boundaries lie.

\begin{remark}[Special boundaries as scaffolding for interpolation]\label{rem:grofs}
Bulatov, Reed and Kumar \cite{Bulatov2014} construct a closed-form grain boundary energy function for fcc
metals by fitting the energy on a few well-sampled lower-dimensional subsets of the five-dimensional space and
using these as a scaffolding for a hierarchical interpolation. Their organizing hypothesis is that the energy
landscape is shaped by special subsets which they call \emph{grofs}: a $k$-grof is a $(5-k)$-dimensional set
along which the energy is smooth and transverse to which, in the complementary $k$ directions, it has a cusp
at which the energy is locally minimal, so that a $5$-grof is an isolated cusp. Their candidates include the high-coincidence
misorientations with arbitrary boundary plane ($3$-grofs), the twist boundaries on $\{111\}$, $\{100\}$ and
$\{110\}$ ($4$-grofs), and the coherent twin, where such sets intersect ($5$-grof); they remark that the
connectivity of the grofs is determined by the crystal symmetry, and leave the precise attribution of grofs
open.

The symmetry strata provide a family of lower-dimensional subsets that is determined by the point group alone,
and Theorem~\ref{thm:crit} says what symmetry implies along them for every invariant function $f$, the energy
included. If $f$ is differentiable, its gradient at a point of a stratum is tangent to the stratum, so every
critical point of the restriction of $f$ to a stratum, or to a fixed-point set (Corollary~\ref{cor:flats}), is
a critical point of $f$. If $f$ only has one-sided directional derivatives, then in the directions normal to the
stratum these cannot form a non-zero linear function (Theorem~\ref{thm:crit}(b)): transverse to a stratum $f$
is either stationary or non-differentiable. The transverse cusp postulated for a grof is the second of these
alternatives; symmetry does not choose between them, nor does it decide whether the point is a minimum. At an
isolated boundary every invariant function with one-sided directional derivatives is critical or not
differentiable (Corollary~\ref{cor:forced}). Some of the special sets above are symmetry strata: for $m\bar3m$ the twist
boundaries on $\{100\}$, $\{111\}$ and $\{110\}$ form, apart from finitely many boundaries with more
symmetry, the one-dimensional strata 9, 10 and 13 of Table~\ref{tab:cubic}, and the coherent twin is an isolated boundary. Others, such as the sets of boundaries
with a fixed coincidence misorientation, are defined by lattice coincidence and are not symmetry strata.

The strata are therefore natural candidates for the scaffolding of such interpolation schemes, and the
distinction between special sets that are forced by symmetry and those that are due to the crystal structure or
to the atomic interactions becomes a well-posed question: along the former the stationary-or-cusp behavior in
transverse directions holds for every invariant function with one-sided directional derivatives, along the latter it is not implied by symmetry
and must come from the lattice geometry or the atomic interactions.
\end{remark}

\section{Distances and invariant metrics}\label{sec:distances}

Interpolation, sampling and fundamental zones all depend on which changes of a boundary a distance counts as
large. The distance $\Omega$ has a feature that is easy to overlook: it cannot tell the surroundings of the
coherent twin from those of a perfect crystal with a marked $\{111\}$ plane, two configurations with very
different physical properties. To see why, we first determine all invariant Riemannian metrics
(\S\ref{sec:metrics}): they weigh three kinds of small change of a boundary. Equal weights for two of them make
the twists about the boundary normal isometries of $\Omega$ (\S\ref{sec:twists}). Closed-form distances with
arbitrary weights follow (\S\ref{sec:dabc}), and the distance to the coherent twin is treated as an application
(\S\ref{sec:twin}).

\subsection{Invariant Riemannian metrics}\label{sec:metrics}
As in Lemma~\ref{lem:tangent}, write a tangent vector at $x=(m,t)$ as $v=(\alpha t+p,\,-\alpha m+p')$ with
$\alpha\in\R$ and $p,p'\in\Pi=\{m,t\}^\perp$: $\alpha$ is a change of the twist angle, $p'$ a change of the
boundary plane at fixed misorientation, and $p$ a change of the misorientation by a rotation about an axis in the
boundary plane. For $A,B,C>0$ let $g_{A,B,C}(v,v)=A\,\alpha^2+B\,|p|^2+C\,|p'|^2$. We also write $T_\varphi$ for
the twist~(\ref{eq:twist}) of one crystal by the angle $\varphi$ about the interface normal,
\[
T_\varphi(m,t)=\big(\cos\tfrac\varphi2\,m+\sin\tfrac\varphi2\,t,\ \cos\tfrac\varphi2\,t-\sin\tfrac\varphi2\,m\big);
\]
it is not an equivalence of boundaries, since it changes the boundary.

\begin{proposition}\label{prop:metrics}
\begin{enumerate}
\item[(i)] The $\K$-invariant Riemannian metrics on $\V$ are exactly the metrics $g_{A,B,C}$, $A,B,C>0$.
\item[(ii)] $d\Omega^2=g_{1,1,1}$, and the metric induced by the embedding $\V\subset\HH\oplus\HH$ is
$g_{2,1,1}$. In matrix notation, for a tangent vector $\Delta=[\,\delta m\ \,\delta t\,]$ at $X=[\,m\ \,t\,]$,
\[
d\Omega^2(\Delta,\Delta)=\operatorname{tr}\Delta^{\top}\big(1-\tfrac12XX^{\top}\big)\Delta .
\]
\item[(iii)] If $B=C$, every twist $T_\varphi$ is an isometry of $g_{A,B,C}$. If $B\neq C$, $T_\varphi$ is an
isometry of $g_{A,B,C}$ only for $\varphi\in2\pi\Z$, when $T_\varphi=\pm1$.
\end{enumerate}
\end{proposition}
\begin{proof}
\emph{Idea.} Since $\K$ is transitive on $\V$, an invariant metric is fixed by its value at one frame, where it
must be invariant under the stabilizer of that frame; this leaves exactly three weights. Parts (ii) and (iii)
are computations in the coordinates $(\alpha,p,p')$.

(i) An element $(g,\epsilon)$ of $\K$ maps $(\alpha,p,p')$ at $x$ to $(\epsilon\alpha,gp,\epsilon gp')$ at
$(gm,\epsilon gt)$ (Lemma~\ref{lem:tangent}(i)); so $g_{A,B,C}$ is $\K$-invariant. Conversely, $\K$ is transitive
on $\V$, so an invariant metric is determined by its quadratic form $q$ at one point $x$, which is invariant
under the stabilizer of $x$: the $(g,\epsilon)$ with $gm=m$, $gt=\epsilon t$ and $g|_\Pi$ an arbitrary element
of $\Or(\Pi)$. The elements with $(g|_\Pi,\epsilon)=(1,-1)$ and $(-1,1)$ act by $(\alpha,p,p')\mapsto
(-\alpha,p,-p')$ and $(\alpha,-p,-p')$, which excludes all mixed terms; so $q=A\alpha^2+q_1(p)+q_2(p')$, and
$q_1,q_2$, being invariant under $\Or(\Pi)$, are multiples of the squared norm.

(ii) $|\delta m|^2=\alpha^2+|p|^2$ and $|\delta t|^2=\alpha^2+|p'|^2$, which gives the induced metric. The
quantity $|d\nA|^2+|d\nB|^2$ is $\K$-invariant by~(\ref{eq:normals-action}) and may be computed at
$(m,t)=(1,i)$, where $\Pi$ is spanned by $j,k$ and $ip=-pi$ for $p\in\Pi$: there $d\nA=\delta t\,\cj m+
t\,\cj{\delta m}=p'-ip$ and $d\nB=\cj{\delta m}\,t+\cj m\,\delta t=p'+ip$, so
$|d\nA|^2+|d\nB|^2=2|p|^2+2|p'|^2$. As in the proof of Proposition~\ref{prop:volume},
$d\Omega^2=\frac12|d\Phi|^2=\frac12\big(|\delta m|^2+|\delta t|^2+\frac12|d\nA|^2+\frac12|d\nB|^2\big)=
\alpha^2+|p|^2+|p'|^2$. Finally $\operatorname{tr}\Delta^{\top}\Delta=2\alpha^2+|p|^2+|p'|^2$, and
$X^{\top}\Delta$ has the entries $0,-\alpha,\alpha,0$, so that
$\operatorname{tr}\Delta^{\top}XX^{\top}\Delta=2\alpha^2$.

(iii) With $c=\cos\frac\varphi2$, $s=\sin\frac\varphi2$, the differential of $T_\varphi$ maps
$(\delta m,\delta t)$ to $(c\,\delta m+s\,\delta t,\ c\,\delta t-s\,\delta m)$, which at the frame $T_\varphi
x$ has the coordinates $(\alpha,\ cp+sp',\ cp'-sp)$; and $B|cp+sp'|^2+C|cp'-sp|^2=B|p|^2+C|p'|^2$ for all
$p,p'$ if and only if $(B-C)s=0$.
\end{proof}

\plain{A small change of a boundary has three parts: a change of the twist angle, a change of the misorientation
about an axis lying in the boundary plane, and a tilt of the boundary plane at fixed misorientation. A smooth
measure of distance that respects the equivalences of all crystal classes alike can only weigh these parts by
three positive numbers $A$, $B$, $C$. The distance $\Omega$ uses equal weights.}

\subsection{Equal weights: the twist isometry}\label{sec:twists}
By Proposition~\ref{prop:metrics}(iii) the twists are isometries of the line element of $\Omega$, for which
$B=C$. In fact they preserve $\Omega$ itself.

\begin{proposition}\label{prop:twistiso}
\begin{enumerate}
\item[(i)] For every $\varphi$, $T_\varphi$ is an isometry of $(\V,\Omega)$. It commutes with $(g,+1)$ for all
$g\in\Or(4)$, and $(g,-1)\,T_\varphi=T_{-\varphi}\,(g,-1)$. Together with $\K$ the twists generate the group
$\Or(4)\times\Or(2)$ acting on orthonormal pairs by $(m,t)\mapsto(gm,gt)A$, $A\in\Or(2)$; all of it acts by
isometries of $\Omega$.
\item[(ii)] The twist by $\pi$, $\tau=T_\pi:(m,t)\mapsto(t,-m)$, satisfies $\tau\gamma\tau^{-1}\in\{\gamma,
-\gamma\}$ for every $\gamma\in\K$. Hence, for every finite $P$, $\tau$ maps $\G_P$-orbits to $\G_P$-orbits,
symmetry strata to symmetry strata of the same dimension, and induces an isometric involution of $\V/\G_P$.
\item[(iii)] $\tau$ maps the trivial frame $(1,n)$ to $(n,-1)$, the twist by $\pi$ about $n$. If $n$ is a
rotation axis of odd order $n_0$, this is equivalent to the half-period twist about $n$; if $n$ is an axis of
even order it is again trivial. In particular, for cubic crystals $\tau$ exchanges the coherent twin with the
perfect crystal in which a $\{111\}$ plane is marked.
\end{enumerate}
\end{proposition}
\begin{proof}
\emph{Idea.} A twist rotates the pair $(m,t)$ within its own plane and leaves both normals unchanged, so it acts
on the embedding $\Phi$ by an orthogonal map of $\R^{14}$; the rest follows from how twists commute with the
equivalences.

(i) $T_\varphi$ acts on the pair $(m,t)\in\R^4\oplus\R^4$ by an orthogonal map. It leaves the normals unchanged:
with $c=\cos\frac\varphi2$, $s=\sin\frac\varphi2$,
$(ct-sm)(c\cj m+s\cj t)=c^2t\cj m-s^2m\cj t+cs(t\cj t-m\cj m)=(c^2+s^2)\nA$, because $t\cj t=m\cj m=1$ and
$m\cj t=\cj{t\cj m}=-\nA$ ($\nA$ is purely imaginary); likewise for $\nB$. So $\Phi\circ T_\varphi=R_\varphi\circ
\Phi$ with $R_\varphi$ orthogonal on $\R^{14}$, and $T_\varphi$ preserves $\Omega$ by
Proposition~\ref{prop:dist}. The commutation rules are immediate from the formula, since $g$ is applied to both
vectors and $\epsilon=-1$ changes the sign of $t$. (ii) By (i), $\tau$ commutes with the elements with $\epsilon=+1$, and $(g,-1)\tau=
T_{-\pi}(g,-1)=-\tau\,(g,-1)$, where $-1=(-\mathrm{id},+1)\in\G_P$. So $\tau\G_P\tau^{-1}=\G_P$, and the isotropy
group of $\tau x$ is $\tau\G_x\tau^{-1}$. (iii) $\tau(1,n)=(n,-1)$ and $n=c_n(\pi)$, with normals $\nA=\nB=n$.
If $n_0$ is odd, $\pi$ is an odd multiple of $\pi/n_0$ and the frame is equivalent to the half-period twist by
the proof of Theorem~\ref{thm:isolated}; if $n_0$ is even, $c_n(\pi)\in\Ghat$.
\end{proof}

\plain{Rotating one crystal by $180^\circ$ about the boundary normal changes a boundary into a different
one, but does not change the distance $\Omega$ between two boundaries that are both rotated. It turns the
perfect crystal with a marked $\{111\}$ plane into the coherent twin, and general planes in a perfect crystal into
$180^\circ$ twist boundaries. So $\Omega$ sees the same geometry around the coherent twin as around the perfect
crystal, although their properties differ: a limitation when $\Omega$ is used to interpolate properties.}

In the bicrystal point groups $\tau$ exchanges the inversion with the reflection in the interface, which is why
the trivial strata $3$ and $18$ of Table~\ref{tab:cubic} (groups $D_{3d}$, $C_i$) are paired with the strata
$4$ and $19$ (groups $D_{3h}$, $C_s$). Thus the twist symmetry of $\Omega$ comes from the equality $B=C$ of the
weights of two different kinds of change of a boundary, which nothing physical requires.

\subsection{Distances with arbitrary weights}\label{sec:dabc}
The following distances are as easy to compute as $\Omega$, and allow all weights.

\begin{proposition}\label{prop:dabc}
Let $a,b,c\ge0$ with $a+b>0$, and $c>0$ if $ab=0$. Put
\[
\Phi_{a,b,c}(m,t)=\big(a\,m,\ b\,t,\ c\,\nA,\ c\,\nB\big)\in\R^{14},\qquad
d_{a,b,c}(x_1,x_2)=\big|\Phi_{a,b,c}(x_1)-\Phi_{a,b,c}(x_2)\big| .
\]
\begin{enumerate}
\item[(i)] $d_{a,b,c}$ is a metric on $\V$, invariant under $\K$, and in the notation of
Corollary~\ref{cor:det}
\[
d_{a,b,c}(x_1,x_2)^2=2a^2\big(1-\ip{m_1}{m_2}\big)+2b^2\big(1-\ip{t_1}{t_2}\big)+4c^2\big(1-\det M\big);
\]
for $(a,b,c)=(1,1,\frac1{\sqrt2})$ this is $8\sin^2\frac12\Omega(x_1,x_2)$.
\item[(ii)] The Riemannian metric induced by $\Phi_{a,b,c}$ is $g_{A,B,C}$ with $A=a^2+b^2$, $B=a^2+2c^2$,
$C=b^2+2c^2$. Every $g_{A,B,C}$ with $|B-C|\le A\le B+C$ is obtained in this way.
\item[(iii)] If $a=b$, every twist $T_\varphi$ is an isometry of $d_{a,b,c}$; if $a\neq b$, only $T_\varphi=\pm1$.
\item[(iv)] Theorem~\ref{thm:dirichlet} and its proof remain valid with $\Phi_{a,b,c}$ and $d_{a,b,c}$ in place
of $\Phi$ and $\Omega$: the Dirichlet zones of $d_{a,b,c}$ are cut out by the linear inequalities
$\ip{\Phi_{a,b,c}(x)}{\Phi_{a,b,c}(x_0)-\Phi_{a,b,c}(hx_0)}\ge0$, $h\in\G$.
\end{enumerate}
\end{proposition}
\begin{proof}
\emph{Idea.} $\Phi_{a,b,c}$ is $\Phi$ with its four blocks rescaled; every property of $\Phi$ used so far
survives the rescaling, because each equivalence acts separately on $m$, on $t$ and on the pair of
normals.

(i) $\Phi_{a,b,c}$ is injective: if $a,b>0$ it contains the frame, and if, say, $b=0$, then $t=\nA m$ is
recovered from $m$ and $\nA$. An element of $\K$ acts on $(m,t,\nA,\nB)$ by orthogonal maps of the first two
components and of the last two together~(\ref{eq:normals-action}), hence on $\Phi_{a,b,c}(\V)$ by an orthogonal
map of $\R^{14}$. The formula follows from $|\Phi_{a,b,c}|^2=a^2+b^2+2c^2$ and Corollary~\ref{cor:det}, and the
case of $\Omega$ from Proposition~\ref{prop:dist}.
(ii) By the proof of Proposition~\ref{prop:metrics}(ii), $|d\Phi_{a,b,c}|^2=a^2(\alpha^2+|p|^2)+
b^2(\alpha^2+|p'|^2)+c^2(2|p|^2+2|p'|^2)$; conversely $a^2=\frac12(A+B-C)$, $b^2=\frac12(A-B+C)$,
$c^2=\frac14(B+C-A)$.
(iii) $T_\varphi$ replaces $M$ by $R^{\top}MR$ with $R$ a rotation, so it preserves $\operatorname{tr}M$ and
$\det M$, hence $d_{a,a,c}$. An isometry of $d_{a,b,c}$ preserves the induced Riemannian metric, for which
$B-C=a^2-b^2$; apply Proposition~\ref{prop:metrics}(iii).
(iv) The proof of Theorem~\ref{thm:dirichlet} uses only that $|\Phi|$ is constant, that $\G$ acts on the
image by orthogonal maps, and that $\Phi$ is injective and real-analytic.
\end{proof}

\plain{Represent each boundary by the vector $(a\,m,\ b\,t,\ c\,\nA,\ c\,\nB)$ in $\R^{14}$ and measure
distances between these vectors. This keeps the practical advantages of $\Omega$ (a closed formula, exact crystal
symmetry, fundamental zones bounded by linear inequalities), lets the three weights be chosen freely within the
range of (ii), and for $a\neq b$ removes the twist symmetry.}

\begin{remark}[Geodesic and chordal distances]\label{rem:canonical}
By Proposition~\ref{prop:metrics}(ii), $d\Omega^2$ is the metric known as the \emph{canonical metric} of the
Stiefel manifold in the literature on optimization with orthogonality constraints: the one for which
$\Or(4)\to\V$, $g\mapsto(ge_1,ge_2)$, is a Riemannian submersion when $\Or(4)$ carries the bi-invariant metric
$\frac12\operatorname{tr}(\xi^{\top}\xi)$; $g_{2,1,1}$, used in \S\ref{sec:critical}, is the one called
Euclidean there. The distance $\Omega$ is not the geodesic distance of $d\Omega^2$ but is bounded by it,
since $\frac12\Omega$ is the restriction to $\V$ of the geodesic distance of $\mathbb{CP}^3$
(\S\ref{sec:space}); likewise $d_{a,b,c}$ is a chordal distance. In $d_{a,b,c}$, two boundaries with the same
misorientation whose normals make the angle $\theta$ are at the distance $2\sqrt C\sin\frac\theta2$, and two
twists about the same normal with angles differing by $\omega$ at $2\sqrt A\sin\frac\omega4$.
\end{remark}

\begin{remark}[Other distances]\label{rem:otherdist}
Every distance that compares the first crystals and the second crystals separately has the twist
symmetry. Olmsted's distance \cite{Olmsted2009}, in the form
given in \cite{Francis2019}, is of this kind: if $R(q)$ denotes the rotation matrix of the unit quaternion $q$,
so that $\operatorname{tr}R(p)^{\top}R(q)=4\ip pq^2-1$, it is
\begin{align*}
d_{\rm O}^2&=\min_{u\in U(1)}\Big[\big(3-\operatorname{tr}R(q_A)^{\top}R(q_Cu)\big)
+\big(3-\operatorname{tr}R(q_B)^{\top}R(q_Du)\big)\Big]\\
&=8-4\max_{u\in U(1)}\big(\ip{q_A}{q_Cu}^2+\ip{q_B}{q_Du}^2\big)
\end{align*}
for the configurations $\pi(q_A,q_B)$ and $\pi(q_C,q_D)$, before the minimization over the equivalences. A twist
of both configurations replaces $(q_B,q_D)$ by $(q_Bv,q_Dv)$ with $v\in U(1)$, and
$\ip{q_Bv}{q_Duv}=\ip{q_B}{q_Du}$ because $u$ and $v$ commute; so $d_{\rm O}$ is invariant under all twists, as is
$\Omega$, which is built from the sum $\ip{q_A}{q_Cu}+\ip{q_B}{q_Du}$ of the same two quantities. A distance built from
the misorientations and the two normals only need not have this symmetry: for example the Euclidean distance between the matrices formed from the misorientation matrix and the two normals, as in the
interface matrices of \cite{Morawiec2019}, has the square
$8\big(1-\ip{m_1}{m_2}^2\big)+2(1-\kappa_A)+2(1-\kappa_B)$, where $\kappa_A=\ip{n_{A1}}{n_{A2}}$ and
$\kappa_B=\ip{n_{B1}}{n_{B2}}$; it contains $m$ but not $t$, and $\tau$ exchanges the two.
\end{remark}

\subsection{Application: the distance to the coherent twin}\label{sec:twin}
Throughout this subsection the distance is $\Omega$, the case $(a,b,c)=(1,1,\frac1{\sqrt2})$ of
Proposition~\ref{prop:dabc} (up to the monotone change $d_{1,1,1/\sqrt2}=2\sqrt2\sin\frac12\Omega$). For $\Omega$
the twist symmetry is \emph{present}, not removed: everything below holds equally for the coherent twin and for
its partner under $\tau$, the perfect crystal with a marked $\{111\}$ plane. What changes for unequal weights
$a\neq b$ is stated after the identity $\rho_{\rm tw}(x)=\Omega(\tau x,\mathcal N_{\{111\}})$ below.

Among the isolated boundaries of cubic crystals the coherent twin is the most familiar, and the distance to it
is a second natural invariant function, besides the distance $\rho_P$ to the perfect crystal (\S\ref{sec:rho}).
Let $P=m\bar3m$, let $x_{\rm tw}$ be the frame of the coherent twin (stratum 4 of Table~\ref{tab:cubic}), and
\[
\rho_{\rm tw}(x)=\min_{\gamma\in\G_P}\Omega(x,\gamma x_{\rm tw})
=2\arccos\Big(\tfrac12\big(1+\max_{y\in\G_Px_{\rm tw}}\ip{\Phi(x)}{\Phi(y)}\big)^{1/2}\Big),
\]
a maximum over the $384$ frames of the orbit of the twin (Proposition~\ref{prop:dist}). It measures how far a
boundary is from the nearest coherent twin in all five parameters at once, whereas the deviation from the
$\Sigma3$ misorientation used in the classification of boundaries by coincidence ignores the boundary plane.

By Proposition~\ref{prop:twistiso}(iii) the $180^\circ$ twist $\tau$ is an isometry of $\Omega$ that maps the
orbit of the coherent twin onto the set $\mathcal N_{\{111\}}$ of trivial frames whose normal is along
$\langle111\rangle$. Hence
\[
\rho_{\rm tw}(x)=\Omega\big(\tau x,\ \mathcal N_{\{111\}}\big):
\]
the distance of a boundary from the coherent twin is the distance of its $180^\circ$-twisted partner from the
perfect crystal with a $\{111\}$ plane marked. The coherent twin is at $30^\circ$ from the nearest perfect
crystal, as it must be by Lemma~\ref{lem:rho}, and at $57.29^\circ$ from its own nearest distinct copy; both
values are obtained from Proposition~\ref{prop:dist}.

This identity is the twist symmetry of $\Omega$ at work, and it is the reason why the profiles of
$\rho_{\rm tw}$ in this subsection and in Fig.~\ref{fig:critical} are, after $\tau$, also profiles of the
distance to the perfect crystal with a marked $\{111\}$ plane. For a distance $d_{a,b,c}$ with $a\neq b$ the
identity need not hold: since $\tau(m,t)=(t,-m)$ leaves both normals, hence $\det M$, unchanged, the
formula of Proposition~\ref{prop:dabc}(i) gives $d_{a,b,c}(\tau x_1,\tau x_2)=d_{b,a,c}(x_1,x_2)$; so the
distance from $x$ to the coherent twin measured with $d_{a,b,c}$ equals the distance from $\tau x$ to
$\mathcal N_{\{111\}}$ measured with the different distance $d_{b,a,c}$, and by
Proposition~\ref{prop:dabc}(iii) no twist other than $\pm1$ is an isometry of $d_{a,b,c}$ that could identify
the two. Only for such weights can the geometry around the coherent twin differ from that around the
perfect crystal; the numerical values of this subsection are for $\Omega$ and do not apply to them.

On the family of $\{100\}$ twist boundaries $\rho_{\rm tw}$ can be computed exactly. The tool is a formula for
the distance between two twist boundaries.

\begin{lemma}\label{lem:twisttwist}
\begin{enumerate}
\item[(i)] For two frames $x_1,x_2$, with $\kappa_A=\ip{n_{A1}}{n_{A2}}$ and $\kappa_B=\ip{n_{B1}}{n_{B2}}$,
$\ 2\cos\frac12\Omega(x_1,x_2)\le\sqrt{\tfrac12(1+\kappa_A)}+\sqrt{\tfrac12(1+\kappa_B)}$.
\item[(ii)] Let $x_1=(c_1,c_1n_1)$ and $x_2=(c_2,c_2n_2)$, $c_i=c_{n_i}(\omega_i)$, be the twists by the angles
$\omega_1,\omega_2$ about the unit vectors $n_1,n_2$, and $\theta$ the angle between $n_1$ and $n_2$. Then
\[
4\cos^2\frac{\Omega(x_1,x_2)}2=(1+\cos\theta)\Big(1+\cos\frac{\omega_1-\omega_2}2\Big),
\]
that is, $\cos\frac12\Omega(x_1,x_2)=\cos\frac\theta2\,\big|\cos\frac14(\omega_1-\omega_2)\big|$.
\end{enumerate}
\end{lemma}
\begin{proof}
\emph{Idea.} $2\cos\frac\Omega2$ is the length of a sum of two plane vectors whose lengths are fixed by the
normals; for two twists they differ by a known rotation.

We use the notation of the proof of Proposition~\ref{prop:dist}, in which $4\cos^2\frac\Omega2=
(p_0+r_0)^2+(p_3+r_3)^2$, $p_0^2+p_3^2=\frac12(1+\kappa_A)$ and $r_0^2+r_3^2=\frac12(1+\kappa_B)$. (i) is the
triangle inequality for the vectors $(p_0,p_3)$ and $(r_0,r_3)$ of $\R^2$.
(ii) Choose $h_i\in S^3$ with $h_iz\cj{h_i}=n_i$. Then $x_i=\pi(h_iu_i,h_i)$ with $u_i=c_z(\omega_i)\in U(1)$,
so that $p=\cj{u_1}su_2$ and $r=s$ with $s=\cj{h_1}h_2$. Multiplication by elements of $U(1)$, on either side,
preserves the plane spanned by $1$ and $z$, a copy of the complex numbers, and its orthogonal complement.
Hence, if $\sigma=s_0+s_3z$ is the component of $s$ in this plane, $p_0+p_3z=\sigma\,
c_z(\omega_2-\omega_1)$ and $(p_0+r_0)+(p_3+r_3)z=\sigma\big(1+c_z(\omega_2-\omega_1)\big)$, whose squared
modulus is $|\sigma|^2\big(2+2\cos\frac{\omega_1-\omega_2}2\big)$; and $|\sigma|^2=s_0^2+s_3^2=\frac12\big(1+
\ip z{sz\cj s}\big)=\frac12(1+\ip{n_1}{n_2})$.
\end{proof}

\begin{proposition}\label{prop:twinprofile}
Let $P=m\bar3m$, let $x_\omega$ be the twist boundary on $(100)$ with twist angle $\omega$, and let
$\theta_0=\arccos(1/\sqrt3)=54.7356^\circ$ be the angle between $[100]$ and $[111]$. Then
\[
\rho_{\rm tw}(x_\omega)=2\arccos\Big(\cos\frac{\theta_0}2\,\cos\frac{d(\omega)}4\Big),\qquad
\cos^2\frac{\theta_0}2=\frac{3+\sqrt3}6,
\]
where $d(\omega)\in[0^\circ,15^\circ]$ is the distance from $\omega$ to the nearest multiple of $30^\circ$. On
this family $\rho_{\rm tw}$ has the minimum $\theta_0$, at the multiples of $30^\circ$, and the maximum
$\Omega^*=2\arccos\big(\cos\frac{\theta_0}2\,\cos\frac\pi{48}\big)=55.2077^\circ$, at $\omega=15^\circ$ and at
$\omega=45^\circ$ (the isolated boundary~1 of Table~\ref{tab:iso-cubic}) and their equivalents.
\end{proposition}
\begin{proof}
\emph{Idea.} The copies $y$ of the twin have both normals along $\langle111\rangle$. Those whose normals make an
obtuse angle with $[100]$ are far away by Lemma~\ref{lem:twisttwist}(i); the others can be moved by symmetry to
twists about one fixed $\langle111\rangle$ axis, and Lemma~\ref{lem:twisttwist}(ii) gives their distances
exactly.

Let $e=[100]$ and $n_0=[111]/\sqrt3$, so that $x_\omega=(c,ce)$ with $c=c_e(\omega)$, and let $y$ run through
the orbit of $x_{\rm tw}$. The normals of $y$ are unit vectors along
$\langle111\rangle$, by~(\ref{eq:normals-action}), so that $\kappa_A=\ip e{\nA(y)}$ and $\kappa_B=\ip e{\nB(y)}$ are
$\pm1/\sqrt3$. If they are not both positive, Lemma~\ref{lem:twisttwist}(i) gives
$4\cos^2\frac12\Omega(x_\omega,y)\le1+\sqrt{2/3}<1.82$ (the orbit and this argument are the same for
$\G_P^{\,s}$).

Suppose both are positive. The four directions
$\langle111\rangle$ with positive first component are permuted transitively by the rotations by multiples of
$90^\circ$ about $e$; hence there are $a=c_e(j\pi/2)$ and $b=c_e(l\pi/2)$ in $\Ghat$ such that
$y'=(L_{a,b},1)\,y$ has both normals equal to $n_0$, while $(L_{a,b},1)\,x_\omega=x_{\omega'}$ with
$\omega'=\omega+(j-l)\,90^\circ$. A frame $(m',t')$ with $\nA=\nB=n_0$ has $m'n_0=n_0m'$ by~(\ref{eq:tn}), so
$m'=c_{n_0}(\psi)$ and $t'=m'n_0$: it is the twist by some angle $\psi$ about $n_0$. To find the possible
$\psi$, note that $\rho_P$ is $\G_P$-invariant and equals $30^\circ$ at $x_{\rm tw}$, while by
Lemma~\ref{lem:rho} it is at most half the distance from $\psi$ to the nearest multiple of $120^\circ$, since
$c_{n_0}(2\pi k/3)\in\Ghat$; therefore $\psi\in60^\circ+120^\circ\Z$. Conversely all these twists belong to the
orbit of $x_{\rm tw}$, the twist by $60^\circ$, under the elements $(L_{a,1},1)$, $a=c_{n_0}(2\pi k/3)$. By
Lemma~\ref{lem:twisttwist}(ii), with $\cos\theta=\ip e{n_0}=1/\sqrt3$,
\[
4\cos^2\tfrac12\Omega(x_\omega,y)=4\cos^2\tfrac12\Omega(x_{\omega'},y')=
\big(1+\tfrac1{\sqrt3}\big)\big(1+\cos\tfrac12(\omega'-\psi)\big),
\]
and $\omega'-\psi$ takes exactly the values $\omega+30^\circ k$, $k\in\Z$. The largest value is
$(1+\frac1{\sqrt3})(1+\cos\frac12d(\omega))\ge3.14$, which exceeds the bound $1.82$ of the first case; it gives
the formula, since $\frac12(1+\frac1{\sqrt3})=\cos^2\frac{\theta_0}2$ and
$1+\cos\frac12d=2\cos^2\frac d4$.
\end{proof}

\begin{remark}[Numerical observations]\label{rem:twin}\label{rem:diam}
The values in this remark are for the distance $\Omega$; with other weights they change (end of
\S\ref{sec:results}).
(a) By Proposition~\ref{prop:twinprofile}, $\rho_{\rm tw}$ varies only between $54.74^\circ$ and $55.21^\circ$
along the $\{100\}$ twist boundaries (Fig.~\ref{fig:critical}(a)). No boundary farther than $\Omega^*=55.21^\circ$
from a coherent twin has been found: in floating-point arithmetic the largest value of $\rho_{\rm tw}$ among
$4\times10^6$ random boundaries was $54.59^\circ$, and local maximization from forty starting points gave no
value above $\Omega^*$. We have no proof that $\Omega^*$ is the maximum of $\rho_{\rm tw}$ on $\V$ (by
Proposition~\ref{prop:twistiso}(iii): that every boundary is within $\Omega^*$ of a perfect crystal with a
marked $\{111\}$ plane), nor that it is the diameter of $\V/\G_{m\bar3m}$ (Remark~\ref{rem:numerical}).

(b) For boundaries distributed uniformly with respect to the invariant measure of $\V$ ($4\times10^5$ samples),
the mean of $\rho_{\rm tw}$ is $33.0^\circ$, against $20.4^\circ$ for $\rho_P$, whose distribution is that of half
the disorientation angle (the distribution of Mackenzie \cite{Mackenzie1958}). A
fraction $0.092$ of all boundaries is nearer to a coherent twin than to a perfect crystal. The fractions within
$10^\circ$, $15^\circ$ and $20^\circ$ of a coherent twin are $0.0013$, $0.0098$ and $0.041$; the corresponding
fractions for the perfect crystal are $0.054$, $0.18$ and $0.42$.

(c) Along the symmetric tilt boundaries about $\langle110\rangle$, parametrized by the tilt angle $\theta$,
$\rho_{\rm tw}=\frac12|\theta-70.53^\circ|$ for $0\le\theta\le180^\circ$; for instance
the incoherent twin $\Sigma3\{112\}$ is at $19.47^\circ$ from the coherent twin, which is the angle between the
planes $\{111\}$ and $\{112\}$, the misorientation being the same.
\end{remark}

\section{The topology of the quotient}\label{sec:remarks}
\begin{figure}[!tb]
\centering
\includegraphics[width=\linewidth]{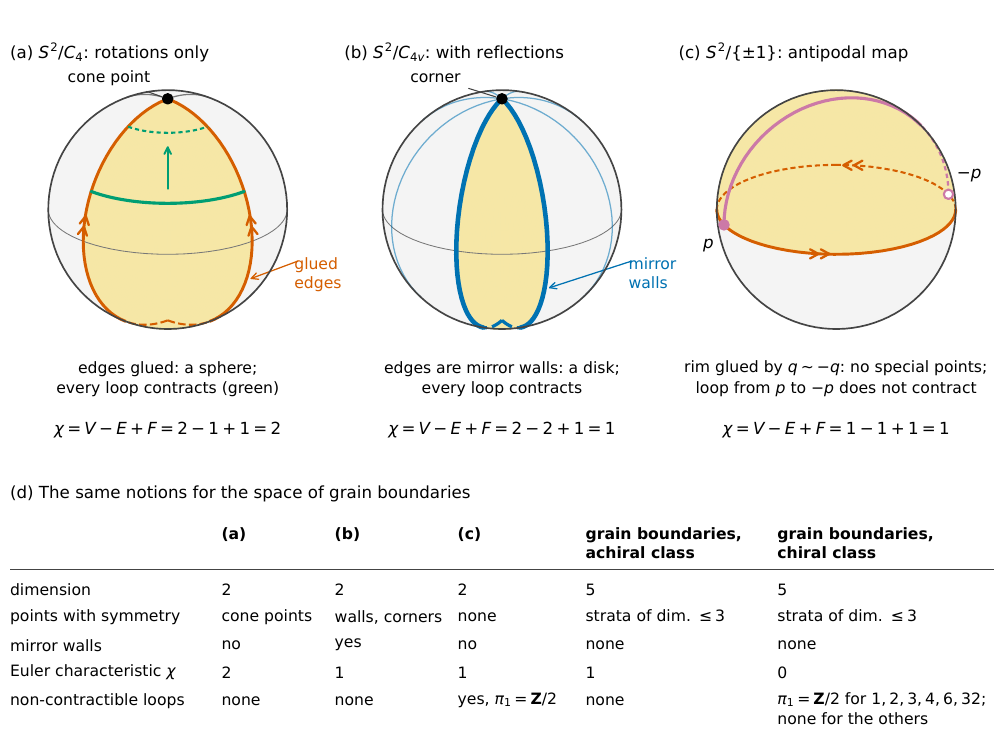}
\caption{Two-dimensional analogs of the notions of this section; this is an analogy only, since the space of
grain boundaries is five-dimensional. The sphere $S^2$ is divided by three groups of orthogonal maps; the shaded
region is a fundamental zone. (a) The rotations $C_4$ about the vertical axis: the two edges of the zone are
glued by the rotation by $90^\circ$ (arrows), the quotient is again a sphere, and the poles become cone points
(the lower one is hidden). The green loop is closed in the quotient and shrinks over the pole. (b) The group
$C_{4v}$, which also contains reflections: the edges are mirror walls, fixed pointwise by reflections, and the
quotient is a disk. (c) The antipodal map $q\mapsto-q$: the upper hemisphere is a fundamental zone whose rim is
glued to itself at antipodal points (arrows); the quotient, the projective plane, has no special points, and
the path from $p$ to $-p$ is a closed loop that cannot be contracted (traversed twice, it can). In each case
the Euler characteristic, the alternating count $V-E+F$ of vertices, edges and faces after gluing, equals the
average over the group of the Euler characteristics of the fixed-point sets, as in
Proposition~\ref{prop:euler}. (d) The corresponding properties of $\V/\G_P$
(Corollary~\ref{cor:nowalls}, Propositions~\ref{prop:homology} and~\ref{prop:euler},
Theorem~\ref{thm:pi1}).}\label{fig:topology}
\end{figure}

The space of grain boundaries is the quotient $\V/\G_P$: the space of frames with all equivalent descriptions
of a boundary identified. Its topology says whether this space has holes, or closed loops of boundaries that
cannot be shrunk to a point. This matters for periodic or globally smooth models of boundary properties, and for
interpolation: in a space without such loops, any two paths of boundaries with the same end points can be
deformed into each other. The answers are simple: rationally there are no holes, except one of top dimension for
chiral classes (Proposition~\ref{prop:homology}); the Euler characteristic is $1$ for achiral and $0$ for chiral
classes (Proposition~\ref{prop:euler}); every closed loop contracts except in six chiral classes, which have
one kind of loop that does not (Theorem~\ref{thm:pi1}); and there are no mirror walls. Figure~\ref{fig:topology}
illustrates these notions in two dimensions.

As a manifold $\V$ is the unit tangent bundle of $S^3$, diffeomorphic to $S^3\times S^2$. We use singular homology
with rational coefficients: for a space $X$, $H_i(X;\Q)$ denotes its $i$-th homology group, a vector space over
$\Q$ whose dimension counts the independent $i$-dimensional holes of $X$ (for $i=0$, the connected components), and $H_*(X;\Q)=\bigoplus_iH_i(X;\Q)$.
A continuous map induces linear maps on these groups, so a group acting on $X$ acts on $H_i(X;\Q)$. The
\emph{Euler characteristic} $\chi(X)$ of a compact space $X$ is the alternating count $\sum_k(-1)^kc_k$, where
$c_k$ is the number of $k$-dimensional cells in a decomposition of $X$ into cells (for a surface, vertices minus
edges plus faces); it does not depend on the decomposition and equals $\sum_i(-1)^i\dim H_i(X;\Q)$.

\begin{proposition}\label{prop:homology}
For every finite $P\subset\Or(3)$, $H_i(\V/\G_P;\Q)=0$ for $i\neq0,5$, and $H_5(\V/\G_P;\Q)$ is $\Q$ if $P$ is
chiral and $0$ otherwise. Thus the space of grain boundaries of a chiral crystal class is a rational homology
$5$-sphere, and that of an achiral class is rationally acyclic.
\end{proposition}
\begin{proof}
\emph{Idea.} The rational homology of a quotient by a finite group is the part of the homology of $\V$ left
unchanged by the group. Each non-zero homology group of $\V\cong S^3\times S^2$ is one-dimensional, and each equivalence
acts on it by a sign, which we determine.

By the transfer, $H_*(\V/\G;\Q)$ is the $\G$-invariant part of $H_*(\V;\Q)$, which is $\Q$ in degrees $0,2,3,5$.
$H_3$ is generated by a section of $\V\to S^3$, on which $(g,\epsilon)$ acts by the degree $\det g$ of $g$ on
$S^3$; $H_2$ is generated by a fiber $S(m^\perp)$, which $(g,\epsilon)$ maps to the fiber over $gm$ by the
restriction of $\epsilon g$, of degree $\epsilon\det g$ with respect to the orientations induced from $\R^4$;
and $(g,\epsilon)$ acts on $H_5$ by the product $\epsilon$ of the two signs. Every $\G_P$ contains $(E,1)$, with
$\det E=-1$, so the invariants in degrees $2$ and $3$ vanish; and $\G_P$ contains an element with $\epsilon=-1$
exactly when $P$ is not chiral, so $H_5$ survives exactly for chiral $P$.
\end{proof}

\plain{Homology counts the `holes' of a space: closed curves, closed surfaces and their higher-dimensional
analogs that cannot be filled in. The space $\V\cong S^3\times S^2$ of frames has such holes in dimensions $2$
and $3$. They disappear when equivalent descriptions are identified: every closed curve, surface or
three-dimensional closed set of boundaries can be filled in, at least after being traversed a suitable number of
times (the meaning of rational coefficients). For a
chiral crystal class the space cannot be distinguished from a five-dimensional sphere by this count; for every
other class, in which a boundary is identified with its mirror image, it is non-orientable and has no
five-dimensional hole either.}

In particular $\V/\G_P$ is a non-orientable orbifold when $P$ is achiral: near a boundary with non-trivial
symmetry it looks like Euclidean space folded by the symmetry group of that boundary. Its singular set is the
image of the strata of dimension at most $3$; by Corollary~\ref{cor:nowalls} the orbifold has no reflector
(codimension-one) strata, that is, no mirror walls (Fig.~\ref{fig:topology}(b), (d)). Since $\V$ is simply
connected, the orbifold fundamental group is $\G_P$ itself, and by a theorem of Armstrong \cite{Armstrong1968}
the fundamental group of the underlying space is the quotient of $\G_P$ by the normal subgroup generated by the
elements that have fixed points. These quotients are determined in Theorem~\ref{thm:pi1} below; the integral
homology in degrees $2$ to $4$ has not been computed.

\begin{proposition}[Euler characteristic]\label{prop:euler}
Let $\G\subset\K$ be finite and $N_4$ the number of its elements $(g,\epsilon)$ with $\det g=\epsilon=-1$. For
$\gamma=(g,\epsilon)\in\G$ the Euler characteristic of the set $\V^\gamma$ of frames fixed by $\gamma$ is $4$ if
$\det g=\epsilon=-1$ and $0$ otherwise, and
\[
\chi(\V/\G)=\frac1{|\G|}\sum_{\gamma\in\G}\chi(\V^\gamma)=\frac{4N_4}{|\G|}\ \in\ \{0,1,2\}.
\]
In particular $\chi(\V/\G_P)=1$ if $P$ is achiral, $\chi(\V/\G_P)=0$ if $P$ is chiral, and
$\chi(\V/\G_P^{\,s})=0$; the orbifold Euler characteristic $\chi(\V)/|\G|$ vanishes in all cases.
\end{proposition}
\begin{proof}
\emph{Idea.} $\chi(\V/\G)$ is the group average of the Lefschetz numbers (traces on homology), which
the signs found for Proposition~\ref{prop:homology} give at once; we then check each against the Euler
characteristic of a fixed-point set.

By the proof of Proposition~\ref{prop:homology}, $\gamma$ acts on $H_i(\V;\Q)$, $i=0,2,3,5$, by the factors
$1$, $\epsilon\det g$, $\det g$, $\epsilon$, so that its Lefschetz number is $L(\gamma)=1+\epsilon\det g-\det
g-\epsilon=(1-\det g)(1-\epsilon)$. The dimension of the space of invariants of a finite group is the average of
the traces of its elements; hence, by the transfer, $\chi(\V/\G)=|\G|^{-1}\sum_\gamma L(\gamma)=4N_4/|\G|$. The
elements with $\det g=\epsilon=-1$ form the empty set or a coset of the kernel of the homomorphism
$(g,\epsilon)\mapsto(\det g,\epsilon)$ to $\{\pm1\}^2$, which gives the three values; in $\G_P$ with $P$ achiral
they are the $|\G_P|/4$ elements of type~4 of Table~\ref{tab:types}. It remains to verify that
$\chi(\V^\gamma)=L(\gamma)$, in accordance with the Lefschetz fixed-point theorem. Let $u=\dim\Fix(g)$,
$w=\dim\Fix(\epsilon g)$. If $\epsilon=1$, $\V^\gamma$ is empty or $V_2(\R^u)$, $u\in\{2,3,4\}$
(Theorem~\ref{thm:fix}), of Euler characteristic $0$. If $\epsilon=-1$, $\V^\gamma=S^{u-1}\times S^{w-1}$, of
Euler characteristic $4$ if $u$ and $w$ are odd and $0$ otherwise; the non-real eigenvalues of $g$ occur in
conjugate pairs, so $u\equiv w\pmod2$, and $w$, the multiplicity of the eigenvalue $-1$, is odd exactly when
$\det g=-1$.
\end{proof}

In the last case $(u,w)$ is $(1,1)$, $(1,3)$ or $(3,1)$: every operation of type~$4$ fixes exactly four frames,
or the frames of two two-spheres.

\begin{theorem}[Fundamental group]\label{thm:pi1}
Let $P\subset\Or(3)$ be finite and $G=P\cap\SO(3)$.
\begin{enumerate}
\item[(i)] If $P$ is achiral, $\V/\G_P$ is simply connected.
\item[(ii)] If $P=G$ is chiral, $\pi_1(\V/\G_G)\cong\Ghat/M$, where $M$ is the subgroup of $\Ghat$ generated by
the elements $a^{-1}b$ with $a,b\in\Ghat$ and $\re a=\re b$. This group is $\Z/2$ if $G$ is cyclic (possibly
trivial) or dihedral of order $2n$ with $n$ odd, and trivial for all other $G$. Thus $\pi_1(\V/\G_P)=\Z/2$ for
the crystal classes $1$, $2$, $3$, $4$, $6$ and $32$, and $\V/\G_P$ is simply connected for $222$, $422$,
$622$, $23$, $432$.
\end{enumerate}
Since $\G_P^{\,s}=\G_G$, statement \emph{(ii)} applied to $G$ gives the fundamental group of the space
$\V/\G_P^{\,s}$ of boundaries up to structural equivalence, for every $P$. In all these cases
the first integral homology group of the quotient is isomorphic to its fundamental group.
\end{theorem}
\begin{proof}
\emph{Idea.} The fundamental group is $\G$ modulo the subgroup $N$ generated by the elements that fix a
frame. In the achiral case $N$ is everything; in the chiral case `fixes a frame' is a condition on real parts of
quaternions, which turns $\G_G/N$ into $\Ghat/M$.

By the theorem of Armstrong quoted above, $\pi_1(\V/\G)=\G/N$, where $N$ is generated by the elements that fix
a frame; and $(g,\epsilon)$ fixes a frame if and only if $\dim\Fix(g)\ge2$ (for $\epsilon=1$) or $\Fix(g)$ and
$\Fix(-g)$ are both non-zero (for $\epsilon=-1$), by Theorem~\ref{thm:fix}. We use the notation $L_{a,b}$, $E$ of
\S\ref{sec:pointgroup}.

(i) Every element $(L_{a,b}E,-1)$, $a,b\in\Chat$, has $\det g=-1$ and therefore fixes a frame. The product of
two of them is $(L_{a,b}EL_{a',b'}E,1)=(L_{ab',ba'},1)$, and $ab'$, $ba'$ are arbitrary elements of
$\Chat\Chat=\Ghat$ (Lemma~\ref{lem:cases}). So $N$ contains all elements of type~1, hence the subgroup of index two formed by the
elements of types 1 and 4. It also contains the element $(\rho_1,1)$ of type~2, which fixes the frames in
$\im\HH$ (Proposition~\ref{prop:three}). Hence $N=\G_P$.

(ii) The map $L_{a,b}$ has a non-zero fixed vector $x$ if and only if $a=xbx^{-1}$, which is possible if and
only if $\re a=\re b$, and then $\dim\Fix(L_{a,b})\ge2$. The maps $L_{a,b}E$ have determinant $-1$ and a fixed
space of dimension $1$ or $3$; those with dimension $3$ are the reflections $\rho_s=L_{s,\cj s}\,\rho_1$,
$s\in\Ghat$ (Proposition~\ref{prop:three}). Since $\re s=\re\cj s$ and $\rho_1L_{a,b}\rho_1=L_{b,a}$, we get
$N=N_1\cup N_1\rho_1$, where $N_1$ is the group generated by the $L_{a,b}$ with $\re a=\re b$, and $\G_G/N$ is
the quotient of the group $\{L_{a,b}\}\cong(\Ghat\times\Ghat)/\{\pm(1,1)\}$ by $N_1$. The pairs $(a,b)$ with
$\re a=\re b$ are the products $(a,a)(1,a^{-1}b)$; they generate the group of the pairs $(d,dm)$, $d\in\Ghat$,
$m\in M$, because $M$ is normal in $\Ghat$ (its generating set is invariant under conjugation). Therefore
$b\mapsto L_{1,b}$ induces an isomorphism $\Ghat/M\cong\G_G/N$.

It remains to compute $\Ghat/M$. Taking $b=\cj a=a^{-1}$ shows that $M$ contains all squares, so every element
of $\Ghat/M$ has order at most $2$. If $G$ is cyclic of order $n\ge1$, then $\Ghat$ is cyclic of order $2n$,
generated by $c=c_z(2\pi/n)$, and $\re c^k=\re c^l$ only if $l\equiv\pm k$ modulo $2n$; so $M=\langle
c^2\rangle$, of index $2$. If $G$ is dihedral of order $2n$, then $\Ghat=\langle c\rangle\cup w\langle c\rangle$
with $w$ a unit vector perpendicular to $z$, and all elements of $w\langle c\rangle$ are purely imaginary; so
$M$ contains $w^{-1}(wc^k)=c^k$ for all $k$. For odd $n$ no power of $c$ is purely imaginary, the pairs with
equal real parts lie in $\langle c\rangle$ or in $w\langle c\rangle$, and $M=\langle c\rangle$, of index $2$;
for even $n$, $c^{n/2}=z$ is purely imaginary, $z^{-1}w\in M$ and $M=\Ghat$. In the remaining cases $G$ is the
tetrahedral, octahedral or icosahedral group and $-1=w^{-1}(-w)\in M$ for a purely imaginary $w\in\Ghat$. If
$M\neq\Ghat$, then $M$ lies in a subgroup of index $2$ of $\Ghat$ containing $-1$, the preimage of a subgroup of
index $2$ of $G$. The tetrahedral and icosahedral groups (the alternating groups on $4$ and $5$ letters) have
none, and the only one of the octahedral group is the tetrahedral group, whose preimage contains $i$ but not
$(i+j)/\sqrt2$, while $i^{-1}(i+j)/\sqrt2\in M$. Finally, $\pi_1$ is abelian, so it equals $H_1$.
\end{proof}

When $\pi_1=\Z/2$, a closed path that is not contractible is obtained by rotating one crystal continuously
into a symmetry-equivalent orientation: about its axis by $2\pi/n$ if $G$ is cyclic of order $n$ (a full turn
if $n=1$), and by $\pi$ about a two-fold axis for the class $32$. Traversed twice, it is contractible, like the
loop of Fig.~\ref{fig:topology}(c).

The Euler characteristic also constrains the critical points of a smooth invariant function. A non-degenerate
critical point with $\lambda$ descending directions plays the role of a $\lambda$-dimensional cell, and the
alternating count of cells becomes an alternating count of critical points, as follows.

\begin{proposition}[A relation between critical points]\label{prop:morse}
Let $\G\subset\K$ be finite and $f$ a smooth $\G$-invariant function on $\V$ all of whose critical points are
non-degenerate. For a critical point $x$ let $E_x^-\subset T_x\V$ be the span of the eigenvectors of the Hessian
with negative eigenvalues and $\lambda_x=\dim E_x^-$. Call the critical orbit $\G x$ \emph{orientable} if every
element of $\G_x$ acts on $E_x^-$ with determinant $+1$. Then the sum of $(-1)^{\lambda_x}$ over the orientable
critical orbits is $\chi(\V/\G)$. A local minimum is always orientable; a non-degenerate local maximum is
orientable exactly when no element of $\G_x$ has $\epsilon=-1$.
\end{proposition}
\begin{proof}
\emph{Idea.} Apply the ordinary Morse relation on each fixed-point set $\V^\gamma$ and average over $\gamma$, as
in Proposition~\ref{prop:euler}.

Let $\gamma\in\G$. The critical points of $f|_{\V^\gamma}$ are the critical points of $f$ that lie in
$\V^\gamma$ (Corollary~\ref{cor:flats}). At such a point $x$ the Hessian of $f$, as a symmetric operator on
$T_x\V$, commutes with $d\gamma_x$ (Theorem~\ref{thm:crit}(d)); so it preserves $(T_x\V)^\gamma=T_x\V^\gamma$
(as in Lemma~\ref{lem:tangent}(ii)), on which it is the Hessian of $f|_{\V^\gamma}$, non-degenerate with
negative space $(E_x^-)^\gamma$. By Morse theory on the closed manifold $\V^\gamma$,
$\chi(\V^\gamma)=\sum_x(-1)^{\dim(E_x^-)^\gamma}$, summed over the critical points fixed by $\gamma$; and
$(-1)^{\dim(E_x^-)^\gamma}=(-1)^{\lambda_x}\det(d\gamma_x|E_x^-)$, because $d\gamma_x$ is orthogonal and its
non-real eigenvalues occur in pairs. Summing over $\gamma$ and using Proposition~\ref{prop:euler},
$|\G|\,\chi(\V/\G)=\sum_x(-1)^{\lambda_x}\sum_{\gamma\in\G_x}\det(d\gamma_x|E_x^-)$, where the inner sum is
$|\G_x|$ if the orbit of $x$ is orientable and $0$ otherwise, and each orbit has $|\G|/|\G_x|$ points. Finally,
by Lemma~\ref{lem:tangent}(i), $(g,\epsilon)\in\G_x$ acts on $T_x\V$ with determinant
$\epsilon\cdot\det(g|_\Pi)\cdot\epsilon^2\det(g|_\Pi)=\epsilon$.
\end{proof}

For an achiral class the alternating count is therefore $1$, and for a chiral class $0$. The relation concerns
smooth functions; it does not apply as it stands to a boundary energy, which has cusps and vanishes on the
whole set $\mathcal N_P$ of trivial configurations.

\plain{(1) The Euler characteristic of a space is the alternating count of its cells: the number of vertices,
minus the number of edges, plus the number of faces, minus the number of three-dimensional cells, and so on, for
any subdivision of the space into cells. For the space of grain boundaries it is $1$ for every crystal class in
which a boundary is identified with its mirror image and $0$ for the chiral classes. (2) Every closed path of boundaries can be contracted to a
point, except for the classes $1$, $2$, $3$, $4$, $6$ and $32$, which have exactly one kind of closed path that
cannot: one crystal is turned continuously until it reaches a symmetry-equivalent orientation. (3) Count the stationary points of a smooth property with the symmetry of the
crystal, one for each set of equivalent ones, with the sign $+$ if the number of descending directions is even
and $-$ if it is odd, leaving out those at which a symmetry of the boundary reverses the orientation of the
descending directions. If all stationary points are non-degenerate, the total is the Euler characteristic.}

\subsection*{Acknowledgments}
{\sloppy The author gratefully acknowledges support from the Physics of Engineering Materials project within
the Advanced Simulation and Computing, Physics and Engineering Materials Program of the U.S. Department of
Energy under contract 89233218CNA000001.\par}

\subsection*{Use of artificial intelligence}
The representation, the
statements and the proofs in this paper were developed by the author in extended interaction with a
large-language-model agent (Claude Opus 5.5), which also wrote the computer programs and drafted the initial text, which was
subsequently edited by the human author over multiple iterations. The author takes responsibility for the correctness of the contents.

\subsection*{Code}
The complete program for the enumeration of symmetry strata, which uses only the Python standard library and reproduces
Table~\ref{tab:census}, is listed in Appendix~\ref{app:code}.

\appendix
\section{Symmetry strata and isolated boundaries of the other centrosymmetric classes}\label{app:groups}

The main text uses the cubic class $m\bar3m$ as its example. This appendix gives the same material for the
other ten centrosymmetric crystal classes (the Laue classes $\bar1$, $2/m$, $mmm$, $4/m$, $4/mmm$, $\bar3$,
$\bar3m$, $6/m$, $6/mmm$ and $m\bar3$): the symmetry strata with their isotropy groups, in the format of
Tables~\ref{tab:cubic} and~\ref{tab:cubic-sets}; the non-trivial isolated boundaries, in the format of
Table~\ref{tab:iso-cubic}; the graphs formed by the strata of dimension $0$ and $1$, as in
Fig.~\ref{fig:skeleton}; and schematic bicrystals of the isolated boundaries, as in Fig.~\ref{fig:bicrystals}.
The strata are those of the exact enumeration of Theorem~\ref{thm:census}; Table~\ref{tab:app-summary} collects
their numbers, and the tables of strata
(Tables~\ref{tab:app-strata-low}--\ref{tab:app-sets-6mmm}) are placed at the end of the appendix.

\begin{table}[t]
\caption{The ten Laue classes other than $m\bar3m$. $G$: rotation group; axes: orders of the classes of
rotation axes of $G$; $p$: number of classes of axes; $k$: number of classes of axes of even order;
$p+2\binom k2$: number of non-trivial isolated boundaries according to Theorem~\ref{thm:isolated}; $\iota^*$:
the number found by the enumeration (Table~\ref{tab:census}); $s_d$: number of strata of dimension $d$; sets:
number of fixed-point sets. In every class $s_0=\iota^*+p$: there is one trivial isolated configuration for
each class of axes.}\label{tab:app-summary}
\centering\small
\begin{tabular}{@{}llcccccccccccc@{}}
\toprule
$P$ & $G$ & axes & $p$ & $k$ & $p+2\binom k2$ & $\iota^{\ast}$ & $s_0$ & $s_1$ & $s_2$ & $s_3$ & $s_5$ & strata & sets\\
\midrule
$\bar1$ & $C_1$ & --- & 0 & 0 & 0 & 0 & 0 & 0 & 2 & 1 & 1 & 4 & 4\\
$2/m$ & $C_2$ & 2 & 1 & 1 & 1 & 1 & 2 & 4 & 4 & 1 & 1 & 12 & 19\\
$mmm$ & $D_2$ & 2, 2, 2 & 3 & 3 & 9 & 9 & 12 & 12 & 8 & 1 & 1 & 34 & 145\\
$4/m$ & $C_4$ & 4 & 1 & 1 & 1 & 1 & 2 & 4 & 4 & 1 & 1 & 12 & 33\\
$4/mmm$ & $D_4$ & 4, 2, 2 & 3 & 3 & 9 & 9 & 12 & 12 & 8 & 1 & 1 & 34 & 477\\
$\bar3$ & $C_3$ & 3 & 1 & 0 & 1 & 1 & 2 & 2 & 2 & 1 & 1 & 8 & 18\\
$\bar3m$ & $D_3$ & 3, 2 & 2 & 1 & 2 & 2 & 4 & 5 & 4 & 1 & 1 & 15 & 141\\
$6/m$ & $C_6$ & 6 & 1 & 1 & 1 & 1 & 2 & 4 & 4 & 1 & 1 & 12 & 47\\
$6/mmm$ & $D_6$ & 6, 2, 2 & 3 & 3 & 9 & 9 & 12 & 12 & 8 & 1 & 1 & 34 & 1001\\
$m\bar3$ & $T$ & 3, 2 & 2 & 1 & 2 & 2 & 4 & 5 & 3 & 1 & 1 & 14 & 345\\
\bottomrule
\end{tabular}

\end{table}

\subsection*{Conventions}
The point groups are in the settings used for the enumeration: the principal axis is along $z$ (the
quaternion unit $k$), and where there are two-fold axes perpendicular to it one of them is along $x$. For the
trigonal and hexagonal classes we use hexagonal axes and four-index notation, with $z=[0001]$,
$x=[2\bar1\bar10]$ and $y=[01\bar10]$; thus in $\bar3m$ the two-fold axes are the directions
$\langle2\bar1\bar10\rangle$ and the mirror planes are the planes $\{2\bar1\bar10\}$. In $2/m$ the two-fold
axis is $[001]$ (unique axis $c$), and in $m\bar3$ the two-fold axes are $\langle100\rangle$. Every plane
named explicitly in the tables is perpendicular to a rotation axis and is denoted by the indices of that axis,
so that no axial ratio enters; the families of planes $(hk0)$, $\{0kl\}$, $\{hhl\}$, $\{hki0\}$,
$\{0h\bar hl\}$, $\{2h\,\bar h\,\bar h\,l\}$ are the planes whose normal is perpendicular to a two-fold axis
($[001]$, $\langle100\rangle$, $\langle110\rangle$, $[0001]$, $\langle2\bar1\bar10\rangle$,
$\langle01\bar10\rangle$, respectively), and similarly $(0kl)$, $(h0l)$, $(hk0)$ for $mmm$. Curly and angle brackets denote the sets of planes and directions
equivalent under the full point group of the lattice. As in Table~\ref{tab:cubic}, $H$ is the isotropy group, written
as the point group of the bicrystal, and $^\circ$ marks the strata of trivial configurations. A number in
square brackets after the description of a zero-dimensional stratum is the number of the isolated boundary in
Table~\ref{tab:app-iso-mmm}, Table~\ref{tab:app-iso-other} or Table~\ref{tab:iso-hex}.

The descriptions in words were not written by hand. For each stratum several points of one of its fixed-point
sets $F(U,W)$ were generated, and the following were computed for each of them and checked to agree: the
isotropy group in $\G_P$ and the numbers of its elements of the four types of Table~\ref{tab:types}; the
normals $\nA=t\cj m$ and $\nB=\cj mt$ and the classes of rotation axes or the zones to which they belong; and
whether, among the equivalent misorientations $mg$, $g\in\Ghat$, which have the same $\nA$, there is the
identity (trivial configuration), a rotation about $\nA$ (twist), the rotation by $\pi$ about $\nA$ (mirror
twin: the boundary plane is a mirror plane of the bicrystal), or a rotation about a fixed crystal direction
perpendicular to $\nA$ (tilt). The same quantities determine the entries of the tables of isolated boundaries.

\subsection*{Families that do not occur for the class $m\bar3m$}
Most entries of Tables~\ref{tab:app-strata-low}--\ref{tab:app-strata-6mmm} are of the kinds met in
Table~\ref{tab:cubic}. Three points are new.

\emph{Polar axes.} A direction $d$ is \emph{polar} for the rotation group $G$ if no element of $G$ maps $d$ to
$-d$. This is the case for the principal axis of the cyclic groups (classes $2/m$, $4/m$, $6/m$, $\bar3$), for
the two-fold axes of $D_3$ (class $\bar3m$) and for the three-fold axes of the tetrahedral group (class
$m\bar3$). By~(\ref{eq:normals-action}) an element of $\G_P$ can reverse $\nA$ and $\nB$ only together, so for
a polar direction $d$ the configurations with $\nA=\nB=d$ and with $\nA=-\nB=d$ are inequivalent, and the plane
perpendicular to $d$ carries two one-parameter families. The first consists of the twist boundaries proper;
its isotropy group is the cyclic group $C_{n_0}$ of the common rotations about the normal, and it joins the
trivial configuration to the half-period twist. In the second the second crystal is in addition turned upside
down (for the principal axis of $4/m$: $[001]_A\|[00\bar1]_B$ along the normal), so that one of the equivalent
misorientations is a rotation by $\pi$ about a direction in the boundary plane, which depends on the twist angle. Its isotropy group is $D_{n_0}$, since the
two-fold rotations about axes in the interface that exchange the crystals are now symmetry operations, and it
contains no isolated configuration. When $d$ is not polar the two families coincide; this is why the twist
families of $m\bar3m$ all have isotropy groups $D_{n_0}$. In the same way the two-dimensional strata with a
mirror plane through the normal include, for a polar two-fold axis $d$, the tilt boundaries about $d$ and a
second stratum in which the common mirror plane is perpendicular to $d$ in both crystals with $d_A\|-d_B$.

\emph{Mirror twins that are not tilt boundaries.} The points of a one-dimensional stratum with isotropy group
$C_{2v}$ are mirror twins whose boundary plane contains a two-fold axis $d$ of the crystal. If $G$ contains a
two-fold axis perpendicular to $d$, the misorientation is also a rotation about $d$, and the stratum is the
family of symmetric tilt boundaries about $d$, as for $m\bar3m$. If not (the principal axis in $2/m$, $4/m$,
$6/m$; the two-fold axes in $\bar3m$), no equivalent misorientation is a rotation about $d$, and the stratum is
listed as the $180^\circ$ twists (mirror twins) on the planes of the zone of $d$.

\emph{Families without end points.} In the classes other than the three classes $mmm$, $4/mmm$, $6/mmm$
several one-dimensional strata contain no
isolated configuration in their closure, or begin and end at the same one; in the graphs of
Fig.~\ref{fig:app-skeleton-low} they are closed loops.

\subsection*{Isolated boundaries}
Theorem~\ref{thm:isolated} applies to every class of this appendix. Its count $p+2\binom k2$ agrees with the
enumeration in each case (Table~\ref{tab:app-summary}). Beyond the count, each configuration of the theorem
(the half-period twist $(c,cn)$ for a representative $n$ of every class of axes and, for every pair of classes
of even order, the configurations in which a two-fold axis of the first crystal in the interface is parallel
to one of the second) was constructed and located in the enumeration: these configurations fall into exactly
$p+2\binom k2$ orbits, which are the zero-dimensional strata of non-trivial configurations, each obtained
once. Crossed-axis boundaries (X) exist only for $mmm$, $4/mmm$ and $6/mmm$, with nine isolated boundaries
each; the other seven classes have only half-period twists (T), whose isotropy groups follow the rule of the
remark at the end of \S\ref{sec:isolated}: $D_{n_0d}$ or $D_{n_0h}$ if the axis is perpendicular to a two-fold
axis, and otherwise the cyclic group $S_{2n_0}$ ($n_0$ even) or $C_{n_0h}$ ($n_0$ odd) generated by a
rotoreflection about the normal.

Table~\ref{tab:app-iso-mmm} lists the nine isolated boundaries of $mmm$ and Table~\ref{tab:app-iso-other}
those of $2/m$, $4/m$, $6/m$, $\bar3$, $\bar3m$ and $m\bar3$. For $6/mmm$ and $4/mmm$ they are in
Table~\ref{tab:iso-hex}, which is not repeated; the boundaries called `asymmetric' there are those of kind (X),
and Table~\ref{tab:app-iso-concord} gives the kind of each and its stratum. The following remarks apply. For
the three boundaries of $mmm$ with disorientation $120^\circ$ the rotation of smallest angle permutes the
directions of the three axes cyclically; its axis is not a lattice direction in general and is omitted. For
$2/m$ the two lattices have only the direction $[001]$ in common, and no pair of lattice directions in the
interface is parallel unless the lattice is specialized. For the $90^\circ$ twist of $m\bar3$ on $\{100\}$ the
entry $\langle100\rangle\|\langle100\rangle$ stands for $[010]_A\|[00\bar1]_B$: the two directions belong to
the same family, but the rotation by $90^\circ$ about $[100]$ that relates them is not a symmetry operation
of the class. None of the isolated boundaries depends on an axial ratio or on a rhombohedral or monoclinic
angle.

\begin{table}[t]
\caption{The nine non-trivial isolated boundaries for $P=mmm$, in the format of Table~\ref{tab:iso-cubic}. Kind:
(T) half-period twist about an axis of order $n_0$, (X) crossed-axis configuration
(Theorem~\ref{thm:isolated}). Stratum: number in Table~\ref{tab:app-strata-mmm}. For the disorientations of
$120^\circ$ see the text.}\label{tab:app-iso-mmm}
\centering\small
\begin{tabular}{@{}cllllcc@{}}
\toprule
no. & kind & $\nA\,\|\,\nB$ & parallel directions in the interface & disorientation & $H$, $|H|$ & stratum\\
\midrule
1 & (T), $n_0=2$ & $[100]\,\|\,[100]$ & $[010]\|[001]$, $[001]\|[010]$ & $90^\circ\ [100]$ & $D_{2d}$, 8 & 4\\
2 & (T), $n_0=2$ & $[010]\,\|\,[010]$ & $[100]\|[001]$, $[001]\|[100]$ & $90^\circ\ [010]$ & $D_{2d}$, 8 & 5\\
3 & (T), $n_0=2$ & $[001]\,\|\,[001]$ & $[100]\|[010]$, $[010]\|[100]$ & $90^\circ\ [001]$ & $D_{2d}$, 8 & 6\\
4 & (X) & $[100]\,\|\,[010]$ & $[010]\|[100]$, $[001]\|[001]$ & $90^\circ\ [001]$ & $C_{2v}$, 4 & 9\\
5 & (X) & $[100]\,\|\,[010]$ & $[010]\|[001]$, $[001]\|[100]$ & $120^\circ$ & $C_{2v}$, 4 & 10\\
6 & (X) & $[100]\,\|\,[001]$ & $[010]\|[010]$, $[001]\|[100]$ & $90^\circ\ [010]$ & $C_{2v}$, 4 & 8\\
7 & (X) & $[100]\,\|\,[001]$ & $[010]\|[100]$, $[001]\|[010]$ & $120^\circ$ & $C_{2v}$, 4 & 12\\
8 & (X) & $[010]\,\|\,[001]$ & $[100]\|[100]$, $[001]\|[010]$ & $90^\circ\ [100]$ & $C_{2v}$, 4 & 7\\
9 & (X) & $[010]\,\|\,[001]$ & $[100]\|[010]$, $[001]\|[100]$ & $120^\circ$ & $C_{2v}$, 4 & 11\\
\bottomrule
\end{tabular}

\end{table}

\begin{table}[t]
\caption{The non-trivial isolated boundaries for the Laue classes with a single class of axes of even order or
none; all are half-period twists. Stratum: number in Tables~\ref{tab:app-strata-low}
and~\ref{tab:app-strata-trig}.}\label{tab:app-iso-other}
\centering\footnotesize\setlength{\tabcolsep}{3.5pt}
\begin{tabular}{@{}lcllllcc@{}}
\toprule
$P$ & no. & kind & $\nA\,\|\,\nB$ & parallel directions in the interface & disorientation & $H$, $|H|$ & stratum\\
\midrule
$2/m$ & 1 & (T), $n_0=2$ & $[001]\,\|\,[001]$ & --- & $90^\circ\ [001]$ & $S_{4}$, 4 & 2\\
\addlinespace[2pt]
$4/m$ & 1 & (T), $n_0=4$ & $[001]\,\|\,[001]$ & $\langle100\rangle\|\langle110\rangle$, $\langle110\rangle\|\langle100\rangle$ & $45^\circ\ [001]$ & $S_{8}$, 8 & 2\\
\addlinespace[2pt]
$6/m$ & 1 & (T), $n_0=6$ & $[0001]\,\|\,[0001]$ & $\langle2\bar1\bar10\rangle\|\langle01\bar10\rangle$, $\langle01\bar10\rangle\|\langle2\bar1\bar10\rangle$ & $30^\circ\ [0001]$ & $S_{12}$, 12 & 2\\
\addlinespace[2pt]
$\bar3$ & 1 & (T), $n_0=3$ & $[0001]\,\|\,[0001]$ & $\langle2\bar1\bar10\rangle\|\langle2\bar1\bar10\rangle$, $\langle01\bar10\rangle\|\langle01\bar10\rangle$ & $60^\circ\ [0001]$ & $C_{3h}$, 6 & 2\\
\addlinespace[2pt]
$\bar3m$ & 1 & (T), $n_0=3$ & $[0001]\,\|\,[0001]$ & $\langle2\bar1\bar10\rangle\|\langle2\bar1\bar10\rangle$, $\langle01\bar10\rangle\|\langle01\bar10\rangle$ & $60^\circ\ [0001]$ & $D_{3h}$, 12 & 2\\
$\bar3m$ & 2 & (T), $n_0=2$ & $\langle2\bar1\bar10\rangle\,\|\,\langle2\bar1\bar10\rangle$ & $[0001]\|\langle01\bar10\rangle$, $\langle01\bar10\rangle\|[0001]$ & $90^\circ\ \langle2\bar1\bar10\rangle$ & $S_{4}$, 4 & 4\\
\addlinespace[2pt]
$m\bar3$ & 1 & (T), $n_0=2$ & $\langle100\rangle\,\|\,\langle100\rangle$ & $\langle100\rangle\|\langle100\rangle$, $\langle110\rangle\|\langle110\rangle$ & $90^\circ\ \langle100\rangle$ & $D_{2d}$, 8 & 2\\
$m\bar3$ & 2 & (T), $n_0=3$ & $\langle111\rangle\,\|\,\langle111\rangle$ & $\langle110\rangle\|\langle110\rangle$, $\langle112\rangle\|\langle112\rangle$ & $60^\circ\ \langle111\rangle$ & $C_{3h}$, 6 & 4\\
\bottomrule
\end{tabular}

\end{table}

\begin{table}[t]
\caption{The isolated boundaries of $6/mmm$ and $4/mmm$, numbered as in Table~\ref{tab:iso-hex}: kind according
to Theorem~\ref{thm:isolated}, the order $n_0$ of the axis for (T) or $L=\operatorname{lcm}(p_X,p_Y)$ for (X),
and the number of the stratum.}\label{tab:app-iso-concord}
\centering\small
\begin{tabular}{@{}ll*{9}{c}@{}}
\toprule
 & no.\ in Table~\ref{tab:iso-hex} & 1 & 2 & 3 & 4 & 5 & 6 & 7 & 8 & 9\\
\midrule
$6/mmm$ & kind & (T) & (T) & (T) & (X) & (X) & (X) & (X) & (X) & (X)\\
 & $n_0$ or $L$ & 6 & 2 & 2 & 6 & 6 & 2 & 2 & 6 & 6\\
 & stratum (Table~\ref{tab:app-strata-6mmm}) & 2 & 5 & 6 & 12 & 9 & 7 & 10 & 11 & 8\\
\addlinespace[3pt]
$4/mmm$ & kind & (T) & (T) & (T) & (X) & (X) & (X) & (X) & (X) & (X)\\
 & $n_0$ or $L$ & 4 & 2 & 2 & 2 & 2 & 4 & 4 & 4 & 4\\
 & stratum (Table~\ref{tab:app-strata-4mmm}) & 2 & 5 & 6 & 10 & 7 & 8 & 11 & 12 & 9\\
\bottomrule
\end{tabular}

\end{table}

\subsection*{Graphs of the strata of dimension \texorpdfstring{$0$ and $1$}{0 and 1}}
\begin{figure}[t]
\centering
\includegraphics[width=0.9\linewidth]{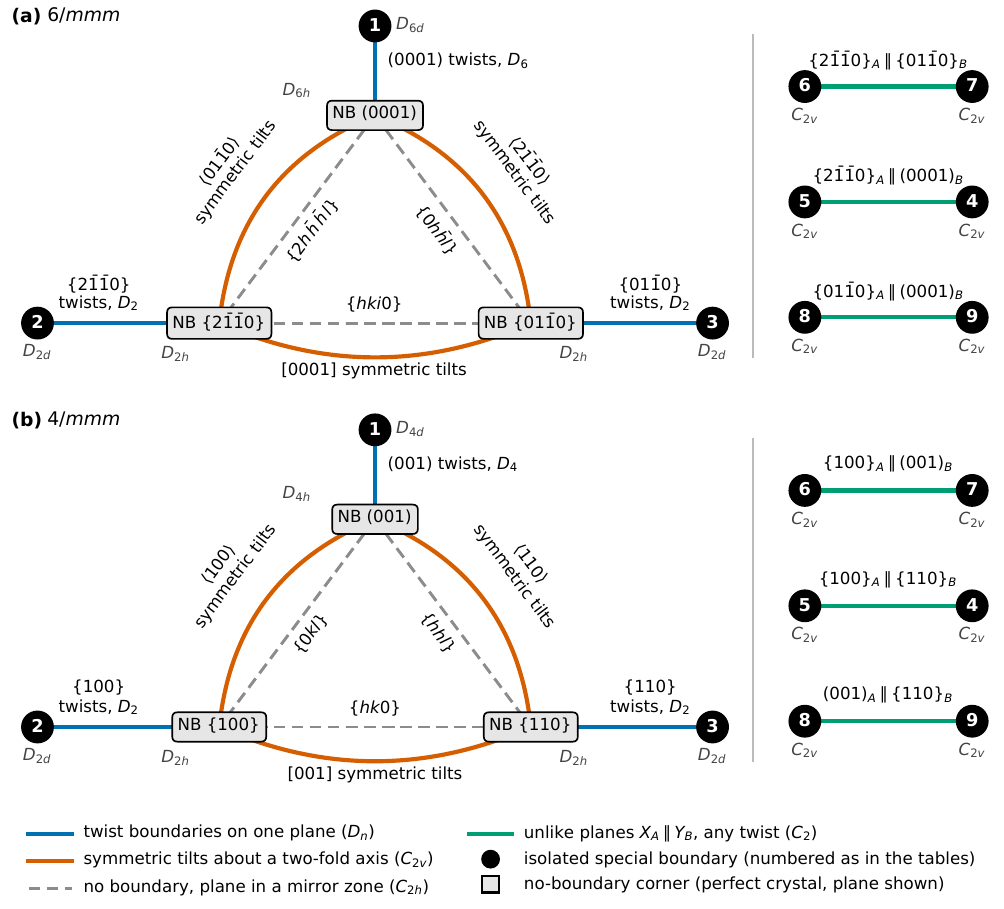}
\caption{The strata of dimension $0$ (nodes) and $1$ (edges) of $\G_P$ for (a) $P=6/mmm$ and (b) $P=4/mmm$,
with their incidences (layout schematic), as in Fig.~\ref{fig:skeleton}. Rectangles: trivial isolated points
(perfect crystal with the plane indicated); numbered nodes: the nine non-trivial isolated boundaries, numbered
as in Table~\ref{tab:iso-hex}. Blue: twist families; orange: symmetric tilt families, labeled by the tilt
axis; dashed: trivial one-dimensional strata, labeled by the zone of planes; green: the families with unlike
planes in the two crystals and an arbitrary twist angle, each of which joins the two crossed-axis boundaries of
a pair of classes of axes.}
\label{fig:app-skeleton-holo}
\end{figure}

\begin{figure}[t]
\centering
\includegraphics[width=0.9\linewidth]{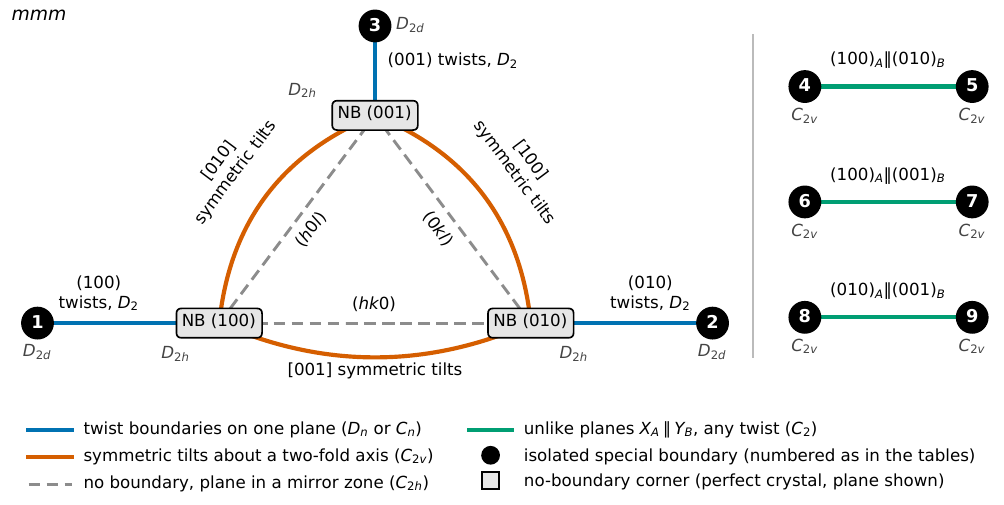}
\caption{The strata of dimension $0$ and $1$ of $\G_{mmm}$ with their incidences, drawn as in
Fig.~\ref{fig:app-skeleton-holo}; the numbered nodes are the isolated boundaries of
Table~\ref{tab:app-iso-mmm}.}
\label{fig:app-skeleton-mmm}
\end{figure}

\begin{figure}[t]
\centering
\includegraphics[width=0.9\linewidth]{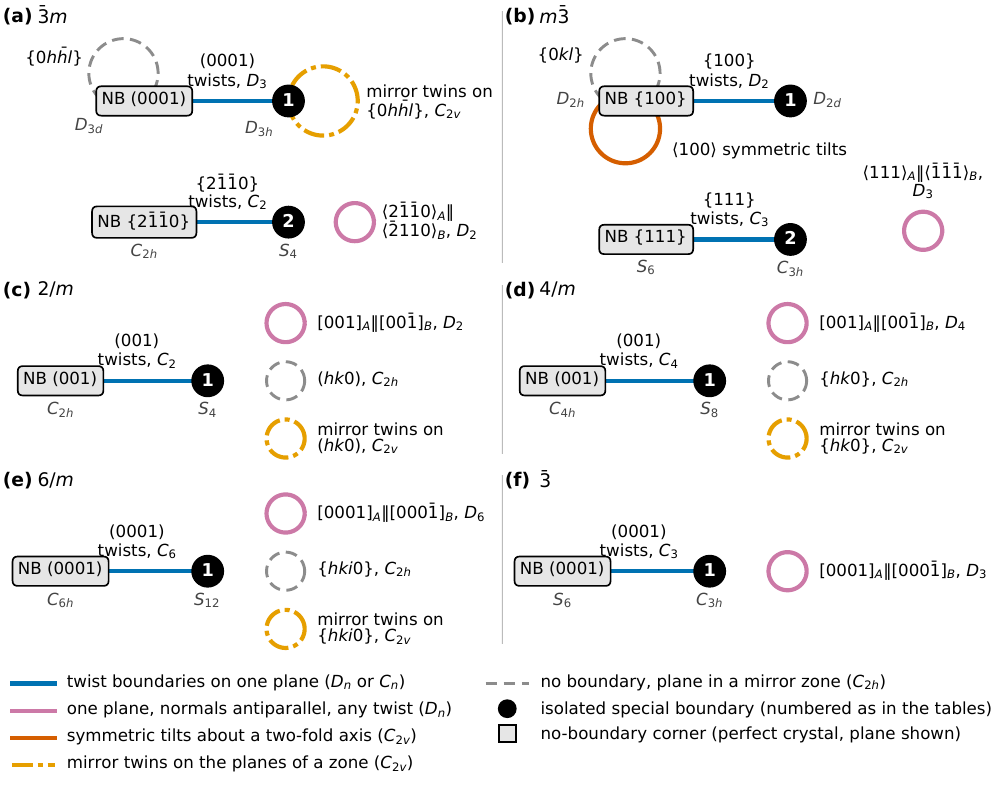}
\caption{The strata of dimension $0$ and $1$ for (a) $\bar3m$, (b) $m\bar3$, (c) $2/m$, (d) $4/m$, (e) $6/m$,
(f) $\bar3$, with their incidences (layout schematic). Rectangles: trivial isolated points; numbered nodes:
the isolated boundaries of Table~\ref{tab:app-iso-other}. A circle not attached to a node is a one-dimensional
stratum whose closure contains no isolated configuration; a circle through a node is one that begins and ends
at the same isolated configuration. Purple: the families with the normals antiparallel along a polar axis;
dash-dotted: mirror twins on the planes of a zone that are not tilt boundaries. The class $\bar1$ has no
strata of dimension $0$ or $1$.}
\label{fig:app-skeleton-low}
\end{figure}

Figures~\ref{fig:app-skeleton-holo}--\ref{fig:app-skeleton-low} show, for every class with strata of
dimension $0$ or $1$ (all except $\bar1$), the graph whose nodes are the isolated configurations and whose
edges are the connected components of the one-dimensional strata in the quotient $\V/\G_P$, computed as for
Fig.~\ref{fig:skeleton}. The three classes $6/mmm$, $4/mmm$ and $mmm$ have the same graph: a triangle on
the three trivial isolated points, each side doubled by a family of symmetric tilt boundaries; a twist family
from each corner to the half-period twist on that plane; and, separately, one edge for each pair of classes of
axes, joining the two crossed-axis boundaries of the pair. No isolated boundary of these classes is a symmetric
tilt boundary (for $m\bar3m$ the coherent twin is one). The graphs of the remaining classes consist of one
twist edge for each class of axes together with the closed loops described above.

\subsection*{Bicrystals}
\begin{figure}[p]
\centering
\includegraphics[width=0.96\linewidth]{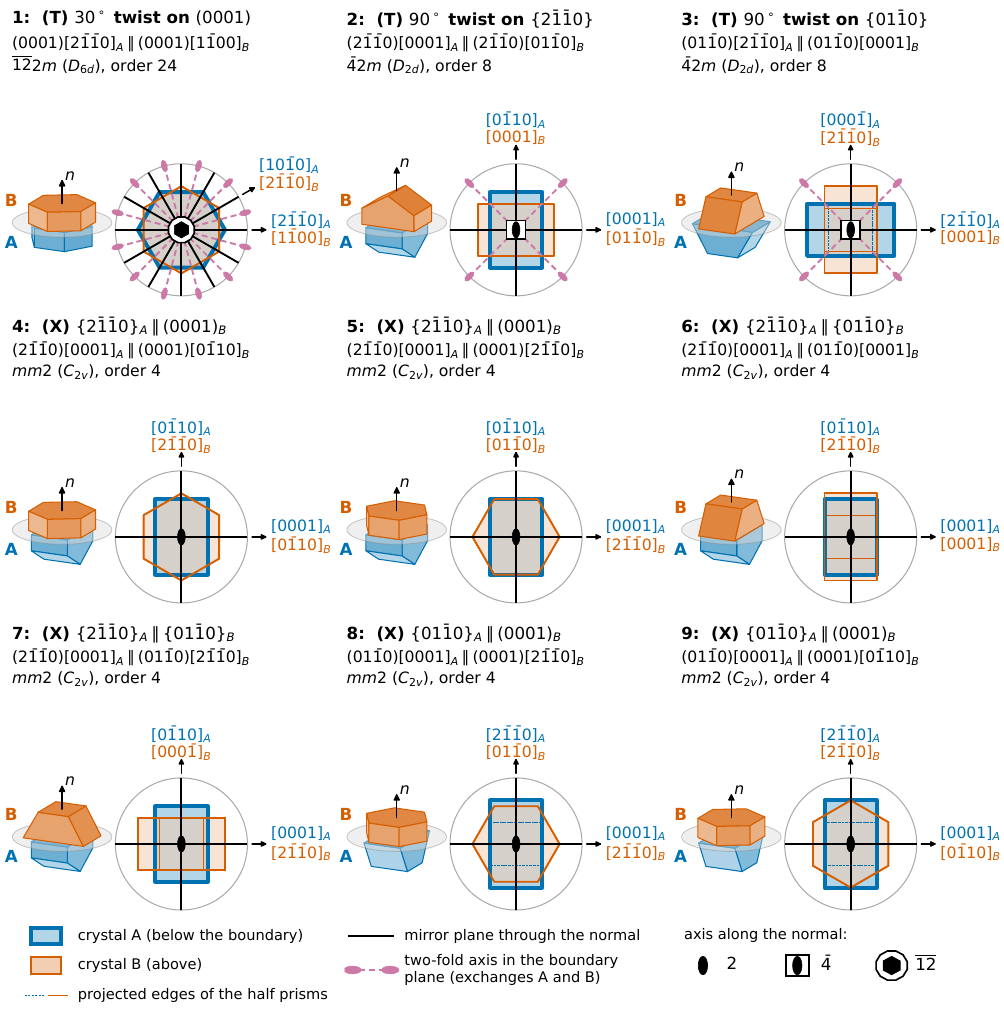}
\caption{The nine non-trivial isolated boundaries of $6/mmm$, numbered as in Table~\ref{tab:iso-hex}, drawn as
in Fig.~\ref{fig:bicrystals}. For each boundary, left: two half hexagonal prisms (axial ratio $c/a=1.2$; the
boundaries do not depend on it), each cut through its center parallel to the boundary plane, crystal $A$
below and crystal $B$ above. Right: the view along the normal $n$, with the sections of the two prisms by the
boundary plane (thick outline: $A$; thin outline: $B$), their remaining edges in projection ($A$ dashed), the
mirror planes through the normal (solid lines), the two-fold axes in the boundary plane that exchange the
crystals (dashed lines with lens symbols) and the axis along the normal (central symbol; an open polygon
denotes a rotoinversion axis). The arrows mark two pairs of parallel directions in the interface. Each
heading gives the kind (T) or (X), the orientation relationship $(hkil)[uvtw]_A\parallel(h'k'i'l')[u'v't'w']_B$
and the symmetry group of the bicrystal with its order.}
\label{fig:app-bicrystals-6mmm}
\end{figure}

\begin{figure}[p]
\centering
\includegraphics[width=0.96\linewidth]{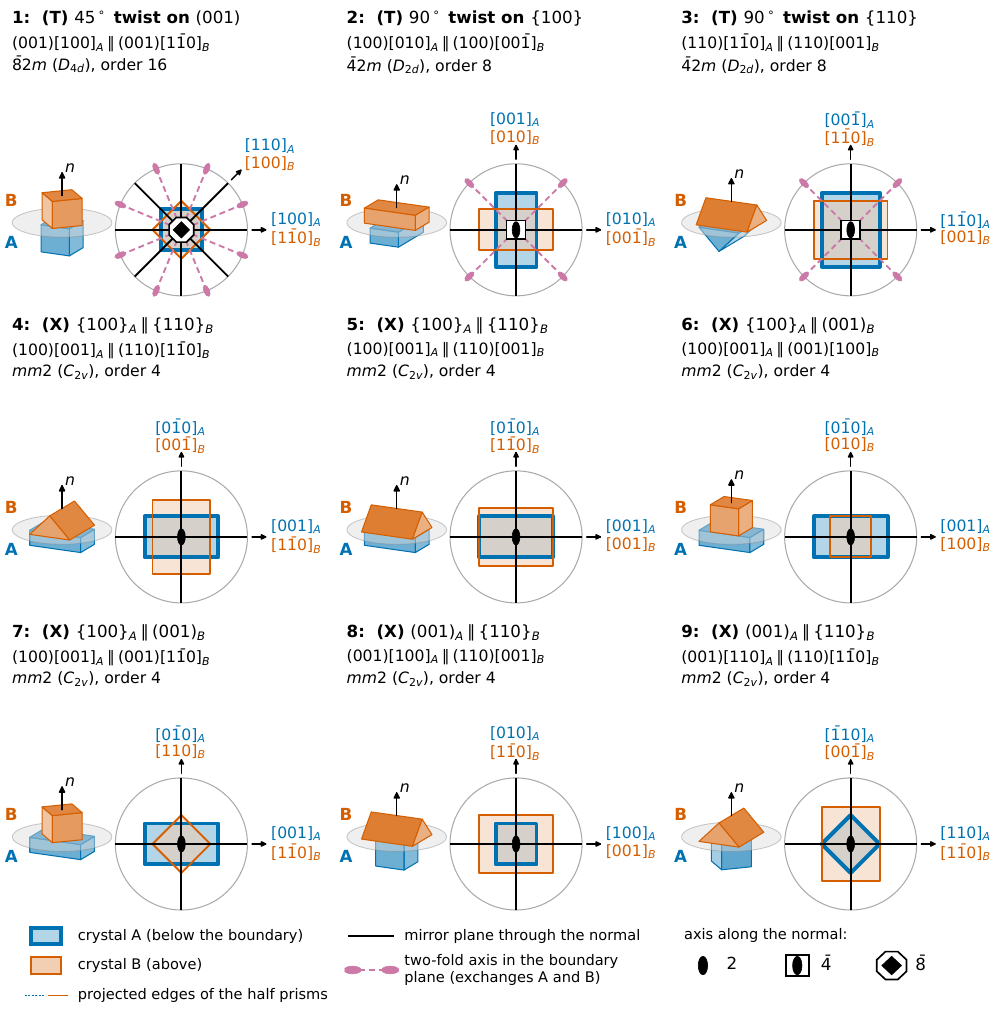}
\caption{The nine non-trivial isolated boundaries of $4/mmm$, numbered as in Table~\ref{tab:iso-hex}; as
Fig.~\ref{fig:app-bicrystals-6mmm}, with square prisms of axial ratio $c/a=1.8$.}
\label{fig:app-bicrystals-4mmm}
\end{figure}

\begin{figure}[p]
\centering
\includegraphics[width=0.96\linewidth]{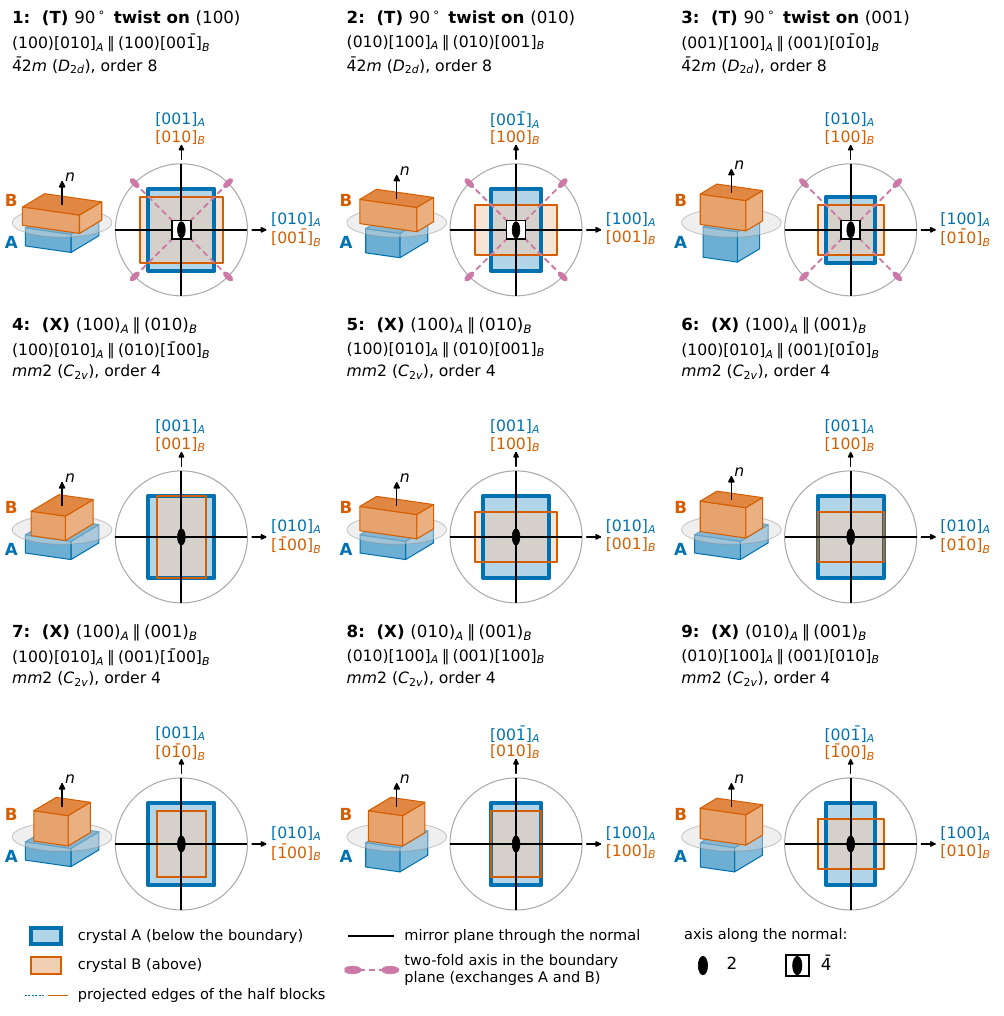}
\caption{The nine non-trivial isolated boundaries of $mmm$, numbered as in Table~\ref{tab:app-iso-mmm}; as
Fig.~\ref{fig:app-bicrystals-6mmm}, with rectangular blocks of edges $a:b:c=3:4:5$.}
\label{fig:app-bicrystals-mmm}
\end{figure}

\begin{figure}[t]
\centering
\includegraphics[width=\linewidth]{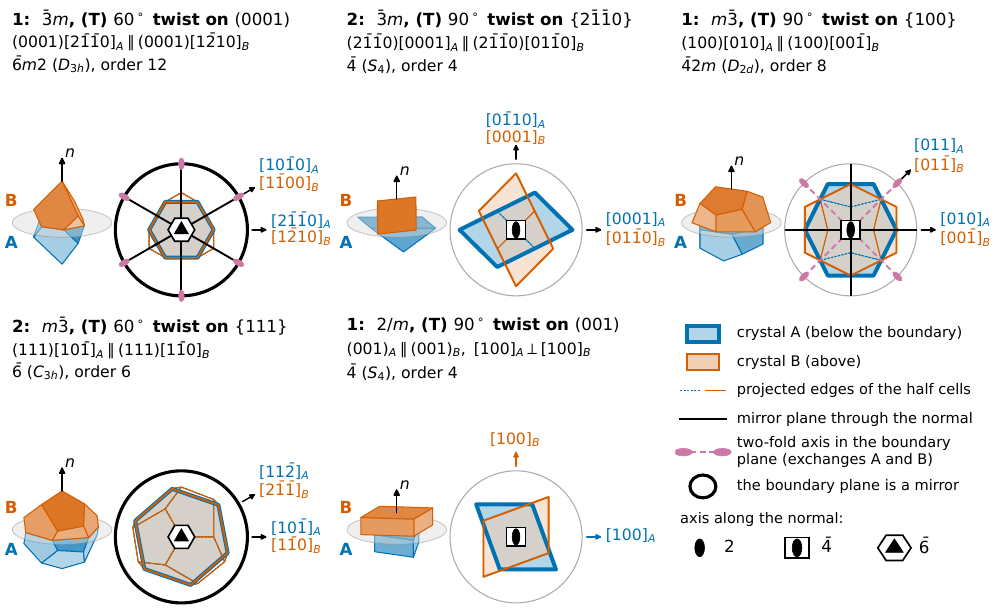}
\caption{The isolated boundaries of $\bar3m$, $m\bar3$ and $2/m$, numbered as in
Table~\ref{tab:app-iso-other}; as Fig.~\ref{fig:app-bicrystals-6mmm}. The cells are a rhombohedron with
rhombohedral angle $75^\circ$ ($\bar3m$), the pentagonal dodecahedron $\{210\}$ ($m\bar3$) and a prism on a
parallelogram with angle $\gamma=110^\circ$ and edges $a:b:c=0.85:1.05:0.7$ ($2/m$). A heavy circle indicates
that the boundary plane is a mirror plane of the bicrystal. The two half-period twists whose axis is not
perpendicular to a two-fold axis (boundary 2 of $\bar3m$ and boundary 2 of $m\bar3$) and that of $2/m$ have
no mirror plane through the normal and no two-fold axis in the boundary plane. For $2/m$ no lattice directions
in the interface are parallel in general, and the arrows mark the directions $[100]$ of the two crystals,
which are at right angles.}
\label{fig:app-bicrystals-low}
\end{figure}

Figures~\ref{fig:app-bicrystals-6mmm}--\ref{fig:app-bicrystals-low} show the isolated boundaries of $6/mmm$,
$4/mmm$, $mmm$, $\bar3m$, $m\bar3$ and $2/m$ in the manner of Fig.~\ref{fig:bicrystals}. Each crystal is
represented by a cell that has exactly the point symmetry of its class: a hexagonal prism, a square prism, a
rectangular block, a rhombohedron, a pentagonal dodecahedron $\{210\}$ and a prism on a parallelogram,
respectively. The symmetry elements drawn were computed from the point group of the class in the frame of the
bicrystal, and their numbers agree with the isotropy groups of the tables. For $4/m$, $6/m$ and $\bar3$ no
figure is given, because a prism or a rhombohedron has more symmetry than these classes; their half-period
twists have the orientation relationships of boundary 1 of $4/mmm$
(Fig.~\ref{fig:app-bicrystals-4mmm}), boundary 1 of $6/mmm$ (Fig.~\ref{fig:app-bicrystals-6mmm}) and
boundary 1 of $\bar3m$ (Fig.~\ref{fig:app-bicrystals-low}), and their symmetry elements are obtained from those
panels by deleting the mirror planes through the normal and the two-fold axes in the boundary plane, which
leaves the rotoinversion axis $\bar8$, $\overline{12}$ or $\bar6$ along the normal.

\begin{table}[p]
\caption{The symmetry strata of $\V$ under $\G_P$ for $P=\bar1$, $2/m$, $4/m$ and $6/m$, in the format of
Table~\ref{tab:cubic}. $H$: isotropy group as the point group of the bicrystal; $^\circ$: trivial
configurations; a number in square brackets is that of the isolated boundary in
Table~\ref{tab:app-iso-other}.}\label{tab:app-strata-low}
\centering\footnotesize
\begin{tabular}{@{}rclrl@{}}
\toprule
no. & dim & $H$ & $|H|$ & boundaries\\
\midrule
\multicolumn{5}{@{}l}{$P=\bar1$\quad($|\Gamma_P|=8$, 4 strata, 4 fixed-point sets)}\\
\addlinespace[2pt]
1$^\circ$ & 2 & $C_{i}$ & 2 & perfect crystal, general plane $(hkl)$\\
2 & 2 & $C_{s}$ & 2 & $180^\circ$ twist on a general plane $(hkl)$ (mirror twins)\\
\addlinespace[2pt]
3 & 3 & $C_{2}$ & 2 & $180^\circ$ rotation about an axis in the boundary plane\\
\addlinespace[2pt]
4 & 5 & $C_{1}$ & 1 & general boundaries\\
\midrule
\multicolumn{5}{@{}l}{$P=2/m$\quad($|\Gamma_P|=32$, 12 strata, 19 fixed-point sets)}\\
\addlinespace[2pt]
1$^\circ$ & 0 & $C_{2h}$ & 4 & perfect crystal, plane $(001)$\\
2 & 0 & $S_{4}$ & 4 & $90^\circ$ twist on $(001)$ \textbf{[1]}\\
\addlinespace[2pt]
3 & 1 & $D_{2}$ & 4 & plane $(001)$ with $[001]_A\|[00\bar1]_B$ along the normal, any twist angle\\
4$^\circ$ & 1 & $C_{2h}$ & 4 & perfect crystal, planes $(hk0)$\\
5 & 1 & $C_{2v}$ & 4 & $180^\circ$ twist on a plane $(hk0)$ (mirror twins)\\
6 & 1 & $C_{2}$ & 2 & twist boundaries on $(001)$\\
\addlinespace[2pt]
7 & 2 & $C_{s}$ & 2 & tilt boundaries about $[001]$, any plane\\
8 & 2 & $C_{s}$ & 2 & tilt boundaries about an axis $[001]_A\|[00\bar1]_B$\\
9$^\circ$ & 2 & $C_{i}$ & 2 & perfect crystal, general plane $(hkl)$\\
10 & 2 & $C_{s}$ & 2 & $180^\circ$ twist on a general plane $(hkl)$ (mirror twins)\\
\addlinespace[2pt]
11 & 3 & $C_{2}$ & 2 & $180^\circ$ rotation about an axis in the boundary plane\\
\addlinespace[2pt]
12 & 5 & $C_{1}$ & 1 & general boundaries\\
\midrule
\multicolumn{5}{@{}l}{$P=4/m$\quad($|\Gamma_P|=128$, 12 strata, 33 fixed-point sets)}\\
\addlinespace[2pt]
1$^\circ$ & 0 & $C_{4h}$ & 8 & perfect crystal, plane $(001)$\\
2 & 0 & $S_{8}$ & 8 & $45^\circ$ twist on $(001)$ \textbf{[1]}\\
\addlinespace[2pt]
3 & 1 & $D_{4}$ & 8 & plane $(001)$ with $[001]_A\|[00\bar1]_B$ along the normal, any twist angle\\
4 & 1 & $C_{4}$ & 4 & twist boundaries on $(001)$\\
5$^\circ$ & 1 & $C_{2h}$ & 4 & perfect crystal, planes $\{hk0\}$\\
6 & 1 & $C_{2v}$ & 4 & $180^\circ$ twist on a plane $\{hk0\}$ (mirror twins)\\
\addlinespace[2pt]
7 & 2 & $C_{s}$ & 2 & tilt boundaries about $[001]$, any plane\\
8 & 2 & $C_{s}$ & 2 & tilt boundaries about an axis $[001]_A\|[00\bar1]_B$\\
9$^\circ$ & 2 & $C_{i}$ & 2 & perfect crystal, general plane $\{hkl\}$\\
10 & 2 & $C_{s}$ & 2 & $180^\circ$ twist on a general plane $\{hkl\}$ (mirror twins)\\
\addlinespace[2pt]
11 & 3 & $C_{2}$ & 2 & $180^\circ$ rotation about an axis in the boundary plane\\
\addlinespace[2pt]
12 & 5 & $C_{1}$ & 1 & general boundaries\\
\midrule
\multicolumn{5}{@{}l}{$P=6/m$\quad($|\Gamma_P|=288$, 12 strata, 47 fixed-point sets)}\\
\addlinespace[2pt]
1$^\circ$ & 0 & $C_{6h}$ & 12 & perfect crystal, plane $(0001)$\\
2 & 0 & $S_{12}$ & 12 & $30^\circ$ twist on $(0001)$ \textbf{[1]}\\
\addlinespace[2pt]
3 & 1 & $D_{6}$ & 12 & plane $(0001)$ with $[0001]_A\|[000\bar1]_B$ along the normal, any twist angle\\
4 & 1 & $C_{6}$ & 6 & twist boundaries on $(0001)$\\
5$^\circ$ & 1 & $C_{2h}$ & 4 & perfect crystal, planes $\{hki0\}$\\
6 & 1 & $C_{2v}$ & 4 & $180^\circ$ twist on a plane $\{hki0\}$ (mirror twins)\\
\addlinespace[2pt]
7 & 2 & $C_{s}$ & 2 & tilt boundaries about $[0001]$, any plane\\
8 & 2 & $C_{s}$ & 2 & tilt boundaries about an axis $[0001]_A\|[000\bar1]_B$\\
9$^\circ$ & 2 & $C_{i}$ & 2 & perfect crystal, general plane $\{hkil\}$\\
10 & 2 & $C_{s}$ & 2 & $180^\circ$ twist on a general plane $\{hkil\}$ (mirror twins)\\
\addlinespace[2pt]
11 & 3 & $C_{2}$ & 2 & $180^\circ$ rotation about an axis in the boundary plane\\
\addlinespace[2pt]
12 & 5 & $C_{1}$ & 1 & general boundaries\\
\bottomrule
\end{tabular}

\end{table}

\begin{table}[p]
\caption{Data for the strata of Table~\ref{tab:app-strata-low}, in the format of Table~\ref{tab:cubic-sets}:
numbers of elements of the isotropy group of the four types of Table~\ref{tab:types}; the subspaces $U$, $W$
of one fixed-point set, each given by a basis in the coordinates $1,i,j,k$ of $\HH$; number of fixed-point
sets in the stratum.}\label{tab:app-sets-low}
\centering\footnotesize\setlength{\tabcolsep}{3.5pt}
\begin{tabular}{@{}rccllr@{}}
\toprule
no. & dim & $(n_1,n_2,n_3,n_4)$ & $U$ & $W$ & sets\\
\midrule
\multicolumn{6}{@{}l}{$P=\bar1$\quad($|\Gamma_P|=8$, 4 strata, 4 fixed-point sets)}\\
\addlinespace[2pt]
1$^\circ$ & 2 & $(1,0,0,1)$ & $(1,0,0,0)$ & $\im\HH$ & 1\\
2 & 2 & $(1,0,0,1)$ & $\im\HH$ & $(1,0,0,0)$ & 1\\
\addlinespace[2pt]
3 & 3 & $(1,1,0,0)$ & $\im\HH$ & $=U$ & 1\\
\addlinespace[2pt]
4 & 5 & $(1,0,0,0)$ & $\R^4$ & $=U$ & 1\\
\midrule
\multicolumn{6}{@{}l}{$P=2/m$\quad($|\Gamma_P|=32$, 12 strata, 19 fixed-point sets)}\\
\addlinespace[2pt]
1$^\circ$ & 0 & $(2,0,0,2)$ & $(1,0,0,0)$ & $(0,0,0,1)$ & 2\\
2 & 0 & $(2,0,0,2)$ & $(1,0,0,-1)$ & $(1,0,0,1)$ & 2\\
\addlinespace[2pt]
3 & 1 & $(2,2,0,0)$ & $(0,1,0,0), (0,0,1,0)$ & $=U$ & 1\\
4$^\circ$ & 1 & $(1,1,1,1)$ & $(1,0,0,0)$ & $(0,1,0,0), (0,0,1,0)$ & 2\\
5 & 1 & $(1,1,1,1)$ & $(0,1,0,0), (0,0,1,0)$ & $(1,0,0,0)$ & 2\\
6 & 1 & $(2,0,0,0)$ & $(1,0,0,0), (0,0,0,1)$ & $=U$ & 1\\
\addlinespace[2pt]
7 & 2 & $(1,0,1,0)$ & $(1,0,0,0), (0,0,0,1)$ & $(0,1,0,0), (0,0,1,0)$ & 1\\
8 & 2 & $(1,0,1,0)$ & $(0,1,0,0), (0,0,1,0)$ & $(1,0,0,0), (0,0,0,1)$ & 1\\
9$^\circ$ & 2 & $(1,0,0,1)$ & $(1,0,0,0)$ & $\im\HH$ & 2\\
10 & 2 & $(1,0,0,1)$ & $\im\HH$ & $(1,0,0,0)$ & 2\\
\addlinespace[2pt]
11 & 3 & $(1,1,0,0)$ & $\im\HH$ & $=U$ & 2\\
\addlinespace[2pt]
12 & 5 & $(1,0,0,0)$ & $\R^4$ & $=U$ & 1\\
\midrule
\multicolumn{6}{@{}l}{$P=4/m$\quad($|\Gamma_P|=128$, 12 strata, 33 fixed-point sets)}\\
\addlinespace[2pt]
1$^\circ$ & 0 & $(4,0,0,4)$ & $(1,0,0,0)$ & $(0,0,0,1)$ & 4\\
2 & 0 & $(4,0,0,4)$ & $(1,0,0,1-\sqrt2)$ & $(1,0,0,1+\sqrt2)$ & 4\\
\addlinespace[2pt]
3 & 1 & $(4,4,0,0)$ & $(0,1,0,0), (0,0,1,0)$ & $=U$ & 1\\
4 & 1 & $(4,0,0,0)$ & $(1,0,0,0), (0,0,0,1)$ & $=U$ & 1\\
5$^\circ$ & 1 & $(1,1,1,1)$ & $(1,0,0,0)$ & $(0,1,0,0), (0,0,1,0)$ & 4\\
6 & 1 & $(1,1,1,1)$ & $(0,1,0,0), (0,0,1,0)$ & $(1,0,0,0)$ & 4\\
\addlinespace[2pt]
7 & 2 & $(1,0,1,0)$ & $(1,0,0,0), (0,0,0,1)$ & $(0,1,0,0), (0,0,1,0)$ & 1\\
8 & 2 & $(1,0,1,0)$ & $(0,1,0,0), (0,0,1,0)$ & $(1,0,0,0), (0,0,0,1)$ & 1\\
9$^\circ$ & 2 & $(1,0,0,1)$ & $(1,0,0,0)$ & $\im\HH$ & 4\\
10 & 2 & $(1,0,0,1)$ & $\im\HH$ & $(1,0,0,0)$ & 4\\
\addlinespace[2pt]
11 & 3 & $(1,1,0,0)$ & $\im\HH$ & $=U$ & 4\\
\addlinespace[2pt]
12 & 5 & $(1,0,0,0)$ & $\R^4$ & $=U$ & 1\\
\midrule
\multicolumn{6}{@{}l}{$P=6/m$\quad($|\Gamma_P|=288$, 12 strata, 47 fixed-point sets)}\\
\addlinespace[2pt]
1$^\circ$ & 0 & $(6,0,0,6)$ & $(1,0,0,0)$ & $(0,0,0,1)$ & 6\\
2 & 0 & $(6,0,0,6)$ & $(1,0,0,-2+\sqrt3)$ & $(1,0,0,2+\sqrt3)$ & 6\\
\addlinespace[2pt]
3 & 1 & $(6,6,0,0)$ & $(0,1,0,0), (0,0,1,0)$ & $=U$ & 1\\
4 & 1 & $(6,0,0,0)$ & $(1,0,0,0), (0,0,0,1)$ & $=U$ & 1\\
5$^\circ$ & 1 & $(1,1,1,1)$ & $(1,0,0,0)$ & $(0,1,0,0), (0,0,1,0)$ & 6\\
6 & 1 & $(1,1,1,1)$ & $(0,1,0,0), (0,0,1,0)$ & $(1,0,0,0)$ & 6\\
\addlinespace[2pt]
7 & 2 & $(1,0,1,0)$ & $(1,0,0,0), (0,0,0,1)$ & $(0,1,0,0), (0,0,1,0)$ & 1\\
8 & 2 & $(1,0,1,0)$ & $(0,1,0,0), (0,0,1,0)$ & $(1,0,0,0), (0,0,0,1)$ & 1\\
9$^\circ$ & 2 & $(1,0,0,1)$ & $(1,0,0,0)$ & $\im\HH$ & 6\\
10 & 2 & $(1,0,0,1)$ & $\im\HH$ & $(1,0,0,0)$ & 6\\
\addlinespace[2pt]
11 & 3 & $(1,1,0,0)$ & $\im\HH$ & $=U$ & 6\\
\addlinespace[2pt]
12 & 5 & $(1,0,0,0)$ & $\R^4$ & $=U$ & 1\\
\bottomrule
\end{tabular}

\end{table}

\begin{table}[p]
\caption{The symmetry strata for $P=\bar3$, $\bar3m$ and $m\bar3$; as
Table~\ref{tab:app-strata-low}.}\label{tab:app-strata-trig}
\centering\footnotesize
\begin{tabular}{@{}rclrl@{}}
\toprule
no. & dim & $H$ & $|H|$ & boundaries\\
\midrule
\multicolumn{5}{@{}l}{$P=\bar3$\quad($|\Gamma_P|=72$, 8 strata, 18 fixed-point sets)}\\
\addlinespace[2pt]
1$^\circ$ & 0 & $S_{6}$ & 6 & perfect crystal, plane $(0001)$\\
2 & 0 & $C_{3h}$ & 6 & $60^\circ$ twist on $(0001)$ \textbf{[1]}\\
\addlinespace[2pt]
3 & 1 & $D_{3}$ & 6 & plane $(0001)$ with $[0001]_A\|[000\bar1]_B$ along the normal, any twist angle\\
4 & 1 & $C_{3}$ & 3 & twist boundaries on $(0001)$\\
\addlinespace[2pt]
5$^\circ$ & 2 & $C_{i}$ & 2 & perfect crystal, general plane $\{hkil\}$\\
6 & 2 & $C_{s}$ & 2 & $180^\circ$ twist on a general plane $\{hkil\}$ (mirror twins)\\
\addlinespace[2pt]
7 & 3 & $C_{2}$ & 2 & $180^\circ$ rotation about an axis in the boundary plane\\
\addlinespace[2pt]
8 & 5 & $C_{1}$ & 1 & general boundaries\\
\midrule
\multicolumn{5}{@{}l}{$P=\bar3m$\quad($|\Gamma_P|=288$, 15 strata, 141 fixed-point sets)}\\
\addlinespace[2pt]
1$^\circ$ & 0 & $D_{3d}$ & 12 & perfect crystal, plane $(0001)$\\
2 & 0 & $D_{3h}$ & 12 & $60^\circ$ twist on $(0001)$ \textbf{[1]}\\
3$^\circ$ & 0 & $C_{2h}$ & 4 & perfect crystal, plane $\{2\bar1\bar10\}$\\
4 & 0 & $S_{4}$ & 4 & $90^\circ$ twist on $\{2\bar1\bar10\}$ \textbf{[2]}\\
\addlinespace[2pt]
5 & 1 & $D_{3}$ & 6 & twist boundaries on $(0001)$\\
6 & 1 & $D_{2}$ & 4 & plane $\{2\bar1\bar10\}$ with $\langle2\bar1\bar10\rangle_A\|\langle\bar2110\rangle_B$ along the normal, any twist angle\\
7$^\circ$ & 1 & $C_{2h}$ & 4 & perfect crystal, planes $\{0h\bar{h}l\}$\\
8 & 1 & $C_{2v}$ & 4 & $180^\circ$ twist on a plane $\{0h\bar{h}l\}$ (mirror twins)\\
9 & 1 & $C_{2}$ & 2 & twist boundaries on $\{2\bar1\bar10\}$\\
\addlinespace[2pt]
10$^\circ$ & 2 & $C_{i}$ & 2 & perfect crystal, general plane $\{hkil\}$\\
11 & 2 & $C_{s}$ & 2 & $180^\circ$ twist on a general plane $\{hkil\}$ (mirror twins)\\
12 & 2 & $C_{s}$ & 2 & tilt boundaries about $\langle2\bar1\bar10\rangle$, any plane\\
13 & 2 & $C_{s}$ & 2 & tilt boundaries about an axis $\langle2\bar1\bar10\rangle_A\|\langle\bar2110\rangle_B$\\
\addlinespace[2pt]
14 & 3 & $C_{2}$ & 2 & $180^\circ$ rotation about an axis in the boundary plane\\
\addlinespace[2pt]
15 & 5 & $C_{1}$ & 1 & general boundaries\\
\midrule
\multicolumn{5}{@{}l}{$P=m\bar3$\quad($|\Gamma_P|=1152$, 14 strata, 345 fixed-point sets)}\\
\addlinespace[2pt]
1$^\circ$ & 0 & $D_{2h}$ & 8 & perfect crystal, plane $\{100\}$\\
2 & 0 & $D_{2d}$ & 8 & $90^\circ$ twist on $\{100\}$ \textbf{[1]}\\
3$^\circ$ & 0 & $S_{6}$ & 6 & perfect crystal, plane $\{111\}$\\
4 & 0 & $C_{3h}$ & 6 & $60^\circ$ twist on $\{111\}$ \textbf{[2]}\\
\addlinespace[2pt]
5 & 1 & $D_{3}$ & 6 & plane $\{111\}$ with $\langle111\rangle_A\|\langle\bar1\bar1\bar1\rangle_B$ along the normal, any twist angle\\
6 & 1 & $D_{2}$ & 4 & twist boundaries on $\{100\}$\\
7$^\circ$ & 1 & $C_{2h}$ & 4 & perfect crystal, planes $\{0kl\}$\\
8 & 1 & $C_{2v}$ & 4 & symmetric tilt boundaries about $\langle100\rangle$\\
9 & 1 & $C_{3}$ & 3 & twist boundaries on $\{111\}$\\
\addlinespace[2pt]
10$^\circ$ & 2 & $C_{i}$ & 2 & perfect crystal, general plane $\{hkl\}$\\
11 & 2 & $C_{s}$ & 2 & $180^\circ$ twist on a general plane $\{hkl\}$ (mirror twins)\\
12 & 2 & $C_{s}$ & 2 & tilt boundaries about $\langle100\rangle$, any plane\\
\addlinespace[2pt]
13 & 3 & $C_{2}$ & 2 & $180^\circ$ rotation about an axis in the boundary plane\\
\addlinespace[2pt]
14 & 5 & $C_{1}$ & 1 & general boundaries\\
\bottomrule
\end{tabular}

\end{table}

\begin{table}[p]
\caption{Data for the strata of Table~\ref{tab:app-strata-trig}; as
Table~\ref{tab:app-sets-low}.}\label{tab:app-sets-trig}
\centering\footnotesize\setlength{\tabcolsep}{3.5pt}
\begin{tabular}{@{}rccllr@{}}
\toprule
no. & dim & $(n_1,n_2,n_3,n_4)$ & $U$ & $W$ & sets\\
\midrule
\multicolumn{6}{@{}l}{$P=\bar3$\quad($|\Gamma_P|=72$, 8 strata, 18 fixed-point sets)}\\
\addlinespace[2pt]
1$^\circ$ & 0 & $(3,0,0,3)$ & $(1,0,0,0)$ & $(0,0,0,1)$ & 3\\
2 & 0 & $(3,0,0,3)$ & $(1,0,0,-\sqrt3/3)$ & $(1,0,0,\sqrt3)$ & 3\\
\addlinespace[2pt]
3 & 1 & $(3,3,0,0)$ & $(0,1,0,0), (0,0,1,0)$ & $=U$ & 1\\
4 & 1 & $(3,0,0,0)$ & $(1,0,0,0), (0,0,0,1)$ & $=U$ & 1\\
\addlinespace[2pt]
5$^\circ$ & 2 & $(1,0,0,1)$ & $(1,0,0,0)$ & $\im\HH$ & 3\\
6 & 2 & $(1,0,0,1)$ & $\im\HH$ & $(1,0,0,0)$ & 3\\
\addlinespace[2pt]
7 & 3 & $(1,1,0,0)$ & $\im\HH$ & $=U$ & 3\\
\addlinespace[2pt]
8 & 5 & $(1,0,0,0)$ & $\R^4$ & $=U$ & 1\\
\midrule
\multicolumn{6}{@{}l}{$P=\bar3m$\quad($|\Gamma_P|=288$, 15 strata, 141 fixed-point sets)}\\
\addlinespace[2pt]
1$^\circ$ & 0 & $(3,3,3,3)$ & $(1,0,0,0)$ & $(0,0,0,1)$ & 6\\
2 & 0 & $(3,3,3,3)$ & $(1,0,0,-\sqrt3/3)$ & $(1,0,0,\sqrt3)$ & 6\\
3$^\circ$ & 0 & $(2,0,0,2)$ & $(1,0,0,0)$ & $(0,1,-\sqrt3,0)$ & 18\\
4 & 0 & $(2,0,0,2)$ & $(1,-1,0,0)$ & $(1,1,0,0)$ & 18\\
\addlinespace[2pt]
5 & 1 & $(3,3,0,0)$ & $(1,0,0,0), (0,0,0,1)$ & $=U$ & 2\\
6 & 1 & $(2,2,0,0)$ & $(1,0,0,-\sqrt3/3), (0,1,\sqrt3/3,0)$ & $=U$ & 9\\
7$^\circ$ & 1 & $(1,1,1,1)$ & $(1,0,0,0)$ & $(0,0,1,0), (0,0,0,1)$ & 18\\
8 & 1 & $(1,1,1,1)$ & $(1,0,0,-\sqrt3/3), (0,1,\sqrt3/3,0)$ & $(1,0,0,\sqrt3)$ & 18\\
9 & 1 & $(2,0,0,0)$ & $(1,0,0,0), (0,1,0,0)$ & $=U$ & 9\\
\addlinespace[2pt]
10$^\circ$ & 2 & $(1,0,0,1)$ & $(1,0,0,0)$ & $\im\HH$ & 6\\
11 & 2 & $(1,0,0,1)$ & $\im\HH$ & $(1,0,0,0)$ & 6\\
12 & 2 & $(1,0,1,0)$ & $(1,0,0,0), (0,1,0,0)$ & $(0,0,1,0), (0,0,0,1)$ & 9\\
13 & 2 & $(1,0,1,0)$ & $(1,0,0,-\sqrt3/3), (0,1,\sqrt3/3,0)$ & $(1,0,0,\sqrt3), (0,1,-\sqrt3,0)$ & 9\\
\addlinespace[2pt]
14 & 3 & $(1,1,0,0)$ & $\im\HH$ & $=U$ & 6\\
\addlinespace[2pt]
15 & 5 & $(1,0,0,0)$ & $\R^4$ & $=U$ & 1\\
\midrule
\multicolumn{6}{@{}l}{$P=m\bar3$\quad($|\Gamma_P|=1152$, 14 strata, 345 fixed-point sets)}\\
\addlinespace[2pt]
1$^\circ$ & 0 & $(2,2,2,2)$ & $(1,0,0,0)$ & $(0,0,0,1)$ & 36\\
2 & 0 & $(2,2,2,2)$ & $(1,-1,0,0)$ & $(1,1,0,0)$ & 36\\
3$^\circ$ & 0 & $(3,0,0,3)$ & $(1,0,0,0)$ & $(0,1,1,1)$ & 48\\
4 & 0 & $(3,0,0,3)$ & $(1,-1/3,-1/3,-1/3)$ & $(1,1,1,1)$ & 48\\
\addlinespace[2pt]
5 & 1 & $(3,3,0,0)$ & $(1,0,-1,0), (0,1,1,0)$ & $=U$ & 16\\
6 & 1 & $(2,2,0,0)$ & $(1,0,0,0), (0,1,0,0)$ & $=U$ & 18\\
7$^\circ$ & 1 & $(1,1,1,1)$ & $(1,0,0,0)$ & $(0,0,1,0), (0,0,0,1)$ & 36\\
8 & 1 & $(1,1,1,1)$ & $(1,0,0,0), (0,1,0,0)$ & $(0,0,0,1)$ & 36\\
9 & 1 & $(3,0,0,0)$ & $(1,0,0,0), (0,1,1,1)$ & $=U$ & 16\\
\addlinespace[2pt]
10$^\circ$ & 2 & $(1,0,0,1)$ & $(1,0,0,0)$ & $\im\HH$ & 12\\
11 & 2 & $(1,0,0,1)$ & $\im\HH$ & $(1,0,0,0)$ & 12\\
12 & 2 & $(1,0,1,0)$ & $(1,0,0,0), (0,1,0,0)$ & $(0,0,1,0), (0,0,0,1)$ & 18\\
\addlinespace[2pt]
13 & 3 & $(1,1,0,0)$ & $\im\HH$ & $=U$ & 12\\
\addlinespace[2pt]
14 & 5 & $(1,0,0,0)$ & $\R^4$ & $=U$ & 1\\
\bottomrule
\end{tabular}

\end{table}

\begin{table}[p]
\caption{The $34$ symmetry strata of $\V$ under $\G_{mmm}$ (order $128$; $145$ fixed-point sets). A number in
square brackets is that of the isolated boundary in Table~\ref{tab:app-iso-mmm}.}\label{tab:app-strata-mmm}
\centering\footnotesize
\begin{tabular}{@{}rclrl@{}}
\toprule
no. & dim & $H$ & $|H|$ & boundaries\\
\midrule
1$^\circ$ & 0 & $D_{2h}$ & 8 & perfect crystal, plane $(100)$\\
2$^\circ$ & 0 & $D_{2h}$ & 8 & perfect crystal, plane $(010)$\\
3$^\circ$ & 0 & $D_{2h}$ & 8 & perfect crystal, plane $(001)$\\
4 & 0 & $D_{2d}$ & 8 & $90^\circ$ twist on $(100)$ \textbf{[1]}\\
5 & 0 & $D_{2d}$ & 8 & $90^\circ$ twist on $(010)$ \textbf{[2]}\\
6 & 0 & $D_{2d}$ & 8 & $90^\circ$ twist on $(001)$ \textbf{[3]}\\
7 & 0 & $C_{2v}$ & 4 & $(010)_A\|(001)_B$, in-plane $[100]_A\|[100]_B$ \textbf{[8]}\\
8 & 0 & $C_{2v}$ & 4 & $(100)_A\|(001)_B$, in-plane $[010]_A\|[010]_B$ \textbf{[6]}\\
9 & 0 & $C_{2v}$ & 4 & $(100)_A\|(010)_B$, in-plane $[010]_A\|[100]_B$ \textbf{[4]}\\
10 & 0 & $C_{2v}$ & 4 & $(100)_A\|(010)_B$, in-plane $[010]_A\|[001]_B$ \textbf{[5]}\\
11 & 0 & $C_{2v}$ & 4 & $(010)_A\|(001)_B$, in-plane $[100]_A\|[010]_B$ \textbf{[9]}\\
12 & 0 & $C_{2v}$ & 4 & $(100)_A\|(001)_B$, in-plane $[010]_A\|[100]_B$ \textbf{[7]}\\
\addlinespace[2pt]
13 & 1 & $D_{2}$ & 4 & twist boundaries on $(100)$\\
14 & 1 & $D_{2}$ & 4 & twist boundaries on $(010)$\\
15 & 1 & $D_{2}$ & 4 & twist boundaries on $(001)$\\
16$^\circ$ & 1 & $C_{2h}$ & 4 & perfect crystal, planes $(0kl)$\\
17$^\circ$ & 1 & $C_{2h}$ & 4 & perfect crystal, planes $(h0l)$\\
18$^\circ$ & 1 & $C_{2h}$ & 4 & perfect crystal, planes $(hk0)$\\
19 & 1 & $C_{2v}$ & 4 & symmetric tilt boundaries about $[100]$\\
20 & 1 & $C_{2v}$ & 4 & symmetric tilt boundaries about $[010]$\\
21 & 1 & $C_{2v}$ & 4 & symmetric tilt boundaries about $[001]$\\
22 & 1 & $C_{2}$ & 2 & $(100)_A\|(010)_B$, any twist angle\\
23 & 1 & $C_{2}$ & 2 & $(100)_A\|(001)_B$, any twist angle\\
24 & 1 & $C_{2}$ & 2 & $(010)_A\|(001)_B$, any twist angle\\
\addlinespace[2pt]
25 & 2 & $C_{s}$ & 2 & tilt boundaries about $[100]$, any plane\\
26 & 2 & $C_{s}$ & 2 & tilt boundaries about $[010]$, any plane\\
27 & 2 & $C_{s}$ & 2 & tilt boundaries about $[001]$, any plane\\
28$^\circ$ & 2 & $C_{i}$ & 2 & perfect crystal, general plane $(hkl)$\\
29 & 2 & $C_{s}$ & 2 & tilt boundaries about an axis $[100]_A\|[010]_B$\\
30 & 2 & $C_{s}$ & 2 & tilt boundaries about an axis $[100]_A\|[001]_B$\\
31 & 2 & $C_{s}$ & 2 & tilt boundaries about an axis $[010]_A\|[001]_B$\\
32 & 2 & $C_{s}$ & 2 & $180^\circ$ twist on a general plane $(hkl)$ (mirror twins)\\
\addlinespace[2pt]
33 & 3 & $C_{2}$ & 2 & $180^\circ$ rotation about an axis in the boundary plane\\
\addlinespace[2pt]
34 & 5 & $C_{1}$ & 1 & general boundaries\\
\bottomrule
\end{tabular}

\end{table}

\begin{table}[p]
\caption{Data for the strata of Table~\ref{tab:app-strata-mmm}; as
Table~\ref{tab:app-sets-low}.}\label{tab:app-sets-mmm}
\centering\footnotesize\setlength{\tabcolsep}{3.5pt}
\begin{tabular}{@{}rccllr@{}}
\toprule
no. & dim & $(n_1,n_2,n_3,n_4)$ & $U$ & $W$ & sets\\
\midrule
1$^\circ$ & 0 & $(2,2,2,2)$ & $(1,0,0,0)$ & $(0,1,0,0)$ & 4\\
2$^\circ$ & 0 & $(2,2,2,2)$ & $(1,0,0,0)$ & $(0,0,1,0)$ & 4\\
3$^\circ$ & 0 & $(2,2,2,2)$ & $(1,0,0,0)$ & $(0,0,0,1)$ & 4\\
4 & 0 & $(2,2,2,2)$ & $(1,-1,0,0)$ & $(1,1,0,0)$ & 4\\
5 & 0 & $(2,2,2,2)$ & $(1,0,-1,0)$ & $(1,0,1,0)$ & 4\\
6 & 0 & $(2,2,2,2)$ & $(1,0,0,-1)$ & $(1,0,0,1)$ & 4\\
7 & 0 & $(2,0,2,0)$ & $(1,-1,0,0)$ & $(0,0,1,-1)$ & 8\\
8 & 0 & $(2,0,2,0)$ & $(1,0,-1,0)$ & $(0,1,0,-1)$ & 8\\
9 & 0 & $(2,0,2,0)$ & $(1,0,0,-1)$ & $(0,1,-1,0)$ & 8\\
10 & 0 & $(2,0,2,0)$ & $(1,-1,-1,-1)$ & $(1,1,1,-1)$ & 8\\
11 & 0 & $(2,0,2,0)$ & $(1,-1,-1,-1)$ & $(1,-1,1,1)$ & 8\\
12 & 0 & $(2,0,2,0)$ & $(1,-1,-1,-1)$ & $(1,1,-1,1)$ & 8\\
\addlinespace[2pt]
13 & 1 & $(2,2,0,0)$ & $(1,0,0,0), (0,1,0,0)$ & $=U$ & 2\\
14 & 1 & $(2,2,0,0)$ & $(1,0,0,0), (0,0,1,0)$ & $=U$ & 2\\
15 & 1 & $(2,2,0,0)$ & $(1,0,0,0), (0,0,0,1)$ & $=U$ & 2\\
16$^\circ$ & 1 & $(1,1,1,1)$ & $(1,0,0,0)$ & $(0,0,1,0), (0,0,0,1)$ & 4\\
17$^\circ$ & 1 & $(1,1,1,1)$ & $(1,0,0,0)$ & $(0,1,0,0), (0,0,0,1)$ & 4\\
18$^\circ$ & 1 & $(1,1,1,1)$ & $(1,0,0,0)$ & $(0,1,0,0), (0,0,1,0)$ & 4\\
19 & 1 & $(1,1,1,1)$ & $(1,0,0,0), (0,1,0,0)$ & $(0,0,1,0)$ & 4\\
20 & 1 & $(1,1,1,1)$ & $(1,0,0,0), (0,0,1,0)$ & $(0,1,0,0)$ & 4\\
21 & 1 & $(1,1,1,1)$ & $(1,0,0,0), (0,0,0,1)$ & $(0,1,0,0)$ & 4\\
22 & 1 & $(2,0,0,0)$ & $(1,0,0,-1), (0,1,1,0)$ & $=U$ & 4\\
23 & 1 & $(2,0,0,0)$ & $(1,0,1,0), (0,1,0,1)$ & $=U$ & 4\\
24 & 1 & $(2,0,0,0)$ & $(1,-1,0,0), (0,0,1,1)$ & $=U$ & 4\\
\addlinespace[2pt]
25 & 2 & $(1,0,1,0)$ & $(1,0,0,0), (0,1,0,0)$ & $(0,0,1,0), (0,0,0,1)$ & 2\\
26 & 2 & $(1,0,1,0)$ & $(1,0,0,0), (0,0,1,0)$ & $(0,1,0,0), (0,0,0,1)$ & 2\\
27 & 2 & $(1,0,1,0)$ & $(1,0,0,0), (0,0,0,1)$ & $(0,1,0,0), (0,0,1,0)$ & 2\\
28$^\circ$ & 2 & $(1,0,0,1)$ & $(1,0,0,0)$ & $\im\HH$ & 4\\
29 & 2 & $(1,0,1,0)$ & $(1,0,0,-1), (0,1,1,0)$ & $(1,0,0,1), (0,1,-1,0)$ & 4\\
30 & 2 & $(1,0,1,0)$ & $(1,0,1,0), (0,1,0,1)$ & $(1,0,-1,0), (0,1,0,-1)$ & 4\\
31 & 2 & $(1,0,1,0)$ & $(1,-1,0,0), (0,0,1,1)$ & $(1,1,0,0), (0,0,1,-1)$ & 4\\
32 & 2 & $(1,0,0,1)$ & $\im\HH$ & $(1,0,0,0)$ & 4\\
\addlinespace[2pt]
33 & 3 & $(1,1,0,0)$ & $\im\HH$ & $=U$ & 4\\
\addlinespace[2pt]
34 & 5 & $(1,0,0,0)$ & $\R^4$ & $=U$ & 1\\
\bottomrule
\end{tabular}

\end{table}

\begin{table}[p]
\caption{The $34$ symmetry strata of $\V$ under $\G_{4/mmm}$ (order $512$; $477$ fixed-point sets). A number
in square brackets is that of the isolated boundary in Table~\ref{tab:iso-hex}.}\label{tab:app-strata-4mmm}
\centering\footnotesize
\begin{tabular}{@{}rclrl@{}}
\toprule
no. & dim & $H$ & $|H|$ & boundaries\\
\midrule
1$^\circ$ & 0 & $D_{4h}$ & 16 & perfect crystal, plane $(001)$\\
2 & 0 & $D_{4d}$ & 16 & $45^\circ$ twist on $(001)$ \textbf{[1]}\\
3$^\circ$ & 0 & $D_{2h}$ & 8 & perfect crystal, plane $\{110\}$\\
4$^\circ$ & 0 & $D_{2h}$ & 8 & perfect crystal, plane $\{100\}$\\
5 & 0 & $D_{2d}$ & 8 & $90^\circ$ twist on $\{100\}$ \textbf{[2]}\\
6 & 0 & $D_{2d}$ & 8 & $90^\circ$ twist on $\{110\}$ \textbf{[3]}\\
7 & 0 & $C_{2v}$ & 4 & $\{100\}_A\|\{110\}_B$, in-plane $[001]_A\|[001]_B$ \textbf{[5]}\\
8 & 0 & $C_{2v}$ & 4 & $\{100\}_A\|(001)_B$, in-plane $[001]_A\|\langle100\rangle_B$ \textbf{[6]}\\
9 & 0 & $C_{2v}$ & 4 & $(001)_A\|\{110\}_B$, in-plane $\langle110\rangle_A\|\langle110\rangle_B$ \textbf{[9]}\\
10 & 0 & $C_{2v}$ & 4 & $\{100\}_A\|\{110\}_B$, in-plane $[001]_A\|\langle110\rangle_B$ \textbf{[4]}\\
11 & 0 & $C_{2v}$ & 4 & $\{100\}_A\|(001)_B$, in-plane $[001]_A\|\langle110\rangle_B$ \textbf{[7]}\\
12 & 0 & $C_{2v}$ & 4 & $(001)_A\|\{110\}_B$, in-plane $\langle100\rangle_A\|[001]_B$ \textbf{[8]}\\
\addlinespace[2pt]
13 & 1 & $D_{4}$ & 8 & twist boundaries on $(001)$\\
14$^\circ$ & 1 & $C_{2h}$ & 4 & perfect crystal, planes $\{hk0\}$\\
15 & 1 & $C_{2v}$ & 4 & symmetric tilt boundaries about $[001]$\\
16 & 1 & $D_{2}$ & 4 & twist boundaries on $\{100\}$\\
17 & 1 & $D_{2}$ & 4 & twist boundaries on $\{110\}$\\
18$^\circ$ & 1 & $C_{2h}$ & 4 & perfect crystal, planes $\{0kl\}$\\
19$^\circ$ & 1 & $C_{2h}$ & 4 & perfect crystal, planes $\{hhl\}$\\
20 & 1 & $C_{2v}$ & 4 & symmetric tilt boundaries about $\langle100\rangle$\\
21 & 1 & $C_{2v}$ & 4 & symmetric tilt boundaries about $\langle110\rangle$\\
22 & 1 & $C_{2}$ & 2 & $\{100\}_A\|(001)_B$, any twist angle\\
23 & 1 & $C_{2}$ & 2 & $(001)_A\|\{110\}_B$, any twist angle\\
24 & 1 & $C_{2}$ & 2 & $\{100\}_A\|\{110\}_B$, any twist angle\\
\addlinespace[2pt]
25 & 2 & $C_{s}$ & 2 & tilt boundaries about $[001]$, any plane\\
26$^\circ$ & 2 & $C_{i}$ & 2 & perfect crystal, general plane $\{hkl\}$\\
27 & 2 & $C_{s}$ & 2 & tilt boundaries about $\langle100\rangle$, any plane\\
28 & 2 & $C_{s}$ & 2 & tilt boundaries about an axis $\langle100\rangle_A\|[001]_B$\\
29 & 2 & $C_{s}$ & 2 & tilt boundaries about $\langle110\rangle$, any plane\\
30 & 2 & $C_{s}$ & 2 & tilt boundaries about an axis $[001]_A\|\langle110\rangle_B$\\
31 & 2 & $C_{s}$ & 2 & $180^\circ$ twist on a general plane $\{hkl\}$ (mirror twins)\\
32 & 2 & $C_{s}$ & 2 & tilt boundaries about an axis $\langle100\rangle_A\|\langle110\rangle_B$\\
\addlinespace[2pt]
33 & 3 & $C_{2}$ & 2 & $180^\circ$ rotation about an axis in the boundary plane\\
\addlinespace[2pt]
34 & 5 & $C_{1}$ & 1 & general boundaries\\
\bottomrule
\end{tabular}

\end{table}

\begin{table}[p]
\caption{Data for the strata of Table~\ref{tab:app-strata-4mmm}; as
Table~\ref{tab:app-sets-low}.}\label{tab:app-sets-4mmm}
\centering\footnotesize\setlength{\tabcolsep}{3.5pt}
\begin{tabular}{@{}rccllr@{}}
\toprule
no. & dim & $(n_1,n_2,n_3,n_4)$ & $U$ & $W$ & sets\\
\midrule
1$^\circ$ & 0 & $(4,4,4,4)$ & $(1,0,0,0)$ & $(0,0,0,1)$ & 8\\
2 & 0 & $(4,4,4,4)$ & $(1,0,0,1-\sqrt2)$ & $(1,0,0,1+\sqrt2)$ & 8\\
3$^\circ$ & 0 & $(2,2,2,2)$ & $(1,0,0,0)$ & $(0,1,-1,0)$ & 16\\
4$^\circ$ & 0 & $(2,2,2,2)$ & $(1,0,0,0)$ & $(0,1,0,0)$ & 16\\
5 & 0 & $(2,2,2,2)$ & $(1,-1,0,0)$ & $(1,1,0,0)$ & 16\\
6 & 0 & $(2,2,2,2)$ & $(1,-\sqrt2/2,-\sqrt2/2,0)$ & $(1,\sqrt2/2,\sqrt2/2,0)$ & 16\\
7 & 0 & $(2,0,2,0)$ & $(1,0,0,1-\sqrt2)$ & $(0,1,-1-\sqrt2,0)$ & 32\\
8 & 0 & $(2,0,2,0)$ & $(1,-1,0,0)$ & $(0,0,1,-1)$ & 32\\
9 & 0 & $(2,0,2,0)$ & $(1,-\sqrt2/2,-\sqrt2/2,0)$ & $(0,1,-1,-\sqrt2)$ & 32\\
10 & 0 & $(2,0,2,0)$ & $(1,-1,1-\sqrt2,1-\sqrt2)$ & $(1,1,-1+\sqrt2,1-\sqrt2)$ & 32\\
11 & 0 & $(2,0,2,0)$ & $(1,-1,1-\sqrt2,1-\sqrt2)$ & $(1,-1,1+\sqrt2,1+\sqrt2)$ & 32\\
12 & 0 & $(2,0,2,0)$ & $(1,-1,1-\sqrt2,1-\sqrt2)$ & $(1,1,-1-\sqrt2,1+\sqrt2)$ & 32\\
\addlinespace[2pt]
13 & 1 & $(4,4,0,0)$ & $(1,0,0,0), (0,0,0,1)$ & $=U$ & 2\\
14$^\circ$ & 1 & $(1,1,1,1)$ & $(1,0,0,0)$ & $(0,1,0,0), (0,0,1,0)$ & 8\\
15 & 1 & $(1,1,1,1)$ & $(1,0,0,0), (0,0,0,1)$ & $(0,1,-1,0)$ & 8\\
16 & 1 & $(2,2,0,0)$ & $(1,0,0,0), (0,1,0,0)$ & $=U$ & 8\\
17 & 1 & $(2,2,0,0)$ & $(1,0,0,0), (0,1,1,0)$ & $=U$ & 8\\
18$^\circ$ & 1 & $(1,1,1,1)$ & $(1,0,0,0)$ & $(0,0,1,0), (0,0,0,1)$ & 16\\
19$^\circ$ & 1 & $(1,1,1,1)$ & $(1,0,0,0)$ & $(0,1,-1,0), (0,0,0,1)$ & 16\\
20 & 1 & $(1,1,1,1)$ & $(1,0,0,0), (0,1,0,0)$ & $(0,0,0,1)$ & 16\\
21 & 1 & $(1,1,1,1)$ & $(1,0,0,0), (0,1,1,0)$ & $(0,0,0,1)$ & 16\\
22 & 1 & $(2,0,0,0)$ & $(1,0,1,0), (0,1,0,1)$ & $=U$ & 8\\
23 & 1 & $(2,0,0,0)$ & $(1,0,\sqrt2,1), (0,1,1,\sqrt2)$ & $=U$ & 8\\
24 & 1 & $(2,0,0,0)$ & $(1,0,0,1-\sqrt2), (0,1,-1+\sqrt2,0)$ & $=U$ & 16\\
\addlinespace[2pt]
25 & 2 & $(1,0,1,0)$ & $(1,0,0,0), (0,0,0,1)$ & $(0,1,0,0), (0,0,1,0)$ & 2\\
26$^\circ$ & 2 & $(1,0,0,1)$ & $(1,0,0,0)$ & $\im\HH$ & 8\\
27 & 2 & $(1,0,1,0)$ & $(1,0,0,0), (0,1,0,0)$ & $(0,0,1,0), (0,0,0,1)$ & 8\\
28 & 2 & $(1,0,1,0)$ & $(1,0,1,0), (0,1,0,1)$ & $(1,0,-1,0), (0,1,0,-1)$ & 8\\
29 & 2 & $(1,0,1,0)$ & $(1,0,0,0), (0,1,1,0)$ & $(0,1,-1,0), (0,0,0,1)$ & 8\\
30 & 2 & $(1,0,1,0)$ & $(1,0,\sqrt2,1), (0,1,1,\sqrt2)$ & $(1,0,-\sqrt2,1), (0,1,1,-\sqrt2)$ & 8\\
31 & 2 & $(1,0,0,1)$ & $\im\HH$ & $(1,0,0,0)$ & 8\\
32 & 2 & $(1,0,1,0)$ & $(1,0,0,1-\sqrt2), (0,1,-1+\sqrt2,0)$ & $(1,0,0,1+\sqrt2), (0,1,-1-\sqrt2,0)$ & 16\\
\addlinespace[2pt]
33 & 3 & $(1,1,0,0)$ & $\im\HH$ & $=U$ & 8\\
\addlinespace[2pt]
34 & 5 & $(1,0,0,0)$ & $\R^4$ & $=U$ & 1\\
\bottomrule
\end{tabular}

\end{table}

\begin{table}[p]
\caption{The $34$ symmetry strata of $\V$ under $\G_{6/mmm}$ (order $1152$; $1001$ fixed-point sets). A number
in square brackets is that of the isolated boundary in Table~\ref{tab:iso-hex}.}\label{tab:app-strata-6mmm}
\centering\footnotesize
\begin{tabular}{@{}rclrl@{}}
\toprule
no. & dim & $H$ & $|H|$ & boundaries\\
\midrule
1$^\circ$ & 0 & $D_{6h}$ & 24 & perfect crystal, plane $(0001)$\\
2 & 0 & $D_{6d}$ & 24 & $30^\circ$ twist on $(0001)$ \textbf{[1]}\\
3$^\circ$ & 0 & $D_{2h}$ & 8 & perfect crystal, plane $\{2\bar1\bar10\}$\\
4$^\circ$ & 0 & $D_{2h}$ & 8 & perfect crystal, plane $\{01\bar10\}$\\
5 & 0 & $D_{2d}$ & 8 & $90^\circ$ twist on $\{2\bar1\bar10\}$ \textbf{[2]}\\
6 & 0 & $D_{2d}$ & 8 & $90^\circ$ twist on $\{01\bar10\}$ \textbf{[3]}\\
7 & 0 & $C_{2v}$ & 4 & $\{2\bar1\bar10\}_A\|\{01\bar10\}_B$, in-plane $[0001]_A\|[0001]_B$ \textbf{[6]}\\
8 & 0 & $C_{2v}$ & 4 & $\{01\bar10\}_A\|(0001)_B$, in-plane $[0001]_A\|\langle01\bar10\rangle_B$ \textbf{[9]}\\
9 & 0 & $C_{2v}$ & 4 & $\{2\bar1\bar10\}_A\|(0001)_B$, in-plane $[0001]_A\|\langle2\bar1\bar10\rangle_B$ \textbf{[5]}\\
10 & 0 & $C_{2v}$ & 4 & $\{2\bar1\bar10\}_A\|\{01\bar10\}_B$, in-plane $[0001]_A\|\langle2\bar1\bar10\rangle_B$ \textbf{[7]}\\
11 & 0 & $C_{2v}$ & 4 & $\{01\bar10\}_A\|(0001)_B$, in-plane $[0001]_A\|\langle2\bar1\bar10\rangle_B$ \textbf{[8]}\\
12 & 0 & $C_{2v}$ & 4 & $\{2\bar1\bar10\}_A\|(0001)_B$, in-plane $[0001]_A\|\langle01\bar10\rangle_B$ \textbf{[4]}\\
\addlinespace[2pt]
13 & 1 & $D_{6}$ & 12 & twist boundaries on $(0001)$\\
14$^\circ$ & 1 & $C_{2h}$ & 4 & perfect crystal, planes $\{hki0\}$\\
15 & 1 & $C_{2v}$ & 4 & symmetric tilt boundaries about $[0001]$\\
16 & 1 & $D_{2}$ & 4 & twist boundaries on $\{2\bar1\bar10\}$\\
17 & 1 & $D_{2}$ & 4 & twist boundaries on $\{01\bar10\}$\\
18$^\circ$ & 1 & $C_{2h}$ & 4 & perfect crystal, planes $\{0h\bar{h}l\}$\\
19$^\circ$ & 1 & $C_{2h}$ & 4 & perfect crystal, planes $\{2h\,\bar{h}\,\bar{h}\,l\}$\\
20 & 1 & $C_{2v}$ & 4 & symmetric tilt boundaries about $\langle2\bar1\bar10\rangle$\\
21 & 1 & $C_{2v}$ & 4 & symmetric tilt boundaries about $\langle01\bar10\rangle$\\
22 & 1 & $C_{2}$ & 2 & $\{2\bar1\bar10\}_A\|(0001)_B$, any twist angle\\
23 & 1 & $C_{2}$ & 2 & $\{01\bar10\}_A\|(0001)_B$, any twist angle\\
24 & 1 & $C_{2}$ & 2 & $\{2\bar1\bar10\}_A\|\{01\bar10\}_B$, any twist angle\\
\addlinespace[2pt]
25 & 2 & $C_{s}$ & 2 & tilt boundaries about $[0001]$, any plane\\
26$^\circ$ & 2 & $C_{i}$ & 2 & perfect crystal, general plane $\{hkil\}$\\
27 & 2 & $C_{s}$ & 2 & tilt boundaries about an axis $\langle2\bar1\bar10\rangle_A\|[0001]_B$\\
28 & 2 & $C_{s}$ & 2 & tilt boundaries about an axis $\langle01\bar10\rangle_A\|[0001]_B$\\
29 & 2 & $C_{s}$ & 2 & $180^\circ$ twist on a general plane $\{hkil\}$ (mirror twins)\\
30 & 2 & $C_{s}$ & 2 & tilt boundaries about $\langle2\bar1\bar10\rangle$, any plane\\
31 & 2 & $C_{s}$ & 2 & tilt boundaries about $\langle01\bar10\rangle$, any plane\\
32 & 2 & $C_{s}$ & 2 & tilt boundaries about an axis $\langle2\bar1\bar10\rangle_A\|\langle01\bar10\rangle_B$\\
\addlinespace[2pt]
33 & 3 & $C_{2}$ & 2 & $180^\circ$ rotation about an axis in the boundary plane\\
\addlinespace[2pt]
34 & 5 & $C_{1}$ & 1 & general boundaries\\
\bottomrule
\end{tabular}

\end{table}

\begin{table}[p]
\caption{Data for the strata of Table~\ref{tab:app-strata-6mmm}; as
Table~\ref{tab:app-sets-low}.}\label{tab:app-sets-6mmm}
\centering\scriptsize\setlength{\tabcolsep}{3.5pt}
\begin{tabular}{@{}rccllr@{}}
\toprule
no. & dim & $(n_1,n_2,n_3,n_4)$ & $U$ & $W$ & sets\\
\midrule
1$^\circ$ & 0 & $(6,6,6,6)$ & $(1,0,0,0)$ & $(0,0,0,1)$ & 12\\
2 & 0 & $(6,6,6,6)$ & $(1,0,0,-2+\sqrt3)$ & $(1,0,0,2+\sqrt3)$ & 12\\
3$^\circ$ & 0 & $(2,2,2,2)$ & $(1,0,0,0)$ & $(0,1,-\sqrt3,0)$ & 36\\
4$^\circ$ & 0 & $(2,2,2,2)$ & $(1,0,0,0)$ & $(0,1,-\sqrt3/3,0)$ & 36\\
5 & 0 & $(2,2,2,2)$ & $(1,-1,0,0)$ & $(1,1,0,0)$ & 36\\
6 & 0 & $(2,2,2,2)$ & $(1,-\sqrt3/2,-1/2,0)$ & $(1,\sqrt3/2,1/2,0)$ & 36\\
7 & 0 & $(2,0,2,0)$ & $(1,0,0,-2+\sqrt3)$ & $(0,1,-2-\sqrt3,0)$ & 72\\
8 & 0 & $(2,0,2,0)$ & $(1,-1,0,0)$ & $(0,0,1,-1)$ & 72\\
9 & 0 & $(2,0,2,0)$ & $(1,-\sqrt3/2,-1/2,0)$ & $(0,1,-\sqrt3,-2)$ & 72\\
10 & 0 & $(2,0,2,0)$ & $(1,-1,-2+\sqrt3,-2+\sqrt3)$ & $(1,1,2-\sqrt3,-2+\sqrt3)$ & 72\\
11 & 0 & $(2,0,2,0)$ & $(1,-1,-2+\sqrt3,-2+\sqrt3)$ & $(1,-1,2+\sqrt3,2+\sqrt3)$ & 72\\
12 & 0 & $(2,0,2,0)$ & $(1,-1,-2+\sqrt3,-2+\sqrt3)$ & $(1,1,-2-\sqrt3,2+\sqrt3)$ & 72\\
\addlinespace[2pt]
13 & 1 & $(6,6,0,0)$ & $(1,0,0,0), (0,0,0,1)$ & $=U$ & 2\\
14$^\circ$ & 1 & $(1,1,1,1)$ & $(1,0,0,0)$ & $(0,1,0,0), (0,0,1,0)$ & 12\\
15 & 1 & $(1,1,1,1)$ & $(1,0,0,0), (0,0,0,1)$ & $(0,1,-\sqrt3,0)$ & 12\\
16 & 1 & $(2,2,0,0)$ & $(1,0,0,0), (0,1,0,0)$ & $=U$ & 18\\
17 & 1 & $(2,2,0,0)$ & $(1,0,0,0), (0,1,\sqrt3/3,0)$ & $=U$ & 18\\
18$^\circ$ & 1 & $(1,1,1,1)$ & $(1,0,0,0)$ & $(0,0,1,0), (0,0,0,1)$ & 36\\
19$^\circ$ & 1 & $(1,1,1,1)$ & $(1,0,0,0)$ & $(0,1,-\sqrt3,0), (0,0,0,1)$ & 36\\
20 & 1 & $(1,1,1,1)$ & $(1,0,0,0), (0,1,0,0)$ & $(0,0,0,1)$ & 36\\
21 & 1 & $(1,1,1,1)$ & $(1,0,0,0), (0,1,\sqrt3/3,0)$ & $(0,0,0,1)$ & 36\\
22 & 1 & $(2,0,0,0)$ & $(1,0,1,0), (0,1,0,1)$ & $=U$ & 12\\
23 & 1 & $(2,0,0,0)$ & $(1,0,2\sqrt3/3,\sqrt3/3), (0,1,\sqrt3/3,2\sqrt3/3)$ & $=U$ & 12\\
24 & 1 & $(2,0,0,0)$ & $(1,0,0,-2+\sqrt3), (0,1,2-\sqrt3,0)$ & $=U$ & 36\\
\addlinespace[2pt]
25 & 2 & $(1,0,1,0)$ & $(1,0,0,0), (0,0,0,1)$ & $(0,1,0,0), (0,0,1,0)$ & 2\\
26$^\circ$ & 2 & $(1,0,0,1)$ & $(1,0,0,0)$ & $\im\HH$ & 12\\
27 & 2 & $(1,0,1,0)$ & $(1,0,1,0), (0,1,0,1)$ & $(1,0,-1,0), (0,1,0,-1)$ & 12\\
28 & 2 & $(1,0,1,0)$ & $(1,0,2\sqrt3/3,\sqrt3/3), (0,1,\sqrt3/3,2\sqrt3/3)$ & $(1,0,-2\sqrt3/3,\sqrt3/3), (0,1,\sqrt3/3,-2\sqrt3/3)$ & 12\\
29 & 2 & $(1,0,0,1)$ & $\im\HH$ & $(1,0,0,0)$ & 12\\
30 & 2 & $(1,0,1,0)$ & $(1,0,0,0), (0,1,0,0)$ & $(0,0,1,0), (0,0,0,1)$ & 18\\
31 & 2 & $(1,0,1,0)$ & $(1,0,0,0), (0,1,\sqrt3/3,0)$ & $(0,1,-\sqrt3,0), (0,0,0,1)$ & 18\\
32 & 2 & $(1,0,1,0)$ & $(1,0,0,-2+\sqrt3), (0,1,2-\sqrt3,0)$ & $(1,0,0,2+\sqrt3), (0,1,-2-\sqrt3,0)$ & 36\\
\addlinespace[2pt]
33 & 3 & $(1,1,0,0)$ & $\im\HH$ & $=U$ & 12\\
\addlinespace[2pt]
34 & 5 & $(1,0,0,0)$ & $\R^4$ & $=U$ & 1\\
\bottomrule
\end{tabular}

\end{table}
\clearpage

\section{The groups of equivalences: proofs, structural equivalence and chirality}\label{app:equiv}

This appendix supplements \S\ref{sec:groups}. It proves the two statements used there without proof: that a
point group falls under exactly one of three cases, and that $\G_P$ is a group of the stated order
(\S\ref{app:cases}). It then gives the physical interpretation of the operations that generate $\G_P$ and
relates the structural group $\G_P^{\,s}$ and the group $\G_P$ to the groups used in \cite{Francis2019} and
\cite{JohnsonBaird2026} (\S\ref{app:generators}), explains what chirality of a boundary means in these terms
(\S\ref{sec:chirality}), and says which point groups the description covers (\S\ref{app:covered}).

\subsection{The three cases of a point group, and the group $\G_P$}\label{app:cases}
Let $P\subset\Or(3)$ be a finite group, $G=P\cap\SO(3)$ its rotation subgroup and $C=\{R\in\SO(3):\ -R\in P\}$
the set of rotation parts of its improper operations, as in \S\ref{sec:pointgroup}.

\begin{lemma}\label{lem:cases}
If $C\neq\emptyset$, then $GC=CG=C$ and $CC=G$, and $C$ has as many elements as $G$. Moreover either $C=G$, which
is the case exactly when $-1\in P$, or $C\cap G=\emptyset$. The same relations hold for the sets $\Ghat$,
$\Chat$ of unit quaternions representing the rotations in $G$ and $C$.
\end{lemma}
\begin{proof}
Everything follows from two facts: the product of two operations of $P$, and the inverse of one, are again
in $P$; and a product of two improper operations, or of two rotations, is a rotation, while a product of a
rotation and an improper operation is improper. Thus, if $-R\in P$ and $S\in G$, then $(-R)S=-RS$ and
$S(-R)=-SR$ lie in $P$, so that $RS,SR\in C$; if $-R,-R'\in P$, then $(-R)(-R')=RR'$ is a rotation in $P$, so that
$RR'\in G$; and if $-R\in P$, then $(-R)^{-1}=-R^{-1}\in P$, so that $R^{-1}\in C$. In short, $GC\subset C$,
$CG\subset C$, $CC\subset G$, and $C$ is closed under inverses. For the reverse inclusions, note that
$R=1\cdot R=R\cdot1$ for $R\in C$, and that, for a fixed $R\in C$, every $S\in G$ is $S=R\,(R^{-1}S)$ with
$R^{-1}S\in C$. Hence $GC=CG=C$ and $CC=G$. In particular $C=RG$ for any $R\in C$ (indeed $RG\subset CG=C$, and
every $R'\in C$ is $R\,(R^{-1}R')$ with $R^{-1}R'\in CC=G$), so that $C$ has as many elements as $G$. Finally, if
some rotation $R_0\in G$ also lies in $C$, then the inversion $-1=(-R_0)R_0^{-1}$ is in $P$, so $-S\in P$ for
every $S\in G$ and $R=(-1)(-R)\in G$ for every $R\in C$, that is, $C=G$ (conversely, if $-1\in P$ then $1\in C\cap G$); otherwise $C\cap G=\emptyset$. The
relations pass to $\Ghat$ and $\Chat$ because these are the full preimages of $G$ and $C$ under the homomorphism
$S^3\to\SO(3)$.
\end{proof}

Together with the case $C=\emptyset$ of a group of rotations, the lemma gives the three cases of
\S\ref{sec:pointgroup}: chiral ($C=\emptyset$), centrosymmetric ($C=G$), and improper without the inversion
($C\cap G=\emptyset\neq C$). In the example $P=\bar43m$ of the third case, $G=23$ has order $12$; the improper
operations are the fourfold rotoinversions $\bar4$ and the mirrors in the $\{110\}$ planes, which are the
inversion composed with the fourfold rotations by $\pm90^\circ$ and with the twofold rotations about
$\langle110\rangle$, so that $C=432\setminus23$ consists of these $12$ rotations.

\begin{proof}[Proof of Proposition~\ref{prop:group}]
\emph{Idea.} Composites of the maps $L_{a,b}$ and $E$ are computed by two simple rules, which reduce closure of
$\G_P$ to the relations of Lemma~\ref{lem:cases}; the order is found by counting pairs $(a,b)$, keeping
in mind that $(a,b)$ and $(-a,-b)$ give the same map.

The rules are $L_{a,b}L_{a',b'}=L_{aa',bb'}$ and $EL_{a,b}=L_{b,a}E$, together with $E^2=1$; the signs $\epsilon$
multiply. Hence the composite of two elements of $\G_P$ is again of the form $(L_{a'',b''},\epsilon'')$ or
$(L_{a'',b''}E,\epsilon'')$, where $a''$ and $b''$ are products of one factor from each of the two elements, and
these products lie in the right set because $\Ghat\Ghat=\Ghat$, $\Ghat\Chat=\Chat\Ghat=\Chat$, $\Chat\Chat=\Ghat$.
A finite nonempty subset of a group that is closed under composition is a subgroup, so $\G_P$ is a subgroup; it
contains $-1=(L_{-1,1},+1)$ because $-1\in\Ghat$. Since $L_{a,b}=L_{a',b'}$ only if $(a',b')=\pm(a,b)$, and
$L_{a,b}\ne L_{a',b'}E$ (their determinants differ), there are $\frac12(2|G|)^2\cdot2=4|G|^2$ elements with
$\epsilon=+1$, and, as $|\Chat|=2|G|$, as many with $\epsilon=-1$ if $C\neq\emptyset$. The last statement holds
because $\G_P\subset\K$ and $\K$ preserves $\Omega$ (\S\ref{sec:ambient}).
\end{proof}

The same rules show that the two properties used in \S\ref{sec:ambient} to define the four types of element
behave multiplicatively: the sign $\epsilon$ of a composite is the product of the signs, and a composite
contains the conjugation $E$ exactly when an odd number of its factors do. For the orders, the classes
$m\bar3m$, $6/mmm$, $4/mmm$, with rotation groups of orders $24$, $12$, $8$, give $|\G_P|=8|G|^2=4608$, $1152$
and $512$.

\subsection{The generators and the two groups}\label{app:generators}
The group $\G_P$ is the group appropriate to scalar properties (functions of a boundary, such as the energy,
that take the same value on a bicrystal and on its mirror image), and its subgroup
$\G_P^{\,s}=\G_P\cap(\Or(4)\times\{1\})$ of elements with $\epsilon=+1$ is the group of structural
equivalences. The following remark derives the action of the three kinds of operation of
\S\ref{sec:pointgroup} on frames from operations on the pair of crystal orientations $(q_A,q_B)$ of
\S\ref{sec:model}.

\begin{remark}[Physical meaning]\label{rem:physical}
The generators of $\G_P$ correspond to the following operations on $(q_A,q_B)$.
(i) $q_A\mapsto aq_A$, $q_B\mapsto bq_B$ with $a,b\in\Ghat$: a symmetry rotation of each crystal lattice; on
frames, $(L_{a,b},+1)$.
(ii) Rotation of the bicrystal by $\pi$ about an axis in the boundary plane, after which the crystals have exchanged
their roles and the normal is reversed: $(q_A,q_B)\mapsto(q_Bw,q_Aw)$ with $w\in S(\im\HH)$, $w\perp z$; on
frames $(E,+1)$, that is, $(m,t)\mapsto(\cj m,\cj t)$.
(iii) Inversion of the bicrystal in a point of the boundary plane. If $-R_a,-R_b\in P$ the inverted crystals are
the original crystals rotated by $R_a$, $R_b$, in exchanged half-spaces: on frames $(L_{a,b},-1)$ with
$(a,b)\in\Chat\times\Chat$; for centrosymmetric $P$ this includes $I=(\mathrm{id},-1)$, $(m,t)\mapsto(m,-t)$.
(Here the description is re-expressed in a frame whose third axis again points from the first crystal to the
second. An inversion that is a \emph{symmetry} of a given bicrystal exchanges its two crystals and appears in
Table~\ref{tab:types} under type 4.)
Operations (i) and (ii) return the same bicrystal. Operation (iii) returns its mirror image, which is in
general a different structure with the same value of every scalar property.
\end{remark}

\emph{Relation to Johnson and Baird.} The distinction between (i), (ii) and (iii) is the distinction between
structural equivalence and identification of `holoenantiomorphs' (a bicrystal and its mirror image) made in
\cite{JohnsonBaird2026}. Accordingly $\G_P^{\,s}$ is the group of structural equivalences (it depends only on
$G$, since $\G_P^{\,s}=\G_G$) and $\G_P$ the group appropriate to scalar properties; their fundamental zones
are the `structural' and `property' fundamental zones of \cite{JohnsonBaird2026}.

\emph{Relation to Francis et al.} The interchange $(q_A,q_B)\mapsto(q_B,q_A)$ used as `grain exchange' in
\cite{Francis2019} is $(E,-1)$, the composite of (ii) with the inversion $I=(\mathrm{id},-1)$. It belongs to $\G_P$
exactly when $P$ is centrosymmetric, and never to $\G_P^{\,s}$; the exchange of the crystals that preserves the
structure of the bicrystal is (ii).

\emph{The cubic group.} For the cubic rotation group the maps $L_{a,b}$, $L_{a,b}E$ with $a,b$ in the binary
octahedral group form the symmetry group of the $24$-cell extended by its duality, which contains the Weyl group
of type $F_4$ with index $2$ \cite{ConwaySmith2003}.

\subsection{Chirality}\label{sec:chirality}
By Remark~\ref{rem:physical} a configuration is achiral in the sense of \S\ref{sec:pointgroup} exactly
when the bicrystal is structurally equivalent to its mirror image, which is the notion of
\cite{JohnsonBaird2026}. In the present description chirality is thus a property of the isotropy group: $x$ is
achiral exactly when $\G_x$ contains an element with $\epsilon=-1$. Since $\epsilon$ is a homomorphism and the
isotropy groups along an orbit are conjugate, this property is the same for all points of a symmetry stratum,
so that the census of \S\ref{sec:census} counts achiral boundaries stratum by stratum.

The improper operation responsible may be of type 3 (a mirror plane containing the
normal, common to both crystals) or of type 4 (an operation exchanging the crystals, such as a mirror in the
boundary plane). Both occur; the frame $(m,t)=(n,-1)$ of \S\ref{sec:pointgroup}, a rotation by $\pi$ about the
normal, is an example of type 4, and for general $n$ its isotropy group is generated by the reflection in
the boundary plane (see \S\ref{sec:census}).

\subsection{The point groups covered}\label{app:covered}
\begin{remark}[The point groups covered]\label{rem:pointgroups}
Johnson and Baird \cite[\S5.1]{JohnsonBaird2026} note that the octonion parameterization applies most naturally
to the $11$ centrosymmetric classes, and to the $11$ chiral classes for bicrystals of a single enantiomorph. In the
present description the orientation of each crystal is given by a unit quaternion whenever $P$ contains some
improper element, not necessarily the inversion: each coset of $P$ in $\Or(3)$ then meets $\SO(3)$, in a coset of
$G$, so that $\Or(3)/P=\SO(3)/G$. The improper elements of $P$ enter $\G_P$ through the elements with
$\epsilon=-1$ (Definition~\ref{def:Gamma}), and frames keep the sign of $t$, so that $(m,t)$ and $(m,-t)$, the
same misorientation with both normals reversed, are identified only when $\G_P$ relates them. All results of
this paper therefore hold for the $21$ achiral classes, including the ten that are not centrosymmetric (for
these, polar directions can make $(m,t)$ and $(m,-t)$ inequivalent; see \S\ref{sec:census}). For a chiral class,
$\V$ describes bicrystals in which both crystals have the same handedness. Boundaries between crystals of
opposite handedness, such as the Brazil twins of quartz, form a separate copy of $\V$ on which a different
subgroup of $\K$ acts. Its elements can only be rotations about the normal and improper operations that exchange
the crystals, since an operation mapping each crystal to itself must be proper, and a proper operation cannot
exchange crystals of opposite handedness. Theorem~\ref{thm:fix} applies to this group as to any subgroup of
$\K$, but we have not computed its strata.
\end{remark}

\section{Program for the enumeration of symmetry strata}\label{app:code}
The following Python program enumerates the symmetry strata by the algorithm of \S\ref{sec:census} for the $32$ crystallographic point
groups and reproduces Table~\ref{tab:census}. It needs Python~3.9 or later and no library beyond the standard
one. Saved as \texttt{census\_appendix.py}, the command \texttt{python3 census\_appendix.py} prints, for each
point group, its order, the order of $\G_P$, the number of fixed-point sets, the numbers $s_0,s_1,s_2,s_3,s_5$ of
symmetry strata, and $\iota$, $\iota^*$, followed by the totals ($6095$ fixed-point sets, $404$ strata); with
arguments, e.g.\ \texttt{python3 census\_appendix.py m-3m 6/mmm}, it treats the named groups only. The whole run
takes about ten seconds on one processor core.

After the table the program lists the zero-dimensional strata of $m\bar3m$ (and of every group named on the
command line): the five isolated boundaries of Table~\ref{tab:iso-cubic} and the three isolated configurations
of the perfect crystal, the latter marked as such. Each is represented by the frame of smallest rotation angle
in its orbit, and the line gives the order of its symmetry group $H$, the misorientation $m$ scaled so that
$m_0=1$ (its vector part is then $\tan(\theta/2)$ times the rotation axis), the disorientation angle $\theta$ in
degrees, and vectors along the normals $\nA$ and $\nB$, all in exact form; for example
\begin{center}
\texttt{|H| = 12 \ m = (1, 1/3, 1/3, 1/3) \ theta = 60.00 \ n\_A = (1, 1, 1) \ n\_B = (1, 1, 1)}
\end{center}
is the coherent twin.

All arithmetic is exact. An element $(a+b\sqrt2+c\sqrt3+d\sqrt6)/q$ of the field $\Q(\sqrt2,\sqrt3)$ is stored
as the tuple of integers $(a,b,c,d,q)$ with $q>0$ and no common factor, and a subspace of $\R^4$ as its reduced
row echelon basis; both representations are unique, so that every decision is a comparison of tuples of
integers. (The list of isolated boundaries also requires signs of elements of the field, which are determined
exactly; the angle $\theta$ is the only floating-point number printed.) The point groups are generated from the unit quaternions of their generating rotations, with a flag
for improper elements, in the standard settings (principal axis along $z$; a two-fold axis or the normal of a
mirror plane along $x$ or $y$ where one exists). The four parts of the program marked in the comments are the
four steps of the algorithm. In step 4 the orbits are computed with a generating set of the matrix parts of
$\G_P$ (left multiplications by $\Ghat$, the conjugation $E$, and one map $x\mapsto cx\cj c$ with $c\in\Chat$),
and the program checks that the orbits exhaust the fixed-point sets. Triviality of a zero-dimensional
fixed-point set $(\R u,\R w)$ is decided by testing whether the line $\R u$ is spanned by an element of $\Ghat$,
and $\iota^*$ by counting the orbits of the group on the four frames $(\pm u,\pm w)/|\cdot|$, in both cases
without normalizing the vectors. For strata of positive dimension the program prints their numbers only; the
symmetry group of a stratum is obtained from a representative pair $(U,W)$ as in step 4 of the algorithm.

\begin{Verbatim}[fontsize=\scriptsize]
"""Census of the symmetry strata of the space of grain-boundary frames, in exact arithmetic.

For each crystallographic point group P this program prints |P|, the order of Gamma_P, the number
of fixed-point sets, the numbers s0 s1 s2 s3 s5 of symmetry strata of dimension 0, 1, 2, 3, 5, the
number iota of zero-dimensional strata of non-trivial frames, and the number iota* of orbits of
non-trivial isolated points; then the totals (6095 fixed-point sets, 404 strata for all 32 groups).
For m-3m, and for every group named on the command line, it then lists the zero-dimensional strata
(isolated boundaries, and isolated configurations of the perfect crystal): the order of the symmetry
group H; the misorientation m, scaled to m_0 = 1 so that its vector part is tan(theta/2) times the
rotation axis (if m_0 = 0, theta = 180, the first non-zero component is 1); the rotation angle theta
in degrees; and the normals n_A, n_B up to positive scale.

Conventions.  Quaternions are tuples (w, x, y, z) with the Hamilton product; x* is the conjugate.
A unit quaternion q stands for the rotation R_q: v -> q v q*, and a pair (q, f), f = 0 or 1, for
the element (-1)^f R_q of O(3).  With P given as a set of such pairs (containing -q with q), G^ is
the set of q with (q, 0) in P and C^ the set of q with (q, 1) in P.  Gamma_P is the set of pairs
h = (g, eps) where g is the 4 x 4 matrix of x -> a x b* or of x -> a x* b*, with a, b in G^ and
eps = 1, or a, b in C^ and eps = -1; h maps the frame (m, t) to (g m, eps g t).  For such h,
U_h = ker(g - 1) and W_h = ker(g - eps).  A pair (U, W) of subspaces of R^4 is admissible if U = W
and dim U >= 2, or if U, W are orthogonal and non-zero; then F(U, W), the set of frames with m in
U and t in W, has dimension 2 dim U - 3 or dim U + dim W - 2, respectively.  The fixed-point sets
are the F(U, W) for the admissible pairs obtained by intersecting pairs (U_h, W_h) componentwise;
the symmetry strata are the orbits of Gamma_P on them.  A frame (m, t) is trivial if m is in G^.
The boundary-plane normal is the vector part of n_A = t m* in the first crystal and of n_B = m* t in
the second.  Each zero-dimensional stratum is listed by a frame of smallest rotation angle in its
orbit (the disorientation); among these, the one with the largest tuple (m, n_A, n_B) as printed.

Exactness.  All numbers lie in the field k = Q(sqrt2, sqrt3).  An element of k is a tuple of
integers (a, b, c, d, q), q > 0, without common factor, meaning (a + b sqrt2 + c sqrt3 + d sqrt6)/q;
a subspace of R^4 is represented by its reduced row echelon basis.  Both forms are unique, so
every decision is a comparison of tuples of integers.  The list of isolated boundaries also needs
signs of elements of k; these are found exactly, and the angle theta is the only floating-point
number in the output.  Python >= 3.9, standard library only.

Usage:  python3 census_appendix.py [P ...]        (e.g. m-3m 6/mmm; default: all 32 groups)
"""
import sys
from functools import cmp_to_key, lru_cache
from math import acos, degrees, gcd, sqrt

# ---- the field k
def K(a, b=0, c=0, d=0, q=1):
    g = gcd(a, b, c, d, q) * (1 if q > 0 else -1)
    return (a // g, b // g, c // g, d // g, q // g)

O, I = K(0), K(1)
def neg(x): return (-x[0], -x[1], -x[2], -x[3], x[4])

def add(x, y):
    a, b, c, d, p = x
    e, f, g, h, q = y
    return K(a * q + e * p, b * q + f * p, c * q + g * p, d * q + h * p, p * q)

def mul(x, y):
    a, b, c, d, p = x
    e, f, g, h, q = y
    return K(a * e + 2 * b * f + 3 * c * g + 6 * d * h, a * f + b * e + 3 * (c * h + d * g),
             a * g + c * e + 2 * (b * h + d * f), a * h + d * e + b * g + c * f, p * q)

def inv(x):
    # q x = A + B sqrt3 with A = a + b sqrt2, B = c + d sqrt2; A^2 - 3 B^2 = e + f sqrt2 with e, f
    # integers; hence 1/x = q (A - B sqrt3)(e - f sqrt2)/(e^2 - 2 f^2)
    a, b, c, d, q = x
    e, f = a * a + 2 * b * b - 3 * c * c - 6 * d * d, 2 * a * b - 6 * c * d
    return mul(mul((a, b, -c, -d, 1), (e, -f, 0, 0, 1)), K(q, 0, 0, 0, e * e - 2 * f * f))

def s2(a, b):
    """Sign of a + b sqrt2 for integers a, b."""
    if a * b >= 0:
        return (a + b > 0) - (a + b < 0)
    return ((a > 0) - (a < 0)) * ((a * a > 2 * b * b) - (a * a < 2 * b * b))

def sgn(x):
    """Sign of x = (A + B sqrt3)/q with A = a + b sqrt2, B = c + d sqrt2: if A and B have opposite
    signs, it is the sign of A times the sign of A^2 - 3 B^2."""
    a, b, c, d, q = x
    sA, sB = s2(a, b), s2(c, d)
    if sA * sB >= 0:
        return sA or sB
    return sA * s2(a * a + 2 * b * b - 3 * c * c - 6 * d * d, 2 * a * b - 6 * c * d)

# order of tuples of elements of k: first by the first entry, then by the second, ...
ORDER = cmp_to_key(lambda X, Y: next((s for x, y in zip(X, Y) if (s := sgn(add(x, neg(y))))), 0))

def show(v):
    """A tuple of elements of k as text, for example (1, -1+sqrt2, 0, 0)."""
    out = []
    for x in v:
        t = [('+' if n > 0 else '-') + (str(abs(n)) if abs(n) != 1 or not r else '') + r
             for n, r in zip(x, ('', 'sqrt2', 'sqrt3', 'sqrt6')) if n]
        s = ''.join(t).lstrip('+') or '0'
        out.append(s if x[4] == 1 else ('(%s)/%d' if len(t) > 1 else '%s/%d') % (s, x[4]))
    return '(' + ', '.join(out) + ')'

def dot(u, v):
    s = O
    for x, y in zip(u, v):
        if x != O and y != O:
            s = add(s, mul(x, y))
    return s

# ---- quaternions, and the matrices of the maps x -> a x b* and x -> a x* b*
UNIT = [(I, O, O, O), (O, I, O, O), (O, O, I, O), (O, O, O, I)]
def conj(q): return (q[0], neg(q[1]), neg(q[2]), neg(q[3]))

def qmul(p, q):
    w, x, y, z = p
    X, Y, Z = neg(x), neg(y), neg(z)
    return tuple(dot(r, q) for r in ((w, X, Y, Z), (x, w, Z, y), (y, z, w, X), (z, Y, x, w)))

@lru_cache(None)
def mat(a, b, s):
    """Matrix (tuple of rows) of x -> a x b* if s = 1, of x -> a x* b* if s = -1."""
    return tuple(zip(*[qmul(qmul(a, e if s == 1 else conj(e)), conj(b)) for e in UNIT]))

def closure(seed, step):
    """The smallest set that contains seed and, with each x, all elements of step(x)."""
    S, new = set(seed), list(seed)
    while new:
        for y in step(new.pop()):
            if y not in S:
                S.add(y)
                new.append(y)
    return S

# ---- subspaces of R^4 defined over k; each is given an integer identifier
def rref(rows):
    """Reduced row echelon basis of the span of the rows."""
    M, n = [list(r) for r in rows], 0
    for c in range(4):
        p = next((i for i in range(n, len(M)) if M[i][c] != O), None)
        if p is not None:
            M[n], M[p] = M[p], M[n]
            s = inv(M[n][c])
            M[n] = [mul(s, x) for x in M[n]]
            for i in range(len(M)):
                if i != n and M[i][c] != O:
                    f = neg(M[i][c])
                    M[i] = [add(x, mul(f, y)) for x, y in zip(M[i], M[n])]
            n += 1
    return tuple(map(tuple, M[:n]))

SUB, ID = [], {}                      # identifier -> basis, basis -> identifier
def span(rows):
    B = rref(rows)
    if B not in ID:
        ID[B] = len(SUB)
        SUB.append(B)
    return ID[B]

def null(rows):
    """The subspace {x: r . x = 0 for all rows r}; one basis vector for each non-pivot column j."""
    R = rref(rows)
    piv = [next(c for c in range(4) if r[c] != O) for r in R]
    return span([[I if c == j else neg(R[piv.index(c)][j]) if c in piv else O for c in range(4)]
                 for j in range(4) if j not in piv])

@lru_cache(None)
def perp(i): return null(SUB[i])

@lru_cache(None)
def meet(i, j):
    """Intersection of two subspaces: the vectors orthogonal to both orthogonal complements."""
    if i >= j:
        return i if i == j else meet(j, i)
    return null(SUB[perp(i)] + SUB[perp(j)])

@lru_cache(None)
def fix(g, e):
    """ker(g - e) for e = 1 or -1."""
    return null([[add(x, K(-e * (i == j))) for j, x in enumerate(r)] for i, r in enumerate(g)])

@lru_cache(None)
def image(g, i): return span([[dot(r, v) for r in g] for v in SUB[i]])

def sign(g, v):
    """s = 1 or -1 if g v = s v, and 0 if there is no such s."""
    gv = tuple(dot(r, v) for r in g)
    return (gv == v) - (gv == tuple(map(neg, v)))

@lru_cache(None)
def dim(p):
    """Dimension of the fixed-point set F(U, W), p = (U, W); None if p is not admissible."""
    U, W = p
    u, w = len(SUB[U]), len(SUB[W])
    if U == W:
        return 2 * u - 3 if u >= 2 else None
    orthogonal = all(dot(x, y) == O for x in SUB[U] for y in SUB[W])
    return u + w - 2 if orthogonal and u >= 1 and w >= 1 else None

# ---- the 32 point groups in their standard settings, by generators.  R names a rotation of the
#      table ROT, -R the improper element (-1) R: -E is the inversion, -C2z the mirror z -> -z,
#      -C2y the mirror y -> -y.  C3d is the rotation by 2 pi/3 about [111].
H, R2, R3 = K(1, q=2), K(0, 1, q=2), K(0, 0, 1, q=2)       # 1/2, sqrt2/2, sqrt3/2
ROT = dict(E=(I, O, O, O), C2x=(O, I, O, O), C2y=(O, O, I, O), C2z=(O, O, O, I),
           C4z=(R2, O, O, R2), C3z=(H, O, O, R3), C6z=(R3, O, O, H), C3d=(H, H, H, H))
GEN = {'1': '', '-1': '-E', '2': 'C2z', 'm': '-C2z', '2/m': 'C2z -E',
       '222': 'C2z C2x', 'mm2': 'C2z -C2y', 'mmm': 'C2z C2x -E',
       '4': 'C4z', '-4': '-C4z', '4/m': 'C4z -E', '422': 'C4z C2x', '4mm': 'C4z -C2y',
       '-42m': '-C4z C2x', '4/mmm': 'C4z C2x -E',
       '3': 'C3z', '-3': 'C3z -E', '32': 'C3z C2x', '3m': 'C3z -C2y', '-3m': 'C3z C2x -E',
       '6': 'C6z', '-6': '-C6z', '6/m': 'C6z -E', '622': 'C6z C2x', '6mm': 'C6z -C2y',
       '-6m2': '-C6z C2x', '6/mmm': 'C6z C2x -E',
       '23': 'C2z C2x C3d', 'm-3': 'C2z C2x C3d -E', '432': 'C4z C3d', '-43m': '-C4z C3d',
       'm-3m': 'C4z C3d -E'}

def scaled(v):
    """v divided by the absolute value of its first non-zero component."""
    c = next(x for x in v if x != O)
    c = inv(c) if sgn(c) > 0 else neg(inv(c))
    return tuple(mul(c, x) for x in v)

def describe(Gamma, u, w):
    """The frame (m, t) of smallest rotation angle in the orbit of (u, w)/|.|: (theta, text)."""
    c2 = [mul(c, c) for c in (dot(g[0], u) for g, eps in Gamma)]         # c2/|u|^2 = cos^2(theta/2)
    best, cand = max(c2, key=lambda c: ORDER((c,))), []
    for (g, eps), c in zip(Gamma, c2):
        if c == best:
            m, t = [dot(r, u) for r in g], [mul(K(eps), dot(r, w)) for r in g]
            nA, nB = qmul(t, conj(m))[1:], qmul(conj(m), t)[1:]
            m = scaled(m)                                                 # m and -m: same rotation
            cand.append((m if sgn(m[0]) >= 0 else tuple(map(neg, m))) + scaled(nA) + scaled(nB))
    x, (a, b, c, d, q) = max(cand, key=ORDER), mul(best, inv(dot(u, u)))
    theta = 2 * degrees(acos(min(1, sqrt((a + b * 2 ** .5 + c * 3 ** .5 + d * 6 ** .5) / q))))
    return theta, 'm = %s  theta = %5.2f  n_A = %s  n_B = %s' % (
        show(x[:4]), theta, show(x[4:7]), show(x[7:]))

def census(name, detail=False):
    # the point group P: all pairs (q, f) generated by its generators and (-1, 0)
    E = UNIT[0]
    gens = [(ROT[x.lstrip('-')], int(x[0] == '-')) for x in GEN[name].split()]
    gens.append(((neg(I), O, O, O), 0))
    P = closure([(E, 0)], lambda x: [(qmul(q, x[0]), x[1] ^ f) for q, f in gens])
    G, C = [q for q, f in P if f == 0], [q for q, f in P if f == 1]

    # Step 1: the elements (g, eps) of Gamma
    Gamma = [(g, eps) for S, eps in ((G, 1), (C, -1))
             for g in {mat(a, b, s) for a in S for b in S for s in (1, -1)}]

    # Step 2: the admissible elementary pairs (U_h, W_h)
    elem = {(fix(g, 1), fix(g, eps)) for g, eps in Gamma}
    elem = {p for p in elem if dim(p) is not None}

    # Step 3: closure under intersection with elementary pairs; F = the set of fixed-point sets
    F = closure(elem, lambda p: [x for x in ((meet(p[0], U), meet(p[1], W)) for U, W in elem)
                                 if dim(x) is not None])

    # Step 4: orbits of Gamma on F (symmetry strata), and the counts.  The matrices g of Gamma form
    # the group generated by x -> a x (a in G^), x -> x* and, if C^ is not empty, x -> c x c* for
    # one c in C^, because x b* = (b x*)* and C^ = c G^.
    gens = [mat(a, E, 1) for a in G] + [mat(E, E, -1)] + [mat(c, c, 1) for c in C[:1]]
    strata, seen = [], set()          # one fixed-point set from each orbit
    for p in F:
        if p not in seen:
            strata.append(p)
            seen |= closure([p], lambda x: [(image(g, x[0]), image(g, x[1])) for g in gens])
    assert seen == F                  # F is invariant under Gamma
    s = [sum(dim(p) == d for p in strata) for d in (0, 1, 2, 3, 5)]

    # A zero-dimensional F(U, W), U = R u, W = R w, is trivial if u is proportional to an element
    # of G^.  Its points are (+-u/|u|, +-w/|w|); they form 4/|A| orbits of Gamma, where A is the
    # set of pairs of signs (s1, s2) such that some h in Gamma maps (u, w) to (s1 u, s2 w).
    # The symmetry group H of the frame (u, w)/|.| consists of the h with (s1, s2) = (1, 1).
    trivial = {span([q]) for q in G}
    iota, istar, lines = 0, 0, []
    for U, W in strata:
        if dim((U, W)) == 0:
            (u,), (w,) = SUB[U], SUB[W]
            A = [(s1, eps * s2) for g, eps in Gamma if (s1 := sign(g, u)) and (s2 := sign(g, w))]
            if U not in trivial:
                iota, istar = iota + 1, istar + 4 // len(set(A))
            if detail:
                theta, text = describe(Gamma, u, w)
                text += '  (perfect crystal)' * (U in trivial)
                lines.append((-A.count((1, 1)), theta, text))
    return [len(P) // 2, len(Gamma), len(F)] + s + [iota, istar], sorted(lines)

if __name__ == '__main__':
    print('P       |P| |Gamma| f.-p. sets   s0  s1  s2  s3  s5  iota iota*')
    total, listed = [0, 0], []
    for name in sys.argv[1:] or GEN:
        r, lines = census(name, detail=bool(sys.argv[1:]) or name == 'm-3m')
        total = [total[0] + r[2], total[1] + sum(r[3:8])]
        listed += [(name, lines)] if lines else []
        print('%-6s %4d %7d %10d  %3d %3d %3d %3d %3d  %4d %5d' % (name, *r), flush=True)
    print('total: %d fixed-point sets, %d symmetry strata' % tuple(total))
    for name, lines in listed:
        print('\nzero-dimensional strata of %s:' % name)
        for order, theta, text in lines:
            print('|H| = %2d  %s' % (-order, text))
\end{Verbatim}

\bibliographystyle{unsrt}
\bibliography{refs_math}

\begin{thebibliography}{10}

\bibitem{OlmstedFoilesHolm2009I}
D.~L. Olmsted, S.~M. Foiles, and E.~A. Holm.
\newblock Survey of computed grain boundary properties in face-centered cubic
  metals: {I}. {G}rain boundary energy.
\newblock {\em Acta Mater.}, 57:3694--3703, 2009.

\bibitem{Bulatov2014}
V.~V. Bulatov, B.~W. Reed, and M.~Kumar.
\newblock Grain boundary energy function for fcc metals.
\newblock {\em Acta Mater.}, 65:161--175, 2014.

\bibitem{Francis2019}
T.~Francis, I.~Chesser, S.~Singh, E.~A. Holm, and M.~De~Graef.
\newblock A geodesic octonion metric for grain boundaries.
\newblock {\em Acta Mater.}, 166:135--147, 2019.

\bibitem{Chesser2020}
I.~Chesser, T.~Francis, M.~De~Graef, and E.~A. Holm.
\newblock Learning the grain boundary manifold: tools for visualizing and
  fitting grain boundary properties.
\newblock {\em Acta Mater.}, 195:209--218, 2020.

\bibitem{Baird2021}
S.~G. Baird, E.~R. Homer, D.~T. Fullwood, and O.~K. Johnson.
\newblock Five degree-of-freedom property interpolation of arbitrary grain
  boundaries via {V}oronoi fundamental zone framework.
\newblock {\em Comput. Mater. Sci.}, 200:110756, 2021.

\bibitem{Rohrer2023}
G.~S. Rohrer, I.~Chesser, A.~R. Krause, S.~K. Naghibzadeh, Z.~Xu, K.~Dayal, and
  E.~A. Holm.
\newblock Grain boundary migration in polycrystals.
\newblock {\em Annu. Rev. Mater. Res.}, 53:347--369, 2023.

\bibitem{Johnson2026}
O.~K. Johnson, S.~G. Baird, E.~R. Homer, D.~T. Fullwood, and G.~L.~W. Hart.
\newblock Characterization of the grain boundary fundamental zone and
  {B}ayesian modeling of grain boundary energy.
\newblock {\em Acta Mater.}, 321:122792, 2026.

\bibitem{Morawiec2025}
A.~Morawiec.
\newblock Interface-plane parameterization for macroscopic grain boundary
  identification.
\newblock {\em Acta Mater.}, 291:120966, 2025.

\bibitem{SuttonBalluffi1987}
A.~P. Sutton and R.~W. Balluffi.
\newblock Overview no. 61: {O}n geometric criteria for low interfacial energy.
\newblock {\em Acta Metall.}, 35:2177--2201, 1987.

\bibitem{Watanabe2011}
T.~Watanabe.
\newblock Grain boundary engineering: historical perspective and future
  prospects.
\newblock {\em J. Mater. Sci.}, 46:4095--4115, 2011.

\bibitem{JohnsonBaird2026}
O.~K. Johnson and S.~G. Baird.
\newblock Grain boundary chirality and the birotational parameterization.
\newblock {\em Acta Mater.}, 313:122218, 2026.

\bibitem{Bredon1972}
G.~E. Bredon.
\newblock {\em Introduction to Compact Transformation Groups}, volume~46 of
  {\em Pure and Applied Mathematics}.
\newblock Academic Press, New York, 1972.

\bibitem{Michel1971}
L.~Michel.
\newblock Points critiques des fonctions invariantes sur une
  {G}-vari{\'e}t{\'e}.
\newblock {\em C. R. Acad. Sci. Paris S{\'e}r. A--B}, 272:433--436, 1971.

\bibitem{Palais1979}
R.~S. Palais.
\newblock The principle of symmetric criticality.
\newblock {\em Commun. Math. Phys.}, 69:19--30, 1979.

\bibitem{Morawiec2004}
A.~Morawiec.
\newblock {\em Orientations and Rotations: Computations in Crystallographic
  Textures}.
\newblock Springer, Berlin, 2004.

\bibitem{Morawiec2019}
A.~Morawiec.
\newblock A new metric for the space of macroscopic parameters of grain
  interfaces.
\newblock {\em Metall. Mater. Trans. A}, 50:4012--4015, 2019.

\bibitem{Morawiec2019b}
A.~Morawiec.
\newblock On distances between grain interfaces in macroscopic parameter space.
\newblock {\em Acta Mater.}, 181:399--407, 2019.

\bibitem{MasonPatala2019}
J.~K. Mason and S.~Patala.
\newblock Basis functions on the grain boundary space: theory.
\newblock arXiv:1909.11838, 2019.

\bibitem{Olmsted2009}
D.~L. Olmsted.
\newblock A new class of metrics for the macroscopic crystallographic space of
  grain boundaries.
\newblock {\em Acta Mater.}, 57:2793--2799, 2009.

\bibitem{KalonjiCahn1982}
G.~Kalonji and J.~W. Cahn.
\newblock Symmetry constraints on the orientation dependence of interfacial
  properties: the group of the {W}ulff plot.
\newblock {\em J. Phys. Colloq.}, 43:C6--25--C6--31, 1982.

\bibitem{PondVlachavas1983}
R.~C. Pond and D.~S. Vlachavas.
\newblock Bicrystallography.
\newblock {\em Proc. R. Soc. London Ser. A}, 386:95--143, 1983.

\bibitem{Vlachavas1985}
D.~S. Vlachavas.
\newblock Symmetry of bicrystals corresponding to a given misorientation
  relationship.
\newblock {\em Acta Cryst. A}, 41:371--376, 1985.

\bibitem{PatalaSchuh2013}
S.~Patala and C.~A. Schuh.
\newblock Symmetries in the representation of grain boundary-plane
  distributions.
\newblock {\em Philos. Mag.}, 93:524--573, 2013.

\bibitem{Homer2015}
E.~R. Homer, S.~Patala, and J.~L. Priedeman.
\newblock Grain boundary plane orientation fundamental zones and
  structure-property relationships.
\newblock {\em Sci. Rep.}, 5:15476, 2015.

\bibitem{Mackenzie1958}
J.~K. Mackenzie.
\newblock Second paper on statistics associated with the random disorientation
  of cubes.
\newblock {\em Biometrika}, 45:229--240, 1958.

\bibitem{Frank1988}
F.~C. Frank.
\newblock Orientation mapping.
\newblock {\em Metall. Trans. A}, 19:403--408, 1988.

\bibitem{HeinzNeumann1991}
A.~Heinz and P.~Neumann.
\newblock Representation of orientation and disorientation data for cubic,
  hexagonal, tetragonal and orthorhombic crystals.
\newblock {\em Acta Cryst. A}, 47:780--789, 1991.

\bibitem{CahnKalonji1982}
J.~W. Cahn and G.~Kalonji.
\newblock Symmetry in solid state transformation morphologies.
\newblock In H.~I. Aaronson, D.~E. Laughlin, R.~F. Sekerka, and C.~M. Wayman,
  editors, {\em Solid--Solid Phase Transformations (Proceedings of an
  International Conference, Pittsburgh, 1981)}, pages 3--15. The Metallurgical
  Society of AIME, Warrendale, PA, 1982.

\bibitem{CahnKalonji1994}
J.~W. Cahn and G.~Kalonji.
\newblock Symmetries of grain boundary trijunctions.
\newblock {\em J. Phys. Chem. Solids}, 55:1017--1022, 1994.

\bibitem{GratiasPortier1982}
D.~Gratias and R.~Portier.
\newblock General geometrical models of grain boundaries.
\newblock {\em J. Phys. Colloq.}, 43:C6--15--C6--24, 1982.

\bibitem{ConwaySmith2003}
J.~H. Conway and D.~A. Smith.
\newblock {\em On Quaternions and Octonions: Their Geometry, Arithmetic, and
  Symmetry}.
\newblock A K Peters, Natick, 2003.

\bibitem{WolfLutsko1989}
D.~Wolf and J.~F. Lutsko.
\newblock On the geometrical relationship between tilt and twist grain
  boundaries.
\newblock {\em Z. Kristallogr.}, 189:239--262, 1989.

\bibitem{Clarke1983}
F.~H. Clarke.
\newblock {\em Optimization and Nonsmooth Analysis}.
\newblock Wiley-Interscience, New York, 1983.

\bibitem{KrawcewiczMarzantowicz1990}
W.~Krawcewicz and W.~Marzantowicz.
\newblock Some remarks on the {L}usternik--{S}chnirelman method for
  non-differentiable functionals invariant with respect to a finite group
  action.
\newblock {\em Rocky Mountain J. Math.}, 20:1041--1049, 1990.

\bibitem{Armstrong1968}
M.~A. Armstrong.
\newblock The fundamental group of the orbit space of a discontinuous group.
\newblock {\em Proc. Cambridge Philos. Soc.}, 64:299--301, 1968.

\end{thebibliography}
\end{document}